\documentclass[aps,prx,twocolumn,nofootinbib,superscriptaddress,longbibliography,floatfix]{revtex4-2}
\usepackage{graphicx}
\usepackage{xcolor}
\usepackage{bm}
\usepackage{times}
\usepackage{amsmath,amssymb,amsfonts}
\usepackage{amsthm}
\usepackage{mathrsfs}
\usepackage{tikz}
\usepackage{ifthen}            %
\usepackage{enumitem}          %
\setlist{leftmargin=*}
\usetikzlibrary{arrows.meta,positioning,calc,decorations.pathreplacing}
\newcommand{\op}[1]{\operatorname{#1}}

\newcommand\bk{\mathbf{k}}

\newcommand\Tr{\operatorname{Tr}}
\newcommand\eq[1]{Eq.~\eqref{#1}}
\newcommand\dd{\mathrm{d}}
\newcommand\real{\operatorname{Re}}
\newcommand\Pf{\operatorname{Pf}}
\newcommand\ch{\mathrm{ch}}

\renewcommand\cp{\mathbb{C}\mathrm{P}}   %
\newcommand\rp{\mathbb{R}\mathrm{P}}
\newcommand\bH{\mathbb{H}}
\newcommand\bC{\mathbb{C}}
\newcommand\bR{\mathbb{R}}
\newcommand\bZ{\mathbb{Z}}
\newcommand\SO{\mathrm{SO}}
\newcommand\Or{\mathrm{O}}
\newcommand\U{\mathrm{U}}
\newcommand\SU{\mathrm{SU}}
\newcommand\Sp{\mathrm{Sp}}
\newcommand\Spin{\mathrm{Spin}}
\newcommand\Gr{\operatorname{Gr}}
\newcommand\Vol{\operatorname{Vol}}
\newcommand\vol{\operatorname{vol}}
\newcommand\sdg{\sqrt{\det g}}

\newcommand\M{\mathcal{M}}
\newcommand\Mp{\mathcal{M}'}
\newcommand\cmass[1]{\|#1\|}
\theoremstyle{plain}
\newtheorem{theorem}{Theorem}
\newtheorem{proposition}{Proposition}
\newtheorem{lemma}{Lemma}
\newtheorem{corollary}{Corollary}
\theoremstyle{definition}

\theoremstyle{remark}

\usepackage{hyperref}
\definecolor{linkblue}{HTML}{1F4E9C}
\definecolor{citeteal}{HTML}{0F6E7B}
\definecolor{urlindigo}{HTML}{3B4CA8}
\hypersetup{colorlinks=true, 
linkcolor=magenta,
filecolor=linkblue,
citecolor=citeteal,
urlcolor=urlindigo,
  pdftitle={A periodic table of quantum geometric inequalities}, pdfauthor={Hyeongmuk Lim, Junseo Jung, Bohm-Jung Yang},
  pdfsubject={quantum band geometry}}
\definecolor{hm}{rgb}{0.93,0.47,0.2}
\definecolor{cardinal}{rgb}{0.77,0.12,0.23}

\definecolor{draft}{rgb}{0.55,0.42,0.78}

\makeatletter\g@addto@macro\UrlBreaks{\do\_}\makeatother
\newcommand{\script}[1]{\nolinkurl{#1}}
\definecolor{newtext}{HTML}{1F4E9C}

\makeatletter
\newcommand\SMtocsectionsonly{\def\l@subsection##1##2{}\def\l@subsubsection##1##2{}}
\makeatother

\newcommand\smref[1]{\ref{#1}}

\begin{document}

\title{A periodic table of quantum geometric inequalities}

\author{Hyeongmuk \surname{Lim}}
\affiliation{Department of Physics and Astronomy, Seoul National University, Seoul 08826, Korea}
\affiliation{Center for Theoretical Physics (CTP), Seoul National University, Seoul 08826, Korea}
\affiliation{Institute of Applied Physics, Seoul National University, Seoul 08826, Korea}

\author{Junseo \surname{Jung}}
\affiliation{Department of Physics and Astronomy, Seoul National University, Seoul 08826, Korea}
\affiliation{Center for Theoretical Physics (CTP), Seoul National University, Seoul 08826, Korea}
\affiliation{Institute of Applied Physics, Seoul National University, Seoul 08826, Korea}

\author{Bohm-Jung \surname{Yang}}
\thanks{Corresponding author. Email: bjyang@snu.ac.kr}
\affiliation{Department of Physics and Astronomy, Seoul National University, Seoul 08826, Korea}
\affiliation{Center for Theoretical Physics (CTP), Seoul National University, Seoul 08826, Korea}
\affiliation{Institute of Applied Physics, Seoul National University, Seoul 08826, Korea}

\date{\today}

\begin{abstract}
Quantum-geometric inequalities express how strongly topological invariants force Bloch states to vary, but they have largely been established case by case. We classify the bounds over all tenfold symmetry classes, and show that these bounds are instances of one inequality of calibrated geometry: a topological density is the pull-back of a closed form on the classifying space of the local symmetry class, its sharp bound by the quantum-volume element is the comass of that form, and bands that attain the bound everywhere are calibrated. We classify the indecomposable invariant forms on the ten local classifying spaces; each gives a frame-independent local topological density and its bound. The resulting table unifies the known Chern, Euler, Kramers-pair and Dirac-model bounds and adds unstable Euler-type bounds in classes AI, BDI and CI. For every listed form through degree four we determine the comass at all allowed band ranks, and periodic lattice models establish pointwise sharpness; all but one family saturate the inequality throughout the Brillouin zone. Dimensional reduction contracts a parent form to a form of the next class and bounds its comass, with equality exactly when a calibrated parent plane contains the dropped direction and is otherwise tangent to the next classifying space. The bounds constrain the Wannier spread, and with it the optical absorption weight of band insulators and the superfluid weight of flat bands, as well as pumping rates, including the quantum volume required for an axion-angle change along a symmetry-breaking gapped interpolation. Torsion and nonlocal invariants lie outside this differential-form classification.
\end{abstract}

\maketitle

\section{Introduction}
\label{sec:intro}

The Bloch states of an insulator carry two elementary geometric quantities. The quantum metric $g$ measures how fast the occupied states change with momentum, and the Berry curvature $F$ dictates the local phase winding and integrates to topological invariants~\cite{Provost1980,Berry1984,TKNN1982,XiaoChangNiu2010,Yu2025QuantumGeometry}. In a Chern band the two obey, at every momentum,
\begin{equation*}
    \tfrac12|F_{xy}|\ \le\ \sdg\ \le\ \tfrac12\Tr g
\end{equation*}
where $\sdg$ is the area element of the quantum metric~\cite{Roy2014,PeottaTorma2015,OzawaMera2021}.
The bounds control measurable quantities: the spread of Wannier functions~\cite{MarzariVanderbilt1997}, the superfluid weight of flat bands~\cite{PeottaTorma2015,Xie2020,HerzogArbeitman2022}, and optical sum rules~\cite{OnishiFu2024,Yu2025QuantumGeometry}.
Moreover, the investigation of when the equalities are attained is a starting point of the theory of fractional Chern insulators~\cite{Roy2014,JacksonMollerRoy2015,Wang2021exact,Ledwith2020}.

Related inequalities are known for Euler bands and Kramers pairs with space-time inversion symmetry~\cite{KwonYang2024,Lim2026QK,ZhaoWu2026,HwangYuCho2026}; for Dirac models the top-degree topological density is a constant multiple of the quantum volume element~\cite{MeraZhangGoldman2022,vonGersdorffChen2021}.
These results reveal a recurring link between topology and quantum geometry, but leave open a systematic question: which topological densities admit such a bound in each symmetry class, how do the bounds depend on symmetry constraints and band rank, and when can they be saturated? 
We note that the topological invariants themselves are organized by the periodic table of topological insulators and superconductors~\cite{AltlandZirnbauer1997,Schnyder2008,Kitaev2009,Ryu2010}, whose neighboring entries are related by dimensional reduction~\cite{QiHughesZhang2008,Ryu2010}.

\begin{figure}[t]
\centering
\includegraphics[width=\columnwidth]{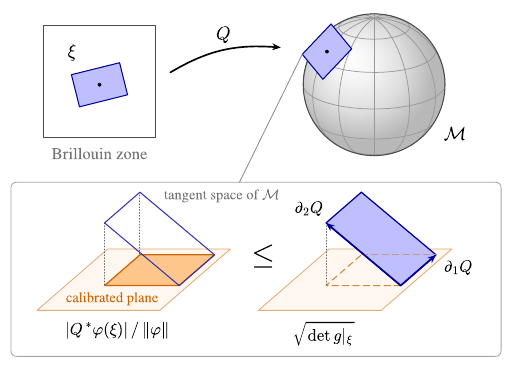}
\caption{\label{fig:scheme}The Bloch map $Q$ sends a plane $\xi$ of momenta to a plane tangent to the classifying space $\M$, depicted as a sphere. Both sides of Eq.~\eqref{eq:comass} are computed from this image plane, redrawn in the box inside the tangent space of $\M$. The quantum volume $\sqrt{\det g|_\xi}$ is the area of the parallelogram spanned by $\partial_1Q$ and $\partial_2Q$ (blue). The shadow on the orange plane illustrates the inequality for a simple, decomposable two-form. For a general calibration, the normalized density is the pairing of the form with the image plane, not a projection onto a fixed calibrated plane. Its magnitude never exceeds the quantum volume, with equality on calibrated image planes.}
\end{figure}

Here we construct the corresponding organization for quantum-geometric bounds. A gapped band defines a map from momentum space into the space $\M$ of flattened Hamiltonians allowed by symmetries acting at fixed momentum [Fig.~\ref{fig:scheme}]. The quantum metric is induced by a natural metric on $\M$, and each symmetry-invariant closed form on $\M$ induces a topological density. The comass of the form, the largest value it takes on a unit plane, is the sharp constant relating the density to the quantum-volume element. Bounds of this kind are the subject of calibrated geometry~\cite{HarveyLawson1982,Palumbo2026calibrated}; Wirtinger's and Kraines's inequalities~\cite{Wirtinger1936,Kraines1966,Berger1972} are classical examples; they underlie the Chern~\cite{MeraOzawa2021} and Kramers-pair~\cite{Lim2026QK} bounds. Because the comass depends only on the form and on $\M$, this approach separates the classification of allowed densities from the determination of their optimal constants.

The result is a table of quantum-geometric bounds associated with differential forms for the ten local symmetry classes. Just as dimensional reduction relates neighboring entries of the topological periodic table, it relates neighboring entries of this table, momentum by momentum. The table covers real-valued differential-form densities; $\mathbb Z_2$ indices, invariants of nested Wilson loops, and Hopf invariants lie outside it (Sec.~\ref{sec:scope}).

Our main results are:
\begin{enumerate}
\item[(i)] \emph{Calibrations as the language of quantum-geometric bounds.} The bounds of Sec.~\ref{sec:review}, and every bound of a topological density by the quantum-volume element, are comass inequalities of closed forms on the classifying space, and the bands that saturate them are calibrated (Sec.~\ref{sec:calibrated}, Table~\ref{tab:dictionary}).
\item[(ii)] \emph{A complete periodic table.} On the ten local classifying spaces, with oriented covers when required, every symmetry-invariant closed form is a linear combination of the listed forms modulo products of lower-degree forms (Proposition~\ref{prop:invariant}). Besides the stable characteristic and winding forms, these include unstable Euler-type forms in classes AI, BDI and CI. The class-CI Lagrangian Euler number describes the real occupied bundle on $C_{2z}\mathcal T$-invariant planes when the required chiral symmetry is also present, as in time-reversal-symmetric superconducting examples~\cite{KobayashiSatoFurusaki2026}.
\item[(iii)] \emph{Sharp constants.} For every listed form through degree four, we determine the comass at all allowed band ranks (Table~\ref{tab:constants}). Periodic models establish pointwise sharpness, and all but one family saturate the pointwise bound at every momentum (Table~\ref{tab:models}); for that family no band does; saturation of an integrated topological bound requires in addition a density of one sign. Where a constant follows from a calibration known in geometry~\cite{GluckMorganZiller1989,Tasaki1985,GluckMackenzieMorgan1995,DadokHarvey1999}, Table~\ref{tab:constants} cites it. A by-product is the bound on the second Chern character of a general complex band without Kramers symmetry: with $r\ge2$ occupied and $s\ge2$ empty bands, $|\ch_2|\le(3/2\pi^2)\sqrt{\det g^{\rm tr}}$ in the trace metric $g^{\rm tr}=rg$, with a sharp constant independent of both ranks (Table~\ref{tab:constants}; SM, Sec.~\smref{sm:ch2}).
\item[(iv)] \emph{Geometric dimensional reduction.} Dimensional reduction of topological invariants drops one Dirac matrix at a time~\cite{Ryu2010}; on the classifying spaces it is the inclusion of the next classifying space as the equator between $J$ and $-J$, the step of Milnor's proof of Bott periodicity~\cite{Milnor1963,Kitaev2009}. We show that it acts on the invariant forms by contraction along the dropped direction: the contracted form is a form of the next class, its comass is bounded by a fixed multiple of the parent comass, and equality holds exactly when a calibrated parent plane contains that direction and is otherwise tangent to the equator (Theorem~\ref{thm:descent}).
\item[(v)] \emph{Observable consequences.} In two dimensions the bounds constrain the Wannier spread, including the known Chern and real Euler bounds~\cite{Roy2014,PeottaTorma2015,Xie2020,JankowskiEuler2025} and their application to the Lagrangian occupied bundle of class CI. They bound polarization and axion pumping rates by swept quantum volume, and the analogous Chern--Simons rates for other forms~\cite{Thouless1983,QiHughesZhang2008}. For example, a gapped interpolation between three-dimensional insulators whose axion angles differ by an odd multiple of $\pi$, with slices of vanishing first Chern numbers, sweeps a trace-metric quantum four-volume of at least $\pi^2/3$, even when it breaks the symmetries that quantize the endpoint angles (Corollary~\ref{cor:pump}).
\end{enumerate}

Section~\ref{sec:review} reviews the known inequalities, Sec.~\ref{sec:dirac} illustrates the steps of the paper on Dirac models, where the density and the reduction are known and every step is explicit, and Sec.~\ref{sec:calibrated} shows that they are one inequality from calibrated geometry. Section~\ref{sec:table} gives the table of inequalities and its constants, Sec.~\ref{sec:reduction} the dimensional reduction, Sec.~\ref{sec:pumping} the Wannier-spread and pump bounds, and Sec.~\ref{sec:discussion} the discussion. Conventions and proofs are in the Supplemental Material (SM)~\cite{SM}.

\section{Quantum geometric inequalities}
\label{sec:review}
This section fixes notation and lists the inequalities that the rest of the paper unifies.

\subsection{Quantum metric and Berry curvature}
\label{sec:qgt}
Let $H(\bk)$ be a gapped Bloch Hamiltonian with $r$ occupied and $s$ empty bands, an $(r+s)\times(r+s)$ matrix for $r+s$ orbitals per unit cell. Let $P(\bk)$ be the projector onto the occupied states and $Q=1-2P$ the flattened Hamiltonian, which has the eigenstates of $H$ with the occupied energies set to $-1$ and the empty ones to $+1$. We call $\bk\mapsto Q(\bk)$ the Bloch map. The quantum metric per occupied state and the non-Abelian Berry curvature are
\begin{equation}
\begin{gathered}
    g_{\mu\nu}=\tfrac1r\real\Tr\big(P\,\partial_\mu P\,\partial_\nu P\big),
\\
    F_{\mu\nu}=iP\,[\partial_\mu P,\partial_\nu P]\,P ,
  \label{eq:gF}
\end{gathered}
\end{equation}
with $\partial_\mu=\partial/\partial k_\mu$~\cite{Provost1980,Yu2025QuantumGeometry}. $F_{\mu\nu}$ is an $r\times r$ Hermitian matrix on the occupied space. The occupied states, the $-1$ eigenspace of $Q(\bk)$, form a vector bundle $E$ of rank $r$, the occupied bundle, whose curvature is $F$; the empty states, the $+1$ eigenspace, form the empty bundle $E^\perp$ of rank $s$. A characteristic form written without argument, such as $\ch_k$, is that of $E$. On a $p$-dimensional plane (a $p$-plane) $\xi$ in momentum space, $g|_\xi$ is the $p\times p$ block of $g$ in a basis of $\xi$, and $\sqrt{\det g|_\xi}$ is its quantum volume element; when $p=d$, the dimension of momentum space, $\Vol_g=\int\sdg\,\dd^dk$ over the Brillouin zone is the quantum volume. The factor $1/r$ makes $g$ the average metric of one occupied state. Part of the literature uses the trace metric $r\,g$, which changes the constants below by powers of $r$ (SM, Sec.~\smref{app:conventions}). The bounds always compare quantities computed in the same Bloch convention. 

Three kinds of symmetry act at fixed momentum and therefore constrain the matrix $Q(\bk)$ itself. They are an antiunitary operator $\mathcal A$ that commutes with $H$, such as $\mathcal{PT}$, the product of inversion $\mathcal P$ and time reversal $\mathcal T$; an antiunitary operator $\mathcal B$ that anticommutes with $H$, such as $\mathcal{CP}$, with $\mathcal C$ the particle--hole operator; and a chiral operator $\mathcal S$. They define the \emph{local} symmetry class~\cite{Kitaev2009,ZhaoSchnyderWang2016,BzdusekSigrist2017} (Table~\ref{tab:local}). Symmetries that relate $\bk$ to $-\bk$, such as $\mathcal T$ alone, do not constrain a single matrix $Q(\bk)$; they relate the Bloch map at $\bk$ and $-\bk$, which restricts invariant momenta and the possible topological numbers. The local class of a $\mathcal T$- and $\mathcal P$-symmetric insulator is therefore fixed by $\mathcal{PT}$: AI for spinless and AII for spinful electrons. A four-dimensional Kramers insulator, for example, has local class AII.

In real symmetry classes we use a convention in which the local antiunitary symmetry is $\bk$ independent; for spatial symmetries such as $\mathcal{PT}$ or $C_{2z}\mathcal T$, this is fixed by the physical orbital positions. This convention must also be used when comparing the bounds with measured polarization or Wannier spread (SM, Sec.~\smref{sm:orbital}).

\subsection{Chern bands}
\label{sec:review_chern}
For a single band in two dimensions, positivity of the quantum geometric tensor gives
\begin{equation}
\tfrac12|F_{xy}|\ \le\ \sdg\ \le\ \tfrac12\big(g_{xx}+g_{yy}\big)
\label{eq:chernbounds}
\end{equation}
at every momentum, so that $\pi|C|\le\Vol_g$ for the Chern number $C=\frac1{2\pi}\int F_{xy}\,\dd^2k$~\cite{Roy2014,PeottaTorma2015,OzawaMera2021}. Equality in the first inequality holds where the band is holomorphic for the complex structure that $g$ induces on the momentum plane, the rotation by a right angle measured with $g$~\cite{MeraOzawa2021}. Every two-band model has this property wherever its Bloch map is nondegenerate~\cite{MeraOzawa2021}, and it attains $\Vol_g=\pi|C|$ when its Berry curvature has one sign; the Haldane model at zero sublattice mass, with orbitals at their honeycomb positions, is an example~\cite{Haldane1988,OzawaMera2021}. Equality in the second inequality requires in addition that $g$ be isotropic. Bands with equality in both are the ideal bands of fractional Chern insulators~\cite{Roy2014,JacksonMollerRoy2015,Wang2021exact,Ledwith2020}; they are holomorphic for the flat complex structure of the Brillouin zone, which is impossible with finite-range hopping~\cite{ZhaoGeRyuYu2026}. 

With $r$ occupied bands the determinant inequality reads 
\begin{equation}
    \left|\frac1{2\pi}\Tr F_{xy}\right|\leq\frac{r}{\pi}\sdg.
  \label{eq:det_rank-r}
\end{equation}
The inequalities of this work generalize \eq{eq:det_rank-r}. Each of them also implies a trace inequality, since $\sqrt{\det g|_\xi}\le(\frac{1}{p}\Tr g|_\xi)^{p/2}$ on a $p$-plane, but such a trace inequality can be an equality only where $g$ is isotropic.

\subsection{Real bands}
\label{sec:review_real}
With $\mathcal{PT}$ symmetry and $(\mathcal{PT})^2=1$ the Bloch Hamiltonian is real in a suitable basis~\cite{BzdusekSigrist2017,AhnParkYang2019}. For two occupied real bands, the Berry curvature between the two real states is $2\pi$ times the Euler density $e$. Its integral, the Euler number $\chi$, is defined when the real occupied bundle is orientable. Adding an occupied band removes the integer Euler invariant as such, although in two dimensions its parity can remain encoded in the stable second Stiefel--Whitney class~\cite{AhnParkYang2019}. Kwon and Yang showed that $|e|\le\sdg/\pi$ at every momentum, so that $\Vol_g\ge\pi|\chi|$~\cite{KwonYang2024}. Combined with $\sdg\le\frac12\Tr g$, the bound gives a lower bound on $\int\Tr g$; lower bounds on the same integral were obtained from optical sum rules~\cite{JankowskiEuler2025} and from Wilson-loop windings~\cite{yu2025universal}.
\begin{table}[tb]
\caption{\label{tab:local}Local symmetry classes: the squares of an antiunitary operator $\mathcal A$ that commutes with $H(\bk)$ and of an antiunitary operator $\mathcal B$ that anticommutes with it (0: absent), the presence of a chiral operator $\mathcal S$, and the classifying space $\M$ (for AII, $r$ and $s$ count bands, i.e.\ twice the Kramers pairs). A superconductor with inversion has $\mathcal B=\mathcal{CP}$, with $\mathcal B^2=+1$ for even-parity and $-1$ for odd-parity pairing, and $\mathcal A=\mathcal{PT}$ if it preserves $\mathcal T$~\cite{BzdusekSigrist2017}; with spin-rotation symmetry its Hamiltonian splits into blocks, of class CI for singlet pairing with $\mathcal T$ and of class C without $\mathcal T$. In rows DIII and CII the chiral block has size $2N$; Table~\ref{tab:constants} instead denotes the size of the block by $N$.}
\begin{ruledtabular}
\begin{tabular}{lcccc}
class & $\mathcal A^2$ & $\mathcal B^2$ & $\mathcal S$ & $\M$\\
\hline
A & 0 & 0 & 0 & $\Gr_r(\bC^{r+s})$\\
AIII & 0 & 0 & 1 & $\U(N)$\\
AI & $+1$ & 0 & 0 & $\Gr_r(\bR^{r+s})$\\
BDI & $+1$ & $+1$ & 1 & $\Or(N)$\\
D & 0 & $+1$ & 0 & $\Or(2N)/\U(N)$\\
DIII & $-1$ & $+1$ & 1 & $\U(2N)/\Sp(N)$\\
AII & $-1$ & 0 & 0 & $\Gr_{r/2}(\bH^{(r+s)/2})$\\
CII & $-1$ & $-1$ & 1 & $\Sp(N)$\\
C & 0 & $-1$ & 0 & $\Sp(N)/\U(N)$\\
CI & $+1$ & $-1$ & 1 & $\U(N)/\Or(N)$\\
\end{tabular}
\end{ruledtabular}
\end{table}
\subsection{Kramers pairs in four dimensions}
\label{sec:review_kramers}
With $(\mathcal{PT})^2=-1$ every band is doubly degenerate. For one Kramers pair, Lim \emph{et al.}~\cite{Lim2026QK} showed that the second Chern density obeys
\begin{equation}
|\ch_2|\le\frac6{\pi^2}\,\sdg ,\qquad \Vol_g\ge\frac{\pi^2}6\,|C_2| ,
\label{eq:kramers}
\end{equation}
with equality where the Bloch map sends the tangent plane to a quaternionic line, the analog of the complex line of a K\"ahler band. They wrote the density as the pull-back of the canonical four-form of quaternionic projective space, the Kraines form (Sec.~\ref{sec:calib_basics}), proved the inequality as its calibration inequality, a quaternionic Wirtinger inequality, and identified the resulting quaternion-K\"ahler structure~\cite{Lim2026QK}. Zhao \emph{et al.}\ derived the bound independently, together with an extension to $\U(2)$ bundles~\cite{ZhaoWu2026}. Hwang, Yu, and Cho also wrote the inequality with the Kraines form and showed that the lowest Landau level on $S^4$ with minimal charge saturates it~\cite{HwangYuCho2026}. References~\cite{ZhaoWu2026,HwangYuCho2026} state the integrated bound as $\op{Vol}_g\geq(2\pi^2/3)|C_2|$ in the trace metric $2g$, whose four-volume element is $4\sdg$, which agrees with Eq.~\eqref{eq:kramers} (SM, Sec.~\smref{app:conventions}).

\section{Dirac models}
\label{sec:dirac}
The paper makes three steps: a topological density is bounded at every momentum by a constant times the quantum volume element, the sharp constant is determined, and the bound descends under dimensional reduction. On Dirac models each step is explicit: the density equals $\kappa_d$ times the volume element (Sec.~\ref{sec:review_dirac})~\cite{MeraZhangGoldman2022,vonGersdorffChen2021}, and the constant descends exactly (Sec.~\ref{sec:equator}). Section~\ref{sec:dirac_leave} states what changes for a general band.

\subsection{Bloch sphere and quantum metric}
\label{sec:dirac_sphere}
The topological hierarchy is generated by the Dirac Hamiltonians~\cite{QiHughesZhang2008,TeoKane2010,Ryu2010}
\begin{equation}
\begin{gathered}
    H_d(\bk) = \sum_{a=1}^{d}\sin k_a\,\Gamma_a+m_d(\bk)\,\Gamma_0,
\\
    m_d=M+\sum_{a=1}^{d}(1-\cos k_a),
  \label{eq:hd}
\end{gathered}
\end{equation}
with mutually anticommuting $\Gamma$'s that square to one. We write $H=\mathbf d\cdot\Gamma$ and $\Gamma(v)=\sum_av_a\Gamma_a$ for a vector $v$. The flattened Hamiltonian is $Q=\Gamma(n)$, with the Bloch vector $n=\mathbf d/|\mathbf d|$, and $P=\frac12(1-\Gamma(n))$ projects onto its $-1$ eigenspace, of dimension $r$, half the size of the $\Gamma$'s. For $-2<M<0$ the Bloch vector has degree $\pm1$. We use the lattice vector $\mathbf d(\bk)=(\sin k_x,\sin k_y,M+2-\cos k_x-\cos k_y)$ of the Qi--Wu--Zhang model~\cite{QiWuZhang2006} and its analogs in other dimensions.

Since $\partial_\mu P=-\frac12\Gamma(\partial_\mu n)$ and $\partial_\mu n\perp n$, Eq.~\eqref{eq:gF} gives
\begin{equation}
    g_{\mu\nu} = \tfrac14\,\partial_\mu n\cdot\partial_\nu n .
\label{eq:diracmetric}
\end{equation}
Here $\Gamma$ consists of $d+1$ mutually anticommuting matrices, so that the Bloch sphere is $S^d$.

\begin{figure}[t]
\centering
\includegraphics[width=\columnwidth]{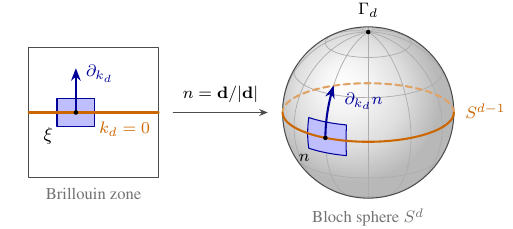}
\caption{\label{fig:dirac}The Bloch map of a Dirac model, drawn for $d=2$. The Bloch vector $n=\mathbf d/|\mathbf d|$ sends a plane $\xi$ of momenta to a patch (blue) of the Bloch sphere $S^d$, which has radius $\frac12$ in the quantum metric, and the slice $k_d=0$ (orange) to the equator $S^{d-1}$, the Bloch sphere of the slice (Sec.~\ref{sec:equator}). The pole is the dropped matrix $\Gamma_d$.}
\end{figure}

For $H=\mathbf d\cdot\Gamma$ the local symmetries are the operators that commute or anticommute with all the $\Gamma$'s it uses, so the local class of a Dirac model is fixed by its matrices. The chain $H_1=\sin k\,\sigma_x+m_1\sigma_z$ is real and anticommutes with $\sigma_y$, so $\mathcal A=K$, the complex conjugation, $\mathcal S=\sigma_y$ and $\mathcal B=\sigma_yK$, with $\mathcal A^2=+1$ and $\mathcal B^2=-1$: class CI. The three Pauli matrices of the Qi--Wu--Zhang model anticommute with $\mathcal B=i\sigma_yK$, $\mathcal B^2=-1$, and the model has no other local symmetry: class C. For irreducible $\Gamma$'s the local class in $d=1,\dots,8$ dimensions is CI, C, CII, AII, DIII, D, BDI and AI, while the global class of the same models, with $\mathcal T$ and $\mathcal C$, is BDI, D, DIII, AII, CII, C, CI and AI~\cite{Ryu2010}. Read from $d=8$ down to $d=1$, the local classes run once around the Bott clock, the cyclic order AI, BDI, D, DIII, AII, CII, C, CI of the eight real classes (A, AIII for the complex ones), one step per dropped dimension.

\subsection{The topological density is the volume element}
\label{sec:review_dirac}
The invariant of a Dirac model is the degree of its Bloch vector, the number of times $n(\bk)$ covers the sphere as $\bk$ runs over the Brillouin zone. Its density is
\begin{equation}
\varrho_d=\frac{\det(n,\partial_1n,\dots,\partial_dn)}{\Vol(S^d)},\qquad \int\varrho_d\,\dd^dk=\deg n ,
\label{eq:rho}
\end{equation}
with the determinant of the $(d+1)\times(d+1)$ matrix whose columns are the vectors listed. The vectors $\partial_\mu n$ are orthogonal to the unit vector $n$, so up to its sign the determinant is the volume of the parallelepiped that they span, which by Eq.~\eqref{eq:diracmetric} is $2^d\sdg$. Hence, at every momentum,
\begin{equation}
\varrho_d=\pm\kappa_d\,\sdg ,\qquad \kappa_d=\frac{2^d}{\Vol(S^d)} ,
\label{eq:cd}
\end{equation}
with the sign of the orientation of the Bloch map: $\kappa_1=\kappa_2=1/\pi$, $\kappa_3=4/\pi^2$, $\kappa_4=6/\pi^2$, $\kappa_5=32/\pi^3$, $\kappa_6=60/\pi^3$, $\kappa_7=384/\pi^4$ and $\kappa_8=840/\pi^4$. Integrated, Eq.~\eqref{eq:cd} gives $\Vol_g\ge|\deg n|/\kappa_d$: a map of degree one covers the volume $2^{-d}\Vol(S^d)$ of the Bloch sphere at least once. For the lattice Dirac models with $d\ge2$, the folds of the Bloch map, where $\varrho_d$ changes sign, make the quantum volume exceed this bound, although $\kappa_d$ is attained pointwise; for $d=1$ the winding density has one sign, and the integrated bound is attained.

For irreducible $\Gamma$'s, $\varrho_d$ is the top topological density of the band~\cite{MeraZhangGoldman2022}: $\ch_{d/2}=\pm\varrho_d$ for even $d$, with $\ch_k=\frac1{k!}\Tr(F/2\pi)^k$ (SM, Sec.~\smref{app:conventions}), and $\nu_d=\pm\varrho_d$ for odd $d$, where the model is chiral and $\nu_d$ is the winding density of its block (Sec.~\ref{sec:stable}).

\subsection{Dimensional reduction}
\label{sec:equator}
Setting $k_d=0$ in \eq{eq:hd} gives $H_{d-1}$. The dropped matrix $\Gamma_d$ anticommutes with $H_{d-1}$ at every momentum, so it is a chiral symmetry of the slice. Together with the symmetries of the parent it moves the class one step around the Bott clock, and the invariant of the parent fixes that of the slice~\cite{Kitaev2009,TeoKane2010,StoneChiuRoy2011}.

The simplest case shows how the relation~\eqref{eq:cd} descends. For the Qi--Wu--Zhang model, $d=2$ with $(\Gamma_1,\Gamma_2,\Gamma_0)=(\sigma_x,\sigma_y,\sigma_z)$ and $\mathbf d=(\sin k_x,\sin k_y,m_2)$, the slice $k_y=0$ is the chain $H_1$ with chiral symmetry $\sigma_y$, a two-band chain of the Su--Schrieffer--Heeger type. On the slice $d_y=\sin k_y=0$, so the Bloch vector lies on the equator $n_y=0$. Write it as $n=(\sin\beta,0,\cos\beta)$, so that $\varrho_1=\partial_x\beta/2\pi$ is the winding density of the chain and $\partial_xn=\partial_x\beta\,(\cos\beta,0,-\sin\beta)$. The derivative in the dropped direction follows from differentiating $n=\mathbf d/|\mathbf d|$,
\begin{equation}
    \partial_\mu n = \frac{\partial_\mu\mathbf d-n\, (n\cdot\partial_\mu\mathbf d)}{|\mathbf d|}.
\label{eq:tilt}
\end{equation}
At $k_y=0$, $\partial_{k_y}\mathbf d=(0,\cos k_y,\sin k_y)=\hat y$, which is normal to $n$, so a step in $k_y$ tilts $n$ off the equator toward $\hat y$ with $\partial_yn=\hat y/|\mathbf d|$. By Eq.~\eqref{eq:diracmetric}, 
\begin{equation}
    g_{xx}=\frac14(\partial_x\beta)^2,\qquad g_{xy}=0,\qquad g_{yy}=\frac{1}{4|\mathbf d|^2}.
  \label{eq:g_diracslice}
\end{equation}
Since $n$, $(\cos\beta,0,-\sin\beta)$ and $\hat y$ form an oriented orthonormal frame, $\det(n,\partial_xn,\partial_yn)=\partial_x\beta/|\mathbf d|$, so Eq.~\eqref{eq:rho} gives $\varrho_2=\varrho_1/2|\mathbf d|$. With $F_{xy}/2\pi=\varrho_2$ (Sec.~\ref{sec:review_dirac}), this gives
\begin{equation}
    \frac{F_{xy}}{2\pi} = \frac{\varrho_1}{2|\mathbf d|},\qquad \sdg=\frac{\sqrt{g_{xx}}}{2|\mathbf d|} ,
\label{eq:qwzslice}
\end{equation}
where $1/2|\mathbf d|=\sqrt{g_{yy}}$ is the quantum speed of the occupied state in the dropped direction, the length per unit momentum of its path in the quantum metric. Dividing out this common factor, the relation $|F_{xy}/2\pi|=\sdg/\pi$ of the parent becomes the relation $|\varrho_1|=\sqrt{g_{xx}}/\pi$ of the chain, with the same constant $\kappa_1=\kappa_2=1/\pi$.

Every Dirac hierarchy works this way. At $k_d=0$, $d_d=\sin k_d=0$, and the slice lies on the equator $n_d=0$ of the Bloch sphere, of which $\hat e_d$, the direction of $\Gamma_d$, is the unit normal (Fig.~\ref{fig:dirac}). The equator is the Bloch sphere $S^{d-1}$ of $H_{d-1}$, and on it $n$ is the Bloch vector $n'$ of $H_{d-1}$, with $|\mathbf d|$ unchanged. By Eq.~\eqref{eq:tilt}:
\begin{itemize}
\item $\partial_{k_d}\mathbf d=\hat e_d$ is normal to $n$, so $\partial_{k_d}n=\hat e_d/|\mathbf d|$: a step in $k_d$ tilts the Bloch vector toward the pole;
\item for $\mu<d$, $\partial_\mu\mathbf d$ has no $\hat e_d$ component, so $\partial_\mu n=\partial_\mu n'$ stays tangent to the equator.
\end{itemize}
In the determinant of Eq.~\eqref{eq:rho} the column $\partial_{k_d}n$ is $\hat e_d/|\mathbf d|$ and no other column has an $\hat e_d$ component, so expanding along it gives 
\begin{equation}
    \det(n,\partial_1n,\dots,\partial_dn)=\pm\frac{1}{|\mathbf d|} \det(n',\partial_1n',\dots,\partial_{d-1}n').
  \label{eq:slice_vol}
\end{equation}
Also, \eq{eq:g_diracslice} generalizes to 
\begin{equation}
    g_{\mu\nu}=g'_{\mu\nu}, \quad g_{\mu d}=0,\quad g_{dd}=\frac{1}{4|\mathbf d|^2}\quad (\mu,\nu<d),
\end{equation}
where $g'$ is the metric of $H_{d-1}$.
Thus $\det g=\det g'/4|\mathbf d|^2$. Dividing \eq{eq:slice_vol} by $\Vol(S^d)$ and using \eq{eq:rho}, the density factorizes as
\begin{equation}
    \varrho_d=\pm\frac{\varrho_{d-1}}{a_d\,|\mathbf d|},\qquad a_d=\frac{\Vol(S^d)}{\Vol(S^{d-1})},
  \label{eq:slice}
\end{equation}
at every momentum of the slice, where $\varrho_{d-1}$ is the density of $H_{d-1}$. The sign depends on the order of the components of $n$, and $1/2|\mathbf d|$ is again the quantum speed in the dropped direction. Dividing Eq.~\eqref{eq:cd} by this speed gives the same relation for the slice, $\varrho_{d-1}=\pm\kappa_{d-1}\sqrt{\det g'}$: the Dirac constants descend exactly,
\begin{equation}
\kappa_{d-1}=\tfrac12\,a_d\,\kappa_d.
\label{eq:kapparec}
\end{equation}

\subsection{Leaving the Bloch sphere}
\label{sec:dirac_leave}
Equation~\eqref{eq:cd} is an equality only because the Bloch map of a Dirac model maps into a sphere. A general band leaves the sphere: its flattened Hamiltonian takes values in the space $\M$ of all flattened Hamiltonians of its local class (Sec.~\ref{sec:maps}), e.g.\ the eight-dimensional $\Gr_2(\bC^4)\supset S^4$ for two occupied among four bands, and its image plane can be any plane tangent to $\M$ (Fig.~\ref{fig:scheme}). In Sec.~\ref{sec:calibrated} we show that the equality~\eqref{eq:cd} then becomes an inequality, whose sharp constant is the comass of the density, the largest value it takes on a unit plane tangent to $\M$. The Dirac value $\kappa_d$ is a lower bound on this constant; it is the constant for the K\"ahler, Kraines and winding forms at the size of the Dirac model, but not for every form of the table (Sec.~\ref{sec:dirac_beyond}). In Sec.~\ref{sec:reduction} we show that the descent~\eqref{eq:kapparec} survives for every band of the next class as an inequality: the constant of the contracted density is at most $\frac12a_d$ times that of the parent, with equality exactly when a calibrated plane contains the dropped direction and is otherwise tangent to the equator.

\section{One inequality}
\label{sec:calibrated}
In this section we show that every inequality of Secs.~\ref{sec:review} and~\ref{sec:dirac} is an instance of one inequality, Eq.~\eqref{eq:comass}. The argument has two steps. A band defines a map from momenta into the space of Hamiltonians allowed by its symmetries (Sec.~\ref{sec:maps}). On that space every topological density is bounded by a constant, its comass, times the quantum volume element (Sec.~\ref{sec:comass}). Bands that saturate the bound are calibrated in the sense of calibrated geometry (Sec.~\ref{sec:calib_basics}).

\subsection{Bands as maps into classifying spaces}
\label{sec:maps}
The flattened Hamiltonians of a local symmetry class (Sec.~\ref{sec:qgt}) form a fixed space $\M$, its classifying space (Table~\ref{tab:local}). In class A, $\M=\Gr_r(\bC^{r+s})$ is the set of $r$-dimensional occupied subspaces. In class AIII a flattened chiral Hamiltonian $Q=\big(\begin{smallmatrix}0&h\\h^\dagger&0\end{smallmatrix}\big)$ is fixed by its flattened block $h\in\U(N)$.

A band is thus a map $\bk\mapsto Q(\bk)$ into $\M$, its Bloch map (Sec.~\ref{sec:qgt}), when the symmetry operators are momentum independent and $Q$ is periodic. With the orbitals at their physical positions, $Q$ can instead be periodic only up to a constant symmetry-preserving rotation, $Q(\bk+\mathbf G)=W_{\mathbf G}Q(\bk)W_{\mathbf G}^{-1}$; the pointwise bounds still hold, but the parity constraints of SM, Proposition~\smref{prop:even} use a periodic $Q$ (SM, Sec.~\smref{sm:orbital_physical}). The space $\M$ carries a natural distance, unchanged by the symmetry-preserving basis-changes, and the quantum metric is this distance measured along the Bloch map~\cite{Provost1980}: the length of a path of momenta in the metric $g$ is the distance traveled by $Q(\bk)$ in $\M$. We normalize the distance on $\M$ so that this holds with $g$ of Eq.~\eqref{eq:gF}; in the language of geometry, $g$ is the pull-back of the metric of $\M$. For Dirac models this gives Eq.~\eqref{eq:diracmetric}. For a chiral Hamiltonian with block $h\in\U(N)$, $g_{\mu\nu}=\frac1{4N}\real\Tr(\partial_\mu h^\dagger\partial_\nu h)$ (SM, Sec.~\smref{app:conventions}).

\subsection{The comass inequality}
\label{sec:comass}
A topological density is likewise a fixed differential form $\varphi$ on $\M$ evaluated along the Bloch map, $Q^*\varphi(\partial_1,\dots,\partial_p)=\varphi(\partial_1Q,\dots,\partial_pQ)$; mathematicians call $Q^*\varphi$ the pull-back of $\varphi$. For example, for a single band $F/2\pi=Q^*\omega/\pi$ with $\omega$ the K\"ahler form of $\cp^{r+s-1}$. The \textit{comass} of a $p$-form is the largest value it takes on a unit $p$-plane~\cite{Federer1969},
\begin{equation}
    \cmass\varphi=\max\{\varphi(e_1,\dots,e_p):\ e_1,\dots,e_p\ \text{orthonormal}\}.
  \label{eq:comassdef}
\end{equation}
For a single band and $\varphi$ normalized so that $Q^*\varphi=\frac12F$, the comass is the constant $1$ of the first inequality in Eq.~\eqref{eq:chernbounds}. On a $p$-plane every $p$-form is a multiple of the volume form, so for any vectors $v_1,\dots,v_p$ spanning the plane, $\varphi(v_1,\dots,v_p)=\varphi(e_1,\dots,e_p)\,|v_1\wedge\dots\wedge v_p|$, with $e_1,\dots,e_p$ an orthonormal basis of the same orientation and $|v_1\wedge\dots\wedge v_p|$ the $p$-volume the vectors span,
\begin{equation}
    |v_1\wedge\dots\wedge v_p|=\sqrt{\det\big[g_\M(v_i,v_j)\big]_{i,j=1}^{p}},
\label{eq:pvolume}
\end{equation}
with $g_\M$ the metric of $\M$, whose pull-back is $g$. As a result, $|\varphi(v_1,\dots,v_p)|\le\cmass\varphi\,|v_1\wedge\dots\wedge v_p|$. 

For example, consider $\varphi=\dd x\wedge\dd y$ in three dimensions. $|\varphi(v_1,v_2)|$ is the area of the shadow that the parallelogram spanned by $v_1$ and $v_2$ casts on the $xy$ plane; it cannot exceed the area of the parallelogram, so $\cmass\varphi\leq1$. The two areas agree for parallelograms in the $xy$ plane (Fig.~\ref{fig:scheme}), so actually $\cmass\varphi=1$. 

Since $g_\M(\partial_iQ,\partial_jQ)=g_{ij}$, Eq.~\eqref{eq:pvolume} gives $|\partial_1Q\wedge\dots\wedge\partial_pQ|=\sqrt{\det g|_\xi}$, so at every momentum and on every $p$-plane $\xi$ of momenta,
\begin{equation}
    \big|Q^*\varphi(\partial_1,\dots,\partial_p) \big|\ \le\ \cmass\varphi\,\sqrt{\det g|_\xi}\,.
\label{eq:comass}
\end{equation}
For a single band with $p=d=2$ and $Q^*\varphi=\frac12F$, Eq.~\eqref{eq:comass} is the first inequality of Eq.~\eqref{eq:chernbounds}. Figure~\ref{fig:scheme} shows how the Bloch map carries a plane of momenta to a plane tangent to $\M$, on which both sides of Eq.~\eqref{eq:comass} are evaluated.
Equation~\eqref{eq:comass} has three consequences.
\begin{itemize}
\item \emph{Universality.} The form $\varphi$ and the distance on $\M$ do not depend on the band. Equation~\eqref{eq:comass} therefore holds for every band of the local symmetry class, at every momentum, and in any dimension. In the complex classes (with an on-site chiral operator in class AIII) it is also independent of the embedding of the orbitals in the unit cell, provided both sides use the same embedding, because a change of embedding moves the Bloch map within $\M$. In the real classes it holds in the convention of Sec.~\ref{sec:qgt}.

\item \emph{Integrated bound.} For closed $\varphi$, $\mathcal N=\int Q^*\varphi$ over the Brillouin zone is a topological number: closedness, $\dd\varphi=0$, implies by Stokes' theorem that the integral does not change under continuous deformations of the Bloch map~\cite{Nakahara2003}, and
\begin{equation}
    |\mathcal N|\ \le\ \int|Q^*\varphi|\ \le\ \cmass\varphi\,\Vol_g .
  \label{eq:intbound}
\end{equation}
A band with invariant $\mathcal N$ has quantum volume at least $|\mathcal N|/\cmass\varphi$. The first step is an equality only if the density does not change sign.
\item \emph{Equality.} Where $\det g|_\xi\ne0$, equality holds at $\bk$ exactly when $\varphi$ attains its comass on the image plane. Such planes are the calibrated planes of the next subsection.
\end{itemize}
Equation~\eqref{eq:comass} has two inputs, a closed form and its comass. Section~\ref{sec:table} determines the forms for all local symmetry classes, and their comass for every form up to four dimensions (Table~\ref{tab:constants}).

\subsection{Calibrated bands}
\label{sec:calib_basics}
A closed form of comass one is called a \emph{calibration}~\cite{HarveyLawson1982}. Dividing a nonzero closed form by its comass gives a calibration, $\varphi/\cmass\varphi$, and Eq.~\eqref{eq:comass} then says that this calibration is at most the quantum volume element on every momentum plane. The quantum-geometric inequality is therefore exactly the defining inequality of calibrated geometry, with the quantum metric as the metric.
A plane is \emph{calibrated} if the calibration equals its volume there, i.e.\ if the comass inequality is an equality on it. Closedness is what makes the definition useful: the integral of the form depends only on topology, so the inequality bounds a topological number by a volume. We call a band calibrated if it saturates Eq.~\eqref{eq:comass} at every momentum. Among all bands of a class with the same invariant, a calibrated band without folds, i.e.\ without points where the Bloch map reverses orientation, has the smallest quantum volume: its Bloch states cover the smallest region of state space that the invariant allows. 

Three classical calibrations underlie the inequalities of Sec.~\ref{sec:review}~\cite{HarveyLawson1982,Federer1969}.
\begin{itemize}
\item \emph{K\"ahler.} On $\cp^{r+s-1}$ the K\"ahler form $\omega$ has comass one (Wirtinger's inequality~\cite{Wirtinger1936}), and its calibrated planes are the complex lines. For a single band $\omega$ pulls back to $\frac12F$, so the first inequality in Eq.~\eqref{eq:chernbounds} is Wirtinger's inequality, and the calibrated bands are the K\"ahler bands~\cite{MeraOzawa2021}.

\item \emph{Kraines.} On a quaternion-K\"ahler manifold, such as the quaternionic projective space of one Kramers pair, the Kraines form $\frac16\sum_A\omega_A\wedge\omega_A$, built from the local triple of K\"ahler forms $\omega_A$, is closed and has comass one; its calibrated planes are the quaternionic lines~\cite{Kraines1966,Berger1972}, \cite[Theorem~8]{Tasaki1985}. For one Kramers pair it pulls back to $\pm\frac{\pi^2}6\ch_2$, so Eq.~\eqref{eq:kramers} is Kraines's inequality.
\item \emph{Winding.} On $\SU(2)$, with the metric $-\frac12\Tr(XY)$ on its Lie algebra of traceless anti-Hermitian matrices, which makes it a unit $S^3$, the three-form $\frac14\Tr(X[Y,Z])$ is the volume form. Since $\SU(2)$ is three-dimensional, this form calibrates its whole tangent space. For a chiral block $h\in\SU(2)$ of class AIII, the pull-back of this form, written with the Maurer--Cartan form $h^{-1}\dd h$, is $-2\pi^2$ times the winding density $\nu_3$.
\end{itemize}
The other entries of the table need other forms. For two real bands the Euler form is the K\"ahler form of the ``Chern basis'' $(u_1\pm iu_2)/\sqrt2$, with $(u_1,u_2)$ a real orthonormal frame of the occupied states: the state $z=(u_1+iu_2)/\sqrt2$ has Berry curvature $\pm2\pi e$ and the same quantum metric as the pair, so the bound $|e|\le\sdg/\pi$ of Sec.~\ref{sec:review_real} is the first inequality in Eq.~\eqref{eq:chernbounds} for $z$. 
The first Pontryagin form needs the forms of Refs.~\cite{GluckMackenzieMorgan1995,DadokHarvey1999}, and the remaining comass values are computed in Sec.~\ref{sec:table} and the SM. Table~\ref{tab:dictionary} summarizes the correspondence between calibrated geometry and band geometry.

\begin{table}[tb]
\caption{\label{tab:dictionary}Calibrated geometry and band geometry.}
\begin{ruledtabular}
\begin{tabular}{ll}
calibrated geometry & band geometry\\
\hline
manifold $\M$, metric $g_\M$ & classifying space, quantum metric\\
closed form $\varphi$ & topological density $Q^*\varphi$\\
comass $\cmass\varphi$ & sharp constant of the bound\\
calibrated plane & momentum where equality holds\\
calibrated submanifold & band with equality at every $\bk$\\
least volume in its class & least quantum volume (no folds)\\
contraction along $\Mp$ & dimensional reduction\\
\end{tabular}
\end{ruledtabular}
\end{table}

\subsection{Dirac planes}
\label{sec:dirac_beyond}
Since the Dirac Hamiltonian $Q(\bk)=\sum_{a=0}^{d} n_a(\bk)\Gamma_a$ lands in the Bloch sphere $S^d\subset\M$, its image plane spanned by $\partial_1Q,\dots,\partial_dQ$ is tangent to the sphere. The operators $R_{ab}=\exp(\frac\theta2\Gamma_a\Gamma_b)$, $a\ne b$, rotate the sphere,
\begin{equation}
    R_{ab}\, \Gamma(n)\,R_{ab}^{-1}=\Gamma(O_{ab}n),
\label{eq:diracrot}
\end{equation}
where $O_{ab}$ rotates $n$ by the angle $\theta$ in the $(n_a,n_b)$ plane: $R_{ab}\Gamma_aR_{ab}^{-1}=\cos\theta\,\Gamma_a-\sin\theta\,\Gamma_b$, $R_{ab}\Gamma_bR_{ab}^{-1}=\sin\theta\,\Gamma_a+\cos\theta\,\Gamma_b$, and the other $\Gamma$ matrices are unchanged. They commute with every operator that commutes with all the $\Gamma$'s or anticommutes with all of them, and therefore with the local symmetries of the model (Sec.~\ref{sec:dirac_sphere}). Hence, they are symmetry-preserving basis-changes. 
An invariant $d$-form $\varphi$ restricted to the sphere is therefore a constant multiple of the volume form of the unit sphere of vectors $n$:
\begin{equation}
\begin{aligned}
    \varphi|_{S^d} &= 
    \frac{\int_{S^d}\varphi}{\Vol(S^d)} \,\dd\op{Vol}_{S^d}
\\
    &= \frac{\int_{S^d}\varphi}{\Vol(S^d)} \,\frac{1}{d!}\, \varepsilon^{a_0a_1\cdots a_d}\,n_{a_0}\, \dd n_{a_1} \wedge\cdots\wedge \dd n_{a_d}.
\end{aligned}
\end{equation}
The Bloch map pulls that volume form back to $Q^{*}(\dd\op{Vol}_{S^d})=\det(n,\partial_1n,\dots,\partial_dn)\,\dd k_1\wedge\dots\wedge\dd k_d$, which is $\Vol(S^d)\,\varrho_d\,\dd k_1\wedge\dots\wedge\dd k_d$ by Eq.~\eqref{eq:rho}. Hence
\begin{equation}
    Q^*\varphi = \Big(\int_{S^d}\varphi\Big)\,\varrho_d\,\dd k_1\wedge\dots\wedge\dd k_d
\label{eq:diracvalue}
\end{equation}
on a Dirac model, where $\int_{S^d}\varphi$ is the integral over its Bloch sphere. By Eqs.~\eqref{eq:cd} and~\eqref{eq:comass}, the Dirac value $\kappa_d|\int_{S^d}\varphi|$ is at most $\cmass\varphi$, with equality exactly when the planes tangent to the Bloch sphere are calibrated. To compare with the comass at a given number of bands, we construct models made of copies of the Dirac model and additional momentum-independent bands. Fixed bands leave the density unchanged and multiply the per-state metric by $r_0/r$ when $r_0$ of the $r$ occupied states move, so they raise the Dirac value by $(r/r_0)^{d/2}$. 
For every entry with $d\le4$ such models attain the comass, except in two cases, listed in Sec.~\ref{sec:howconstants}. First, no Dirac model of the given size exists. A real Dirac model in $d$ dimensions needs $d+1$ anticommuting real symmetric matrices with unit square, which requires matrices of size at least $2,4,8,8$ for $d=1,2,3,4$~\cite{AtiyahBottShapiro1964}. So a real Dirac model in three or four dimensions has eight bands. In the chiral rows the same count applies to the block: in row CI, $h=n_0+i\sum_{a=1}^dn_aX_a$ needs $d$ anticommuting real symmetric $X_a$ with unit square, hence $N\ge8$ for $d=4$, and in row BDI, $h=n_0+\sum_{a=1}^dn_aY_a$ needs $d$ anticommuting real antisymmetric $Y_a$ with $Y_a^2=-1$, hence $N\ge4$ for $d=3$. Second, for the Euler form of four real bands, the second Euler form~\cite{BouhonSecondEuler2024}, and for its counterpart $\bar e$ of the empty bands, the Dirac value is half the comass (Sec.~\ref{sec:euler_real}).

\begin{figure*}[t]
\centering
\includegraphics[width=\textwidth]{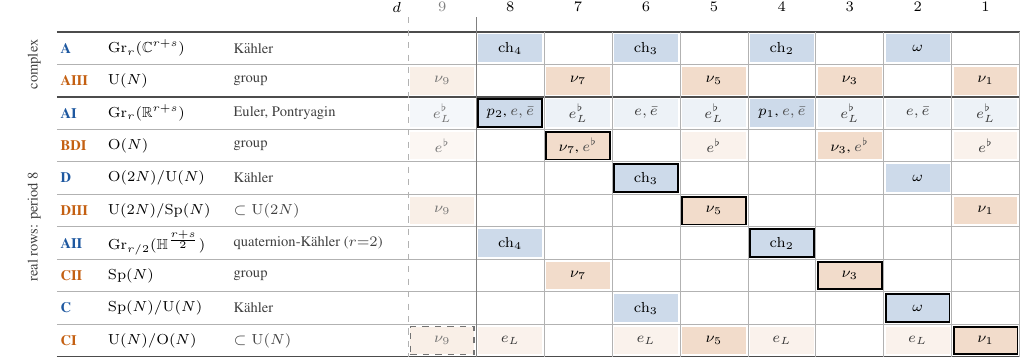}%
\caption{\label{fig:periodic}The periodic table of quantum geometric inequalities. Rows: the ten classifying spaces $\M$, labeled by the local class (blue: Grassmannian type; orange: group type). Columns: the dimension $d$. A cell holds the invariant $d$-forms on $\M$ that are not products of lower-degree forms (rows AI and CI: the Euler forms need an orientation of the real occupied states, Sec.~\ref{sec:unstable}). Each form gives the inequality~\eqref{eq:comass}. Dark cells: stable forms---Chern characters $\ch_k$ [Eq.~\eqref{eq:chk}] (with $\omega\propto\ch_1$ the K\"ahler form, and in row AII $\ch_2$ the Kraines form for one Kramers pair), Pontryagin forms $p_k$ [Eq.~\eqref{eq:pk}], and winding forms $\nu_k$ [Eq.~\eqref{eq:nuk}]. Light cells and gray symbols: unstable forms, the Euler forms $e$, $\bar e$, $e_L$ (Sec.~\ref{sec:unstable}) and their contractions $e^\flat$, $e_L^\flat$ [Eq.~\eqref{eq:contraction}]. Empty cells: no form. The dimension decreases to the right, in the direction of dimensional reduction. Framed cells: the class and dimension of the irreducible Dirac models of Sec.~\ref{sec:dirac}, from AI in $d=8$ to CI in $d=1$; dropping a Dirac matrix moves one framed cell to the right, and contraction maps their forms in the same way (Sec.~\ref{sec:reduction}). Column $d=9$ (faded): the cells of $d=1$ recur, with $\nu_9$ in place of $\nu_1$.}
\end{figure*}
\begin{table*}[t]
\caption{\label{tab:constants}Comass $\cmass\varphi$ of the density $\varphi$ of every entry of Fig.~\ref{fig:periodic} with $d\le4$, normalized so that its integral over a band is the invariant in the third column, in the per-state metric of Eq.~\eqref{eq:gF}: the sharp constant in $|Q^*\varphi|\le\cmass\varphi\,\sdg$. A cell is labeled by its class and by the degree $d$ of the form. The unstable forms $e^\flat$ and $e_L^\flat$ are defined in Sec.~\ref{sec:unstable_chains}. Column ``size": $r$ occupied and $s$ empty bands ($r/2$ and $s/2$ Kramers pairs in row AII), or a chiral block of size $N$; where $s$ is not given, the value holds for every $s$ at which the form exists; the form is nonzero in class D only for $r\ge2$ and in class DIII only for even $N$. For $p_1$, $\mu=\sqrt{3/2}$ if $r=s=3$, $\frac43$ if $\min(r,s)=3<\max(r,s)$ and $\frac32$ if $\min(r,s)\ge4$; for $\min(r,s)=2$, $p_1$ is a product of Euler forms. Last column: the cited works, where the bound is known, or the section of the SM~\cite{SM} that proves it.}
\begin{ruledtabular}
\begin{tabular}{llllll}
cell (class; $d$) & density & integer & size & $\cmass\varphi$ & proved in\\
\hline
\multicolumn{6}{l}{\emph{stable forms}}\\
AIII, DIII, CI; 1 & $\frac1{2\pi i}\Tr(h^{-1}\partial h)$ & winding $\nu_1$ & $N$ & $N/\pi$ & SM, \smref{app:proof_aiii}\\
A, D, C; 2 & $\frac1{2\pi}\Tr F$ & Chern number $C$ & $r$ & $r/\pi$ & Refs.~\cite{Wirtinger1936,Roy2014,OzawaMera2021,MeraOzawa2021}\\
AIII, CII; 3 & $\nu_3$ & winding $\nu_3$ & $\U(N)$, $\Sp(N/2)$ & $\sqrt2\,N^{3/2}/\pi^2$ & Refs.~\cite{Tasaki1985,Palumbo2026calibrated}\\
BDI; 3 & $\nu_3$ & winding $\nu_3$ & $\SO(N)$, $N\ge5$ & $N^{3/2}/2\pi^2$ & Ref.~\cite{Tasaki1985}\\
BDI; 3 & $\nu_3$ & winding $\nu_3$ & $\SO(4)$ & $4/\pi^2$ & SM, \smref{app:proof_cartan3}\\
BDI; 3 & $\nu_3$ & degree of $h$ & $\SO(3)$ & $3\sqrt6/4\pi^2$ & Ref.~\cite{Tasaki1985}\\
AII; 4 & $\ch_2$ & $C_2$ & one Kramers pair & $6/\pi^2$ & Refs.~\cite{Kraines1966,Tasaki1985,Lim2026QK,ZhaoWu2026,HwangYuCho2026}\\
A, AII; 4 & $\ch_2$ & $C_2$ & $r,s\ge2$ & $3r^2/2\pi^2$ & SM, \smref{sm:ch2}\\
AI; 4 & $p_1$ & Pontryagin number & $\min(r,s)=2$ & $r^2/2\pi^2$ & Ref.~\cite{Wirtinger1936}\\
AI; 4 & $p_1$ & Pontryagin number & $\min(r,s)\ge3$ & $r^2\mu/2\pi^2$ & Refs.~\cite{DadokHarvey1999,GluckMackenzieMorgan1995}\\
\hline
\multicolumn{6}{l}{\emph{unstable forms}}\\
AI; 2 & $e$ & Euler number & $r=2$ & $1/\pi$ & Refs.~\cite{Wirtinger1936,KwonYang2024}\\
AI; 2 & $\bar e$ & Euler number (empty) & $s=2$ & $r/2\pi$ & Refs.~\cite{Wirtinger1936,KwonYang2024}\\
AI; 4 & $e$ & Euler number & $r=4$ & $12/\pi^2$ & SM, \smref{sm:euler}\\
AI; 4 & $\bar e$ & Euler number (empty) & $s=4$ & $3r^2/4\pi^2$ & SM, \smref{sm:euler}\\
CI; 2 & $e_L$ & Euler number (Lagrangian) & $N=2$ & $1/\pi$ & SM, \smref{app:proof_ci}\\
CI; 4 & $e_L$ & Euler number (Lagrangian) & $N=4$ & $2\sqrt6/\pi^2$ & SM, \smref{sm:ci4}\\
BDI; 1 & $e^\flat$ & winding & $N=2$ & $1/\pi$ & SM, \smref{sm:topdegree}\\
BDI; 3 & $e^\flat$ & $\deg q_R-\deg q_L$ & $N=4$ & $4/\pi^2$ & SM, \smref{app:proof_cartan3}\\
AI; 1 & $e_L^\flat$ & degree in $\rp^1$ & $r=s=1$ & $1/\pi$ & SM, \smref{sm:topdegree}\\
AI; 3 & $e_L^\flat$ & degree in $\rp^3$ & $r=1$ & $1/\pi^2$ & SM, \smref{sm:topdegree}\\
AI; 3 & $e_L^\flat$ & degree in $\rp^3$ & $s=1$ & $3\sqrt3/\pi^2$ & SM, \smref{sm:topdegree}\\
\end{tabular}
\end{ruledtabular}
\end{table*}
\section{The periodic table}
\label{sec:table}

This section answers, for every symmetry class, the three questions of the introduction: which densities give independent comass inequalities, what the sharp constants are, and when the equalities are attained. Section~\ref{sec:which} shows which forms give independent bounds (Proposition~\ref{prop:invariant}), and Sec.~\ref{sec:scope} what the table therefore contains and what lies outside it. Section~\ref{sec:howconstants} explains how each constant of Table~\ref{tab:constants} is established and where each proof is. Sections~\ref{sec:stable}--\ref{sec:products} then go through the entries: the stable forms, whose constants up to four dimensions are in Table~\ref{tab:constants}; the unstable forms, whose constants up to four dimensions are also all known (Secs.~\ref{sec:euler_real}--\ref{sec:euler_lagrangian} and~\ref{sec:unstable_chains}); and products and several forms of one degree.

\subsection{\texorpdfstring{Invariant forms}{Invariant forms}}
\label{sec:which}
Equation~\eqref{eq:comass} holds for any closed form, and many closed forms give the same topological number.
Which form should be used? In physical terms the answer has two parts. 

First, many closed forms give the same topological number: adding a nonzero exact form $\dd\alpha$ to a density changes it at every momentum but not its integral. Exactly one of them is unchanged by the symmetry-preserving basis-changes $Q\mapsto VQV^\dagger$, the momentum-independent rotations of the orbital basis, which do not change the band physically; for the Chern number it is $\frac1{2\pi}\Tr F$. By Proposition~\ref{prop:invariant}(b) below, its comass inequality is the strongest: for any other density of the same invariant the inequality is the same or weaker.

Second, densities that are products of lower-degree densities, such as $(\Tr F)\wedge(\Tr F)$, need not be listed separately: by Proposition~\ref{prop:invariant}(c) they integrate to zero over every sphere and to polynomials in lower-dimensional invariants over the Brillouin zone, so they carry no new invariant. Their bounds are discussed in Sec.~\ref{sec:products}. The following proposition states this precisely.

\begin{proposition}[Invariant forms]
\label{prop:invariant}
Let $G$ be the identity component of the group of unitary basis-changes $Q\mapsto VQV^\dagger$ that commute with the symmetry operators.
\begin{enumerate}
\item[(a)] Every $G$-invariant form on $\M$ is closed, and the invariant forms correspond one to one to the real cohomology classes of $\M$~\cite{ECartan1929}.
\item[(b)] In each cohomology class the invariant form has the least comass. Its integrated inequality~\eqref{eq:intbound} is therefore the strongest bound on the corresponding topological number.
\item[(c)] A product of invariant forms of positive degree integrates to zero over every sphere $S^d\to\M$, e.g.\ over the Bloch sphere $S^d\subset\M$ of a Dirac model (Sec.~\ref{sec:dirac_sphere}). Over the Brillouin zone torus, its integral is a polynomial in weak (lower-dimensional) invariants, the integrals of the factors over subtori of the Brillouin zone. Conversely, every invariant form that is not a sum of products of lower-degree invariant forms, an indecomposable form, integrates to a nonzero number over some sphere $S^d\to\M$. 
\end{enumerate}
In rows AI and CI the statements refer to forms on the double cover of $\M$, formed by the oriented real occupied subspaces; the Bloch map of a band whose real occupied bundle is orientable lifts to it once an orientation is chosen.
\end{proposition}
Part (a) is \'E.~Cartan's theorem; the proofs are in Sec.~\smref{sm:cohomology} of the SM. We use the identity component because in rows AI and BDI the other components contain orientation-reversing basis-changes, under which the Euler forms of Sec.~\ref{sec:unstable} and their contraction $e^\flat$ (Sec.~\ref{sec:unstable_chains}) change sign; invariance under them would exclude these forms, whose absolute values still give bounds. By part (c), Fig.~\ref{fig:periodic} lists only indecomposable invariant forms, one for each generator of the real cohomology rings of the classifying spaces~\cite{Borel1953,HCartan1950}.

Topological invariants are either stable, surviving the addition of trivial bands~\cite{Schnyder2008,Kitaev2009,Ryu2010}, or unstable, as fragile~\cite{PoWatanabeVishwanath2018,AhnParkYang2019,Cano2018} and delicate~\cite{Nelson2021,Nelson2022} topology. The forms come in the same two kinds. Dark cells of Fig.~\ref{fig:periodic} hold stable forms, which exist for all sufficiently large numbers of bands (Sec.~\ref{sec:stable}). Light cells hold unstable forms, which exist only at fixed numbers of occupied or empty bands (Sec.~\ref{sec:unstable}).
\subsection{\texorpdfstring{Scope of the table}{Scope of the table}}
\label{sec:scope}
The table contains bounds of one type: a topological density that is the pull-back of a closed form on $\M$, bounded by the quantum volume element locally in momentum space. Such a density has two properties:
\begin{enumerate}
\item[(i)] at each momentum it depends only on the projector and its derivatives there, and

\item[(ii)] it depends on the projector alone, not on other operators or a choice of occupied or empty states.
\end{enumerate}
Figure~\ref{fig:periodic} lists the invariant forms of this type on the ten local classifying spaces, determined up to sums of products of lower-degree forms (Proposition~\ref{prop:invariant}(c)), and Table~\ref{tab:constants} gives the comass of every entry with $d\le4$. For the stable forms of higher degree, $\ch_3$, $\ch_4$, $\nu_5$, $\nu_7$ and $p_2$, the comass is, to our knowledge, not known.

The forms of the table bound more than the invariants of the cells. Products and linear combinations of the forms of one cell bound polynomials in weak invariants and pairs of invariants (Sec.~\ref{sec:products}). Momenta can be traded for pump parameters (Sec.~\ref{sec:pumping}), so a $d$-form also bounds the response of a lower-dimensional system driven by several parameters, as in the four-dimensional responses measured with two pump parameters~\cite{Lohse2018,Zilberberg2018}.

The list of bounds is nevertheless not complete, and three kinds lie outside it. First, bounds that violate (i): those obtained from nonlocal Wilson-loop windings, which include $\bZ_2$ indices~\cite{yu2025universal}, from obstructed atomic limits~\cite{HerzogArbeitman2022}, from nested Wilson loops~\cite{LiQinFuLi2026}, and from isoperimetric inequalities for loops~\cite{PaiZhang2025}. Differential forms do not detect torsion invariants such as $\bZ_2$ indices, so an empty cell means only that no form of this type exists; the bands may still be topological. Second, bounds that violate (ii): bounds that use the spectrum of a band-projected operator such as projected spin~\cite{Hung2026,JankowskiSlagerLange2025}, which depend on that operator as well, and bounds on Hopf invariants~\cite{MooreRanWen2008,DengWangShenDuan2013} and the invariants of delicate insulators~\cite{Nelson2021,Nelson2022,LimKimYang2023}, whose densities depend on the chosen frame.
Third, bounds on other parameter spaces. We take the parameter space to be the classifying space in Table~\ref{tab:local}.
Every gapped Hamiltonian of one of the ten local classes becomes a point of $\M$ when flattened, so the forms of Fig.~\ref{fig:periodic}, with their sums and products, give inequalities that hold for every band of that class.
A smaller family of Hamiltonians can lower the constant of a form: on the Bloch sphere of Dirac models a form attains only its Dirac value (Sec.~\ref{sec:dirac_beyond}). Further invariants and bounds come with more structure than one gap: Hamiltonians with several gaps, whose spectral projectors take values in flag manifolds, and chiral bands with one more orbital on one sublattice and a flat band at zero energy, whose occupied states take values in a Stiefel manifold and obey Palumbo's bound on the Dixmier--Douady invariant~\cite{Palumbo2026calibrated}.

\subsection{\texorpdfstring{How the comass values are determined}{How the comass values are determined}}
\label{sec:howconstants}

\begin{table*}[t]
\caption{\label{tab:models}Lattice models that attain the pointwise bounds of Table~\ref{tab:constants} with $d\le4$, one for every entry. Each model is a map $f$ from the Brillouin zone to a sphere or to a product of spheres, followed by a map $\iota$ from there into $\M$. The rows are grouped by $f$; the column $\iota$ gives the flattened Hamiltonian $Q$, or the block $h$ of a chiral one. The Dirac vector in $m$ dimensions is $n(\bk)=\mathbf d/|\mathbf d|\in S^m$ with $\mathbf d=\big(\sin k_1,\dots,\sin k_m,\ M+\sum_{\mu\le m}(1-\cos k_\mu)\big)$ and $-2<M<0$ [Eq.~\eqref{eq:hd}]; it has degree $\pm1$. We write $n=(\mathbf n,n_0)$, with $n_0$ the last component, $a=n(k_1,k_2)$ and $b=n(k_3,k_4)$, and read $n\in S^3$ as the unit quaternion $n_0+n_1i+n_2j+n_3k$. $L_q$ and $R_q$ are the multiplications $x\mapsto qx$ and $x\mapsto x\bar q$ on $\bH=\bR^4$, and $a\cdot L=\sum_ia_iL_{e_i}$ with $(e_1,e_2,e_3)=(i,j,k)$, and likewise $n\cdot L$ and $b\cdot R$. The $\sigma$ are Pauli matrices and the $\Gamma$ the $4\times4$ matrices of Eq.~\eqref{eq:hd}. The blocks $-\mathbf 1$ and $+\mathbf 1$ are momentum-independent occupied and empty bands; they do not change the density. Last column: where pointwise equality holds; equality in the integrated bound requires in addition a density of one sign. The models are explained in SM, Sec.~\smref{sm:models}.}
\begin{center}
\begin{tabular}{lllp{10.4cm}l}
\hline\hline
cell & density & size & $\iota$ & attained\\
\hline
\multicolumn{5}{l}{One sphere: $f=n(\bk)\in S^d$; for $d=1$, $f=e^{ik}\in S^1$}\\
\hline
A; 2 & $\ch_1$ & $r$, $s$ & $Q=(n\cdot\sigma)\oplus(-\mathbf 1_{r-1})\oplus\mathbf 1_{s-1}$ & every $\bk$\\
C; 2 & $\ch_1$ & $r$ & $Q=n\cdot\sigma\otimes\mathbf 1_r$ & every $\bk$\\
D; 2 & $\ch_1$ & $r\ge2$ & $Q=(i\,n\cdot L)\oplus(\sigma_y\otimes\mathbf 1_{r-2})$, with $\mathcal B$ the complex conjugation & every $\bk$\\
A, AII; 4 & $\ch_2$ & $r,s\ge2$ & $Q=(n\cdot\Gamma)\oplus(-\mathbf 1_{r-2})\oplus\mathbf 1_{s-2}$ (AII: $r$, $s$ even) & every $\bk$\\
AI; 4 & $p_1$ & $r,s\ge4$ & $Q=Q_8\oplus(-\mathbf 1_{r-4})\oplus\mathbf 1_{s-4}$, $Q_8$ the real eight-band Dirac model of Eq.~(\ref{eq:dirac8}) & every $\bk$\\
AI; 2, 4 & $e$ & $r=2,4$ & $Q=(2nn^T-1)\oplus\mathbf 1_{s-1}$ & every $\bk$\\
AI; 2, 4 & $\bar e$ & $s=2,4$ & $Q=(1-2nn^T)\oplus(-\mathbf 1_{r-1})$ & every $\bk$\\
AI; 1, 3 & $e_L^\flat$ & $r=1$; $s=1$ & $Q=1-2nn^T$; $Q=2nn^T-1$ & every $\bk$\\
CI; 2 & $e_L$ & $N=2$ & $h=n_0+in_1\sigma_x+in_2\sigma_z$ & every $\bk$\\
AIII, CI; 1 & $\nu_1$ & $N$ & $h=e^{ik}\,\mathbf 1_N$ & every $k$\\
DIII; 1 & $\nu_1$ & $N$ even & $h=e^{ik}\,i\sigma_y\otimes\mathbf 1_{N/2}$ & every $k$\\
BDI; 1 & $e^\flat$ & $N=2$ & $h$ the rotation by the angle $k$ & every $k$\\
AIII, CII; 3 & $\nu_3$ & $\U(N)$, $\Sp(N/2)$ & $h=(n_0+i\mathbf n\cdot\sigma)\oplus\mathbf 1_{N-2}$ & every $\bk$\\
BDI; 3 & $\nu_3$ & $\SO(N)$, $N\ge4$ & $h=L_n\oplus\mathbf 1_{N-4}$ & every $\bk$\\
BDI; 3 & $\nu_3$ & $\SO(3)$ & $h:x\mapsto nx\bar n$ on the imaginary quaternions & every $\bk$\\
BDI; 3 & $e^\flat$ & $N=4$ & $h=L_n$ or $h=R_n$ & every $\bk$\\
\hline
\multicolumn{5}{l}{Two spheres: $f=(a,b)\in S^2\times S^2$}\\
\hline
AI; 4 & $p_1$ & $\min(r,s)=2$ & $Q=\big[-(a\cdot L)(b\cdot R)\big]\oplus(-\mathbf 1_{r-2})\oplus\mathbf 1_{s-2}$ & every $\bk$\\
AI; 4 & $p_1$ & $r\ge5$, $s=3$ & \raggedright $Q=(2P_E-1)\oplus(-\mathbf 1_{r-5})$ on $\bR^8=\mathfrak{su}(3)$, where $P_E$ projects onto $E=\{X\in\mathfrak{su}(3):Xu=0\}$, $u=(\alpha_1\beta_1,\,\alpha_1\beta_2+\alpha_2\beta_1,\,\alpha_2\beta_2)$, and $\alpha$, $\beta$ are the occupied states of $a\cdot\sigma$, $b\cdot\sigma$; $-Q$ for $r=3$, $s\ge5$ & every $\bk$\tabularnewline
\hline
\multicolumn{5}{l}{Cone over $\rp^3$: $f=(\psi,\pm\hat n)$ with $n\in S^4$, $\psi=\frac\pi4(1-n_0)\in[0,\frac\pi2]$, $\hat n=\mathbf n/|\mathbf n|\in S^3$}\\
\hline
CI; 4 & $e_L$ & $N=4$ & $h=e^{i\psi}(1-\hat n\hat n^T)+e^{-3i\psi}\hat n\hat n^T$ & every $\bk$\\
AI; 4 & $p_1$ & $r=s=3$ & \raggedright $Q=e^{\psi J}Q_0e^{-\psi J}$, $Q_0=\mathrm{diag}(-\mathbf 1_3,\mathbf 1_3)$, $J=\big(\begin{smallmatrix}0&-A^T\\A&0\end{smallmatrix}\big)$, $A:y\mapsto\hat ny\bar{\hat n}$ on the imaginary quaternions & every $\bk$\tabularnewline
\hline
\multicolumn{5}{l}{No sphere: $Q$ rotated from $Q_0$ along the $\sin k_\mu$}\\
\hline
AI; 4 & $p_1$ & $r=4$, $s=3$ & \raggedright $Q=e^{G}Q_0e^{-G}$, $G=\big(\begin{smallmatrix}0&-X^T\\X&0\end{smallmatrix}\big)$, $X=\frac1{\sqrt3}\big(\sin k_1\op{Im}L_1+\sin k_2\op{Im}L_i+\sin k_3\op{Im}L_j+\sin k_4\op{Im}L_k\big)$, with $\op{Im}$ the last three rows; $Q\to-Q$ for $r=3$, $s=4$ & $\bk=0$\tabularnewline
\hline\hline
\end{tabular}
\end{center}
\end{table*}
Each value of $\cmass\varphi$ in Table~\ref{tab:constants} is obtained in two steps. First, we prove that for all tangent vectors $v_1,\dots,v_p$ at every point of $\M$
\begin{equation}
    |\varphi(v_1,\dots,v_p)|\le B\,|v_1\wedge\dots\wedge v_p|
\label{eq:upperB}
\end{equation}
for a constant $B$, which by Eq.~\eqref{eq:comassdef} gives $\cmass\varphi\le B$. Second, we give a band whose density attains this bound at some momentum, $|Q^*\varphi|=B\sqrt{\det g|_\xi}$; then $\cmass\varphi\ge B$, so $\cmass\varphi$ is exactly $B$. The proofs of Eq.~\eqref{eq:upperB} are of two kinds, and the last column of Table~\ref{tab:constants} shows which kind each entry is.
\begin{itemize}
\item \emph{Known bounds.} Where the last column cites references, Eq.~\eqref{eq:upperB} is a known inequality, and we only rewrite it in the per-state metric and for the normalization of Table~\ref{tab:constants}, in which the integral of the density is the invariant. Wirtinger's inequality (Sec.~\ref{sec:calib_basics}) gives the Chern entries~\cite{MeraOzawa2021}, the Euler forms of two real occupied or empty bands~\cite{KwonYang2024}, and $p_1$ for two occupied or two empty bands, where $p_1$ is a product of Euler forms. Kraines's inequality gives the entry of one Kramers pair~\cite{Lim2026QK,ZhaoWu2026,HwangYuCho2026}. Tasaki's calibration of compact simple Lie groups by the three-form $\Tr(X[Y,Z])$~\cite[Theorem~5]{Tasaki1985} gives $\nu_3$ on $\U(N)$, $\Sp(N/2)$, $\SO(3)$ and $\SO(N)$ with $N\ge5$. The comass of the first Pontryagin form of real Grassmannians~\cite{DadokHarvey1999,GluckMackenzieMorgan1995} gives $p_1$ for three or more occupied and empty bands. Palumbo obtained the same constants for $\nu_3$ on $\U(N)$ and for the Euler form of four real occupied bands with at least four empty bands~\cite{Palumbo2026calibrated}.

\item \emph{Proofs in the SM.} Where the last column gives a section of the SM, we did not find the bound in the literature, and the SM proves it. Three of these proofs rest on the results above: the Euler forms of four real occupied or empty bands use the spheres that Gluck, Morgan and Ziller showed to be calibrated~\cite{GluckMorganZiller1989} (SM, Sec.~\smref{sm:euler}), $\ch_2$ at every rank uses the comass of $p_1$ (SM, Sec.~\smref{sm:ch2}), and $e_L$ with $N=4$ uses that of $p_1$ for three occupied bands among six (Sec.~\ref{sec:euler_lagrangian}). The others need only linear algebra. Among them are the forms of top degree, $e^\flat$ on $\SO(2)$ and $e_L^\flat$ with $r=1$ or $s=1$. A form whose degree equals the dimension of $\M$ is a constant multiple of the volume form, and every tangent plane is calibrated. The comass is automatically
\begin{equation}
    \cmass{\varphi} = \frac{1}{\op{Vol}(\M)}\left|\int_{\M}\varphi\right|,
\end{equation}
where $\varphi$ is normalized so that $\int_{\M}\varphi$ is an integer (for example, $e_L^\flat$ integrates to one over $\rp^3$). The comass is therefore this integer divided by the volume of $\M$.
\end{itemize}

As for the lower bound, Table~\ref{tab:models} gives for every entry a band with $|Q^*\varphi|=B\sqrt{\det g|_\xi}$: Dirac models with additional momentum-independent bands for the stable forms, and the models of Sec.~\ref{sec:unstable} for the unstable forms. Dirac models, with copies and momentum-independent bands, attain the comass of every entry except $\nu_3$ on $\SO(3)$, $p_1$ with $\min(r,s)\le3$, $e_L$ with $N=4$ and $e_L^\flat$ with $d=3$, where no such model of the given size exists (Sec.~\ref{sec:dirac_beyond}), and $e$ with $r=4$ and $\bar e$ with $s=4$, where they reach half the comass (Sec.~\ref{sec:euler_real}). All but one of the models attain the bound at every momentum. The model for $p_1$ with $(r,s)=(4,3)$ or $(3,4)$ attains it at $\bk=0$, which is enough for $\cmass\varphi=B$; for these sizes no band attains it at every momentum unless its density vanishes identically (SM, Sec.~\smref{sm:models_43}).

In the rest of this section, every numbered statement is followed by the place of its proof, in the SM or in the cited works; the other statements are either computed in the text or taken from the cited works.

\subsection{Stable forms}
\label{sec:stable}
This subsection defines the stable forms of Fig.~\ref{fig:periodic} ; their constants are in Table~\ref{tab:constants}.
The stable forms are of two kinds. On the Grassmannian rows (blue in Fig.~\ref{fig:periodic}) they are characteristic forms in the sense of Chern--Weil theory~\cite{KobayashiNomizu1969,Nakahara2003}, i.e.\ invariant polynomials in the Berry curvature; on the group rows (orange) they are the winding forms of chiral Hamiltonians. (The Euler forms of Sec.~\ref{sec:unstable} are characteristic forms too, but exist only at fixed ranks.)
\begin{itemize}
\item For the complex occupied bundles of rows A, D, AII and C the stable forms are the Chern characters
\begin{equation}
    \ch_k = \frac1{k!}\Tr\left( \frac{F}{2\pi}\right)^k.
\label{eq:chk}
\end{equation}
For a single band $\ch_k\propto\omega^k$ is a product; $\ch_k$ is a new form only when $\min(r,s)\ge k$.
\item On row AI they are the Pontryagin forms $p_k$ of the real occupied bundle $E$, given by
\begin{equation}
\begin{gathered}
    \sum_k p_k=\det\Big(1+\frac{R}{2\pi}\Big),\qquad p_0=1,
\\
    p_1=-\frac1{8\pi^2}\Tr R\wedge R=\ch_2(E\otimes\bC),
  \label{eq:pk}
\end{gathered}
\end{equation}
where $R=u^T\dd P\wedge\dd P\,u$ is the real curvature: $u$ is the $(r+s)\times r$ matrix whose columns form a real orthonormal frame of the occupied states, and $R$ is an $r\times r$ antisymmetric matrix of two-forms. Thus $p_1$ is the same trace four-form as the second Chern density. For even $r$, $p_{r/2}=e^2$, with $e$ the Euler form of Sec.~\ref{sec:unstable}.
\item On the group rows they are the winding forms $\nu_k$, $k$ odd, built from the Maurer--Cartan form $h^{-1}\dd h$ and normalized to integrate to the winding numbers:
\begin{equation}
\nu_{2k-1}=\frac{(k-1)!}{(2k-1)!\,(2\pi i)^k}\Tr\big(h^{-1}\dd h\big)^{2k-1},
\label{eq:nuk}
\end{equation}
which integrates to the winding number of $h$ in $\U(N)$ over a sphere. On the real and quaternionic group rows the form is normalized in the same way to integrate to one over the Dirac spheres of the row; on $\SO(N)$ this is one half of Eq.~\eqref{eq:nuk} for $\nu_3$ ($N\ge4$) and Eq.~\eqref{eq:nuk} itself for $\nu_7$ ($N\ge8$); see Eq.~\eqref{eq:wLR}. On $\SO(3)$, which contains no Dirac sphere (Sec.~\ref{sec:dirac_beyond}), we keep the form of $\SO(N\ge4)$. It integrates to one over $\SO(3)$, so $\int h^*\nu_3$ is the degree of $h$, which is even on $T^3$.
\end{itemize}
On the real row $j$ (AI, BDI, D, DIII, AII, CII, C, CI for $j=0,\dots,7$) a stable $d$-form exists exactly when $d+j\equiv0\pmod4$ (SM, Sec.~\smref{sm:completeness}). These are the $\bZ$ and $2\bZ$ entries of the periodic table of the local class~\cite{Kitaev2009,ZhaoSchnyderWang2016}. Forms see only the torsion-free part of the cohomology, so they miss the $\bZ_2$ entries, and the stable forms recur with period four on the real rows while the spaces recur with period eight.

\subsection{Unstable forms}
\label{sec:unstable}
The only indecomposable cohomology classes of the classifying spaces that are not stable are Euler classes and their contractions~\cite{Borel1953} (SM, Sec.~\smref{sm:completeness}). They give the light cells of Fig.~\ref{fig:periodic} and occur in two rows.
\begin{itemize}
\item \emph{Row AI.} An antiunitary local symmetry $\mathcal A$ with $\mathcal A^2=1$ makes the occupied and empty states real. For even ranks $r$ and $s$ the real occupied and empty bundles carry Euler forms $e$ and $\bar e$ of degrees $r$ and $s$: $e=\Pf(R/2\pi)$, with $\Pf$ the Pfaffian, $(\Pf R)^2=\det R$, with the real curvature $R$ of Eq.~\eqref{eq:pk}, and $\bar e$ the same for the empty states. Adding one occupied band makes $r$ odd and removes $e$; adding one empty band removes $\bar e$; at $d=2$ this is the fragility of the Euler class~\cite{AhnParkYang2019}.
\item \emph{Row CI.} The band has in addition a chiral symmetry $\mathcal S$ with $\mathcal{AS}=-\mathcal{SA}$. The real operator $i\mathcal S$ maps the real occupied states onto the real empty states. In geometric terms the real occupied states form a Lagrangian bundle for the symplectic form $\langle u,i\mathcal Sv\rangle$. Its Euler form $e_L$, again $\Pf(R/2\pi)$, has degree $r$; its curvature is written out in Sec.~\ref{sec:euler_lagrangian}. Its integral is the Euler number of the real occupied bundle; we call it the Lagrangian Euler number $\chi_L$.
\end{itemize}
Dimensional reduction (Sec.~\ref{sec:unstable_chains}) produces the remaining light cells, $e^\flat$ on row BDI and $e_L^\flat$ on row AI. Like $e_L$, these disappear when a band of either kind is added. The Euler forms change sign under reversal of orientation, so they apply to bands whose real occupied or empty bundle is orientable.\footnote{Rows AI and CI of Fig.~\ref{fig:periodic} are drawn for the oriented double covers. In row CI the bundle is orientable exactly when the winding of $\det h$ is even along every cycle, with $h$ the block of $Q$ between the eigenspaces of $\mathcal S$; this winding is the Maslov index~\cite{Arnold1967}. The contracted forms need no orientation.}

The unstable forms differ from the stable ones in one respect: their degree equals the rank of the bundle. The Euler form $e$ of $r$ real occupied bands is an $r$-form, so the cell AI;\,$d$ concerns bands with exactly $r=d$ real occupied bands, and the cell CI;\,$d$ concerns chiral blocks of size $N=d$. The comass values, derived below, are
\begin{equation}
\begin{aligned}
\cmass e&=(2m-1)!!\Big(\frac m\pi\Big)^m &&(r=2m),\\
\cmass e&=\frac1\pi\ \ (r=2),\qquad \frac{12}{\pi^2}\ \ (r=4),\\
\cmass{e_L}&=\frac1\pi\ \ (N=2),\qquad \frac{2\sqrt6}{\pi^2}\ \ (N=4).
\end{aligned}
\label{eq:unstableconst}
\end{equation}

The two constants for $N=4$ differ because the Lagrangian condition keeps a class-CI band away from the planes calibrated by $e$ (Sec.~\ref{sec:euler_lagrangian}).

\subsubsection{Euler forms of real bands}
\label{sec:euler_real}
For $r=2m$ real occupied bands the Euler form is the Pfaffian of the real curvature $R$ of Eq.~\eqref{eq:pk}, an $r\times r$ antisymmetric matrix of two-forms. For two and for four bands,
\begin{equation}
\begin{aligned}
    e&=\frac{R_{12}}{2\pi} &&(r=2),\\
    e&=\frac{R_{12}\wedge R_{34}-R_{13}\wedge R_{24}+R_{14}\wedge R_{23}}{4\pi^2} &&(r=4).
\end{aligned}
\label{eq:eulerdef}
\end{equation}
In four dimensions $e$ is the second Euler form~\cite{BouhonSecondEuler2024}. The constant of its bound, $|e|\le\cmass e\,\sdg$, is known for every even number of bands and every number of empty bands:
\begin{proposition}[Euler form of real bands; calibrated planes: Ref.~\cite{GluckMorganZiller1989}]
  \label{prop:euler4}
For $r=2m$ occupied real bands and any $s\ge1$ empty bands, $\cmass e=(2m-1)!!\,(m/\pi)^m$. For $r\ge4$ the calibrated planes are exactly the tangent planes of the spheres $S^r\simeq\widetilde\Gr_r(\bR^{r+1})\subset\widetilde\Gr_r(\bR^{r+s})$.
\end{proposition}
Here $\widetilde\Gr$ is the Grassmannian of oriented subspaces; an oriented $r$-dimensional occupied space in $\bR^{r+1}$ is fixed by its unit normal, the empty state, so these Grassmannians are spheres. The proof is in SM, Sec.~\smref{sm:euler} (Theorem~\smref{thm:euler}). In band terms, the tangent planes of these spheres are the momenta at which all occupied states move into one real empty state $|v\rangle$. With a real orthonormal frame $|u_1\rangle,\dots,|u_r\rangle$ of the occupied states,
\begin{equation}
    (1-P)\,\partial_\mu P\,|u_a\rangle=w_{\mu a}\,|v\rangle,\qquad \mu,a=1,\dots,r,
\label{eq:eulersat}
\end{equation}
with real numbers $w_{\mu a}$. For $r\ge4$ a band saturates the bound at a momentum with $\sdg\ne0$ exactly when Eq.~\eqref{eq:eulersat} holds there.

Two kinds of models show what happens. The model $H=2nn^T-1$ with $n\in S^r$ has the single empty state $n$, satisfies Eq.~\eqref{eq:eulersat} at every momentum, and has $|e|=\cmass e\,\sdg$ and $\chi=2\deg n$ (Table~\ref{tab:models}); for $r=2$ these models saturate the bound of Kwon and Yang~\cite{KwonYang2024}. Dirac models do not satisfy Eq.~\eqref{eq:eulersat} for $r\ge4$. In the real Dirac model with eight bands,
\begin{equation}
\begin{gathered}
    H=\sum_{a=1}^4\sin k_a\,G_a+m_4\,G_0,
\\
    m_4=M+\sum_{a=1}^4(1-\cos k_a),
\\
    G_0=\begin{pmatrix}0&\mathbf 1_4\\ \mathbf 1_4&0\end{pmatrix},\quad
    G_4=\begin{pmatrix}\mathbf 1_4&0\\ 0&-\mathbf 1_4\end{pmatrix},
\\
    G_a=\begin{pmatrix}0&L_a\\ L_a^T&0\end{pmatrix},
\label{eq:dirac8}
\end{gathered}
\end{equation}
with the anticommuting real antisymmetric matrices $L_1=\mathbf 1\otimes i\sigma_y$, $L_2=i\sigma_y\otimes\sigma_z$, $L_3=i\sigma_y\otimes\sigma_x$ that square to $-\mathbf 1_4$, each momentum derivative maps the four occupied states onto all four empty states, and the model attains only the Dirac value of Sec.~\ref{sec:dirac_beyond},
\begin{equation}
    |e|=\kappa_4\,\sdg=\frac6{\pi^2}\,\sdg=\frac12\,\cmass e\,\sdg .
\end{equation}
For $r=2$, instead, the Dirac value $\kappa_2=1/\pi$ is the comass.

\subsubsection{The Lagrangian Euler form}
\label{sec:euler_lagrangian}
A class-CI band is a class-AI band with an additional chiral symmetry, and $e_L$ is the restriction of the Euler form $e$ to the Lagrangian Grassmannian $\U(N)/\Or(N)$, a submanifold of $\Gr_N(\bR^{2N})$ of dimension $N(N+1)/2$. The two forms $e,e_L$ give the same topological invariant for a given band, but must be distinguished, since for $N\ge4$ the comass on the submanifold is smaller, as shown below.

In local class CI choose $\mathcal S=\rho_z$ and $\mathcal A=\rho_xK$, with Pauli matrices $\rho$. Then $H=\big(\begin{smallmatrix}0&b\\b^\dagger&0\end{smallmatrix}\big)$ with $b=b^T$, and the flattened block $h=b(b^\dagger b)^{-1/2}$ is symmetric and unitary. Write $h=VV^T$. The columns of $V$ form a real frame of the Lagrangian occupied bundle, and $V^{-1}\partial_\mu V=B_\mu+iX_\mu$ with $B_\mu$ real antisymmetric and $X_\mu$ real symmetric (SM, Sec.~\smref{sm:realgr}). The matrix $X_\mu$ collects the amplitudes with which the occupied states move along $k_\mu$ into the empty states, written in the basis of empty states that $i\mathcal S$ pairs with the occupied frame. In these variables
\begin{equation}
R=X\wedge X,\qquad g_{\mu\nu}=\tfrac1N\Tr(X_\mu X_\nu).
\label{eq:ciX}
\end{equation}
Hence $\Tr R^k=\Tr X^{2k}=0$: all Pontryagin forms~\eqref{eq:pk} vanish identically on row CI.

For $N=2$, $h=e^{i\alpha}(m_0+im_1\sigma_x+im_2\sigma_z)$ with $m\in S^2$. The Euler form $e_L$ is the area form of the sphere of $m$ and does not involve $\alpha$, while the phase $\alpha$, with $e^{2i\alpha}=\det h$, adds to the metric (SM, Sec.~\smref{app:proof_ci}). Hence
\begin{equation}
|e_L|\le\frac1\pi\,\sdg,
\label{eq:eLN2}
\end{equation}
with equality exactly when $\dd\alpha\wedge\dd m=0$: the whole deficit comes from the phase of $\det h$. The model of Table~\ref{tab:models} has $\alpha=0$ and $\chi_L=\pm1$, and attains the bound at every momentum.

For $N=2$ the integer is the Euler class of $4\times4$ Bogoliubov--de Gennes Hamiltonians with $C_{2z}\mathcal T$ studied by Kobayashi, Sato and Furusaki~\cite{KobayashiSatoFurusaki2026}: on a $C_{2z}\mathcal T$-invariant plane of $^3$He-B, $\mathcal A=C_{2z}\mathcal T$ and the chiral operator $\mathcal{TC}$ give class CI. A Zeeman field breaks $\mathcal T$ and with it $\mathcal S$; if it keeps $C_{2z}\mathcal T$, the band is in row AI, and the same Euler number obeys the bound of $e$.

For $N=4$ the Lagrangian constraint sharpens the bound to
\begin{equation}
|e_L|\le\frac{2\sqrt6}{\pi^2}\,\sdg=\frac1{\sqrt6}\cdot\frac{12}{\pi^2}\,\sdg ,
\label{eq:eLN4}
\end{equation}
below the constant $12/\pi^2$ of row AI. In the variables of Eq.~\eqref{eq:ciX}, a plane calibrated by $e$ consists of the matrices $X=vw^T$ with one fixed unit vector $v$: every occupied state moves into the single empty state paired with $v$, as in Eq.~\eqref{eq:eulersat}. Such a matrix is symmetric only for $w\parallel v$, so no tangent plane of the Lagrangian Grassmannian is calibrated by $e$. The value $2\sqrt6/\pi^2$ comes from the comass of the first Pontryagin form of $\widetilde\Gr_3(\bR^6)$~\cite{GluckMackenzieMorgan1995}, which equals $2e_L$ under the isomorphism $\SU(4)/\SO(4)\cong\widetilde\Gr_3(\bR^6)$ (SM, Sec.~\smref{sm:ci4}). As for $N=2$, $e_L$ does not involve the phase of $\det h$, which only adds to the metric, and equality with $\sdg\ne0$ requires $\dd\arg\det h=0$.

\subsection{Products and several forms of one degree}
\label{sec:products}
Products and sums of products of forms add no cells to the table, but they add bounds: a product of invariant forms is again closed and invariant, so Eq.~\eqref{eq:comass} applies to it; integrated, it bounds a polynomial in weak (lower-dimensional) invariants by the quantum volume [Proposition~\ref{prop:invariant}(c)]. 
However, the comass of such a composite form is not fixed by those of its factors. The comass of a product obeys~\cite{Federer1969}
\begin{equation}
\cmass{\alpha\wedge\beta}\le\binom{p+q}{p}\cmass\alpha\,\cmass\beta
\label{eq:federerprod}
\end{equation}
for a $p$-form $\alpha$ and a $q$-form $\beta$, but the equality need not hold in general.

For instance $\omega^k/k!$, not $\omega^k$, is a calibration for $k\geq2$~\cite{Federer1969}. Since $\omega^2/2$ has comass one, $\cmass{\omega\wedge\omega}=2$, while the inequality gives $\binom42\cmass\omega^2=6$. For a single band in four dimensions, $\ch_2=\frac12\ch_1^{\,2}$, and Wirtinger's inequality for $\omega^2/2$ with $\omega=\frac12F$ gives
\begin{equation}
    \Big|\int\ch_2\Big|=\big|C_{12}C_{34}-C_{13}C_{24}+C_{14}C_{23}\big|\le\frac{\Vol_g}{\pi^2},
\label{eq:pfaffbound}
\end{equation}
with $C_{ij}$ the Chern numbers of the coordinate two-tori. This bounds a polynomial in weak invariants by the four-dimensional quantum volume. It does not follow from the two-dimensional bounds: by Fischer's inequality~\cite{HornJohnson2013} $\det g\le\det g^{(12)}\det g^{(34)}$, with $g^{(12)}$ and $g^{(34)}$ the blocks of $g$ on the $(k_1,k_2)$ and $(k_3,k_4)$ planes, the four-volume element is at most the product of the two area elements.

A cell of Fig.~\ref{fig:periodic} can hold several independent forms of one degree, such as $e$ and $p_1$ on row AI, and a form can share its degree with a product, such as $\ch_2$ and $\ch_1^{\,2}$ on row A in four dimensions. Every linear combination of them has its own comass, and a band with given invariants obeys all the resulting bounds; together they can be stronger than the bounds of the separate forms~\cite{Federer1969}. These joint bounds are not needed for the comass of any single entry of Table~\ref{tab:constants}. For four real occupied bands, $e$ and $p_1$ are the difference and the sum of two Kraines forms; Palumbo identified these combinations and obtained the resulting joint bound for at least four empty bands~\cite{Palumbo2026calibrated}. For every number $s\ge2$ of empty bands, a band with Euler number $\chi$ and Pontryagin number $P_1$ has
\begin{equation}
    \Vol_g\ge\frac{\pi^2}{12}\max\Big\{\frac{|P_1|}{c_s},\ |\chi|+\frac12|P_1|\Big\},
  \label{eq:jointAI}
\end{equation}
with $c_s=\frac23$, $\frac89$ and $1$ for $s=2$, $3$ and $s\ge4$. For four complex bands, two occupied and two empty,
\begin{equation}
\begin{aligned}
\Vol_g&\ge\frac{\pi^2}{24}\max\big\{3|N_1|,\ 4|C_2|+|N_1|\big\},\\
N_1&=\int\ch_1^{\,2}\\
&=2\,(C_{12}C_{34}-C_{13}C_{24}+C_{14}C_{23}),
\end{aligned}
\label{eq:jointA}
\end{equation}
where $N_1$ is an even integer. The second combines Wirtinger's inequality with the bound of Zhao \emph{et al.}\ for the occupied and the empty pair (SM, Sec.~\smref{sm:d4}).
The eight-band real Dirac model~\eqref{eq:dirac8} shows that such bounds can be sharp. It has $|\chi|=1$ and $|P_1|=2$ and saturates both the Pontryagin bound $|p_1|\le(12/\pi^2)\sdg$ and the joint bound~\eqref{eq:jointAI} at every momentum, so a covering of its Bloch sphere without folds has the least quantum volume, $\pi^2/6$, that these two invariants allow, although its Euler density is only half of the Euler bound of Sec.~\ref{sec:euler_real} (SM, Sec.~\smref{sm:d4}).

\section{Dimensional reduction}
\label{sec:reduction}
Recall how a Dirac model reduces (Sec.~\ref{sec:equator}): setting $k_d=0$ removes the matrix $\Gamma_d$, which becomes a chiral symmetry of the slice, so the slice is a Dirac model of the next class in $d-1$ dimensions. The invariant of the parent fixes that of the slice~\cite{QiHughesZhang2008,Ryu2010,Chiu2016}. On the Bloch sphere $S^d$ the slice lies on the equator $S^{d-1}$ (Fig.~\ref{fig:dirac}), whose unit normal is the direction of $\Gamma_d$, and a step in $k_d$ moves the Bloch vector along this normal. Expanding the density along the normal gives $\varrho_d=\pm\varrho_{d-1}/(a_d|\mathbf d|)$, Eq.~\eqref{eq:slice}, so the Dirac constants descend, $\kappa_{d-1}=\frac12a_d\kappa_d$.

This section replaces the Bloch sphere by $\M$ and the Dirac density by any invariant form (Theorem~\ref{thm:descent}): every invariant form of a class contracts to an invariant form of the next class, the comass of the contracted form is at most a fixed multiple of the parent comass, and equality descends with the calibrated planes. The constants of Table~\ref{tab:constants} are obtained directly (Sec.~\ref{sec:howconstants}); the theorem relates the constants of neighboring entries. Section~\ref{sec:contraction} states it, and Sec.~\ref{sec:extension} applies it to bands through dimensional extension.

\subsection{Statement: contraction on classifying spaces}
\label{sec:contraction}
\begin{figure}[t]
\centering
\includegraphics[width=\columnwidth]{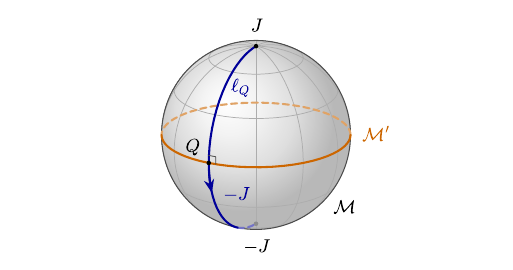}
\caption{\label{fig:reduction}Dimensional reduction, with the classifying space $\M$ depicted as a sphere as in Fig.~\ref{fig:scheme}. The flattened Hamiltonians $Q$ that anticommute with a fixed $J$ form the equator $\Mp$ (orange), the classifying space of the next class. The shortest paths from $J$ to $-J$ (gray meridians) cross $\Mp$ at right angles; the path $\ell_Q$ through $Q$ (blue) has velocity $-J$ there. For a Dirac model, $J=\Gamma_d$ and the equator of its Bloch sphere (Fig.~\ref{fig:dirac}) lies in $\Mp$.}
\end{figure}

Fix a flattened Hamiltonian $J$ of the parent class; for Dirac models it is the dropped matrix (Sec.~\ref{sec:equator}). The flattened Hamiltonians of the next class form the equator of $\M$ seen from $J$ [Fig.~\ref{fig:reduction}],
\begin{equation}
    \Mp=\{Q\in\M:\ QJ=-JQ\},
  \label{eq:Mprime}
\end{equation}
which is nonempty only at half filling, $r=s$, and is the classifying space of the next class~\cite{Kitaev2009}. 
For $Q\in\Mp$ the curve $\ell_Q(t)=J\cos t+Q\sin t$ is a shortest path from $J$ to $-J$; Sec.~\ref{sec:extension} uses these paths. Every point of $\Mp$ is thus a midpoint of shortest paths from $J$ to $-J$, at equal distance from both, as the equator of a sphere is the set of midpoints between its poles.\footnote{In the mathematical literature $\Mp$ is the centriole of $J$ and $-J$~\cite{Quast2013}. That the $\ell_Q$ are all the shortest paths is the first step of Bott's proof of periodicity in Milnor's form~\cite{Bott1959,Milnor1963}.} A tangent vector of $\M$ at $Q$ is a small change $\delta Q$ that keeps $Q^2=1$, i.e.\ a Hermitian matrix that anticommutes with $Q$ and respects the symmetries. At $Q\in\Mp$ the matrix $J$ is such a matrix, so $J$ is a tangent vector of $\M$, normal to $\Mp$, of length $\frac12$. The contraction of a $p$-form $\varphi$ on $\M$ is the $(p-1)$-form on $\Mp$
\begin{gather}
\varphi^\flat=-a_p\,\iota_J\varphi,\nonumber\\
\iota_J\varphi(X_1,\dots,X_{p-1})=\varphi(J,X_1,\dots,X_{p-1}),\nonumber\\
a_p=\int_0^\pi\sin^{p-1}t\,\dd t=\frac{\Vol(S^p)}{\Vol(S^{p-1})},
\label{eq:contraction}
\end{gather}
for $X_i$ tangent to $\Mp$. The constant $a_p$ and the sign make $\varphi^\flat$ integer-normalized when $\varphi$ is.

For the Dirac models of Sec.~\ref{sec:equator}, $J=\Gamma_d$ and $\partial_{k_d}Q=\Gamma_d/|\mathbf d|$ on the slice $k_d=0$. The density of $H_d$ on a plane that contains $\partial_{k_d}$ is therefore $1/|\mathbf d|$ times the parent density with $\partial_{k_d}Q$ replaced by $\Gamma_d$, and by Eq.~\eqref{eq:contraction}
\begin{equation}
Q^*\varphi(\partial_{k_d},\partial_1,\dots)=-\frac{1}{a_p|\mathbf d|}\,Q'^*\varphi^\flat(\partial_1,\dots)
\label{eq:fixedk}
\end{equation}
at every momentum of the slice. For the top form of a Dirac model this is Eq.~\eqref{eq:slice}.

The condition $r=s$ restricts only the parent space, not the bands of the next class: if the next class is chiral, its flattened Hamiltonians have $r=s$ automatically, and otherwise the parent class is chiral and $r=s$ holds throughout $\M$.
\begin{theorem}[Descent]
\label{thm:descent}
Let $\varphi$ be a $G$-invariant $p$-form on $\M$.
\begin{enumerate}
\item[(a)] $\varphi^\flat$ is invariant under the symmetry-preserving basis-changes that fix $J$, and it is closed.
\item[(b)] $\varphi^\flat$ is the integral of $\varphi$ along the paths $\ell_Q$; integrated over a band of the next class, it gives the invariant of its extension.
\item[(c)] In the metric that $\Mp$ inherits from $\M$, $\cmass{\varphi^\flat}\le\frac12a_p\cmass\varphi$, with equality if and only if $\varphi$ attains its comass on a plane that contains $J$ and is otherwise tangent to $\Mp$.
\end{enumerate}
\end{theorem}
Parts (a) and (b) say that $\varphi^\flat$ is an invariant closed form of the next class: an entry of the table, a polynomial in entries, or zero. Its comass, the sharp constant of the descended inequality, can be smaller than $\frac12a_p\cmass\varphi$. The inherited metric is the per-state metric of Eq.~\eqref{eq:gF} of the next class, except in the steps AIII\,$\to$\,A, DIII\,$\to$\,AII and CI\,$\to$\,AI away from half filling, where the two differ by a constant factor (Sec.~\ref{sec:extension}). The proof is in Sec.~\smref{app:proof_descent} of the SM. The relation between invariants in (b) is classical; part (c) compares the constants, and its idea is the following observation.

Part (c) rests on a simple observation. Since $J$ is normal to $\Mp$ and has length $\frac12$, the contracted form on a unit $(p-1)$-plane $\xi$ tangent to $\Mp$ is $\frac12a_p$ times the parent form on the unit $p$-plane $2J\wedge\xi$. Hence $\cmass{\varphi^\flat}=\frac12a_p\max_\xi|\varphi(2J\wedge\xi)|$: the constant of the contracted form is the largest value of the parent form on the planes that contain the dropped direction, and it equals $\frac12a_p\cmass\varphi$ exactly when one of these planes is calibrated. The maximum exists because $\Mp$ is compact. Dirac planes contain $J$ and are calibrated for the K\"ahler, winding and Kraines forms, so the slices of these Dirac models attain the descended bound. For the second Euler form no calibrated plane contains $J$, at any point of any equator: the tangent vectors of a calibrated plane move the occupied states into a single empty state (Sec.~\ref{sec:euler_real}), while $J$, which anticommutes with $Q$ and squares to one, maps the occupied states of $Q$ one-to-one onto its empty states. The slice $k_4=0$ of the model~\eqref{eq:dirac8}, a Dirac model of row BDI, therefore attains $\kappa_3=4/\pi^2$, the comass of $e^\flat$, and not the $8/\pi^2$ allowed by Eq.~\eqref{eq:descended}.

Applied to the stable forms, Theorem~\ref{thm:descent} links the top forms of neighboring classes along the Bott clock.
\begin{corollary}[Constants along the clock]
\label{cor:clock}
Let $\ch_k$ and $\nu_{2k-1}$ be the forms of Sec.~\ref{sec:stable}, Eq.~\eqref{eq:nuk}, normalized to integrate to one over Dirac spheres. On the equator $\U(N)$ of $J=\mathrm{diag}(\mathbf 1_N,-\mathbf 1_N)$ in $\Gr_N(\bC^{2N})$, and on the equator $\{h=iW:\ W^2=1\}$ of the chiral Hamiltonian with block $h=\mathbf 1$ in $\U(N)$,
\begin{equation}
\ch_k^\flat=\pm\nu_{2k-1},\qquad \nu_{2k-1}^\flat=\pm\ch_{k-1}\ (k\ge2) .
\label{eq:clock}
\end{equation}
The real and quaternionic classifying spaces sit inside the complex ones, and Eq.~\eqref{eq:clock} holds there for the forms that survive, each normalized to integrate to one over the Dirac spheres of its row, e.g.\ $\frac12p_1$ on row AI and $\frac12\ch_1$ on row D.
\end{corollary}
Along the framed diagonal of Fig.~\ref{fig:periodic} the top forms
\begin{equation*}
-\tfrac16p_2\to\nu_7\to\ch_3\to\nu_5\to\ch_2\to\nu_3\to\ch_1\to\nu_1
\end{equation*}
of classes AI, BDI, D, DIII, AII, CII, C and CI form one chain, each the contraction of the one before, as the invariants do, $C_k\to\nu_{2k-1}\to C_{k-1}$; here $-p_2/6$ is the multiple of $p_2$ that integrates to one over the Dirac sphere (SM, Sec.~\smref{app:proof_descent}).

\label{sec:unstable_chains}Contraction acts on the unstable forms in the same way, and produces the remaining light cells of Fig.~\ref{fig:periodic}. Contracting the Euler form $e$ of row AI with $r=s=d$ gives a $(d-1)$-form $e^\flat$ on $\Or(d)$ in row BDI, independent of the stable winding for $d=4$, $8$. Contracting $e_L$ of row CI gives a form $e_L^\flat$ on a real Grassmannian in row AI; its comass values are in Table~\ref{tab:constants} and SM, Secs.~\smref{sm:topdegree} and~\smref{sm:eLflat}. The identification of these forms is in SM, Sec.~\smref{sm:generators}. By Theorem~\ref{thm:descent}(b), $\int e^\flat$ and $\int e_L^\flat$ are Euler numbers one dimension up, and the densities are the transgression (Chern--Simons) forms of the Euler class on the orthogonal group~\cite{ChernSimons1974}, polynomials in $h^{-1}\dd h$ for a BDI block $h$ and in $Q^{-1}\dd Q$ for an AI band [SM, Eq.~(\smref{eq:tau})]. On $\SO(4)$, with $h=L_{q_L}R_{q_R}$ and $R_qx=x\bar q$,
\begin{equation}
\int h^*e^\flat=\deg q_R-\deg q_L,\qquad \nu_3=\deg q_L+\deg q_R ,
\label{eq:wLR}
\end{equation}
after a lift to $(q_L,q_R)$ that does not change the integrals (SM, Sec.~\smref{app:proof_frames}). The two Hopf invariants of the real Hopf insulator~\cite{LimKimYang2023} are the integrals~\eqref{eq:wLR} of the chiral Hamiltonian whose block is its oriented real frame (SM, Sec.~\smref{app:proof_frames}). For one occupied band among $d+1$ real bands, $\int Q^*e_L^\flat$ is the degree of $\bk\mapsto\pm u(\bk)\in\rp^d$ (SM, Sec.~\smref{sm:topdegree}); for $d=1$ its parity is the quantized Berry phase.

\subsection{General bands: dimensional extension}
\label{sec:extension}
This subsection builds, from a band of the next class, a band of the parent class with one more parameter. The construction carries the invariant to the parent class [Theorem~\ref{thm:descent}(b)], turns Theorem~\ref{thm:descent}(c) into an inequality for every band of the next class, not only for slices of Dirac models, and is the pump of Sec.~\ref{sec:pumping}.
A general band of the next class has no momentum to drop. Its inequality follows instead from dimensional extension, the inverse of reduction~\cite{TeoKane2010,QiHughesZhang2008}. Let $J$ be the dropped matrix, a fixed flattened Hamiltonian of the parent class, and let $Q'(\bk')$ be any flattened Hamiltonian of the next class, i.e.\ one that anticommutes with $J$. Then
\begin{equation}
H(\bk',t)=\cos t\,J+\sin t\,Q'(\bk'),\qquad 0\le t\le\pi ,
\label{eq:extension}
\end{equation}
is a band of the parent class over $[0,\pi]\times T^{d-1}$, equal to $J$ at $t=0$ and to $-J$ at $t=\pi$. It is a flattened Hamiltonian because $J$ and $Q'$ anticommute, so that $H^2=1$. At each $\bk'$ it rotates the Hamiltonian from $J$ to $-J$ through $Q'(\bk')$ along a shortest path [Fig.~\ref{fig:reduction}], and at $t=\frac\pi2$ it is the band $Q'$ we started from. Its metric and density factorize (SM, Sec.~\smref{app:proof_descent}):
\begin{gather}
g=\tfrac14\,\dd t^2+\sin^2t\,g',\nonumber\\
Q^*\varphi(\partial_t,\partial_1,\dots)=\frac{\sin^{p-1}t}{a_p}\;Q'^*\varphi^\flat(\partial_1,\dots) ,
\label{eq:extdensity}
\end{gather}
with $g'$ the metric of $\M$ restricted to $\Mp$ and pulled back by $Q'$, and the orientation $\dd t\wedge\dd^{d-1}k$. The metric is that of a sphere in polar coordinates: $t$ is the polar angle, the direction $\partial_t$ has quantum speed $\frac12$, and the slice at fixed $t$ is the band $Q'$ shrunk by the factor $\sin t$, like a circle of latitude. Correspondingly, on a plane that contains $\partial_t$ the parent density is the contracted density of $Q'$ times the volume factor $\sin^{p-1}t$. At $t=\frac\pi2$ the extended band is $Q'$ itself, moving in the $t$ direction with quantum speed $\frac12$. The parent inequality~\eqref{eq:comass} on the planes that contain $\partial_t$ there reads
\begin{equation}
|Q'^*\varphi^\flat(\partial_1,\dots,\partial_{p-1})|\le\tfrac12a_p\cmass\varphi\,\sqrt{\det g'}
\label{eq:descended}
\end{equation}
for every band $Q'$ of the next class. If the parent class is chiral with block size $N$ and $Q'$ has $r'$ occupied bands, $g'$ is $2r'/N$ times the per-state metric of Eq.~\eqref{eq:gF} of $Q'$; the two agree at half filling. The factor $\frac12$ is the quantum speed in the $t$ direction, and $a_p$ converts the parent density into the integer-normalized density of the next class. Integration of Eq.~\eqref{eq:extdensity} over $t$ gives $\int Q^*\varphi=\int Q'^*\varphi^\flat$: the extension carries the invariant of $Q'$ to the parent class. In physical terms, $Q'^*\varphi^\flat$ is the parent density accumulated, momentum by momentum, as the Hamiltonian is swept from $J$ through $Q'$ to $-J$; its rate at $Q'$ is $Q'^*\varphi^\flat/a_p$. Section~\ref{sec:pumping} reads the sweep as a pump. In the Qi--Wu--Zhang example of Sec.~\ref{sec:equator}, $J=\sigma_y$ and $Q'=\cos\beta\,\sigma_z+\sin\beta\,\sigma_x$ is any chiral chain; the extended band is a two-band Chern band whose Bloch vector sweeps the sphere between the poles $\pm\hat y$, and Eq.~\eqref{eq:descended} is the chain inequality $|\varrho_1|\le\sqrt{g'_{xx}}/\pi$, which every such chain saturates.

\section{\texorpdfstring{Physical consequences}{Physical consequences}}
\label{sec:pumping}
Both physical readings of the inequalities rest on known identities: in two dimensions the quantum volume bounds the spread of the Wannier functions~\cite{MarzariVanderbilt1997,SouzaWilkensMartin2000}, and through the same integral of the quantum metric the optical absorption weight of insulators and the superfluid weight of flat bands~\cite{OnishiFu2024,PeottaTorma2015,HerzogArbeitman2022} (Sec.~\ref{sec:wannier}), while Chern densities give the rates of polarization and axion-angle pumps~\cite{Thouless1983,QiHughesZhang2008} (Secs.~\ref{sec:rates}--\ref{sec:experiments}); more generally, the same construction bounds changes of geometric Chern--Simons quantities. What the table adds is the constant of each class and, for pumps between symmetric end points, a minimal swept quantum volume [Corollary~\ref{cor:pump}(c)].

\subsection{Wannier spread, optical weight and superfluid weight}
\label{sec:wannier}
In two dimensions the minimal quantum volume~\eqref{eq:intbound} becomes a lower bound on a squared length. The gauge-invariant part of the spread of the Wannier functions of the occupied bands, per unit cell, is~\cite{MarzariVanderbilt1997,SouzaWilkensMartin2000}
\begin{equation}
\Omega_I=\frac{a^2r}{4\pi^2}\int\big(g_{xx}+g_{yy}\big)\,\dd^2k
\label{eq:omegaI}
\end{equation}
for a square lattice of constant $a$, with $g$ computed with the orbitals at their physical positions; the factor $r$ appears because $g$ is the metric per occupied state. It is fixed by the projector alone and is finite even when exponentially localized Wannier functions do not exist. For a charge-conserving band insulator, the sum rule of Souza, Wilkens and Martin relates $\Omega_I$ to a frequency integral of the optical absorption~\cite{SouzaWilkensMartin2000}, and hence to the quantum weight of Onishi and Fu~\cite{OnishiFu2024}. For a Bogoliubov--de Gennes projector, Eq.~\eqref{eq:omegaI} instead defines the corresponding localization functional of the quasiparticle subspace. Its geometric bound remains valid, but does not by itself identify an electrical optical weight: the physical current operator and Nambu coherence factors must also enter that identification. In two dimensions $\frac12(g_{xx}+g_{yy})\ge\sdg$, so a band with invariant $\mathcal N$ of comass $\cmass\varphi$ has
\begin{equation}
\Omega_I\ \ge\ \frac{a^2r}{2\pi^2}\,\Vol_g\ \ge\ \frac{a^2r}{2\pi^2}\,\frac{|\mathcal N|}{\cmass\varphi} .
\label{eq:wannier2d}
\end{equation}
The two-dimensional entries of Fig.~\ref{fig:periodic} are the Chern form (rows A, D, C), the Euler forms $e$ and $\bar e$ (row AI) and the Lagrangian Euler form $e_L$ (row CI); the other classes have only $\bZ_2$ invariants or none in two dimensions. With the constants of Table~\ref{tab:constants}, $\Omega_I\ge a^2|C|/2\pi$ for the Chern number of $r$ bands and $\Omega_I\ge a^2|\chi|/\pi$ for the Euler number of two real bands, the known bounds of Refs.~\cite{Roy2014,PeottaTorma2015} and~\cite{Xie2020,JankowskiEuler2025,yu2025universal}; the Euler number $\bar\chi$ of two empty bands and the Lagrangian Euler number $\chi_L$ of class CI with $N=2$ obey the same bound, $\Omega_I\ge a^2|\bar\chi|/\pi$ and $\Omega_I\ge a^2|\chi_L|/\pi$; in the first, the Euler number of the two bands above the gap bounds the spread of the occupied Wannier functions, even when a single real band is occupied.
The invariants $C$, $\chi$ and $\chi_L$ do not depend on the placement of the orbitals, and in the convention with the orbitals at their physical positions the comass inequality holds for the complex classes and for $\mathcal{PT}$- or $C_{2z}\mathcal T$-symmetric bands (Sec.~\ref{sec:comass}). The Chern bound uses no symmetry and therefore holds for bands of classes D and C as well; in class D, for a periodic Bloch map (Sec.~\ref{sec:maps}), the Chern number is even (SM, Proposition~\smref{prop:even}), so $\Omega_I\ge a^2/\pi$ for $C\ne0$, and the Lagrangian Euler bound holds in the same convention as the Euler bound when the chiral operator is on-site, as for a sublattice symmetry.
Equality in Eq.~\eqref{eq:wannier2d} requires a calibrated band without folds and with an isotropic metric. Two measurable quantities are fixed by the same integral of the quantum metric and inherit the bound. For a charge-conserving insulator, the sum rule above turns Eq.~\eqref{eq:wannier2d} into a lower bound on the frequency-integrated optical absorption $\int\dd\omega\,\op{Re}(\sigma_{xx}+\sigma_{yy})/\omega$~\cite{SouzaWilkensMartin2000,OnishiFu2024}. Where the geometric superfluid weight of an isolated flat band is proportional to the same integral~\cite{PeottaTorma2015,Xie2020,HerzogArbeitman2022}, Eq.~\eqref{eq:wannier2d} bounds it from below; for Chern and Euler bands this was shown in Refs.~\cite{PeottaTorma2015,Xie2020}. In both cases the table supplies the bound for the other two-dimensional invariants, the Euler number of the empty bands and the Lagrangian Euler number of class CI.

\subsection{Pumping rates and their bounds}
\label{sec:rates}
The hierarchy of topological invariants has a physical reading. Replace the dropped momentum by a slowly varied parameter $\lambda$. A $d$-dimensional band then describes a family of $(d-1)$-dimensional insulators, and a characteristic density gives the rate of change of its associated Chern--Simons quantity. For Chern forms these quantities include the polarization and the axion angle~\cite{Thouless1983,QiHughesZhang2008}; for other forms the rate bound is geometric and need not describe charge transport. Esin \emph{et al.}\ used the same pointwise inequality on a torus of drive phases to bound the dissipation of slowly driven systems~\cite{Esin2025}.

For a family of charge-conserving one-dimensional insulators, the Wannier center $x_{\rm W}$ per unit cell, summed over the $r$ occupied bands and in units of the lattice constant, changes at the rate~\cite{Thouless1983,KingSmithVanderbilt1993}
\begin{equation}
\frac{\dd x_{\rm W}}{\dd\lambda}=-\frac1{2\pi}\int_0^{2\pi}\Tr F_{k\lambda}\,\dd k ,
\label{eq:Prate}
\end{equation}
and $\Delta x_{\rm W}=-C$ over a closed cycle with Chern number $C$. For equally filled bands, the center-of-mass displacement per particle is $\Delta x_{\rm COM}=\Delta x_{\rm W}/r$. 
For a family of three-dimensional charge-conserving insulators, assume that the first Chern numbers of every three-dimensional slice vanish. A smooth periodic occupied frame can then be chosen on each slice, locally continuously in $\lambda$, and the axion angle admits a continuous real lift along the path. Its rate is $\dd\theta/\dd\lambda=2\pi\int_{T^3}\ch_2(\partial_1,\partial_2,\partial_3,\partial_\lambda)\,\dd^3k$, up to orientation~\cite{QiHughesZhang2008,TaherinejadVanderbilt2015}. The vanishing first Chern numbers are automatic along a gapped path with a time-reversal-invariant end point, since they cannot change without closing the gap.

More generally, we use $\mathrm{CS}$ for a Chern--Simons quantity of the slice, defined modulo integers, whose derivative is the integral of $Q^*\varphi(\partial_\lambda,\partial_1,\dots,\partial_{d-1})$. Derivatives and finite differences always refer to a continuous lift along the chosen path. The physical examples are $x_{\rm W}$ for $d=2$ and $\theta/2\pi$ for $d=4$; for the Euler form of a real pair the corresponding quantity is a Wilson-loop phase (below). The rate is not quantized, whereas its integral over a closed cycle is the characteristic number of the family.

Let $g'$ be the quantum metric of the slice at fixed $\lambda$. The metric of the family on the planes spanned by $\partial_\lambda$ and the slice obeys $\det g=|\partial_\lambda Q|_\perp^2\det g'$. Here $|\partial_\lambda Q|_\perp$ is the length of the component of $\partial_\lambda Q$ normal to the slice: the quantum speed, per unit $\lambda$, at which the slice moves.

\begin{corollary}[Pumping bounds]
\label{cor:pump}
Let $\varphi$ be a closed form on the classifying space of the family, normalized so that $\partial_\lambda\mathrm{CS}=\int Q^*\varphi(\partial_\lambda,\partial_1,\dots)\,\dd^{d-1}k$.
\begin{enumerate}
\item[(a)] At every $\lambda$,
\begin{equation}
|\partial_\lambda\mathrm{CS}|\le\cmass\varphi\int|\partial_\lambda Q|_\perp\sqrt{\det g'}\,\dd^{d-1}k=\cmass\varphi\,\frac{\dd V}{\dd\lambda},
\label{eq:ratebound}
\end{equation}
where $V$ is the quantum $d$-volume swept by the slice. Hence $|\Delta\mathrm{CS}|\le\cmass\varphi\,V$ between any two slices, for any parametrization.
\item[(b)] For the extension~\eqref{eq:extension}, with $t$ renamed $\lambda$,
\begin{equation}
\frac{\dd\mathrm{CS}}{\dd\lambda}=\frac{\mathcal N}{a_d}\,\sin^{d-1}\lambda ,
\label{eq:profile}
\end{equation}
with $a_d$ of Eq.~\eqref{eq:contraction} at $p=d$, where $\mathcal N=\int Q'^*\varphi^\flat$ is the integer pumped from $\lambda=0$ to $\pi$, where the Hamiltonian goes from $J$ to $-J$. At the symmetric slice $\lambda=\frac\pi2$, the bound~\eqref{eq:ratebound} is the descended inequality~\eqref{eq:descended}.
\item[(c)] Consider a gapped class-A family with $r\ge2$ occupied and $s\ge2$ empty bands, with the axion angle defined as above. If the end slices have symmetry-quantized axion angles differing by an odd multiple of $\pi$, then the swept quantum four-volume obeys $V\ge\pi^2/(3r^2)$. Equivalently, in the trace metric $g^{\rm tr}=rg$, its volume is $V_{\rm tr}=r^2V\ge\pi^2/3$. For two occupied bands this gives $V\ge\pi^2/12$, even when the interpolation breaks $\mathcal{PT}$ and lifts the Kramers degeneracy. If instead the summed Wannier center of the end slices of a one-dimensional family is quantized to $\frac12\bZ$, by chiral or inversion symmetry, and changes by $\Delta x_{\rm W}\in\frac12+\bZ$, then the swept quantum area $\Sigma$, i.e.\ $V$ of part~(a) at $d=2$, obeys $\Sigma\ge\pi/(2r)$.
\end{enumerate}
\end{corollary}

Part (a) is Eq.~\eqref{eq:comass} on the planes spanned by $\partial_\lambda$ and the slice, integrated over the slice. Equality holds where these planes are calibrated and the density has one sign on the slice. In time, $|\dd\mathrm{CS}/\dd t|\le\cmass\varphi\int v_\perp\sqrt{\det g'}\,\dd^{d-1}k$ with $v_\perp=|\partial_\lambda Q|_\perp|\dot\lambda|$ the quantum speed normal to the slice. Over a closed cycle, (a) reduces to the integrated bound~\eqref{eq:intbound}~\cite{OzawaMera2021}; its content is the bound at each $\lambda$ and on partial cycles.

Part (b) follows from Eq.~\eqref{eq:extdensity}. The extension is a pump whose slice moves along the shortest paths $\ell_{Q'}$ with constant normal speed $\frac12$. Its rate profile is $\sin^{d-1}\lambda/a_d$ times the contracted density of $Q'$. The constant $a_d$ of the contraction is therefore the ratio of the integer pumped from $\lambda=0$ to $\pi$ to the peak rate. It is $a_2=2$ for a chiral chain and $a_4=\frac43$ for a chiral three-dimensional insulator.

Part (c) follows from (a) with the constants $r/\pi$ and $3r^2/2\pi^2$ of Table~\ref{tab:constants}. With chiral symmetry and all orbitals at the same position, the Berry phase of the occupied bands is $\pi\nu$ modulo $2\pi$~\cite{Zak1989,RyuHatsugai2002}. For one orbital per sublattice at arbitrary positions the Wannier center shifts by a constant, since chiral symmetry puts weight $\frac12$ on each sublattice. In either case a path between chains with windings of opposite parity has $\Delta x_{\rm W}\in\frac12+\bZ$, whatever happens in between. Attaining a bound requires in addition calibrated tangent planes and no cancellation of the density along the path. The bounds concern the ground states that the system follows adiabatically. Since $\sqrt{\det g}\le\frac12\Tr g$, the same bound applies to $\frac12\iint(g_{kk}+g_{\lambda\lambda})\,\dd k\,\dd\lambda$: the Wannier spread of the slices, the one-dimensional analog of Eq.~\eqref{eq:omegaI}, integrated over $\lambda$, plus the fidelity susceptibility of the slices along $\lambda$, which enters adiabatic-error estimates together with the excitation gaps and the driving protocol~\cite{Kolodrubetz2017,Song2024}.

\emph{Euler forms.} For real bands $\Tr F=0$, so a pump of local class AI does not change the polarization; with two occupied real bands its density is the Euler form. When the occupied pair is orientable along the slice, its Wilson loop is a rotation by an angle $\gamma$, and the hybrid Wannier centers of the pair are $x_\pm=\pm\gamma/2\pi$, measured from the $\mathcal{PT}$ center in the convention of Sec.~\ref{sec:qgt}. Since the Berry curvature between the two real states is $2\pi e$ (Sec.~\ref{sec:review_real}), $|\dd x_\pm/\dd\lambda|=|\int Q^*e(\partial_\lambda,\partial_k)\,\dd k|$: the two centers move in opposite directions, and over a closed cycle each moves by $|\chi|$ lattice constants~\cite{AhnParkYang2019}. With $\cmass e=1/\pi$, Eq.~\eqref{eq:ratebound} limits their speed,
\begin{equation}
\Big|\frac{\dd x_\pm}{\dd\lambda}\Big|\le\frac1\pi\,\frac{\dd\Sigma}{\dd\lambda},
\label{eq:eulerrate}
\end{equation}
where $\Sigma$ is the quantum area swept by the slice. The same bound holds in class CI with $N=2$, whose real occupied states carry the Lagrangian Euler number, and for the two empty bands with $\bar e$ and the constant $r/2\pi$ of Table~\ref{tab:constants}. In four dimensions the quantity whose rate is the density of $e$ is the Chern--Simons integral of the Euler class over the slice~\cite{ChernSimons1974}, built from the real Berry connection of an oriented frame of the four occupied bands where such a frame exists over the slice, and otherwise from local frames with their transition terms;  Eq.~\eqref{eq:ratebound} bounds its rate by $12/\pi^2$ times the rate of the swept quantum volume.

\subsection{Examples}
\label{sec:pumpexamples}

\begin{figure}[tb]
\centering
\includegraphics[width=\columnwidth]{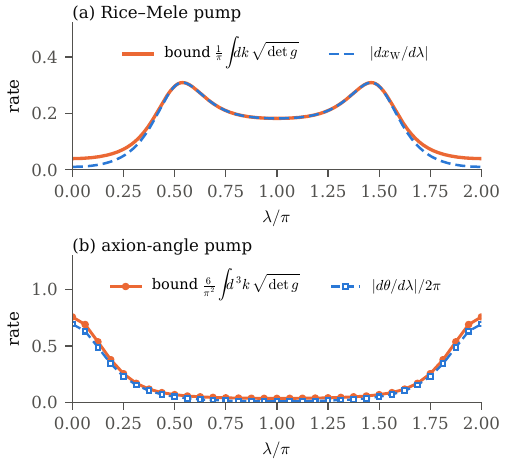}
\caption{\label{fig:pump}Pumping rates and their bounds. (a) Rice--Mele pump, Eq.~\eqref{eq:ricemele} with $\delta=\Delta=0.5$: $|\dd x_{\rm W}/\dd\lambda|$ (dashed) and the bound $\frac1\pi\int\sdg\,\dd k$ of Eq.~\eqref{eq:ratebound} (solid). They coincide where $F_{k\lambda}$ has one sign along the slice. (b) Axion-angle pump~\eqref{eq:thetapump}: $|\dd\theta/\dd\lambda|/2\pi$ (dashed) and the bound $\frac6{\pi^2}\int\sdg\,\dd^3k$ (solid). The pointwise bound is saturated; the curves differ because $\ch_2$ has both signs on a slice.}
\end{figure}

\emph{Rice--Mele pump.} The Rice--Mele model~\cite{RiceMele1982} $H=\varepsilon_0\,\mathbf d\cdot\sigma$ with
\begin{equation}
\begin{split}
\mathbf d=\big(&1+\delta\cos\lambda+(1-\delta\cos\lambda)\cos k,\\
&(1-\delta\cos\lambda)\sin k,\ \Delta\sin\lambda\big)
\end{split}
\label{eq:ricemele}
\end{equation}
pumps $|C|=1$ per cycle. At $\lambda=0$ and $\pi$ it is a Su--Schrieffer--Heeger chain with winding $0$ and $1$. Since $\frac12|F|=\sdg$ for two bands, the rate equals the bound wherever $F_{k\lambda}$ has one sign along the slice, here on half of the cycle [Fig.~\ref{fig:pump}(a)]. The half cycle changes the winding by one and therefore sweeps a quantum area of at least $\pi/2$ [Corollary~\ref{cor:pump}(c)].

\emph{Extension.} The rate profiles of Corollary~\ref{cor:pump}(b) are $\frac{|\nu|}2\sin\lambda$ for the extension of a chiral chain and $\frac34|\nu_3|\sin^3\lambda$ for that of a three-dimensional chiral insulator. For a chain with $h=e^{i\phi(k)}$ the rate equals the bound at every $\lambda$ when $\phi$ is monotonic.

\emph{Axion-angle pump.} The four-band model
\begin{equation}
\begin{split}
H={}&\sum_{a=1}^3\sin k_a\,\Gamma_a+\sin\lambda\,\Gamma_4\\
&+\Big[M+\sum_{a=1}^3(1-\cos k_a)+1-\cos\lambda\Big]\Gamma_0
\end{split}
\label{eq:thetapump}
\end{equation}
at $M=-1$ pumps $C_2=1$ per cycle. An antiunitary operator $\mathcal A$ with $\mathcal A^2=-1$ commutes with all five $\Gamma$'s; it plays the role of $\mathcal{PT}$, and every $(\bk,\lambda)$ carries a Kramers pair. The $\Gamma_4$ term breaks $\mathcal P=\Gamma_0$, and with it $\mathcal T$, for $\lambda\neq0,\pi$, and the slices $\lambda=0$ and $\pi$ are a strong topological insulator and a trivial insulator. The rate stays below the bound at every $\lambda$ [Fig.~\ref{fig:pump}(b)]. The half cycle changes $\theta$ by $\pi$ and therefore sweeps a quantum four-volume of at least $\pi^2/12$ [Corollary~\ref{cor:pump}(c)]. The pointwise Kraines bound is saturated, and the excess comes entirely from sign changes of $\ch_2$.

\subsection{Experimental tests}
\label{sec:experiments}
Thouless pumps of the Rice--Mele type have been realized with ultracold atoms in optical superlattices~\cite{Lohse2016,Nakajima2016}, and four-dimensional responses with two pump parameters~\cite{Lohse2018,Zilberberg2018}. The quantum metric of Bloch states has been measured in solids~\cite{KangKim2025QGT,KimChung2025QM}, and Bloch states of cold atoms have been reconstructed by tomography~\cite{Flaschner2016}. These platforms motivate tests of parts (a) and (c) of Corollary~\ref{cor:pump}. The comparison must distinguish the summed Wannier center $x_{\rm W}$ from the center of mass per particle: for $r$ equally filled bands, $\Delta x_{\rm COM}=\Delta x_{\rm W}/r$, so part (a) gives $|\Delta x_{\rm COM}|\le\Sigma/\pi$. The smallest half-quantized change $|\Delta x_{\rm W}|=1/2$ corresponds to $|\Delta x_{\rm COM}|=1/(2r)$ and requires $\Sigma\ge\pi/(2r)$. A test would combine center-of-mass measurements with Bloch-state tomography along the path to reconstruct the metric on $(k,\lambda)$, including $g_{k\lambda}$ and $g_{\lambda\lambda}$. The metric and polarization must use the same physical orbital positions; Fig.~\ref{fig:pump} uses the same-position convention.

\section{Discussion}
\label{sec:discussion}

Bounds of topological densities by the quantum volume are the comass inequalities of calibrated geometry, with the classifying space of the local symmetry class as the ambient manifold. Within the ten local classifying spaces, the table organizes the indecomposable invariant differential-form densities and their quantum-volume bounds. For every listed form through degree four, the sharp pointwise constant is determined at all allowed band ranks. Periodic models realize the maximizing tangent planes. Pointwise saturation throughout the Brillouin zone and saturation of an integrated topological bound are stronger conditions, the latter also requiring a density of one sign. Through the quantum metric, the bounds also constrain measurable responses: in two dimensions they bound from below the Wannier spread and, with it, the frequency-integrated optical absorption of insulators and the geometric superfluid weight of isolated flat bands (Sec.~\ref{sec:wannier}). Open problems include the comass of the higher-degree forms not treated here and of further composite forms, and experimental tests of the swept-volume lower bounds.

A further direction is the physics of calibrated bands beyond the Wannier spread and pumping rates. The K\"ahler bound is central to the question of when a Chern band resembles the lowest Landau level, a property that favors fractional Chern insulators~\cite{Roy2014,JacksonMollerRoy2015,Wang2021exact,Ledwith2020}. Similarly, the Kraines bound~\eqref{eq:kramers} reflects the quaternion-K\"ahler geometry of Kramers pairs~\cite{Lim2026QK}, and the lowest Landau level on $S^4$ attains it~\cite{HwangYuCho2026}, which suggests a connection to four-dimensional quantum Hall states~\cite{Zhang2001}. In these two cases a physical band realizes a calibration, not only an analogy. Whether calibrated bands in other classes favor fractionalized ground states once interactions are added remains open.

\emph{Note added.}---While this manuscript was being completed, Palumbo posted a study that also derives quantum geometric bounds from calibrated geometry~\cite{Palumbo2026calibrated}. It treats the winding three-form of balanced class-AIII bands at every rank, chiral bands with one more orbital on one sublattice, whose occupied states take values in a Stiefel manifold, and the joint bound on the Euler and Pontryagin numbers of four real occupied bands with at least four empty bands. Where the two works overlap, the constants agree after the conversion between the trace metric and the per-state metric (SM, Sec.~\smref{app:conventions}). The classification of indecomposable differential-form bounds on the ten local classifying spaces, the descent of their constants, the Lagrangian and contracted Euler forms, and the sharp class-A second-Chern bound at all allowed band ranks are new results of the present work.

\section*{Data Availability}
The analytical derivations, model Hamiltonians, and parameters supporting the results are provided in this article and its Supplemental Material. The pumping curves in Fig.~\ref{fig:pump} are specified by Eqs.~\eqref{eq:profile}, \eqref{eq:ricemele}, and~\eqref{eq:thetapump} and the parameters given in the text and caption. No external datasets were used.

\section*{Use of Large Language Models}
The large language model Claude (Anthropic) was used to derive and check proofs of several of the comass bounds, among them those of Secs.~\smref{sm:ch2}, \smref{sm:ci4} and~\smref{sm:d4} of the SM; to write and run the numerical tests of all bounds; and to proofread and edit the text. ChatGPT (OpenAI) was used for technical review and revision of the manuscript, including consistency checks of normalization, assumptions, and the relation to prior work. The authors checked the derivations and the numerical results and take full responsibility for the content of this paper.

\begin{acknowledgments}
H.L., J.J., and B.-J.Y. were supported by the Samsung Science and Technology Foundation under Project No.~\mbox{SSTF-BA2601-02}; by the National Research Foundation of Korea (NRF), funded by the Korean government (MSIT), under Grants No.~\mbox{RS-2021-NR060087} and No.~\mbox{RS-2025-00562579}; by the Global Research Development Center (GRDC) Cooperative Hub Program through the NRF, funded by the MSIT, under Grant No.~\mbox{RS-2023-00258359}; and by the \mbox{Global-LAMP} program of the NRF, funded by the Ministry of Education, under Grant No.~\mbox{RS-2023-00301976}.
\end{acknowledgments}

\bibliography{refs}

\begin{thebibliography}{98}%
\makeatletter
\providecommand \@ifxundefined [1]{%
 \@ifx{#1\undefined}
}%
\providecommand \@ifnum [1]{%
 \ifnum #1\expandafter \@firstoftwo
 \else \expandafter \@secondoftwo
 \fi
}%
\providecommand \@ifx [1]{%
 \ifx #1\expandafter \@firstoftwo
 \else \expandafter \@secondoftwo
 \fi
}%
\providecommand \natexlab [1]{#1}%
\providecommand \enquote  [1]{``#1''}%
\providecommand \bibnamefont  [1]{#1}%
\providecommand \bibfnamefont [1]{#1}%
\providecommand \citenamefont [1]{#1}%
\providecommand \href@noop [0]{\@secondoftwo}%
\providecommand \href [0]{\begingroup \@sanitize@url \@href}%
\providecommand \@href[1]{\@@startlink{#1}\@@href}%
\providecommand \@@href[1]{\endgroup#1\@@endlink}%
\providecommand \@sanitize@url [0]{\catcode `\\12\catcode `\$12\catcode
  `\&12\catcode `\#12\catcode `\^12\catcode `\_12\catcode `\%12\relax}%
\providecommand \@@startlink[1]{}%
\providecommand \@@endlink[0]{}%
\providecommand \url  [0]{\begingroup\@sanitize@url \@url }%
\providecommand \@url [1]{\endgroup\@href {#1}{\urlprefix }}%
\providecommand \urlprefix  [0]{URL }%
\providecommand \Eprint [0]{\href }%
\providecommand \doibase [0]{https://doi.org/}%
\providecommand \selectlanguage [0]{\@gobble}%
\providecommand \bibinfo  [0]{\@secondoftwo}%
\providecommand \bibfield  [0]{\@secondoftwo}%
\providecommand \translation [1]{[#1]}%
\providecommand \BibitemOpen [0]{}%
\providecommand \bibitemStop [0]{}%
\providecommand \bibitemNoStop [0]{.\EOS\space}%
\providecommand \EOS [0]{\spacefactor3000\relax}%
\providecommand \BibitemShut  [1]{\csname bibitem#1\endcsname}%
\let\auto@bib@innerbib\@empty
\bibitem [{\citenamefont {Provost}\ and\ \citenamefont
  {Vall{\'e}e}(1980)}]{Provost1980}%
  \BibitemOpen
  \bibfield  {author} {\bibinfo {author} {\bibfnamefont {J.~P.}\ \bibnamefont
  {Provost}}\ and\ \bibinfo {author} {\bibfnamefont {G.}~\bibnamefont
  {Vall{\'e}e}},\ }\bibfield  {title} {\bibinfo {title} {{Riemannian} structure
  on manifolds of quantum states},\ }\href {https://doi.org/10.1007/bf02193559}
  {\bibfield  {journal} {\bibinfo  {journal} {Commun. Math. Phys.}\ }\textbf
  {\bibinfo {volume} {76}},\ \bibinfo {pages} {289} (\bibinfo {year}
  {1980})}\BibitemShut {NoStop}%
\bibitem [{\citenamefont {Berry}(1984)}]{Berry1984}%
  \BibitemOpen
  \bibfield  {author} {\bibinfo {author} {\bibfnamefont {M.~V.}\ \bibnamefont
  {Berry}},\ }\bibfield  {title} {\bibinfo {title} {Quantal phase factors
  accompanying adiabatic changes},\ }\href
  {https://doi.org/10.1098/rspa.1984.0023} {\bibfield  {journal} {\bibinfo
  {journal} {Proc. R. Soc. A}\ }\textbf {\bibinfo {volume} {392}},\ \bibinfo
  {pages} {45–57} (\bibinfo {year} {1984})}\BibitemShut {NoStop}%
\bibitem [{\citenamefont {Thouless}\ \emph {et~al.}(1982)\citenamefont
  {Thouless}, \citenamefont {Kohmoto}, \citenamefont {Nightingale},\ and\
  \citenamefont {den Nijs}}]{TKNN1982}%
  \BibitemOpen
  \bibfield  {author} {\bibinfo {author} {\bibfnamefont {D.~J.}\ \bibnamefont
  {Thouless}}, \bibinfo {author} {\bibfnamefont {M.}~\bibnamefont {Kohmoto}},
  \bibinfo {author} {\bibfnamefont {M.~P.}\ \bibnamefont {Nightingale}},\ and\
  \bibinfo {author} {\bibfnamefont {M.}~\bibnamefont {den Nijs}},\ }\bibfield
  {title} {\bibinfo {title} {Quantized {H}all conductance in a two-dimensional
  periodic potential},\ }\href {https://doi.org/10.1103/PhysRevLett.49.405}
  {\bibfield  {journal} {\bibinfo  {journal} {Phys. Rev. Lett.}\ }\textbf
  {\bibinfo {volume} {49}},\ \bibinfo {pages} {405} (\bibinfo {year}
  {1982})}\BibitemShut {NoStop}%
\bibitem [{\citenamefont {Xiao}\ \emph {et~al.}(2010)\citenamefont {Xiao},
  \citenamefont {Chang},\ and\ \citenamefont {Niu}}]{XiaoChangNiu2010}%
  \BibitemOpen
  \bibfield  {author} {\bibinfo {author} {\bibfnamefont {D.}~\bibnamefont
  {Xiao}}, \bibinfo {author} {\bibfnamefont {M.-C.}\ \bibnamefont {Chang}},\
  and\ \bibinfo {author} {\bibfnamefont {Q.}~\bibnamefont {Niu}},\ }\bibfield
  {title} {\bibinfo {title} {{Berry} phase effects on electronic properties},\
  }\href {https://doi.org/10.1103/RevModPhys.82.1959} {\bibfield  {journal}
  {\bibinfo  {journal} {Rev. Mod. Phys.}\ }\textbf {\bibinfo {volume} {82}},\
  \bibinfo {pages} {1959} (\bibinfo {year} {2010})}\BibitemShut {NoStop}%
\bibitem [{\citenamefont {Yu}\ \emph {et~al.}(2025{\natexlab{a}})\citenamefont
  {Yu}, \citenamefont {Bernevig}, \citenamefont {Queiroz}, \citenamefont
  {Rossi}, \citenamefont {T{\"o}rm{\"a}},\ and\ \citenamefont
  {Yang}}]{Yu2025QuantumGeometry}%
  \BibitemOpen
  \bibfield  {author} {\bibinfo {author} {\bibfnamefont {J.}~\bibnamefont
  {Yu}}, \bibinfo {author} {\bibfnamefont {B.~A.}\ \bibnamefont {Bernevig}},
  \bibinfo {author} {\bibfnamefont {R.}~\bibnamefont {Queiroz}}, \bibinfo
  {author} {\bibfnamefont {E.}~\bibnamefont {Rossi}}, \bibinfo {author}
  {\bibfnamefont {P.}~\bibnamefont {T{\"o}rm{\"a}}},\ and\ \bibinfo {author}
  {\bibfnamefont {B.-J.}\ \bibnamefont {Yang}},\ }\bibfield  {title} {\bibinfo
  {title} {Quantum geometry in quantum materials},\ }\href
  {https://doi.org/10.1038/s41535-025-00801-3} {\bibfield  {journal} {\bibinfo
  {journal} {npj Quantum Mater.}\ }\textbf {\bibinfo {volume} {10}},\ \bibinfo
  {pages} {101} (\bibinfo {year} {2025}{\natexlab{a}})}\BibitemShut {NoStop}%
\bibitem [{\citenamefont {Roy}(2014)}]{Roy2014}%
  \BibitemOpen
  \bibfield  {author} {\bibinfo {author} {\bibfnamefont {R.}~\bibnamefont
  {Roy}},\ }\bibfield  {title} {\bibinfo {title} {Band geometry of fractional
  topological insulators},\ }\href {https://doi.org/10.1103/PhysRevB.90.165139}
  {\bibfield  {journal} {\bibinfo  {journal} {Phys. Rev. B}\ }\textbf {\bibinfo
  {volume} {90}},\ \bibinfo {pages} {165139} (\bibinfo {year}
  {2014})}\BibitemShut {NoStop}%
\bibitem [{\citenamefont {Peotta}\ and\ \citenamefont
  {T\"{o}rm\"{a}}(2015)}]{PeottaTorma2015}%
  \BibitemOpen
  \bibfield  {author} {\bibinfo {author} {\bibfnamefont {S.}~\bibnamefont
  {Peotta}}\ and\ \bibinfo {author} {\bibfnamefont {P.}~\bibnamefont
  {T\"{o}rm\"{a}}},\ }\bibfield  {title} {\bibinfo {title} {Superfluidity in
  topologically nontrivial flat bands},\ }\href
  {https://doi.org/10.1038/ncomms9944} {\bibfield  {journal} {\bibinfo
  {journal} {Nat. Commun.}\ }\textbf {\bibinfo {volume} {6}},\ \bibinfo {pages}
  {8944} (\bibinfo {year} {2015})}\BibitemShut {NoStop}%
\bibitem [{\citenamefont {Ozawa}\ and\ \citenamefont
  {Mera}(2021)}]{OzawaMera2021}%
  \BibitemOpen
  \bibfield  {author} {\bibinfo {author} {\bibfnamefont {T.}~\bibnamefont
  {Ozawa}}\ and\ \bibinfo {author} {\bibfnamefont {B.}~\bibnamefont {Mera}},\
  }\bibfield  {title} {\bibinfo {title} {Relations between topology and the
  quantum metric for {C}hern insulators},\ }\href
  {https://doi.org/10.1103/PhysRevB.104.045103} {\bibfield  {journal} {\bibinfo
   {journal} {Phys. Rev. B}\ }\textbf {\bibinfo {volume} {104}},\ \bibinfo
  {pages} {045103} (\bibinfo {year} {2021})},\ \bibinfo {note}
  {arXiv:2103.11582}\BibitemShut {NoStop}%
\bibitem [{\citenamefont {Marzari}\ and\ \citenamefont
  {Vanderbilt}(1997)}]{MarzariVanderbilt1997}%
  \BibitemOpen
  \bibfield  {author} {\bibinfo {author} {\bibfnamefont {N.}~\bibnamefont
  {Marzari}}\ and\ \bibinfo {author} {\bibfnamefont {D.}~\bibnamefont
  {Vanderbilt}},\ }\bibfield  {title} {\bibinfo {title} {Maximally localized
  generalized {W}annier functions for composite energy bands},\ }\href
  {https://doi.org/10.1103/PhysRevB.56.12847} {\bibfield  {journal} {\bibinfo
  {journal} {Phys. Rev. B}\ }\textbf {\bibinfo {volume} {56}},\ \bibinfo
  {pages} {12847} (\bibinfo {year} {1997})}\BibitemShut {NoStop}%
\bibitem [{\citenamefont {Xie}\ \emph {et~al.}(2020)\citenamefont {Xie},
  \citenamefont {Song}, \citenamefont {Lian},\ and\ \citenamefont
  {Bernevig}}]{Xie2020}%
  \BibitemOpen
  \bibfield  {author} {\bibinfo {author} {\bibfnamefont {F.}~\bibnamefont
  {Xie}}, \bibinfo {author} {\bibfnamefont {Z.}~\bibnamefont {Song}}, \bibinfo
  {author} {\bibfnamefont {B.}~\bibnamefont {Lian}},\ and\ \bibinfo {author}
  {\bibfnamefont {B.~A.}\ \bibnamefont {Bernevig}},\ }\bibfield  {title}
  {\bibinfo {title} {Topology-bounded superfluid weight in twisted bilayer
  graphene},\ }\href {https://doi.org/10.1103/PhysRevLett.124.167002}
  {\bibfield  {journal} {\bibinfo  {journal} {Phys. Rev. Lett.}\ }\textbf
  {\bibinfo {volume} {124}},\ \bibinfo {pages} {167002} (\bibinfo {year}
  {2020})}\BibitemShut {NoStop}%
\bibitem [{\citenamefont {Herzog-Arbeitman}\ \emph {et~al.}(2022)\citenamefont
  {Herzog-Arbeitman}, \citenamefont {Peri}, \citenamefont {Schindler},
  \citenamefont {Huber},\ and\ \citenamefont {Bernevig}}]{HerzogArbeitman2022}%
  \BibitemOpen
  \bibfield  {author} {\bibinfo {author} {\bibfnamefont {J.}~\bibnamefont
  {Herzog-Arbeitman}}, \bibinfo {author} {\bibfnamefont {V.}~\bibnamefont
  {Peri}}, \bibinfo {author} {\bibfnamefont {F.}~\bibnamefont {Schindler}},
  \bibinfo {author} {\bibfnamefont {S.~D.}\ \bibnamefont {Huber}},\ and\
  \bibinfo {author} {\bibfnamefont {B.~A.}\ \bibnamefont {Bernevig}},\
  }\bibfield  {title} {\bibinfo {title} {Superfluid weight bounds from symmetry
  and quantum geometry in flat bands},\ }\href
  {https://doi.org/10.1103/PhysRevLett.128.087002} {\bibfield  {journal}
  {\bibinfo  {journal} {Phys. Rev. Lett.}\ }\textbf {\bibinfo {volume} {128}},\
  \bibinfo {pages} {087002} (\bibinfo {year} {2022})}\BibitemShut {NoStop}%
\bibitem [{\citenamefont {Onishi}\ and\ \citenamefont
  {Fu}(2024)}]{OnishiFu2024}%
  \BibitemOpen
  \bibfield  {author} {\bibinfo {author} {\bibfnamefont {Y.}~\bibnamefont
  {Onishi}}\ and\ \bibinfo {author} {\bibfnamefont {L.}~\bibnamefont {Fu}},\
  }\bibfield  {title} {\bibinfo {title} {Fundamental bound on topological
  gap},\ }\href {https://doi.org/10.1103/PhysRevX.14.011052} {\bibfield
  {journal} {\bibinfo  {journal} {Phys. Rev. X}\ }\textbf {\bibinfo {volume}
  {14}},\ \bibinfo {pages} {011052} (\bibinfo {year} {2024})}\BibitemShut
  {NoStop}%
\bibitem [{\citenamefont {Jackson}\ \emph {et~al.}(2015)\citenamefont
  {Jackson}, \citenamefont {M{\"o}ller},\ and\ \citenamefont
  {Roy}}]{JacksonMollerRoy2015}%
  \BibitemOpen
  \bibfield  {author} {\bibinfo {author} {\bibfnamefont {T.~S.}\ \bibnamefont
  {Jackson}}, \bibinfo {author} {\bibfnamefont {G.}~\bibnamefont
  {M{\"o}ller}},\ and\ \bibinfo {author} {\bibfnamefont {R.}~\bibnamefont
  {Roy}},\ }\bibfield  {title} {\bibinfo {title} {Geometric stability of
  topological lattice phases},\ }\href {https://doi.org/10.1038/ncomms9629}
  {\bibfield  {journal} {\bibinfo  {journal} {Nat. Commun.}\ }\textbf {\bibinfo
  {volume} {6}},\ \bibinfo {pages} {8629} (\bibinfo {year} {2015})}\BibitemShut
  {NoStop}%
\bibitem [{\citenamefont {Wang}\ \emph {et~al.}(2021)\citenamefont {Wang},
  \citenamefont {Cano}, \citenamefont {Millis}, \citenamefont {Liu},\ and\
  \citenamefont {Yang}}]{Wang2021exact}%
  \BibitemOpen
  \bibfield  {author} {\bibinfo {author} {\bibfnamefont {J.}~\bibnamefont
  {Wang}}, \bibinfo {author} {\bibfnamefont {J.}~\bibnamefont {Cano}}, \bibinfo
  {author} {\bibfnamefont {A.~J.}\ \bibnamefont {Millis}}, \bibinfo {author}
  {\bibfnamefont {Z.}~\bibnamefont {Liu}},\ and\ \bibinfo {author}
  {\bibfnamefont {B.}~\bibnamefont {Yang}},\ }\bibfield  {title} {\bibinfo
  {title} {Exact {Landau} level description of geometry and interaction in a
  flatband},\ }\href {https://doi.org/10.1103/PhysRevLett.127.246403}
  {\bibfield  {journal} {\bibinfo  {journal} {Phys. Rev. Lett.}\ }\textbf
  {\bibinfo {volume} {127}},\ \bibinfo {pages} {246403} (\bibinfo {year}
  {2021})}\BibitemShut {NoStop}%
\bibitem [{\citenamefont {Ledwith}\ \emph {et~al.}(2020)\citenamefont
  {Ledwith}, \citenamefont {Tarnopolsky}, \citenamefont {Khalaf},\ and\
  \citenamefont {Vishwanath}}]{Ledwith2020}%
  \BibitemOpen
  \bibfield  {author} {\bibinfo {author} {\bibfnamefont {P.~J.}\ \bibnamefont
  {Ledwith}}, \bibinfo {author} {\bibfnamefont {G.}~\bibnamefont
  {Tarnopolsky}}, \bibinfo {author} {\bibfnamefont {E.}~\bibnamefont
  {Khalaf}},\ and\ \bibinfo {author} {\bibfnamefont {A.}~\bibnamefont
  {Vishwanath}},\ }\bibfield  {title} {\bibinfo {title} {Fractional {Chern}
  insulator states in twisted bilayer graphene: An analytical approach},\
  }\href {https://doi.org/10.1103/PhysRevResearch.2.023237} {\bibfield
  {journal} {\bibinfo  {journal} {Phys. Rev. Res.}\ }\textbf {\bibinfo {volume}
  {2}},\ \bibinfo {pages} {023237} (\bibinfo {year} {2020})}\BibitemShut
  {NoStop}%
\bibitem [{\citenamefont {Kwon}\ and\ \citenamefont
  {Yang}(2024)}]{KwonYang2024}%
  \BibitemOpen
  \bibfield  {author} {\bibinfo {author} {\bibfnamefont {S.}~\bibnamefont
  {Kwon}}\ and\ \bibinfo {author} {\bibfnamefont {B.-J.}\ \bibnamefont
  {Yang}},\ }\bibfield  {title} {\bibinfo {title} {Quantum geometric bound and
  ideal condition for {E}uler band topology},\ }\href
  {https://doi.org/10.1103/PhysRevB.109.L161111} {\bibfield  {journal}
  {\bibinfo  {journal} {Phys. Rev. B}\ }\textbf {\bibinfo {volume} {109}},\
  \bibinfo {pages} {L161111} (\bibinfo {year} {2024})},\ \Eprint
  {https://arxiv.org/abs/2311.11577} {arXiv:2311.11577} \BibitemShut {NoStop}%
\bibitem [{\citenamefont {Lim}\ \emph {et~al.}(2026)\citenamefont {Lim},
  \citenamefont {Jung}, \citenamefont {Qian},\ and\ \citenamefont
  {Yang}}]{Lim2026QK}%
  \BibitemOpen
  \bibfield  {author} {\bibinfo {author} {\bibfnamefont {H.}~\bibnamefont
  {Lim}}, \bibinfo {author} {\bibfnamefont {J.}~\bibnamefont {Jung}}, \bibinfo
  {author} {\bibfnamefont {Y.}~\bibnamefont {Qian}},\ and\ \bibinfo {author}
  {\bibfnamefont {B.-J.}\ \bibnamefont {Yang}},\ }\href@noop {} {\bibinfo
  {title} {Quaternion-{K\"ahler} geometry of time reversal symmetric crystals}}
  (\bibinfo {year} {2026}),\ \Eprint {https://arxiv.org/abs/2608.03178}
  {arXiv:2608.03178 [cond-mat.mes-hall]} \BibitemShut {NoStop}%
\bibitem [{\citenamefont {Zhao}\ \emph
  {et~al.}(2026{\natexlab{a}})\citenamefont {Zhao}, \citenamefont {Pan},
  \citenamefont {Yang},\ and\ \citenamefont {Wu}}]{ZhaoWu2026}%
  \BibitemOpen
  \bibfield  {author} {\bibinfo {author} {\bibfnamefont {J.}~\bibnamefont
  {Zhao}}, \bibinfo {author} {\bibfnamefont {Z.}~\bibnamefont {Pan}}, \bibinfo
  {author} {\bibfnamefont {K.}~\bibnamefont {Yang}},\ and\ \bibinfo {author}
  {\bibfnamefont {C.}~\bibnamefont {Wu}},\ }\href
  {https://arxiv.org/abs/2608.12221} {\bibinfo {title} {Second-{Chern} bounds
  in non-{Abelian} quantum geometry}} (\bibinfo {year} {2026}{\natexlab{a}}),\
  \Eprint {https://arxiv.org/abs/2608.12221} {arXiv:2608.12221
  [cond-mat.mes-hall]} \BibitemShut {NoStop}%
\bibitem [{\citenamefont {Hwang}\ \emph {et~al.}(2026)\citenamefont {Hwang},
  \citenamefont {Yu},\ and\ \citenamefont {Cho}}]{HwangYuCho2026}%
  \BibitemOpen
  \bibfield  {author} {\bibinfo {author} {\bibfnamefont {D.}~\bibnamefont
  {Hwang}}, \bibinfo {author} {\bibfnamefont {M.}~\bibnamefont {Yu}},\ and\
  \bibinfo {author} {\bibfnamefont {G.~Y.}\ \bibnamefont {Cho}},\ }\href@noop
  {} {\bibinfo {title} {Quaternionic {H}ermitian band geometry in four
  dimensions: Realization on ${S}^4$ and obstruction on ${T}^4$}} (\bibinfo
  {year} {2026}),\ \Eprint {https://arxiv.org/abs/2608.23556} {arXiv:2608.23556
  [cond-mat.mes-hall]} \BibitemShut {NoStop}%
\bibitem [{\citenamefont {Mera}\ \emph {et~al.}(2022)\citenamefont {Mera},
  \citenamefont {Zhang},\ and\ \citenamefont {Goldman}}]{MeraZhangGoldman2022}%
  \BibitemOpen
  \bibfield  {author} {\bibinfo {author} {\bibfnamefont {B.}~\bibnamefont
  {Mera}}, \bibinfo {author} {\bibfnamefont {A.}~\bibnamefont {Zhang}},\ and\
  \bibinfo {author} {\bibfnamefont {N.}~\bibnamefont {Goldman}},\ }\bibfield
  {title} {\bibinfo {title} {Relating the topology of {D}irac {H}amiltonians to
  quantum geometry: When the quantum metric dictates {C}hern numbers and
  winding numbers},\ }\href {https://doi.org/10.21468/SciPostPhys.12.1.018}
  {\bibfield  {journal} {\bibinfo  {journal} {SciPost Phys.}\ }\textbf
  {\bibinfo {volume} {12}},\ \bibinfo {pages} {018} (\bibinfo {year} {2022})},\
  \bibinfo {note} {arXiv:2106.00800}\BibitemShut {NoStop}%
\bibitem [{\citenamefont {von Gersdorff}\ and\ \citenamefont
  {Chen}(2021)}]{vonGersdorffChen2021}%
  \BibitemOpen
  \bibfield  {author} {\bibinfo {author} {\bibfnamefont {G.}~\bibnamefont {von
  Gersdorff}}\ and\ \bibinfo {author} {\bibfnamefont {W.}~\bibnamefont
  {Chen}},\ }\bibfield  {title} {\bibinfo {title} {Measurement of topological
  order based on metric-curvature correspondence},\ }\href
  {https://doi.org/10.1103/PhysRevB.104.195133} {\bibfield  {journal} {\bibinfo
   {journal} {Phys. Rev. B}\ }\textbf {\bibinfo {volume} {104}},\ \bibinfo
  {pages} {195133} (\bibinfo {year} {2021})}\BibitemShut {NoStop}%
\bibitem [{\citenamefont {Altland}\ and\ \citenamefont
  {Zirnbauer}(1997)}]{AltlandZirnbauer1997}%
  \BibitemOpen
  \bibfield  {author} {\bibinfo {author} {\bibfnamefont {A.}~\bibnamefont
  {Altland}}\ and\ \bibinfo {author} {\bibfnamefont {M.~R.}\ \bibnamefont
  {Zirnbauer}},\ }\bibfield  {title} {\bibinfo {title} {Nonstandard symmetry
  classes in mesoscopic normal-superconducting hybrid structures},\ }\href
  {https://doi.org/10.1103/PhysRevB.55.1142} {\bibfield  {journal} {\bibinfo
  {journal} {Phys. Rev. B}\ }\textbf {\bibinfo {volume} {55}},\ \bibinfo
  {pages} {1142} (\bibinfo {year} {1997})}\BibitemShut {NoStop}%
\bibitem [{\citenamefont {Schnyder}\ \emph {et~al.}(2008)\citenamefont
  {Schnyder}, \citenamefont {Ryu}, \citenamefont {Furusaki},\ and\
  \citenamefont {Ludwig}}]{Schnyder2008}%
  \BibitemOpen
  \bibfield  {author} {\bibinfo {author} {\bibfnamefont {A.~P.}\ \bibnamefont
  {Schnyder}}, \bibinfo {author} {\bibfnamefont {S.}~\bibnamefont {Ryu}},
  \bibinfo {author} {\bibfnamefont {A.}~\bibnamefont {Furusaki}},\ and\
  \bibinfo {author} {\bibfnamefont {A.~W.~W.}\ \bibnamefont {Ludwig}},\
  }\bibfield  {title} {\bibinfo {title} {Classification of topological
  insulators and superconductors in three spatial dimensions},\ }\href
  {https://doi.org/10.1103/PhysRevB.78.195125} {\bibfield  {journal} {\bibinfo
  {journal} {Phys. Rev. B}\ }\textbf {\bibinfo {volume} {78}},\ \bibinfo
  {pages} {195125} (\bibinfo {year} {2008})}\BibitemShut {NoStop}%
\bibitem [{\citenamefont {Kitaev}(2009)}]{Kitaev2009}%
  \BibitemOpen
  \bibfield  {author} {\bibinfo {author} {\bibfnamefont {A.}~\bibnamefont
  {Kitaev}},\ }\bibfield  {title} {\bibinfo {title} {Periodic table for
  topological insulators and superconductors},\ }\href
  {https://doi.org/10.1063/1.3149495} {\bibfield  {journal} {\bibinfo
  {journal} {AIP Conf. Proc.}\ }\textbf {\bibinfo {volume} {1134}},\ \bibinfo
  {pages} {22} (\bibinfo {year} {2009})}\BibitemShut {NoStop}%
\bibitem [{\citenamefont {Ryu}\ \emph {et~al.}(2010)\citenamefont {Ryu},
  \citenamefont {Schnyder}, \citenamefont {Furusaki},\ and\ \citenamefont
  {Ludwig}}]{Ryu2010}%
  \BibitemOpen
  \bibfield  {author} {\bibinfo {author} {\bibfnamefont {S.}~\bibnamefont
  {Ryu}}, \bibinfo {author} {\bibfnamefont {A.~P.}\ \bibnamefont {Schnyder}},
  \bibinfo {author} {\bibfnamefont {A.}~\bibnamefont {Furusaki}},\ and\
  \bibinfo {author} {\bibfnamefont {A.~W.~W.}\ \bibnamefont {Ludwig}},\
  }\bibfield  {title} {\bibinfo {title} {Topological insulators and
  superconductors: tenfold way and dimensional hierarchy},\ }\href
  {https://doi.org/10.1088/1367-2630/12/6/065010} {\bibfield  {journal}
  {\bibinfo  {journal} {New J. Phys.}\ }\textbf {\bibinfo {volume} {12}},\
  \bibinfo {pages} {065010} (\bibinfo {year} {2010})}\BibitemShut {NoStop}%
\bibitem [{\citenamefont {Qi}\ \emph {et~al.}(2008)\citenamefont {Qi},
  \citenamefont {Hughes},\ and\ \citenamefont {Zhang}}]{QiHughesZhang2008}%
  \BibitemOpen
  \bibfield  {author} {\bibinfo {author} {\bibfnamefont {X.-L.}\ \bibnamefont
  {Qi}}, \bibinfo {author} {\bibfnamefont {T.~L.}\ \bibnamefont {Hughes}},\
  and\ \bibinfo {author} {\bibfnamefont {S.-C.}\ \bibnamefont {Zhang}},\
  }\bibfield  {title} {\bibinfo {title} {Topological field theory of
  time-reversal invariant insulators},\ }\href
  {https://doi.org/10.1103/PhysRevB.78.195424} {\bibfield  {journal} {\bibinfo
  {journal} {Phys. Rev. B}\ }\textbf {\bibinfo {volume} {78}},\ \bibinfo
  {pages} {195424} (\bibinfo {year} {2008})}\BibitemShut {NoStop}%
\bibitem [{\citenamefont {Harvey}\ and\ \citenamefont
  {Lawson}(1982)}]{HarveyLawson1982}%
  \BibitemOpen
  \bibfield  {author} {\bibinfo {author} {\bibfnamefont {R.}~\bibnamefont
  {Harvey}}\ and\ \bibinfo {author} {\bibfnamefont {H.~B.}\ \bibnamefont
  {Lawson}, \bibfnamefont {Jr.}},\ }\bibfield  {title} {\bibinfo {title}
  {Calibrated geometries},\ }\href {https://doi.org/10.1007/BF02392726}
  {\bibfield  {journal} {\bibinfo  {journal} {Acta Math.}\ }\textbf {\bibinfo
  {volume} {148}},\ \bibinfo {pages} {47} (\bibinfo {year} {1982})}\BibitemShut
  {NoStop}%
\bibitem [{\citenamefont {Palumbo}(2026)}]{Palumbo2026calibrated}%
  \BibitemOpen
  \bibfield  {author} {\bibinfo {author} {\bibfnamefont {G.}~\bibnamefont
  {Palumbo}},\ }\href@noop {} {\bibinfo {title} {Quantum geometric bounds in
  topological matter from calibrated geometry}} (\bibinfo {year} {2026}),\
  \Eprint {https://arxiv.org/abs/2612.06307} {arXiv:2612.06307
  [cond-mat.mes-hall]} \BibitemShut {NoStop}%
\bibitem [{\citenamefont {Wirtinger}(1936)}]{Wirtinger1936}%
  \BibitemOpen
  \bibfield  {author} {\bibinfo {author} {\bibfnamefont {W.}~\bibnamefont
  {Wirtinger}},\ }\bibfield  {title} {\bibinfo {title} {Eine
  {D}eterminantenidentit{\"a}t und ihre {A}nwendung auf analytische {G}ebilde
  in euklidischer und {H}ermitescher {M}a{\ss}bestimmung},\ }\href
  {https://doi.org/10.1007/BF01699328} {\bibfield  {journal} {\bibinfo
  {journal} {Monatsh. Math. Phys.}\ }\textbf {\bibinfo {volume} {44}},\
  \bibinfo {pages} {343} (\bibinfo {year} {1936})}\BibitemShut {NoStop}%
\bibitem [{\citenamefont {Kraines}(1966)}]{Kraines1966}%
  \BibitemOpen
  \bibfield  {author} {\bibinfo {author} {\bibfnamefont {V.~Y.}\ \bibnamefont
  {Kraines}},\ }\bibfield  {title} {\bibinfo {title} {Topology of quaternionic
  manifolds},\ }\href {https://doi.org/10.1090/S0002-9947-1966-0192513-X}
  {\bibfield  {journal} {\bibinfo  {journal} {Trans. Am. Math. Soc.}\ }\textbf
  {\bibinfo {volume} {122}},\ \bibinfo {pages} {357} (\bibinfo {year}
  {1966})}\BibitemShut {NoStop}%
\bibitem [{\citenamefont {Berger}(1972)}]{Berger1972}%
  \BibitemOpen
  \bibfield  {author} {\bibinfo {author} {\bibfnamefont {M.}~\bibnamefont
  {Berger}},\ }\bibfield  {title} {\bibinfo {title} {Du c\^ot\'e de chez
  {P}u},\ }\href {https://doi.org/10.24033/asens.1219} {\bibfield  {journal}
  {\bibinfo  {journal} {Ann. Sci. \'Ec. Norm. Sup\'er. (4)}\ }\textbf {\bibinfo
  {volume} {5}},\ \bibinfo {pages} {1} (\bibinfo {year} {1972})}\BibitemShut
  {NoStop}%
\bibitem [{\citenamefont {Mera}\ and\ \citenamefont
  {Ozawa}(2021)}]{MeraOzawa2021}%
  \BibitemOpen
  \bibfield  {author} {\bibinfo {author} {\bibfnamefont {B.}~\bibnamefont
  {Mera}}\ and\ \bibinfo {author} {\bibfnamefont {T.}~\bibnamefont {Ozawa}},\
  }\bibfield  {title} {\bibinfo {title} {{K\"ahler} geometry and {C}hern
  insulators: Relations between topology and the quantum metric},\ }\href
  {https://doi.org/10.1103/PhysRevB.104.045104} {\bibfield  {journal} {\bibinfo
   {journal} {Phys. Rev. B}\ }\textbf {\bibinfo {volume} {104}},\ \bibinfo
  {pages} {045104} (\bibinfo {year} {2021})},\ \bibinfo {note}
  {arXiv:2103.11583}\BibitemShut {NoStop}%
\bibitem [{\citenamefont {Kobayashi}\ \emph {et~al.}(2026)\citenamefont
  {Kobayashi}, \citenamefont {Sato},\ and\ \citenamefont
  {Furusaki}}]{KobayashiSatoFurusaki2026}%
  \BibitemOpen
  \bibfield  {author} {\bibinfo {author} {\bibfnamefont {S.}~\bibnamefont
  {Kobayashi}}, \bibinfo {author} {\bibfnamefont {M.}~\bibnamefont {Sato}},\
  and\ \bibinfo {author} {\bibfnamefont {A.}~\bibnamefont {Furusaki}},\
  }\bibfield  {title} {\bibinfo {title} {Euler band topology in superfluids and
  superconductors},\ }\href {https://doi.org/10.1103/nxxl-wxwm} {\bibfield
  {journal} {\bibinfo  {journal} {Phys. Rev. B}\ }\textbf {\bibinfo {volume}
  {113}},\ \bibinfo {pages} {L060501} (\bibinfo {year} {2026})}\BibitemShut
  {NoStop}%
\bibitem [{\citenamefont {Gluck}\ \emph {et~al.}(1989)\citenamefont {Gluck},
  \citenamefont {Morgan},\ and\ \citenamefont
  {Ziller}}]{GluckMorganZiller1989}%
  \BibitemOpen
  \bibfield  {author} {\bibinfo {author} {\bibfnamefont {H.}~\bibnamefont
  {Gluck}}, \bibinfo {author} {\bibfnamefont {F.}~\bibnamefont {Morgan}},\ and\
  \bibinfo {author} {\bibfnamefont {W.}~\bibnamefont {Ziller}},\ }\bibfield
  {title} {\bibinfo {title} {Calibrated geometries in {G}rassmann manifolds},\
  }\href {https://doi.org/10.1007/BF02564674} {\bibfield  {journal} {\bibinfo
  {journal} {Comment. Math. Helv.}\ }\textbf {\bibinfo {volume} {64}},\
  \bibinfo {pages} {256} (\bibinfo {year} {1989})}\BibitemShut {NoStop}%
\bibitem [{\citenamefont {Tasaki}(1985)}]{Tasaki1985}%
  \BibitemOpen
  \bibfield  {author} {\bibinfo {author} {\bibfnamefont {H.}~\bibnamefont
  {Tasaki}},\ }\bibfield  {title} {\bibinfo {title} {Certain minimal or
  homologically volume minimizing submanifolds in compact symmetric spaces},\
  }\href@noop {} {\bibfield  {journal} {\bibinfo  {journal} {Tsukuba J. Math.}\
  }\textbf {\bibinfo {volume} {9}},\ \bibinfo {pages} {117} (\bibinfo {year}
  {1985})}\BibitemShut {NoStop}%
\bibitem [{\citenamefont {Gluck}\ \emph {et~al.}(1995)\citenamefont {Gluck},
  \citenamefont {Mackenzie},\ and\ \citenamefont
  {Morgan}}]{GluckMackenzieMorgan1995}%
  \BibitemOpen
  \bibfield  {author} {\bibinfo {author} {\bibfnamefont {H.}~\bibnamefont
  {Gluck}}, \bibinfo {author} {\bibfnamefont {D.}~\bibnamefont {Mackenzie}},\
  and\ \bibinfo {author} {\bibfnamefont {F.}~\bibnamefont {Morgan}},\
  }\bibfield  {title} {\bibinfo {title} {Volume-minimizing cycles in
  {G}rassmann manifolds},\ }\href
  {https://doi.org/10.1215/S0012-7094-95-07909-5} {\bibfield  {journal}
  {\bibinfo  {journal} {Duke Math. J.}\ }\textbf {\bibinfo {volume} {79}},\
  \bibinfo {pages} {335} (\bibinfo {year} {1995})}\BibitemShut {NoStop}%
\bibitem [{\citenamefont {Dadok}\ and\ \citenamefont
  {Harvey}(1999)}]{DadokHarvey1999}%
  \BibitemOpen
  \bibfield  {author} {\bibinfo {author} {\bibfnamefont {J.}~\bibnamefont
  {Dadok}}\ and\ \bibinfo {author} {\bibfnamefont {R.}~\bibnamefont {Harvey}},\
  }\bibfield  {title} {\bibinfo {title} {The {P}ontryagin 4-form},\ }\href
  {https://doi.org/10.1090/S0002-9939-99-05443-X} {\bibfield  {journal}
  {\bibinfo  {journal} {Proc. Amer. Math. Soc.}\ }\textbf {\bibinfo {volume}
  {127}},\ \bibinfo {pages} {3175} (\bibinfo {year} {1999})}\BibitemShut
  {NoStop}%
\bibitem [{\citenamefont {Milnor}(1963)}]{Milnor1963}%
  \BibitemOpen
  \bibfield  {author} {\bibinfo {author} {\bibfnamefont {J.}~\bibnamefont
  {Milnor}},\ }\href@noop {} {\emph {\bibinfo {title} {{Morse} Theory}}},\
  \bibinfo {series} {Annals of Mathematics Studies}, Vol.~\bibinfo {volume}
  {51}\ (\bibinfo  {publisher} {Princeton University Press},\ \bibinfo
  {address} {Princeton},\ \bibinfo {year} {1963})\BibitemShut {NoStop}%
\bibitem [{\citenamefont {Jankowski}\ \emph
  {et~al.}(2025{\natexlab{a}})\citenamefont {Jankowski}, \citenamefont
  {Morris}, \citenamefont {Bouhon}, \citenamefont {{\"U}nal},\ and\
  \citenamefont {Slager}}]{JankowskiEuler2025}%
  \BibitemOpen
  \bibfield  {author} {\bibinfo {author} {\bibfnamefont {W.~J.}\ \bibnamefont
  {Jankowski}}, \bibinfo {author} {\bibfnamefont {A.~S.}\ \bibnamefont
  {Morris}}, \bibinfo {author} {\bibfnamefont {A.}~\bibnamefont {Bouhon}},
  \bibinfo {author} {\bibfnamefont {F.~N.}\ \bibnamefont {{\"U}nal}},\ and\
  \bibinfo {author} {\bibfnamefont {R.-J.}\ \bibnamefont {Slager}},\ }\bibfield
   {title} {\bibinfo {title} {Optical manifestations and bounds of topological
  {E}uler class},\ }\href {https://doi.org/10.1103/PhysRevB.111.L081103}
  {\bibfield  {journal} {\bibinfo  {journal} {Phys. Rev. B}\ }\textbf {\bibinfo
  {volume} {111}},\ \bibinfo {pages} {L081103} (\bibinfo {year}
  {2025}{\natexlab{a}})}\BibitemShut {NoStop}%
\bibitem [{\citenamefont {Thouless}(1983)}]{Thouless1983}%
  \BibitemOpen
  \bibfield  {author} {\bibinfo {author} {\bibfnamefont {D.~J.}\ \bibnamefont
  {Thouless}},\ }\bibfield  {title} {\bibinfo {title} {Quantization of particle
  transport},\ }\href {https://doi.org/10.1103/PhysRevB.27.6083} {\bibfield
  {journal} {\bibinfo  {journal} {Phys. Rev. B}\ }\textbf {\bibinfo {volume}
  {27}},\ \bibinfo {pages} {6083} (\bibinfo {year} {1983})}\BibitemShut
  {NoStop}%
\bibitem [{SM()}]{SM}%
  \BibitemOpen
  \href@noop {} {}\bibinfo {note} {See Supplemental Material at [URL will be
  inserted by publisher] for the conventions, the dependence on the orbital
  positions, the classification of the invariant forms, the proofs of the
  comass values and of the descent theorem, and the lattice models that attain
  the bounds, which includes
  Refs.~\cite{FelixHalperinThomas2001,Macdonald1980,Gu1998,HalperinStasheff1979,GreubHalperinVanstone1976,MilnorStasheff1974}.}\BibitemShut
  {Stop}%
\bibitem [{\citenamefont {Zhao}\ \emph {et~al.}(2016)\citenamefont {Zhao},
  \citenamefont {Schnyder},\ and\ \citenamefont {Wang}}]{ZhaoSchnyderWang2016}%
  \BibitemOpen
  \bibfield  {author} {\bibinfo {author} {\bibfnamefont {Y.~X.}\ \bibnamefont
  {Zhao}}, \bibinfo {author} {\bibfnamefont {A.~P.}\ \bibnamefont {Schnyder}},\
  and\ \bibinfo {author} {\bibfnamefont {Z.~D.}\ \bibnamefont {Wang}},\
  }\bibfield  {title} {\bibinfo {title} {Unified theory of {$PT$} and {$CP$}
  invariant topological metals and nodal superconductors},\ }\href
  {https://doi.org/10.1103/PhysRevLett.116.156402} {\bibfield  {journal}
  {\bibinfo  {journal} {Phys. Rev. Lett.}\ }\textbf {\bibinfo {volume} {116}},\
  \bibinfo {pages} {156402} (\bibinfo {year} {2016})}\BibitemShut {NoStop}%
\bibitem [{\citenamefont {Bzdu\v{s}ek}\ and\ \citenamefont
  {Sigrist}(2017)}]{BzdusekSigrist2017}%
  \BibitemOpen
  \bibfield  {author} {\bibinfo {author} {\bibfnamefont {T.}~\bibnamefont
  {Bzdu\v{s}ek}}\ and\ \bibinfo {author} {\bibfnamefont {M.}~\bibnamefont
  {Sigrist}},\ }\bibfield  {title} {\bibinfo {title} {Robust doubly charged
  nodal lines and nodal surfaces in centrosymmetric systems},\ }\href
  {https://doi.org/10.1103/PhysRevB.96.155105} {\bibfield  {journal} {\bibinfo
  {journal} {Phys. Rev. B}\ }\textbf {\bibinfo {volume} {96}},\ \bibinfo
  {pages} {155105} (\bibinfo {year} {2017})}\BibitemShut {NoStop}%
\bibitem [{\citenamefont {Haldane}(1988)}]{Haldane1988}%
  \BibitemOpen
  \bibfield  {author} {\bibinfo {author} {\bibfnamefont {F.~D.~M.}\
  \bibnamefont {Haldane}},\ }\bibfield  {title} {\bibinfo {title} {Model for a
  quantum {H}all effect without {L}andau levels: Condensed-matter realization
  of the ``parity anomaly''},\ }\href
  {https://doi.org/10.1103/PhysRevLett.61.2015} {\bibfield  {journal} {\bibinfo
   {journal} {Phys. Rev. Lett.}\ }\textbf {\bibinfo {volume} {61}},\ \bibinfo
  {pages} {2015} (\bibinfo {year} {1988})}\BibitemShut {NoStop}%
\bibitem [{\citenamefont {Zhao}\ \emph
  {et~al.}(2026{\natexlab{b}})\citenamefont {Zhao}, \citenamefont {Ge},
  \citenamefont {Ryu},\ and\ \citenamefont {Yu}}]{ZhaoGeRyuYu2026}%
  \BibitemOpen
  \bibfield  {author} {\bibinfo {author} {\bibfnamefont {L.}~\bibnamefont
  {Zhao}}, \bibinfo {author} {\bibfnamefont {Y.}~\bibnamefont {Ge}}, \bibinfo
  {author} {\bibfnamefont {S.}~\bibnamefont {Ryu}},\ and\ \bibinfo {author}
  {\bibfnamefont {J.}~\bibnamefont {Yu}},\ }\href@noop {} {\bibinfo {title}
  {Ideal bands in tight-binding models}} (\bibinfo {year}
  {2026}{\natexlab{b}}),\ \Eprint {https://arxiv.org/abs/2607.20624}
  {arXiv:2607.20624} \BibitemShut {NoStop}%
\bibitem [{\citenamefont {Ahn}\ \emph {et~al.}(2019)\citenamefont {Ahn},
  \citenamefont {Park},\ and\ \citenamefont {Yang}}]{AhnParkYang2019}%
  \BibitemOpen
  \bibfield  {author} {\bibinfo {author} {\bibfnamefont {J.}~\bibnamefont
  {Ahn}}, \bibinfo {author} {\bibfnamefont {S.}~\bibnamefont {Park}},\ and\
  \bibinfo {author} {\bibfnamefont {B.-J.}\ \bibnamefont {Yang}},\ }\bibfield
  {title} {\bibinfo {title} {Failure of {N}ielsen--{N}inomiya theorem and
  fragile topology in two-dimensional systems with space-time inversion
  symmetry: application to twisted bilayer graphene at magic angle},\ }\href
  {https://doi.org/10.1103/PhysRevX.9.021013} {\bibfield  {journal} {\bibinfo
  {journal} {Phys. Rev. X}\ }\textbf {\bibinfo {volume} {9}},\ \bibinfo {pages}
  {021013} (\bibinfo {year} {2019})}\BibitemShut {NoStop}%
\bibitem [{\citenamefont {Yu}\ \emph {et~al.}(2025{\natexlab{b}})\citenamefont
  {Yu}, \citenamefont {Herzog-Arbeitman},\ and\ \citenamefont
  {Bernevig}}]{yu2025universal}%
  \BibitemOpen
  \bibfield  {author} {\bibinfo {author} {\bibfnamefont {J.}~\bibnamefont
  {Yu}}, \bibinfo {author} {\bibfnamefont {J.}~\bibnamefont
  {Herzog-Arbeitman}},\ and\ \bibinfo {author} {\bibfnamefont {B.~A.}\
  \bibnamefont {Bernevig}},\ }\bibfield  {title} {\bibinfo {title} {Universal
  {Wilson} loop bound of quantum geometry},\ }\href
  {https://doi.org/10.1103/mp2c-zzkt} {\bibfield  {journal} {\bibinfo
  {journal} {Phys. Rev. Lett.}\ }\textbf {\bibinfo {volume} {135}},\ \bibinfo
  {pages} {086401} (\bibinfo {year} {2025}{\natexlab{b}})}\BibitemShut
  {NoStop}%
\bibitem [{\citenamefont {Teo}\ and\ \citenamefont {Kane}(2010)}]{TeoKane2010}%
  \BibitemOpen
  \bibfield  {author} {\bibinfo {author} {\bibfnamefont {J.~C.~Y.}\
  \bibnamefont {Teo}}\ and\ \bibinfo {author} {\bibfnamefont {C.~L.}\
  \bibnamefont {Kane}},\ }\bibfield  {title} {\bibinfo {title} {Topological
  defects and gapless modes in insulators and superconductors},\ }\href
  {https://doi.org/10.1103/PhysRevB.82.115120} {\bibfield  {journal} {\bibinfo
  {journal} {Phys. Rev. B}\ }\textbf {\bibinfo {volume} {82}},\ \bibinfo
  {pages} {115120} (\bibinfo {year} {2010})}\BibitemShut {NoStop}%
\bibitem [{\citenamefont {Qi}\ \emph {et~al.}(2006)\citenamefont {Qi},
  \citenamefont {Wu},\ and\ \citenamefont {Zhang}}]{QiWuZhang2006}%
  \BibitemOpen
  \bibfield  {author} {\bibinfo {author} {\bibfnamefont {X.-L.}\ \bibnamefont
  {Qi}}, \bibinfo {author} {\bibfnamefont {Y.-S.}\ \bibnamefont {Wu}},\ and\
  \bibinfo {author} {\bibfnamefont {S.-C.}\ \bibnamefont {Zhang}},\ }\bibfield
  {title} {\bibinfo {title} {Topological quantization of the spin {H}all effect
  in two-dimensional paramagnetic semiconductors},\ }\href
  {https://doi.org/10.1103/PhysRevB.74.085308} {\bibfield  {journal} {\bibinfo
  {journal} {Phys. Rev. B}\ }\textbf {\bibinfo {volume} {74}},\ \bibinfo
  {pages} {085308} (\bibinfo {year} {2006})}\BibitemShut {NoStop}%
\bibitem [{\citenamefont {Stone}\ \emph {et~al.}(2011)\citenamefont {Stone},
  \citenamefont {Chiu},\ and\ \citenamefont {Roy}}]{StoneChiuRoy2011}%
  \BibitemOpen
  \bibfield  {author} {\bibinfo {author} {\bibfnamefont {M.}~\bibnamefont
  {Stone}}, \bibinfo {author} {\bibfnamefont {C.-K.}\ \bibnamefont {Chiu}},\
  and\ \bibinfo {author} {\bibfnamefont {A.}~\bibnamefont {Roy}},\ }\bibfield
  {title} {\bibinfo {title} {Symmetries, dimensions and topological insulators:
  the mechanism behind the face of the {B}ott clock},\ }\href@noop {}
  {\bibfield  {journal} {\bibinfo  {journal} {J. Phys. A: Math. Theor.}\
  }\textbf {\bibinfo {volume} {44}},\ \bibinfo {pages} {045001} (\bibinfo
  {year} {2011})}\BibitemShut {NoStop}%
\bibitem [{\citenamefont {Federer}(1969)}]{Federer1969}%
  \BibitemOpen
  \bibfield  {author} {\bibinfo {author} {\bibfnamefont {H.}~\bibnamefont
  {Federer}},\ }\href@noop {} {\emph {\bibinfo {title} {Geometric Measure
  Theory}}}\ (\bibinfo  {publisher} {Springer},\ \bibinfo {address} {Berlin},\
  \bibinfo {year} {1969})\BibitemShut {NoStop}%
\bibitem [{\citenamefont {Nakahara}(2003)}]{Nakahara2003}%
  \BibitemOpen
  \bibfield  {author} {\bibinfo {author} {\bibfnamefont {M.}~\bibnamefont
  {Nakahara}},\ }\href@noop {} {\emph {\bibinfo {title} {Geometry, Topology and
  Physics}}},\ \bibinfo {edition} {2nd}\ ed.\ (\bibinfo  {publisher} {Institute
  of Physics Publishing},\ \bibinfo {address} {Bristol},\ \bibinfo {year}
  {2003})\BibitemShut {NoStop}%
\bibitem [{\citenamefont {Atiyah}\ \emph {et~al.}(1964)\citenamefont {Atiyah},
  \citenamefont {Bott},\ and\ \citenamefont {Shapiro}}]{AtiyahBottShapiro1964}%
  \BibitemOpen
  \bibfield  {author} {\bibinfo {author} {\bibfnamefont {M.~F.}\ \bibnamefont
  {Atiyah}}, \bibinfo {author} {\bibfnamefont {R.}~\bibnamefont {Bott}},\ and\
  \bibinfo {author} {\bibfnamefont {A.}~\bibnamefont {Shapiro}},\ }\bibfield
  {title} {\bibinfo {title} {{Clifford} modules},\ }\href
  {https://doi.org/10.1016/0040-9383(64)90003-5} {\bibfield  {journal}
  {\bibinfo  {journal} {Topology}\ }\textbf {\bibinfo {volume} {3}},\ \bibinfo
  {pages} {3} (\bibinfo {year} {1964})}\BibitemShut {NoStop}%
\bibitem [{\citenamefont {Bouhon}\ \emph {et~al.}(2024)\citenamefont {Bouhon},
  \citenamefont {Zhu}, \citenamefont {Slager},\ and\ \citenamefont
  {Palumbo}}]{BouhonSecondEuler2024}%
  \BibitemOpen
  \bibfield  {author} {\bibinfo {author} {\bibfnamefont {A.}~\bibnamefont
  {Bouhon}}, \bibinfo {author} {\bibfnamefont {Y.-Q.}\ \bibnamefont {Zhu}},
  \bibinfo {author} {\bibfnamefont {R.-J.}\ \bibnamefont {Slager}},\ and\
  \bibinfo {author} {\bibfnamefont {G.}~\bibnamefont {Palumbo}},\ }\bibfield
  {title} {\bibinfo {title} {Second {E}uler number in four-dimensional
  matter},\ }\href {https://doi.org/10.1103/PhysRevB.110.195144} {\bibfield
  {journal} {\bibinfo  {journal} {Phys. Rev. B}\ }\textbf {\bibinfo {volume}
  {110}},\ \bibinfo {pages} {195144} (\bibinfo {year} {2024})}\BibitemShut
  {NoStop}%
\bibitem [{\citenamefont {Cartan}(1929)}]{ECartan1929}%
  \BibitemOpen
  \bibfield  {author} {\bibinfo {author} {\bibfnamefont {E.}~\bibnamefont
  {Cartan}},\ }\bibfield  {title} {\bibinfo {title} {Sur les invariants
  int\'egraux de certains espaces homog\`enes clos et les propri\'et\'es
  topologiques de ces espaces},\ }\href@noop {} {\bibfield  {journal} {\bibinfo
   {journal} {Ann. Soc. Polon. Math.}\ }\textbf {\bibinfo {volume} {8}},\
  \bibinfo {pages} {181} (\bibinfo {year} {1929})}\BibitemShut {NoStop}%
\bibitem [{\citenamefont {Borel}(1953)}]{Borel1953}%
  \BibitemOpen
  \bibfield  {author} {\bibinfo {author} {\bibfnamefont {A.}~\bibnamefont
  {Borel}},\ }\bibfield  {title} {\bibinfo {title} {Sur la cohomologie des
  espaces fibr\'es principaux et des espaces homog\`enes de groupes de {L}ie
  compacts},\ }\href@noop {} {\bibfield  {journal} {\bibinfo  {journal} {Ann.
  of Math.}\ }\textbf {\bibinfo {volume} {57}},\ \bibinfo {pages} {115}
  (\bibinfo {year} {1953})}\BibitemShut {NoStop}%
\bibitem [{\citenamefont {Cartan}(1951)}]{HCartan1950}%
  \BibitemOpen
  \bibfield  {author} {\bibinfo {author} {\bibfnamefont {H.}~\bibnamefont
  {Cartan}},\ }\bibfield  {title} {\bibinfo {title} {La transgression dans un
  groupe de {L}ie et dans un espace fibr\'e principal},\ }in\ \href@noop {}
  {\emph {\bibinfo {booktitle} {Colloque de Topologie (Espaces Fibr\'es),
  Bruxelles, 1950}}}\ (\bibinfo  {publisher} {Georges Thone, Li\`ege; Masson,
  Paris},\ \bibinfo {year} {1951})\ pp.\ \bibinfo {pages} {57--71}\BibitemShut
  {NoStop}%
\bibitem [{\citenamefont {Po}\ \emph {et~al.}(2018)\citenamefont {Po},
  \citenamefont {Watanabe},\ and\ \citenamefont
  {Vishwanath}}]{PoWatanabeVishwanath2018}%
  \BibitemOpen
  \bibfield  {author} {\bibinfo {author} {\bibfnamefont {H.~C.}\ \bibnamefont
  {Po}}, \bibinfo {author} {\bibfnamefont {H.}~\bibnamefont {Watanabe}},\ and\
  \bibinfo {author} {\bibfnamefont {A.}~\bibnamefont {Vishwanath}},\ }\bibfield
   {title} {\bibinfo {title} {Fragile topology and {W}annier obstructions},\
  }\href {https://doi.org/10.1103/PhysRevLett.121.126402} {\bibfield  {journal}
  {\bibinfo  {journal} {Phys. Rev. Lett.}\ }\textbf {\bibinfo {volume} {121}},\
  \bibinfo {pages} {126402} (\bibinfo {year} {2018})}\BibitemShut {NoStop}%
\bibitem [{\citenamefont {Cano}\ \emph {et~al.}(2018)\citenamefont {Cano},
  \citenamefont {Bradlyn}, \citenamefont {Wang}, \citenamefont {Elcoro},
  \citenamefont {Vergniory}, \citenamefont {Felser}, \citenamefont {Aroyo},\
  and\ \citenamefont {Bernevig}}]{Cano2018}%
  \BibitemOpen
  \bibfield  {author} {\bibinfo {author} {\bibfnamefont {J.}~\bibnamefont
  {Cano}}, \bibinfo {author} {\bibfnamefont {B.}~\bibnamefont {Bradlyn}},
  \bibinfo {author} {\bibfnamefont {Z.}~\bibnamefont {Wang}}, \bibinfo {author}
  {\bibfnamefont {L.}~\bibnamefont {Elcoro}}, \bibinfo {author} {\bibfnamefont
  {M.~G.}\ \bibnamefont {Vergniory}}, \bibinfo {author} {\bibfnamefont
  {C.}~\bibnamefont {Felser}}, \bibinfo {author} {\bibfnamefont {M.~I.}\
  \bibnamefont {Aroyo}},\ and\ \bibinfo {author} {\bibfnamefont {B.~A.}\
  \bibnamefont {Bernevig}},\ }\bibfield  {title} {\bibinfo {title} {Topology of
  disconnected elementary band representations},\ }\href
  {https://doi.org/10.1103/PhysRevLett.120.266401} {\bibfield  {journal}
  {\bibinfo  {journal} {Phys. Rev. Lett.}\ }\textbf {\bibinfo {volume} {120}},\
  \bibinfo {pages} {266401} (\bibinfo {year} {2018})}\BibitemShut {NoStop}%
\bibitem [{\citenamefont {Nelson}\ \emph {et~al.}(2021)\citenamefont {Nelson},
  \citenamefont {Neupert}, \citenamefont {Bzdu\v{s}ek},\ and\ \citenamefont
  {Alexandradinata}}]{Nelson2021}%
  \BibitemOpen
  \bibfield  {author} {\bibinfo {author} {\bibfnamefont {A.}~\bibnamefont
  {Nelson}}, \bibinfo {author} {\bibfnamefont {T.}~\bibnamefont {Neupert}},
  \bibinfo {author} {\bibfnamefont {T.}~\bibnamefont {Bzdu\v{s}ek}},\ and\
  \bibinfo {author} {\bibfnamefont {A.}~\bibnamefont {Alexandradinata}},\
  }\bibfield  {title} {\bibinfo {title} {Multicellularity of delicate
  topological insulators},\ }\href
  {https://doi.org/10.1103/PhysRevLett.126.216404} {\bibfield  {journal}
  {\bibinfo  {journal} {Phys. Rev. Lett.}\ }\textbf {\bibinfo {volume} {126}},\
  \bibinfo {pages} {216404} (\bibinfo {year} {2021})}\BibitemShut {NoStop}%
\bibitem [{\citenamefont {Nelson}\ \emph {et~al.}(2022)\citenamefont {Nelson},
  \citenamefont {Neupert}, \citenamefont {Alexandradinata},\ and\ \citenamefont
  {Bzdu\v{s}ek}}]{Nelson2022}%
  \BibitemOpen
  \bibfield  {author} {\bibinfo {author} {\bibfnamefont {A.}~\bibnamefont
  {Nelson}}, \bibinfo {author} {\bibfnamefont {T.}~\bibnamefont {Neupert}},
  \bibinfo {author} {\bibfnamefont {A.}~\bibnamefont {Alexandradinata}},\ and\
  \bibinfo {author} {\bibfnamefont {T.}~\bibnamefont {Bzdu\v{s}ek}},\
  }\bibfield  {title} {\bibinfo {title} {Delicate topology protected by
  rotation symmetry: Crystalline {H}opf insulators and beyond},\ }\href
  {https://doi.org/10.1103/PhysRevB.106.075124} {\bibfield  {journal} {\bibinfo
   {journal} {Phys. Rev. B}\ }\textbf {\bibinfo {volume} {106}},\ \bibinfo
  {pages} {075124} (\bibinfo {year} {2022})}\BibitemShut {NoStop}%
\bibitem [{\citenamefont {Lohse}\ \emph {et~al.}(2018)\citenamefont {Lohse},
  \citenamefont {Schweizer}, \citenamefont {Price}, \citenamefont
  {Zilberberg},\ and\ \citenamefont {Bloch}}]{Lohse2018}%
  \BibitemOpen
  \bibfield  {author} {\bibinfo {author} {\bibfnamefont {M.}~\bibnamefont
  {Lohse}}, \bibinfo {author} {\bibfnamefont {C.}~\bibnamefont {Schweizer}},
  \bibinfo {author} {\bibfnamefont {H.~M.}\ \bibnamefont {Price}}, \bibinfo
  {author} {\bibfnamefont {O.}~\bibnamefont {Zilberberg}},\ and\ \bibinfo
  {author} {\bibfnamefont {I.}~\bibnamefont {Bloch}},\ }\bibfield  {title}
  {\bibinfo {title} {Exploring {4D} quantum {H}all physics with a {2D}
  topological charge pump},\ }\href {https://doi.org/10.1038/nature25000}
  {\bibfield  {journal} {\bibinfo  {journal} {Nature}\ }\textbf {\bibinfo
  {volume} {553}},\ \bibinfo {pages} {55} (\bibinfo {year} {2018})}\BibitemShut
  {NoStop}%
\bibitem [{\citenamefont {Zilberberg}\ \emph {et~al.}(2018)\citenamefont
  {Zilberberg}, \citenamefont {Huang}, \citenamefont {Guglielmon},
  \citenamefont {Wang}, \citenamefont {Chen}, \citenamefont {Kraus},\ and\
  \citenamefont {Rechtsman}}]{Zilberberg2018}%
  \BibitemOpen
  \bibfield  {author} {\bibinfo {author} {\bibfnamefont {O.}~\bibnamefont
  {Zilberberg}}, \bibinfo {author} {\bibfnamefont {S.}~\bibnamefont {Huang}},
  \bibinfo {author} {\bibfnamefont {J.}~\bibnamefont {Guglielmon}}, \bibinfo
  {author} {\bibfnamefont {M.}~\bibnamefont {Wang}}, \bibinfo {author}
  {\bibfnamefont {K.~P.}\ \bibnamefont {Chen}}, \bibinfo {author}
  {\bibfnamefont {Y.~E.}\ \bibnamefont {Kraus}},\ and\ \bibinfo {author}
  {\bibfnamefont {M.~C.}\ \bibnamefont {Rechtsman}},\ }\bibfield  {title}
  {\bibinfo {title} {Photonic topological boundary pumping as a probe of {4D}
  quantum {H}all physics},\ }\href {https://doi.org/10.1038/nature25011}
  {\bibfield  {journal} {\bibinfo  {journal} {Nature}\ }\textbf {\bibinfo
  {volume} {553}},\ \bibinfo {pages} {59} (\bibinfo {year} {2018})}\BibitemShut
  {NoStop}%
\bibitem [{\citenamefont {Li}\ \emph {et~al.}(2026)\citenamefont {Li},
  \citenamefont {Qin}, \citenamefont {Fu},\ and\ \citenamefont
  {Li}}]{LiQinFuLi2026}%
  \BibitemOpen
  \bibfield  {author} {\bibinfo {author} {\bibfnamefont {C.-A.}\ \bibnamefont
  {Li}}, \bibinfo {author} {\bibfnamefont {Y.}~\bibnamefont {Qin}}, \bibinfo
  {author} {\bibfnamefont {B.}~\bibnamefont {Fu}},\ and\ \bibinfo {author}
  {\bibfnamefont {J.}~\bibnamefont {Li}},\ }\href@noop {} {\bibinfo {title}
  {Hidden topology and strong quantum metric bounds in trivial systems}}
  (\bibinfo {year} {2026}),\ \Eprint {https://arxiv.org/abs/2607.24208}
  {arXiv:2607.24208} \BibitemShut {NoStop}%
\bibitem [{\citenamefont {Pai}\ and\ \citenamefont
  {Zhang}(2025)}]{PaiZhang2025}%
  \BibitemOpen
  \bibfield  {author} {\bibinfo {author} {\bibfnamefont {P.}~\bibnamefont
  {Pai}}\ and\ \bibinfo {author} {\bibfnamefont {F.}~\bibnamefont {Zhang}},\
  }\href@noop {} {\bibinfo {title} {Isoperimetric inequalities in quantum
  geometry}} (\bibinfo {year} {2025}),\ \Eprint
  {https://arxiv.org/abs/2503.16604} {arXiv:2503.16604} \BibitemShut {NoStop}%
\bibitem [{\citenamefont {Hung}\ \emph {et~al.}(2026)\citenamefont {Hung},
  \citenamefont {Onishi}, \citenamefont {Lin}, \citenamefont {Fu},\ and\
  \citenamefont {Bansil}}]{Hung2026}%
  \BibitemOpen
  \bibfield  {author} {\bibinfo {author} {\bibfnamefont {Y.-C.}\ \bibnamefont
  {Hung}}, \bibinfo {author} {\bibfnamefont {Y.}~\bibnamefont {Onishi}},
  \bibinfo {author} {\bibfnamefont {H.}~\bibnamefont {Lin}}, \bibinfo {author}
  {\bibfnamefont {L.}~\bibnamefont {Fu}},\ and\ \bibinfo {author}
  {\bibfnamefont {A.}~\bibnamefont {Bansil}},\ }\bibfield  {title} {\bibinfo
  {title} {Extending topological bound on quantum weight beyond
  symmetry-protected topological phases},\ }\href
  {https://doi.org/10.1103/vmhd-jn5y} {\bibfield  {journal} {\bibinfo
  {journal} {Phys. Rev. Lett.}\ }\textbf {\bibinfo {volume} {137}},\ \bibinfo
  {pages} {126601} (\bibinfo {year} {2026})}\BibitemShut {NoStop}%
\bibitem [{\citenamefont {Jankowski}\ \emph
  {et~al.}(2025{\natexlab{b}})\citenamefont {Jankowski}, \citenamefont
  {Slager},\ and\ \citenamefont {Lange}}]{JankowskiSlagerLange2025}%
  \BibitemOpen
  \bibfield  {author} {\bibinfo {author} {\bibfnamefont {W.~J.}\ \bibnamefont
  {Jankowski}}, \bibinfo {author} {\bibfnamefont {R.-J.}\ \bibnamefont
  {Slager}},\ and\ \bibinfo {author} {\bibfnamefont {G.~F.}\ \bibnamefont
  {Lange}},\ }\bibfield  {title} {\bibinfo {title} {Quantum geometric bounds in
  spinful systems with trivial band topology},\ }\href
  {https://doi.org/10.1103/zlxq-fxgc} {\bibfield  {journal} {\bibinfo
  {journal} {Phys. Rev. Res.}\ }\textbf {\bibinfo {volume} {7}},\ \bibinfo
  {pages} {L042011} (\bibinfo {year} {2025}{\natexlab{b}})}\BibitemShut
  {NoStop}%
\bibitem [{\citenamefont {Moore}\ \emph {et~al.}(2008)\citenamefont {Moore},
  \citenamefont {Ran},\ and\ \citenamefont {Wen}}]{MooreRanWen2008}%
  \BibitemOpen
  \bibfield  {author} {\bibinfo {author} {\bibfnamefont {J.~E.}\ \bibnamefont
  {Moore}}, \bibinfo {author} {\bibfnamefont {Y.}~\bibnamefont {Ran}},\ and\
  \bibinfo {author} {\bibfnamefont {X.-G.}\ \bibnamefont {Wen}},\ }\bibfield
  {title} {\bibinfo {title} {Topological surface states in three-dimensional
  magnetic insulators},\ }\href
  {https://doi.org/10.1103/PhysRevLett.101.186805} {\bibfield  {journal}
  {\bibinfo  {journal} {Phys. Rev. Lett.}\ }\textbf {\bibinfo {volume} {101}},\
  \bibinfo {pages} {186805} (\bibinfo {year} {2008})}\BibitemShut {NoStop}%
\bibitem [{\citenamefont {Deng}\ \emph {et~al.}(2013)\citenamefont {Deng},
  \citenamefont {Wang}, \citenamefont {Shen},\ and\ \citenamefont
  {Duan}}]{DengWangShenDuan2013}%
  \BibitemOpen
  \bibfield  {author} {\bibinfo {author} {\bibfnamefont {D.-L.}\ \bibnamefont
  {Deng}}, \bibinfo {author} {\bibfnamefont {S.-T.}\ \bibnamefont {Wang}},
  \bibinfo {author} {\bibfnamefont {C.}~\bibnamefont {Shen}},\ and\ \bibinfo
  {author} {\bibfnamefont {L.-M.}\ \bibnamefont {Duan}},\ }\bibfield  {title}
  {\bibinfo {title} {{H}opf insulators and their topologically protected
  surface states},\ }\href {https://doi.org/10.1103/PhysRevB.88.201105}
  {\bibfield  {journal} {\bibinfo  {journal} {Phys. Rev. B}\ }\textbf {\bibinfo
  {volume} {88}},\ \bibinfo {pages} {201105} (\bibinfo {year}
  {2013})}\BibitemShut {NoStop}%
\bibitem [{\citenamefont {Lim}\ \emph {et~al.}(2023)\citenamefont {Lim},
  \citenamefont {Kim},\ and\ \citenamefont {Yang}}]{LimKimYang2023}%
  \BibitemOpen
  \bibfield  {author} {\bibinfo {author} {\bibfnamefont {H.}~\bibnamefont
  {Lim}}, \bibinfo {author} {\bibfnamefont {S.}~\bibnamefont {Kim}},\ and\
  \bibinfo {author} {\bibfnamefont {B.-J.}\ \bibnamefont {Yang}},\ }\bibfield
  {title} {\bibinfo {title} {Real {H}opf insulator},\ }\href
  {https://doi.org/10.1103/PhysRevB.108.125101} {\bibfield  {journal} {\bibinfo
   {journal} {Phys. Rev. B}\ }\textbf {\bibinfo {volume} {108}},\ \bibinfo
  {pages} {125101} (\bibinfo {year} {2023})}\BibitemShut {NoStop}%
\bibitem [{\citenamefont {Kobayashi}\ and\ \citenamefont
  {Nomizu}(1969)}]{KobayashiNomizu1969}%
  \BibitemOpen
  \bibfield  {author} {\bibinfo {author} {\bibfnamefont {S.}~\bibnamefont
  {Kobayashi}}\ and\ \bibinfo {author} {\bibfnamefont {K.}~\bibnamefont
  {Nomizu}},\ }\href@noop {} {\emph {\bibinfo {title} {Foundations of
  Differential Geometry}}},\ Vol.~\bibinfo {volume} {II}\ (\bibinfo
  {publisher} {Interscience},\ \bibinfo {address} {New York},\ \bibinfo {year}
  {1969})\BibitemShut {NoStop}%
\bibitem [{\citenamefont {Arnold}(1967)}]{Arnold1967}%
  \BibitemOpen
  \bibfield  {author} {\bibinfo {author} {\bibfnamefont {V.~I.}\ \bibnamefont
  {Arnold}},\ }\bibfield  {title} {\bibinfo {title} {Characteristic class
  entering in quantization conditions},\ }\href
  {https://doi.org/10.1007/BF01075861} {\bibfield  {journal} {\bibinfo
  {journal} {Funct. Anal. Appl.}\ }\textbf {\bibinfo {volume} {1}},\ \bibinfo
  {pages} {1} (\bibinfo {year} {1967})}\BibitemShut {NoStop}%
\bibitem [{\citenamefont {Horn}\ and\ \citenamefont
  {Johnson}(2013)}]{HornJohnson2013}%
  \BibitemOpen
  \bibfield  {author} {\bibinfo {author} {\bibfnamefont {R.~A.}\ \bibnamefont
  {Horn}}\ and\ \bibinfo {author} {\bibfnamefont {C.~R.}\ \bibnamefont
  {Johnson}},\ }\href {https://doi.org/10.1017/CBO9781139020411} {\emph
  {\bibinfo {title} {Matrix Analysis}}},\ \bibinfo {edition} {2nd}\ ed.\
  (\bibinfo  {publisher} {Cambridge University Press},\ \bibinfo {address}
  {Cambridge},\ \bibinfo {year} {2013})\BibitemShut {NoStop}%
\bibitem [{\citenamefont {Chiu}\ \emph {et~al.}(2016)\citenamefont {Chiu},
  \citenamefont {Teo}, \citenamefont {Schnyder},\ and\ \citenamefont
  {Ryu}}]{Chiu2016}%
  \BibitemOpen
  \bibfield  {author} {\bibinfo {author} {\bibfnamefont {C.-K.}\ \bibnamefont
  {Chiu}}, \bibinfo {author} {\bibfnamefont {J.~C.~Y.}\ \bibnamefont {Teo}},
  \bibinfo {author} {\bibfnamefont {A.~P.}\ \bibnamefont {Schnyder}},\ and\
  \bibinfo {author} {\bibfnamefont {S.}~\bibnamefont {Ryu}},\ }\bibfield
  {title} {\bibinfo {title} {Classification of topological quantum matter with
  symmetries},\ }\href {https://doi.org/10.1103/RevModPhys.88.035005}
  {\bibfield  {journal} {\bibinfo  {journal} {Rev. Mod. Phys.}\ }\textbf
  {\bibinfo {volume} {88}},\ \bibinfo {pages} {035005} (\bibinfo {year}
  {2016})}\BibitemShut {NoStop}%
\bibitem [{\citenamefont {Quast}(2013)}]{Quast2013}%
  \BibitemOpen
  \bibfield  {author} {\bibinfo {author} {\bibfnamefont {P.}~\bibnamefont
  {Quast}},\ }\bibfield  {title} {\bibinfo {title} {Centrioles in symmetric
  spaces},\ }\href {https://doi.org/10.1215/00277630-2141499} {\bibfield
  {journal} {\bibinfo  {journal} {Nagoya Math. J.}\ }\textbf {\bibinfo {volume}
  {211}},\ \bibinfo {pages} {51} (\bibinfo {year} {2013})}\BibitemShut
  {NoStop}%
\bibitem [{\citenamefont {Bott}(1959)}]{Bott1959}%
  \BibitemOpen
  \bibfield  {author} {\bibinfo {author} {\bibfnamefont {R.}~\bibnamefont
  {Bott}},\ }\bibfield  {title} {\bibinfo {title} {The stable homotopy of the
  classical groups},\ }\href@noop {} {\bibfield  {journal} {\bibinfo  {journal}
  {Ann. of Math.}\ }\textbf {\bibinfo {volume} {70}},\ \bibinfo {pages} {313}
  (\bibinfo {year} {1959})}\BibitemShut {NoStop}%
\bibitem [{\citenamefont {Chern}\ and\ \citenamefont
  {Simons}(1974)}]{ChernSimons1974}%
  \BibitemOpen
  \bibfield  {author} {\bibinfo {author} {\bibfnamefont {S.-S.}\ \bibnamefont
  {Chern}}\ and\ \bibinfo {author} {\bibfnamefont {J.}~\bibnamefont {Simons}},\
  }\bibfield  {title} {\bibinfo {title} {Characteristic forms and geometric
  invariants},\ }\href {https://doi.org/10.2307/1971013} {\bibfield  {journal}
  {\bibinfo  {journal} {Ann. of Math.}\ }\textbf {\bibinfo {volume} {99}},\
  \bibinfo {pages} {48} (\bibinfo {year} {1974})}\BibitemShut {NoStop}%
\bibitem [{\citenamefont {Souza}\ \emph {et~al.}(2000)\citenamefont {Souza},
  \citenamefont {Wilkens},\ and\ \citenamefont
  {Martin}}]{SouzaWilkensMartin2000}%
  \BibitemOpen
  \bibfield  {author} {\bibinfo {author} {\bibfnamefont {I.}~\bibnamefont
  {Souza}}, \bibinfo {author} {\bibfnamefont {T.}~\bibnamefont {Wilkens}},\
  and\ \bibinfo {author} {\bibfnamefont {R.~M.}\ \bibnamefont {Martin}},\
  }\bibfield  {title} {\bibinfo {title} {Polarization and localization in
  insulators: Generating function approach},\ }\href
  {https://doi.org/10.1103/PhysRevB.62.1666} {\bibfield  {journal} {\bibinfo
  {journal} {Phys. Rev. B}\ }\textbf {\bibinfo {volume} {62}},\ \bibinfo
  {pages} {1666} (\bibinfo {year} {2000})}\BibitemShut {NoStop}%
\bibitem [{\citenamefont {Esin}\ \emph {et~al.}(2025)\citenamefont {Esin},
  \citenamefont {Lantagne-Hurtubise}, \citenamefont {Nathan},\ and\
  \citenamefont {Refael}}]{Esin2025}%
  \BibitemOpen
  \bibfield  {author} {\bibinfo {author} {\bibfnamefont {I.}~\bibnamefont
  {Esin}}, \bibinfo {author} {\bibfnamefont {E.}~\bibnamefont
  {Lantagne-Hurtubise}}, \bibinfo {author} {\bibfnamefont {F.}~\bibnamefont
  {Nathan}},\ and\ \bibinfo {author} {\bibfnamefont {G.}~\bibnamefont
  {Refael}},\ }\bibfield  {title} {\bibinfo {title} {Quantum geometry and
  bounds on dissipation in slowly driven quantum systems},\ }\href
  {https://doi.org/10.1103/PhysRevLett.134.146603} {\bibfield  {journal}
  {\bibinfo  {journal} {Phys. Rev. Lett.}\ }\textbf {\bibinfo {volume} {134}},\
  \bibinfo {pages} {146603} (\bibinfo {year} {2025})}\BibitemShut {NoStop}%
\bibitem [{\citenamefont {King-Smith}\ and\ \citenamefont
  {Vanderbilt}(1993)}]{KingSmithVanderbilt1993}%
  \BibitemOpen
  \bibfield  {author} {\bibinfo {author} {\bibfnamefont {R.~D.}\ \bibnamefont
  {King-Smith}}\ and\ \bibinfo {author} {\bibfnamefont {D.}~\bibnamefont
  {Vanderbilt}},\ }\bibfield  {title} {\bibinfo {title} {Theory of polarization
  of crystalline solids},\ }\href {https://doi.org/10.1103/PhysRevB.47.1651}
  {\bibfield  {journal} {\bibinfo  {journal} {Phys. Rev. B}\ }\textbf {\bibinfo
  {volume} {47}},\ \bibinfo {pages} {1651} (\bibinfo {year}
  {1993})}\BibitemShut {NoStop}%
\bibitem [{\citenamefont {Taherinejad}\ and\ \citenamefont
  {Vanderbilt}(2015)}]{TaherinejadVanderbilt2015}%
  \BibitemOpen
  \bibfield  {author} {\bibinfo {author} {\bibfnamefont {M.}~\bibnamefont
  {Taherinejad}}\ and\ \bibinfo {author} {\bibfnamefont {D.}~\bibnamefont
  {Vanderbilt}},\ }\bibfield  {title} {\bibinfo {title} {Adiabatic pumping of
  {C}hern-{S}imons axion coupling},\ }\href
  {https://doi.org/10.1103/PhysRevLett.114.096401} {\bibfield  {journal}
  {\bibinfo  {journal} {Phys. Rev. Lett.}\ }\textbf {\bibinfo {volume} {114}},\
  \bibinfo {pages} {096401} (\bibinfo {year} {2015})}\BibitemShut {NoStop}%
\bibitem [{\citenamefont {Zak}(1989)}]{Zak1989}%
  \BibitemOpen
  \bibfield  {author} {\bibinfo {author} {\bibfnamefont {J.}~\bibnamefont
  {Zak}},\ }\bibfield  {title} {\bibinfo {title} {{Berry}'s phase for energy
  bands in solids},\ }\href {https://doi.org/10.1103/PhysRevLett.62.2747}
  {\bibfield  {journal} {\bibinfo  {journal} {Phys. Rev. Lett.}\ }\textbf
  {\bibinfo {volume} {62}},\ \bibinfo {pages} {2747} (\bibinfo {year}
  {1989})}\BibitemShut {NoStop}%
\bibitem [{\citenamefont {Ryu}\ and\ \citenamefont
  {Hatsugai}(2002)}]{RyuHatsugai2002}%
  \BibitemOpen
  \bibfield  {author} {\bibinfo {author} {\bibfnamefont {S.}~\bibnamefont
  {Ryu}}\ and\ \bibinfo {author} {\bibfnamefont {Y.}~\bibnamefont {Hatsugai}},\
  }\bibfield  {title} {\bibinfo {title} {Topological origin of zero-energy edge
  states in particle-hole symmetric systems},\ }\href
  {https://doi.org/10.1103/PhysRevLett.89.077002} {\bibfield  {journal}
  {\bibinfo  {journal} {Phys. Rev. Lett.}\ }\textbf {\bibinfo {volume} {89}},\
  \bibinfo {pages} {077002} (\bibinfo {year} {2002})}\BibitemShut {NoStop}%
\bibitem [{\citenamefont {Kolodrubetz}\ \emph {et~al.}(2017)\citenamefont
  {Kolodrubetz}, \citenamefont {Sels}, \citenamefont {Mehta},\ and\
  \citenamefont {Polkovnikov}}]{Kolodrubetz2017}%
  \BibitemOpen
  \bibfield  {author} {\bibinfo {author} {\bibfnamefont {M.}~\bibnamefont
  {Kolodrubetz}}, \bibinfo {author} {\bibfnamefont {D.}~\bibnamefont {Sels}},
  \bibinfo {author} {\bibfnamefont {P.}~\bibnamefont {Mehta}},\ and\ \bibinfo
  {author} {\bibfnamefont {A.}~\bibnamefont {Polkovnikov}},\ }\bibfield
  {title} {\bibinfo {title} {Geometry and non-adiabatic response in quantum and
  classical systems},\ }\href {https://doi.org/10.1016/j.physrep.2017.07.001}
  {\bibfield  {journal} {\bibinfo  {journal} {Phys. Rep.}\ }\textbf {\bibinfo
  {volume} {697}},\ \bibinfo {pages} {1} (\bibinfo {year} {2017})}\BibitemShut
  {NoStop}%
\bibitem [{\citenamefont {Song}\ \emph {et~al.}(2024)\citenamefont {Song},
  \citenamefont {You}, \citenamefont {Sun}, \citenamefont {Wu}, \citenamefont
  {Chen}, \citenamefont {Huang}, \citenamefont {Qiu}, \citenamefont {Zhu},
  \citenamefont {Zhang},\ and\ \citenamefont {Li}}]{Song2024}%
  \BibitemOpen
  \bibfield  {author} {\bibinfo {author} {\bibfnamefont {W.}~\bibnamefont
  {Song}}, \bibinfo {author} {\bibfnamefont {O.}~\bibnamefont {You}}, \bibinfo
  {author} {\bibfnamefont {J.}~\bibnamefont {Sun}}, \bibinfo {author}
  {\bibfnamefont {S.}~\bibnamefont {Wu}}, \bibinfo {author} {\bibfnamefont
  {C.}~\bibnamefont {Chen}}, \bibinfo {author} {\bibfnamefont {C.}~\bibnamefont
  {Huang}}, \bibinfo {author} {\bibfnamefont {K.}~\bibnamefont {Qiu}}, \bibinfo
  {author} {\bibfnamefont {S.}~\bibnamefont {Zhu}}, \bibinfo {author}
  {\bibfnamefont {S.}~\bibnamefont {Zhang}},\ and\ \bibinfo {author}
  {\bibfnamefont {T.}~\bibnamefont {Li}},\ }\bibfield  {title} {\bibinfo
  {title} {Fast topological pumps via quantum metric engineering on photonic
  chips},\ }\href {https://doi.org/10.1126/sciadv.adn5028} {\bibfield
  {journal} {\bibinfo  {journal} {Sci. Adv.}\ }\textbf {\bibinfo {volume}
  {10}},\ \bibinfo {pages} {eadn5028} (\bibinfo {year} {2024})}\BibitemShut
  {NoStop}%
\bibitem [{\citenamefont {Rice}\ and\ \citenamefont
  {Mele}(1982)}]{RiceMele1982}%
  \BibitemOpen
  \bibfield  {author} {\bibinfo {author} {\bibfnamefont {M.~J.}\ \bibnamefont
  {Rice}}\ and\ \bibinfo {author} {\bibfnamefont {E.~J.}\ \bibnamefont
  {Mele}},\ }\bibfield  {title} {\bibinfo {title} {Elementary excitations of a
  linearly conjugated diatomic polymer},\ }\href
  {https://doi.org/10.1103/PhysRevLett.49.1455} {\bibfield  {journal} {\bibinfo
   {journal} {Phys. Rev. Lett.}\ }\textbf {\bibinfo {volume} {49}},\ \bibinfo
  {pages} {1455} (\bibinfo {year} {1982})}\BibitemShut {NoStop}%
\bibitem [{\citenamefont {Lohse}\ \emph {et~al.}(2016)\citenamefont {Lohse},
  \citenamefont {Schweizer}, \citenamefont {Zilberberg}, \citenamefont
  {Aidelsburger},\ and\ \citenamefont {Bloch}}]{Lohse2016}%
  \BibitemOpen
  \bibfield  {author} {\bibinfo {author} {\bibfnamefont {M.}~\bibnamefont
  {Lohse}}, \bibinfo {author} {\bibfnamefont {C.}~\bibnamefont {Schweizer}},
  \bibinfo {author} {\bibfnamefont {O.}~\bibnamefont {Zilberberg}}, \bibinfo
  {author} {\bibfnamefont {M.}~\bibnamefont {Aidelsburger}},\ and\ \bibinfo
  {author} {\bibfnamefont {I.}~\bibnamefont {Bloch}},\ }\bibfield  {title}
  {\bibinfo {title} {A {T}houless quantum pump with ultracold bosonic atoms in
  an optical superlattice},\ }\href {https://doi.org/10.1038/nphys3584}
  {\bibfield  {journal} {\bibinfo  {journal} {Nat. Phys.}\ }\textbf {\bibinfo
  {volume} {12}},\ \bibinfo {pages} {350} (\bibinfo {year} {2016})}\BibitemShut
  {NoStop}%
\bibitem [{\citenamefont {Nakajima}\ \emph {et~al.}(2016)\citenamefont
  {Nakajima}, \citenamefont {Tomita}, \citenamefont {Taie}, \citenamefont
  {Ichinose}, \citenamefont {Ozawa}, \citenamefont {Wang}, \citenamefont
  {Troyer},\ and\ \citenamefont {Takahashi}}]{Nakajima2016}%
  \BibitemOpen
  \bibfield  {author} {\bibinfo {author} {\bibfnamefont {S.}~\bibnamefont
  {Nakajima}}, \bibinfo {author} {\bibfnamefont {T.}~\bibnamefont {Tomita}},
  \bibinfo {author} {\bibfnamefont {S.}~\bibnamefont {Taie}}, \bibinfo {author}
  {\bibfnamefont {T.}~\bibnamefont {Ichinose}}, \bibinfo {author}
  {\bibfnamefont {H.}~\bibnamefont {Ozawa}}, \bibinfo {author} {\bibfnamefont
  {L.}~\bibnamefont {Wang}}, \bibinfo {author} {\bibfnamefont {M.}~\bibnamefont
  {Troyer}},\ and\ \bibinfo {author} {\bibfnamefont {Y.}~\bibnamefont
  {Takahashi}},\ }\bibfield  {title} {\bibinfo {title} {Topological {T}houless
  pumping of ultracold fermions},\ }\href {https://doi.org/10.1038/nphys3622}
  {\bibfield  {journal} {\bibinfo  {journal} {Nat. Phys.}\ }\textbf {\bibinfo
  {volume} {12}},\ \bibinfo {pages} {296} (\bibinfo {year} {2016})}\BibitemShut
  {NoStop}%
\bibitem [{\citenamefont {Kang}\ \emph {et~al.}(2025)\citenamefont {Kang},
  \citenamefont {Kim}, \citenamefont {Qian}, \citenamefont {Neves},
  \citenamefont {Ye}, \citenamefont {Jung}, \citenamefont {Puntel},
  \citenamefont {Mazzola}, \citenamefont {Fang}, \citenamefont {Jozwiak},
  \citenamefont {Bostwick}, \citenamefont {Rotenberg}, \citenamefont {Fuji},
  \citenamefont {Vobornik}, \citenamefont {Park}, \citenamefont {Checkelsky},
  \citenamefont {Yang},\ and\ \citenamefont {Comin}}]{KangKim2025QGT}%
  \BibitemOpen
  \bibfield  {author} {\bibinfo {author} {\bibfnamefont {M.}~\bibnamefont
  {Kang}}, \bibinfo {author} {\bibfnamefont {S.}~\bibnamefont {Kim}}, \bibinfo
  {author} {\bibfnamefont {Y.}~\bibnamefont {Qian}}, \bibinfo {author}
  {\bibfnamefont {P.~M.}\ \bibnamefont {Neves}}, \bibinfo {author}
  {\bibfnamefont {L.}~\bibnamefont {Ye}}, \bibinfo {author} {\bibfnamefont
  {J.}~\bibnamefont {Jung}}, \bibinfo {author} {\bibfnamefont {D.}~\bibnamefont
  {Puntel}}, \bibinfo {author} {\bibfnamefont {F.}~\bibnamefont {Mazzola}},
  \bibinfo {author} {\bibfnamefont {S.}~\bibnamefont {Fang}}, \bibinfo {author}
  {\bibfnamefont {C.}~\bibnamefont {Jozwiak}}, \bibinfo {author} {\bibfnamefont
  {A.}~\bibnamefont {Bostwick}}, \bibinfo {author} {\bibfnamefont
  {E.}~\bibnamefont {Rotenberg}}, \bibinfo {author} {\bibfnamefont
  {J.}~\bibnamefont {Fuji}}, \bibinfo {author} {\bibfnamefont {I.}~\bibnamefont
  {Vobornik}}, \bibinfo {author} {\bibfnamefont {J.-H.}\ \bibnamefont {Park}},
  \bibinfo {author} {\bibfnamefont {J.~G.}\ \bibnamefont {Checkelsky}},
  \bibinfo {author} {\bibfnamefont {B.-J.}\ \bibnamefont {Yang}},\ and\
  \bibinfo {author} {\bibfnamefont {R.}~\bibnamefont {Comin}},\ }\bibfield
  {title} {\bibinfo {title} {Measurements of the quantum geometric tensor in
  solids},\ }\href {https://doi.org/10.1038/s41567-024-02678-8} {\bibfield
  {journal} {\bibinfo  {journal} {Nat. Phys.}\ }\textbf {\bibinfo {volume}
  {21}},\ \bibinfo {pages} {110} (\bibinfo {year} {2025})}\BibitemShut
  {NoStop}%
\bibitem [{\citenamefont {Kim}\ \emph {et~al.}(2025)\citenamefont {Kim},
  \citenamefont {Chung}, \citenamefont {Qian}, \citenamefont {Park},
  \citenamefont {Jozwiak}, \citenamefont {Rotenberg}, \citenamefont {Bostwick},
  \citenamefont {Kim},\ and\ \citenamefont {Yang}}]{KimChung2025QM}%
  \BibitemOpen
  \bibfield  {author} {\bibinfo {author} {\bibfnamefont {S.}~\bibnamefont
  {Kim}}, \bibinfo {author} {\bibfnamefont {Y.}~\bibnamefont {Chung}}, \bibinfo
  {author} {\bibfnamefont {Y.}~\bibnamefont {Qian}}, \bibinfo {author}
  {\bibfnamefont {S.}~\bibnamefont {Park}}, \bibinfo {author} {\bibfnamefont
  {C.}~\bibnamefont {Jozwiak}}, \bibinfo {author} {\bibfnamefont
  {E.}~\bibnamefont {Rotenberg}}, \bibinfo {author} {\bibfnamefont
  {A.}~\bibnamefont {Bostwick}}, \bibinfo {author} {\bibfnamefont {K.~S.}\
  \bibnamefont {Kim}},\ and\ \bibinfo {author} {\bibfnamefont {B.-J.}\
  \bibnamefont {Yang}},\ }\bibfield  {title} {\bibinfo {title} {Direct
  measurement of the quantum metric tensor in solids},\ }\href
  {https://doi.org/10.1126/science.ado6049} {\bibfield  {journal} {\bibinfo
  {journal} {Science}\ }\textbf {\bibinfo {volume} {388}},\ \bibinfo {pages}
  {1050} (\bibinfo {year} {2025})}\BibitemShut {NoStop}%
\bibitem [{\citenamefont {Fl{\"a}schner}\ \emph {et~al.}(2016)\citenamefont
  {Fl{\"a}schner}, \citenamefont {Rem}, \citenamefont {Tarnowski},
  \citenamefont {Vogel}, \citenamefont {L{\"u}hmann}, \citenamefont
  {Sengstock},\ and\ \citenamefont {Weitenberg}}]{Flaschner2016}%
  \BibitemOpen
  \bibfield  {author} {\bibinfo {author} {\bibfnamefont {N.}~\bibnamefont
  {Fl{\"a}schner}}, \bibinfo {author} {\bibfnamefont {B.~S.}\ \bibnamefont
  {Rem}}, \bibinfo {author} {\bibfnamefont {M.}~\bibnamefont {Tarnowski}},
  \bibinfo {author} {\bibfnamefont {D.}~\bibnamefont {Vogel}}, \bibinfo
  {author} {\bibfnamefont {D.-S.}\ \bibnamefont {L{\"u}hmann}}, \bibinfo
  {author} {\bibfnamefont {K.}~\bibnamefont {Sengstock}},\ and\ \bibinfo
  {author} {\bibfnamefont {C.}~\bibnamefont {Weitenberg}},\ }\bibfield  {title}
  {\bibinfo {title} {Experimental reconstruction of the {B}erry curvature in a
  {F}loquet {B}loch band},\ }\href {https://doi.org/10.1126/science.aad4568}
  {\bibfield  {journal} {\bibinfo  {journal} {Science}\ }\textbf {\bibinfo
  {volume} {352}},\ \bibinfo {pages} {1091} (\bibinfo {year}
  {2016})}\BibitemShut {NoStop}%
\bibitem [{\citenamefont {Zhang}\ and\ \citenamefont {Hu}(2001)}]{Zhang2001}%
  \BibitemOpen
  \bibfield  {author} {\bibinfo {author} {\bibfnamefont {S.-C.}\ \bibnamefont
  {Zhang}}\ and\ \bibinfo {author} {\bibfnamefont {J.}~\bibnamefont {Hu}},\
  }\bibfield  {title} {\bibinfo {title} {A four-dimensional generalization of
  the quantum {Hall} effect},\ }\href
  {https://doi.org/10.1126/science.294.5543.823} {\bibfield  {journal}
  {\bibinfo  {journal} {Science}\ }\textbf {\bibinfo {volume} {294}},\ \bibinfo
  {pages} {823–828} (\bibinfo {year} {2001})}\BibitemShut {NoStop}%
\bibitem [{\citenamefont {F\'elix}\ \emph {et~al.}(2001)\citenamefont
  {F\'elix}, \citenamefont {Halperin},\ and\ \citenamefont
  {Thomas}}]{FelixHalperinThomas2001}%
  \BibitemOpen
  \bibfield  {author} {\bibinfo {author} {\bibfnamefont {Y.}~\bibnamefont
  {F\'elix}}, \bibinfo {author} {\bibfnamefont {S.}~\bibnamefont {Halperin}},\
  and\ \bibinfo {author} {\bibfnamefont {J.-C.}\ \bibnamefont {Thomas}},\
  }\href@noop {} {\emph {\bibinfo {title} {Rational Homotopy Theory}}},\
  \bibinfo {series} {Graduate Texts in Mathematics}, Vol.\ \bibinfo {volume}
  {205}\ (\bibinfo  {publisher} {Springer},\ \bibinfo {address} {New York},\
  \bibinfo {year} {2001})\BibitemShut {NoStop}%
\bibitem [{\citenamefont {Macdonald}(1980)}]{Macdonald1980}%
  \BibitemOpen
  \bibfield  {author} {\bibinfo {author} {\bibfnamefont {I.~G.}\ \bibnamefont
  {Macdonald}},\ }\bibfield  {title} {\bibinfo {title} {The volume of a compact
  {L}ie group},\ }\href {https://doi.org/10.1007/BF01392542} {\bibfield
  {journal} {\bibinfo  {journal} {Invent. Math.}\ }\textbf {\bibinfo {volume}
  {56}},\ \bibinfo {pages} {93} (\bibinfo {year} {1980})}\BibitemShut {NoStop}%
\bibitem [{\citenamefont {Gu}(1998)}]{Gu1998}%
  \BibitemOpen
  \bibfield  {author} {\bibinfo {author} {\bibfnamefont {W.}~\bibnamefont
  {Gu}},\ }\bibfield  {title} {\bibinfo {title} {The stable 4-dimensional
  geometry of the real {G}rassmann manifolds},\ }\href
  {https://doi.org/10.1215/S0012-7094-98-09306-1} {\bibfield  {journal}
  {\bibinfo  {journal} {Duke Math. J.}\ }\textbf {\bibinfo {volume} {93}},\
  \bibinfo {pages} {155} (\bibinfo {year} {1998})}\BibitemShut {NoStop}%
\bibitem [{\citenamefont {Halperin}\ and\ \citenamefont
  {Stasheff}(1979)}]{HalperinStasheff1979}%
  \BibitemOpen
  \bibfield  {author} {\bibinfo {author} {\bibfnamefont {S.}~\bibnamefont
  {Halperin}}\ and\ \bibinfo {author} {\bibfnamefont {J.}~\bibnamefont
  {Stasheff}},\ }\bibfield  {title} {\bibinfo {title} {Obstructions to homotopy
  equivalences},\ }\href {https://doi.org/10.1016/0001-8708(79)90043-4}
  {\bibfield  {journal} {\bibinfo  {journal} {Adv. Math.}\ }\textbf {\bibinfo
  {volume} {32}},\ \bibinfo {pages} {233} (\bibinfo {year} {1979})}\BibitemShut
  {NoStop}%
\bibitem [{\citenamefont {Greub}\ \emph {et~al.}(1976)\citenamefont {Greub},
  \citenamefont {Halperin},\ and\ \citenamefont
  {Vanstone}}]{GreubHalperinVanstone1976}%
  \BibitemOpen
  \bibfield  {author} {\bibinfo {author} {\bibfnamefont {W.}~\bibnamefont
  {Greub}}, \bibinfo {author} {\bibfnamefont {S.}~\bibnamefont {Halperin}},\
  and\ \bibinfo {author} {\bibfnamefont {R.}~\bibnamefont {Vanstone}},\
  }\href@noop {} {\emph {\bibinfo {title} {Connections, Curvature, and
  Cohomology, Vol. {III}: Cohomology of Principal Bundles and Homogeneous
  Spaces}}},\ \bibinfo {series} {Pure and Applied Mathematics}, Vol.\ \bibinfo
  {volume} {47-III}\ (\bibinfo  {publisher} {Academic Press},\ \bibinfo
  {address} {New York},\ \bibinfo {year} {1976})\BibitemShut {NoStop}%
\bibitem [{\citenamefont {Milnor}\ and\ \citenamefont
  {Stasheff}(1974)}]{MilnorStasheff1974}%
  \BibitemOpen
  \bibfield  {author} {\bibinfo {author} {\bibfnamefont {J.~W.}\ \bibnamefont
  {Milnor}}\ and\ \bibinfo {author} {\bibfnamefont {J.~D.}\ \bibnamefont
  {Stasheff}},\ }\href@noop {} {\emph {\bibinfo {title} {Characteristic
  Classes}}},\ \bibinfo {series} {Annals of Mathematics Studies}, Vol.~\bibinfo
  {volume} {76}\ (\bibinfo  {publisher} {Princeton University Press},\ \bibinfo
  {address} {Princeton},\ \bibinfo {year} {1974})\BibitemShut {NoStop}%
\end{thebibliography}%

\clearpage
\onecolumngrid
\begin{center}
{\large\bfseries Supplemental Material for ``A periodic table of quantum geometric inequalities''}\\[1.5ex]
Hyeongmuk Lim, Junseo Jung, and Bohm-Jung Yang
\end{center}
\bigskip
\twocolumngrid

\newcommand\tGr{\widetilde{\Gr}}
\newcommand\Sym{\mathrm{Sym}}
\newcommand\so{\mathfrak{so}}
\newcommand\vecop{\operatorname{vec}}
\newcommand\Pfpol{\Pf_{\rm pol}}
\providecommand\tr{\operatorname{tr}}
\emergencystretch=2em
\sloppy

\setcounter{section}{0}
\setcounter{equation}{0}
\setcounter{theorem}{0}
\setcounter{proposition}{0}
\setcounter{lemma}{0}
\setcounter{corollary}{0}
\setcounter{remark}{0}
\addcontentsline{toc}{section}{Supplemental Material}
\addtocontents{toc}{\protect\SMtocsectionsonly}
\setcounter{table}{0}
\setcounter{figure}{0}
\setcounter{footnote}{0}
\renewcommand\thesection{S\arabic{section}}
\renewcommand\theequation{S\arabic{equation}}
\renewcommand\thetheorem{S\arabic{theorem}}
\renewcommand\theproposition{S\arabic{proposition}}
\renewcommand\thelemma{S\arabic{lemma}}
\renewcommand\thecorollary{S\arabic{corollary}}
\renewcommand\theremark{S\arabic{remark}}
\renewcommand\thetable{S\arabic{table}}
\renewcommand\thefigure{S\arabic{figure}}
\def\theHsection{S\arabic{section}}
\def\theHequation{S\arabic{equation}}
\def\theHtheorem{S\arabic{theorem}}
\def\theHproposition{S\arabic{proposition}}
\def\theHlemma{S\arabic{lemma}}
\def\theHcorollary{S\arabic{corollary}}
\def\theHremark{S\arabic{remark}}
\def\theHtable{S\arabic{table}}
\def\theHfigure{S\arabic{figure}}

This Supplemental Material is organized as follows. Section~\ref{app:conventions} fixes the conventions, and Sec.~\ref{sm:orbital} treats the dependence of the bounds on the orbital positions. Section~\ref{sm:tools} collects the elementary lemmas and the results from the literature that the proofs use repeatedly. Section~\ref{sm:cohomology} gives the classification behind Fig.~\ref{fig:periodic} and proves Proposition~\ref{prop:invariant}. Sections~\ref{sm:stable}--\ref{sm:d4} prove the comass values of the stable and unstable forms of Table~\ref{tab:constants} and the joint bounds. Section~\ref{sm:contracted} proves Theorem~\ref{thm:descent} and Corollary~\ref{cor:clock} and the comass values of the contracted Euler forms. Section~\ref{sm:models} gives the lattice models of Table~\ref{tab:models}. Equation, section and table numbers without the prefix S refer to the main text. Table~\ref{tab:notation} lists the symbols used in more than one section.

\begin{table}[ht]
\caption{\label{tab:notation}Notation.}
\begin{center}
\begin{tabular}{ll}
\hline\hline
$P$, $Q=1-2P$ & occupied projector, flattened Hamiltonian\\
$r$, $s$ & numbers of occupied and empty bands\\
$g$, $F$, $R$ & metric per state, Berry and real curvature\\
$\M$, $g_\M$, $G$ & classifying space, metric, symmetries\\
$\cmass\varphi$ & comass of a form $\varphi$\\
$\langle X,Y\rangle$, $|X|$ & Frobenius product $\real\Tr X^\dagger Y$, norm\\
$\Sym(N)$, $\Sym_0(N)$ & real symmetric, traceless symmetric $N\times N$\\
$\mathcal T$, $\mathcal P$, $\mathcal C$, $\mathcal S$ & time reversal, inversion, particle-hole, chiral\\
$\mathcal A$ & antiunitary $\bk$-local symmetry\\
$h$ & flattened chiral block, or a real frame\\
$q$, $L_q$, $R_q$ & unit quaternion, its left/right action\\
$\ch_k$, $p_k$, $\nu_k$ & Chern, Pontryagin, winding forms\\
$e$, $\bar e$, $e_L$ & Euler forms (occupied, empty, Lagrangian)\\
$J$, $\Mp$ & dropped Dirac matrix, its equator\\
$\varphi^\flat$, $a_p$ & contraction and its constant, Eq.~(\ref{eq:contraction})\\
$\kappa_d$ & Dirac constant, Eq.~(\ref{eq:cd})\\
$\chi$; $\chi_z$, $\chi_w$ & Euler number; Hopf invariants\\
\hline\hline
\end{tabular}
\end{center}
\end{table}

\begin{table*}[t]
\caption{\label{tab:proofindex}Proof map for the comass values that this SM proves: the entries of Table~\ref{tab:constants} whose last column gives a section of the SM, in the order of that table, $e_L^\flat$ in higher odd dimensions (Sec.~\ref{sec:unstable_chains}), and the joint bounds. ``Upper bound from'' names the lemma or the result from the literature (Sec.~\ref{sm:tools}) that gives the inequality; ``attained on'' names the tangent planes on which it is an equality.}
\begin{ruledtabular}
\begin{tabular}{lllll}
cell & density & statement & upper bound from & attained on\\
\hline
AIII, DIII, CI; 1 & $\nu_1$ & Proposition~\ref{prop:nu1} & Cauchy--Schwarz & $h=e^{i\theta}h_0$\\
A, AII; 4 & $\ch_2$ & Theorem~\ref{prop:ch2rank} & Lemma~\ref{lem:restrict}, Theorem~\ref{thm:gmm} & Dirac plane $\tau_\mu\oplus0$\\
AI; 4, $r=4$ or $s=4$ & $e$, $\bar e$ & Theorem~\ref{thm:euler} & calibrated spheres~\cite{GluckMorganZiller1989} & tangent planes of $S^r$, $S^s$\\
CI; 2 & $e_L$ & Proposition~\ref{prop:ci2} & Lemmas~\ref{lem:project}, \ref{lem:topdeg} & planes with $\dd\alpha=0$\\
CI; 4 & $e_L$ & Theorem~\ref{thm:ci4} & Lemma~\ref{lem:project}, Theorem~\ref{thm:gmm} & traceless $\{ue^T+eu^T\}$\\
BDI; 1 & $e^\flat$ & Proposition~\ref{prop:topdeg} & Lemma~\ref{lem:topdeg} & every plane\\
BDI; 3, $N=4$ & $\nu_3$, $e^\flat$ & Proposition~\ref{prop:so4} & principal angles & $L_q$, $R_q$\\
AI; odd $d$, $r=1$ or $s=1$ & $e_L^\flat$ & Proposition~\ref{prop:topdeg} & Lemma~\ref{lem:topdeg} & every plane\\
AI; 5 & $e_L^\flat$ & Theorem~\ref{thm:eLflat} & Lemma~\ref{lem:hodge}, Theorem~\ref{thm:gmm} & $\Sym_0(3)$\\
joint bounds, $d=4$ & $(e,p_1)$; $(\ch_2,\ch_1^{\,2})$ & Theorems~\ref{prop:hexagon_real}, \ref{prop:hexagon_cplx} & Lemma~\ref{lem:kraines4}, Theorems~\ref{thm:gmm}, \ref{prop:ch2rank} & vertex planes\\
\end{tabular}
\end{ruledtabular}
\end{table*}

\section{Conventions}
\label{app:conventions}
\subsection{Forms}
A $k$-form is evaluated on $k$ vectors, and the wedge product of a $p$-form $\alpha$ and a $q$-form $\beta$ is
\begin{equation*}
\begin{split}
&(\alpha\wedge\beta)(v_1,\dots,v_{p+q})\\
&\quad=\frac1{p!\,q!}\sum_\sigma\op{sgn}(\sigma)\,\alpha(v_{\sigma_1},\dots,v_{\sigma_p})\,\beta(v_{\sigma_{p+1}},\dots,v_{\sigma_{p+q}}).
\end{split}
\end{equation*}
With $F=\frac12F_{\mu\nu}\dd k^\mu\wedge\dd k^\nu$, the matrix-valued form $F^{\wedge k}$ evaluated on $\partial_1,\dots,\partial_{2k}$ is
\begin{equation*}
F^{\wedge k}=2^{-k}\sum_{\sigma\in S_{2k}}\op{sgn}(\sigma)\,F_{\sigma_1\sigma_2}\cdots F_{\sigma_{2k-1}\sigma_{2k}},
\end{equation*}
the sum running over the permutations $\sigma$ of $2k$ indices, a product of $r\times r$ matrices, and $\ch_k=\frac1{k!}\Tr(F/2\pi)^k$ has the density
\begin{equation*}
\ch_k(\partial_1,\dots,\partial_{2k})=\frac{\Tr F^{\wedge k}}{k!\,(2\pi)^k};
\end{equation*}
in particular $\ch_2=\frac1{8\pi^2}\Tr F^{\wedge2}$. For a single band, $F_{\mu\nu}=\partial_\mu A_\nu-\partial_\nu A_\mu$ with $A=i\langle u|\dd u\rangle$, and $C=\frac1{2\pi}\int\Tr F$. For a $2m\times2m$ antisymmetric matrix of two-forms,
\begin{equation*}
\Pf\Omega=\frac1{2^mm!}\,\varepsilon_{a_1\cdots a_{2m}}\Omega_{a_1a_2}\wedge\cdots\wedge\Omega_{a_{2m-1}a_{2m}}
\end{equation*}
with the wedge convention above. For a $3\times3$ antisymmetric matrix $A$ we write $\vecop A=(A_{23},A_{31},A_{12})$, so that $-\frac12\tr AB=\vecop A\cdot\vecop B$.

\subsection{Trace versus per-state metric}
Tangent vectors of the classifying space $\M$ at $Q$ are Hermitian matrices $\delta Q$ that anticommute with $Q$ and obey the linearized symmetry constraints. Since $P=\frac12(1-Q)$,
\begin{equation}
\begin{aligned}
    &\Tr(P\partial_\mu P\partial_\nu P) 
\\
    &= \frac18\big[\Tr(\partial_\mu Q\partial_\nu Q)-\Tr(Q\partial_\mu Q\partial_\nu Q)\big],
  \label{eq:metric_PQ}
\end{aligned}
\end{equation}
and $\Tr(Q\,\partial_\mu Q\,\partial_\nu Q)$ is imaginary, since $\partial_\mu Q$ and $\partial_\nu Q$ anticommute with $Q$. Hence the per-state metric~(\ref{eq:gF}) is
\begin{equation*}
g_{\mu\nu}=\frac1r\real\Tr(P\partial_\mu P\partial_\nu P)=\frac1{8r}\Tr(\partial_\mu Q\partial_\nu Q),
\end{equation*}
the pull-back by the Bloch map of the metric
\begin{equation}
    g_\M(\delta Q,\delta Q') = \frac1{8r}\Tr(\delta Q\,\delta Q')
  \label{eq:gM}
\end{equation}
on the tangent vectors of $\M$.
A flattened Hamiltonian $J\in\M$ that anticommutes with $Q$ is a tangent vector at $Q$; it exists only if $r=s$, and then $|J|^2=\frac1{8r}\Tr\mathbf 1=\frac14$.

The trace metric $g^{\rm tr}=\real\Tr(P\partial P\partial P)=r\,g$ has
\begin{equation*}
\sqrt{\det g^{\rm tr}|_\zeta}=r^{p/2}\sqrt{\det g|_\zeta}
\end{equation*}
on a $p$-plane $\zeta$, so a comass $\cmass\varphi$ of Table~\ref{tab:constants} becomes $\cmass\varphi/r^{p/2}$ in the trace metric. Examples: $|\frac1{2\pi}\Tr F|\le(r/\pi)\sdg$ is $|\Tr F|\le2\sqrt{\det g^{\rm tr}}$; the Kraines bound $|\ch_2|\le(6/\pi^2)\sdg$ for one Kramers pair is $|\ch_2|\le\frac3{2\pi^2}\sqrt{\det g^{\rm tr}}$, the form used in Refs.~\cite{ZhaoWu2026,HwangYuCho2026}, whose metric is the trace metric $2g$ of the pair and whose integrated bound reads $(2\pi^2/3)|C_2|$ with integer $C_2$. The per-state metric makes the Dirac Bloch sphere a sphere of radius $\frac12$ for every $r$, and $\M$ carries a fixed metric independent of the band.

\subsection{Examples}
\label{sm:realgr}
\emph{Chiral classes.}
In the chiral classes, in a basis in which $\mathcal S=\mathrm{diag}(\mathbf 1_N,-\mathbf 1_N)$, a Hamiltonian that anticommutes with $\mathcal S$ and its flattening is
\begin{equation}
    H=\begin{pmatrix}0&b\\b^\dagger&0\end{pmatrix},\quad 
    Q=\begin{pmatrix}0&h\\h^\dagger&0\end{pmatrix},\quad 
    h=b(b^\dagger b)^{-1/2}.
\end{equation}
Then $Q^2=1$ is equivalent to $hh^\dagger=1$, so $h\in\U(N)$, and $r=s=N$. For such $Q$, the last trace in \eq{eq:metric_PQ} vanishes because $Q\,\partial_\mu Q\,\partial_\nu Q$ is block off-diagonal, and the first is $2\real\Tr(\partial_\mu h^\dagger\partial_\nu h)$; with $r=N$ this gives
\begin{equation}
    g_{\mu\nu}=\frac1{4N}\real\Tr(\partial_\mu h^\dagger\partial_\nu h).
  \label{eq:g_chiral}
\end{equation}
For $h=e^{i\phi}$, $g=\frac14(\partial\phi)^2$.

\emph{Dirac models.} For $H=\mathbf d\cdot\Gamma{}=\sum_ad_a\Gamma_a$, with mutually anticommuting $\Gamma_a$ that square to one [Eq.~(\ref{eq:hd})], write $\Gamma(v)=\sum_av_a\Gamma_a$ for a vector $v$ and $n=\mathbf d/|\mathbf d|$. The occupied space, the $-1$ eigenspace of $\Gamma(n)$, has dimension $r$, half the size of the $\Gamma$'s. Then $P=\frac12(1-\Gamma(n))$ and $\partial_\mu P=-\frac12\Gamma(\partial_\mu n)$, so
\begin{equation*}
\begin{split}\real\Tr(P\partial_\mu P\partial_\nu P)&=\frac18\Tr\big(P\{\Gamma(\partial_\mu n),\Gamma(\partial_\nu n)\}\big)\\&=\frac r4\,\partial_\mu n\cdot\partial_\nu n\end{split}
\end{equation*}
and $g_{\mu\nu}=\frac14\partial_\mu n\cdot\partial_\nu n$, Eq.~(\ref{eq:diracmetric}). For orthonormal $e_i\perp n$, tangent vectors of the sphere of unit vectors $n$, $F(e_i,e_j)=\frac i2\Gamma(e_i)\Gamma(e_j)|_{\rm occ}$ for $i\ne j$. For two bands, $\Gamma_a=\sigma_a$ and $r=1$, the lower band of $H=\mathbf d\cdot\sigma$ has $F_{xy}=\frac12\,n\cdot(\partial_xn\times\partial_yn)$. Because the $\Gamma(e_i)$ anticommute, all terms of the $k$-fold product $F^{\wedge k}$ on $\partial_1,\dots,\partial_{2k}$, momentum directions orthonormal in $g$ with $\partial_\mu n=2e_\mu$, are equal, and
\begin{gather*}
F^{\wedge k}(\partial_1,\dots,\partial_{2k})=(2k)!\,\gamma,\\
\gamma=i^k\,\Gamma(e_1)\cdots\Gamma(e_{2k})\big|_{\rm occ},
\end{gather*}
a Hermitian matrix with $\gamma^2=1$. For $2k<d$ its trace vanishes, since the trace of a product of distinct $\Gamma$'s is zero unless it contains all of them: every $\ch_k$ below the top degree vanishes on the tangent planes of the Bloch sphere. For $2k=d$ and irreducible $\Gamma$'s the product of the $d$ matrices $\Gamma(e_i)$ is proportional to $\Gamma(n)$, so $\gamma=\pm1$ on the $r=2^{d/2-1}$ occupied states, and $\ch_{d/2}=\pm\frac{(2k)!\,r}{k!\,(2\pi)^k}\sdg=\pm\kappa_d\sdg$, which is $\pm\varrho_d$ by Eq.~(\ref{eq:cd}).

\emph{Grassmannians.} At a point $E_0$ of the Grassmannian $\Gr_r(\bC^{r+s})$ of complex $r$-planes, a tangent vector is $A\in\bC^{s\times r}$, a map from $E_0$ to $E_0^\perp$: in the basis $(E_0,E_0^\perp)$ every $r$-plane near $E_0$ is spanned by the columns of $W=\big(\begin{smallmatrix}\mathbf 1_r\\A\end{smallmatrix}\big)$ for a unique $A$, and its projector is
\begin{equation*}
\begin{split}
P&=W(W^\dagger W)^{-1}W^\dagger\\
&=\begin{pmatrix}(1+A^\dagger A)^{-1}&(1+A^\dagger A)^{-1}A^\dagger\\A(1+A^\dagger A)^{-1}&A(1+A^\dagger A)^{-1}A^\dagger\end{pmatrix}.
\end{split}
\end{equation*}
To first order in $A$ the projector therefore changes by
\begin{equation*}
\dd P(A)=\begin{pmatrix}0&A^\dagger\\A&0\end{pmatrix}
\end{equation*}
and the flattened Hamiltonian by $\dd Q(A)=-2\,\dd P(A)$. Since
\begin{equation*}
\dd Q(A)\,\dd Q(B)=4\begin{pmatrix}A^\dagger B&0\\0&AB^\dagger\end{pmatrix},
\end{equation*}
Eq.~\eqref{eq:gM} gives the per-state metric
\begin{equation*}
\begin{split}
g(A,B)&=\frac1{8r}\Tr\big(\dd Q(A)\,\dd Q(B)\big)=\frac1{2r}\Tr\big(A^\dagger B+AB^\dagger\big)\\
&=\frac1r\real\Tr(A^\dagger B).
\end{split}
\end{equation*}
On the Grassmannian $\tGr_r(\bR^{r+s})$ of oriented real $r$-planes the tangent vectors are real, $X\in\bR^{s\times r}$, and $\real\Tr(X^TY)=\langle X,Y\rangle$, the Frobenius product, so $g=|X|^2/r$. The occupied bundle $E$ and the empty bundle $E^\perp$ (Sec.~\ref{sec:qgt}) have as fibers at a point of the Grassmannian that $r$-plane and its orthogonal complement. Their curvatures, the blocks of the real curvature $P[\dd P,\dd P]P$ and $(1-P)[\dd P,\dd P](1-P)$ (Eq.~(\ref{eq:gF}) with $F=iR$), are
\begin{equation}
\begin{split}
\Omega^E(X,Y)&=X^TY-Y^TX,\\
\Omega^\perp(X,Y)&=XY^T-YX^T ,
\end{split}
\label{eq:Omega}
\end{equation}
and $\Omega^E$ is the real curvature $R$ of the main text; $e=\Pf(\Omega^E/2\pi)$.

\emph{Lagrangian Grassmannian.} In class CI the chiral block $h$ is symmetric and unitary (Sec.~\ref{sec:euler_lagrangian}). Every such $h$ can be written as $h=VV^T$ with $V$ unitary, and $V^{-1}\dd V=B+iX$ with $B$ real antisymmetric and $X$ real symmetric. Then
\begin{equation}
\begin{aligned}
    \dd h &= \dd V\,V^T+V\,\dd V^T
\\
    &=V\big[(B+iX)+(B+iX)^T\big]V^T
\\
    &= 2i\,VXV^T,
\end{aligned}
\end{equation}
and the chiral metric in \eq{eq:g_chiral}, with $\Tr(\dd h^\dagger\dd h)=4\Tr X^2$, gives
\begin{equation*}
    g_{\mu\nu} = \frac1N\Tr(X_\mu X_\nu),
\end{equation*}
which is Eq.~(\ref{eq:ciX}). The tangent space at a point of $\U(N)/\Or(N)$ is thus $\Sym(N)$ with $g=|X|^2/N$.

\section{Orbital positions}
\label{sm:orbital}
If the orbitals sit at positions $\mathbf x_\alpha$ in the unit cell, the Bloch Hamiltonian depends on the convention through $V(\bk)=\mathrm{diag}(e^{i\bk\cdot\mathbf x_\alpha})$: moving the orbitals from the origin to $\mathbf x_\alpha$ replaces $P$ by $P'=VPV^\dagger$. Since $V(\bk)$ depends on $\bk$, $g$ and $F$ at fixed $\bk$ change. This section computes the change of $g$ (Sec.~\ref{sm:orbital_metric}) and says when \eq{eq:comass} survives it, in the complex classes (Sec.~\ref{sm:orbital_complex}) and in the real classes (Sec.~\ref{sm:orbital_real}); Sec.~\ref{sm:orbital_physical} fixes the convention used in the main text. For physical intracell positions, $V(\bk)$ need not be periodic. If $P$ is written in a periodic orbital convention and $\mathbf G$ is a reciprocal-lattice vector, the transformed projector obeys the constant boundary sewing $P'(\bk+\mathbf G)=W_{\mathbf G}P'(\bk)W_{\mathbf G}^\dagger$ with $W_{\mathbf G}=V(\mathbf G)$. Since $W_{\mathbf G}$ is independent of $\bk$, the derivatives obey the same sewing and the quantum metric is periodic.

\subsection{Change of the metric}
\label{sm:orbital_metric}
The derivatives of $V$ define the intracell position operators
\begin{equation*}
V^\dagger\partial_\mu V=i\hat x_\mu,\qquad \hat x_\mu=\mathrm{diag}(x_{\alpha,\mu}),
\end{equation*}
which are real diagonal matrices. Differentiating $P'=VPV^\dagger$ gives, without approximation,
\begin{equation}
\partial_\mu P'=V\big(\partial_\mu P+i[\hat x_\mu,P]\big)V^\dagger .
\label{eq:orb_dP}
\end{equation}
Inserting Eq.~\eqref{eq:orb_dP} into $g'_{\mu\nu}=\frac1r\real\Tr(P'\partial_\mu P'\partial_\nu P')$ therefore leads to the following lemma:
\begin{lemma}[Change of the metric]
  \label{lem:orbital}
The per-state metrics of $P$ and $P'=VPV^\dagger$ are related by
\begin{equation}
g'_{\mu\nu}=g_{\mu\nu}+\ell_{\mu\nu}+h_{\mu\nu},
\label{eq:orb_g}
\end{equation}
where
\begin{equation*}
\begin{split}
\ell_{\mu\nu}&=\frac1r\real\Big[i\Tr\big(P\,\partial_\mu P\,[\hat x_\nu,P]\big)+i\Tr\big(P\,[\hat x_\mu,P]\,\partial_\nu P\big)\Big],\\
h_{\mu\nu}&=\frac1r\real\Tr\big(P\,\hat x_\mu(1-P)\,\hat x_\nu P\big).
\end{split}
\end{equation*}
The term $\ell$ is linear and $h$ quadratic in the positions $\mathbf x_\alpha$. The matrix $h$ is positive semidefinite. If $P$ is real, $\ell=0$.
\end{lemma}
\begin{proof}
The terms of $\real\Tr(P'\partial_\mu P'\partial_\nu P')$ that contain no $\hat x$ give $g$, those with one $\hat x$ give $\ell$, and those with two give $\real\Tr\big(P(i[\hat x_\mu,P])(i[\hat x_\nu,P])\big)=\real\Tr\big(P[\hat x_\mu,P]^\dagger[\hat x_\nu,P]\big)$, since $[\hat x_\nu,P]$ is anti-Hermitian. With $C_\mu=[\hat x_\mu,P]P=(1-P)\hat x_\mu P$ and $P^2=P$, this is $\real\Tr(C_\mu^\dagger C_\nu)=\real\Tr\big(P\hat x_\mu(1-P)\hat x_\nu P\big)$, a Gram matrix, hence positive semidefinite. If $P$ is real, $\partial P$ and $[\hat x,P]$ are real, so the traces in $\ell$ are real and $\ell=0$.
\end{proof}
The matrix $h$ measures how much the intracell position operator mixes occupied and empty states. The term $\ell$ has no definite sign, so in general neither $g'\ge g$ nor $g'\le g$. For real $P$ the vanishing of $\ell$ follows also from a symmetry: complex conjugation maps $P'$ for the positions $\mathbf x_\alpha$ to $P'$ for $-\mathbf x_\alpha$ and leaves the metric unchanged, so $g'$ is an even function of the positions, and an even polynomial of degree two has no linear term. The convention in which $P$ is real then minimizes the metric.

\subsection{Complex classes}
\label{sm:orbital_complex}
In classes A and AIII, with a chiral operator $\mathcal S$ that is diagonal in the orbitals, $P'$ takes values in the same classifying space as $P$: it is a projector of the same rank, and $\mathcal S$ commutes with $V$, so $\mathcal SQ'\mathcal S^{-1}=-Q'$. Equation~\eqref{eq:comass} therefore holds for $P'$ in every convention, with the density and the metric $g'$ computed in that convention. Since $\ell$ has no sign, the two conventions give different bounds, neither of which implies the other.

\subsection{Real classes}
\label{sm:orbital_real}
Let $\mathcal A=K$ be the complex conjugation in the basis of orbitals, so that $\mathcal A$ maps each orbital to itself and $P$ is real.
\begin{proposition}[Orbital positions in the real classes]
\label{prop:orbital}
Let $u$ be a real orthonormal frame of the occupied states of $P$. Then:
\begin{enumerate}
\item[(a)] In the new convention the symmetry is $V\mathcal AV^\dagger=V^2K$, which depends on $\bk$, so $P'$ does not take values in the classifying space.
\item[(b)] The frame $Vu$ of $P'$ is fixed by $V\mathcal AV^\dagger$ and has the same real connection as $u$; every form built from the real curvature has the same density for $P'$ as for $P$. (The full $\U(r)$ Berry curvature does change.)
\item[(c)] $g'-g=h$ is positive semidefinite, so on every plane $\xi$
\begin{equation*}
|Q^*\varphi|\le\cmass\varphi\sqrt{\det g|_\xi}\le\cmass\varphi\sqrt{\det g'|_\xi}.
\end{equation*}
The inequality in the convention in which $P$ is real implies the same inequality with the metric of any other placement.
\end{enumerate}
\end{proposition}
\begin{proof}
(a) $VKV^\dagger=VK\,V^\dagger=V(V^\dagger)^*K=V^2K$, since $V$ is diagonal. (b) $V^2K(Vu)=V^2\,\bar V\bar u=Vu$, since $u$ is real. The real connection of $Vu$ is
\begin{equation*}
\real\big((Vu)^\dagger\dd(Vu)\big)=u^T\dd u+\real\big(i\,u^T\hat x\,u\big)=u^T\dd u ,
\end{equation*}
because $u^T\hat x u$ is real. (c) By Lemma~\ref{lem:orbital} with $\ell=0$, $g'=g+h$ with $h\ge0$, and $\det(g+h)|_\xi\ge\det g|_\xi$ for positive semidefinite $g$ and $h$.
\end{proof}

\subsection{The convention used in the main text}
\label{sm:orbital_physical}
In the real classes an antiunitary local symmetry $\mathcal A$ becomes $V(\bk)\mathcal AV(\bk)^\dagger$, which in general depends on $\bk$, and Eq.~(\ref{eq:comass}) is applied in a convention in which it does not. For spatial antiunitary symmetries such as $\mathcal{PT}$ and $C_{2z}\mathcal T$, on the momenta where the symmetry acts locally, this is the convention in which the Bloch phase of each orbital is $e^{i\bk\cdot\mathbf r}$ with $\mathbf r$ its physical position. There the symmetry is a constant matrix times an overall phase, which drops out of $\mathcal AQ\mathcal A^{-1}$. Proposition~\ref{prop:orbital} covers the case in which $\mathcal A$ maps each orbital to itself without a lattice translation; then every orbital sits at a point fixed by the spatial part of $\mathcal A$, the physical convention is the real one, and the proposition says that any other placement still obeys the bound. If $\mathcal A$ maps an orbital to itself only up to a lattice translation, as for orbitals at inequivalent inversion centers, the physical convention has $Q(\bk+\mathbf G)=W_{\mathbf G}Q(\bk)W_{\mathbf G}^{-1}$ with a constant orthogonal $W_{\mathbf G}$. Eq.~(\ref{eq:comass}) still holds at every momentum, but $Q$ is not a map from $T^d$ to $\M$, and Proposition~\ref{prop:even} does not apply. The model Hamiltonians of Secs.~\ref{sec:table}--\ref{sec:pumping} are written in bases in which their symmetry operators are constant, and the examples of Sec.~\ref{sec:pumpexamples} place all orbitals at the same position.

\section{\texorpdfstring{Tools}{Tools}}
\label{sm:tools}
Every comass value that this SM proves is proved in the same steps: the form and the metric at one point of the classifying space (\emph{Setup}), an inequality that holds on every tangent plane (\emph{Upper bound}), and a plane on which it is an equality (\emph{Attained on}). Table~\ref{tab:proofindex} lists these steps for each of them.

The proofs of Secs.~\ref{sm:stable}--\ref{sm:contracted} use the elementary lemmas of Sec.~\ref{sm:lemmas} and two results from the literature, stated in Sec.~\ref{sm:literature} in the conventions of Sec.~\ref{app:conventions}. A $p$-vector $\xi=X_1\wedge\dots\wedge X_p$ is called unit if $\det g(X_i,X_j)=1$, and the comass~\eqref{eq:comassdef} of a $p$-form $\varphi$ is
\begin{equation*}
\cmass\varphi=\max_{\xi\ \rm unit}|\varphi(\xi)|=\max_{\text{orthonormal }X_1,\dots,X_p}|\varphi(X_1,\dots,X_p)|,
\end{equation*}
the maximum running over all points. A plane attains the comass, or is calibrated by $\varphi/\cmass\varphi$, if its unit $p$-vector does.

\subsection{Elementary lemmas}
\label{sm:lemmas}
\begin{lemma}[Convexity]\label{lem:convex}
The comass is a norm on $p$-forms, and isometries preserve it. Let $\varphi_t$ be a family of $p$-forms that depends continuously on a parameter $t$ in a compact space $T$, such as a group or a sphere, and let $\varphi=\int_T\varphi_t\,\dd t$ be its average for a measure $\dd t$ of total mass one that is positive on every open set, such as the Haar measure or the uniform measure on the sphere. If $\cmass{\varphi_t}\le c$ for every $t$, then $\cmass\varphi\le c$, and $\varphi(\xi)=c$ for a unit $p$-vector $\xi$ only if $\varphi_t(\xi)=c$ for every $t$.
\end{lemma}
\begin{proof}
For each unit $p$-vector $\xi$, $|(\varphi+\psi)(\xi)|\le|\varphi(\xi)|+|\psi(\xi)|$ and $|(\lambda\varphi)(\xi)|=|\lambda||\varphi(\xi)|$, and these inequalities survive the maximum over $\xi$. The comass vanishes only for $\varphi=0$, since the unit simple $p$-vectors span all $p$-vectors. An isometry maps unit $p$-vectors to unit $p$-vectors. Hence the comass is a norm on $p$-forms and invariant under isometries. 

For the average, $\varphi(\xi)=\int_T\varphi_t(\xi)\,\dd t$ with $\varphi_t(\xi)\le c$, so $\varphi(\xi)\le c$. Equality means that the continuous function $c-\varphi_t(\xi)\ge0$ has integral zero, so it vanishes for every $t$.
\end{proof}
\begin{lemma}[One point]\label{lem:onepoint}
Let a group act transitively and by isometries on a Riemannian manifold, and let $\varphi$ be an invariant $p$-form. Then $\cmass\varphi$ is the maximum of $|\varphi(X_1,\dots,X_p)|$ over the orthonormal frames of the tangent space at any one point. If the metric is multiplied by $\lambda>0$, the comass is multiplied by $\lambda^{-p/2}$.
\end{lemma}
\begin{proof}
The group maps orthonormal frames at one point to orthonormal frames at any other and preserves $\varphi$. An orthonormal frame of $\lambda g$ is $\lambda^{-1/2}$ times one of $g$.
\end{proof}
Since the per-state metrics of Sec.~\ref{sm:realgr} are $|X|^2/r$ on Grassmannians, $|h^{-1}\partial h|^2/4N$ for chiral blocks and $|X|^2/N$ on $\U(N)/\SO(N)$, the comass of a $p$-form in the per-state metric is $r^{p/2}$, $(4N)^{p/2}$ and $N^{p/2}$ times its comass in the Frobenius metric $|X|^2$. In the trace metric $r\,g$ it is $r^{-p/2}$ times the per-state value.

\begin{lemma}[Restriction]\label{lem:restrict}
Let $M'\subset M$ be a submanifold with the induced metric and $\varphi$ a form on $M$. Then $\cmass{\varphi|_{M'}}\le\cmass\varphi$, with equality if a plane that attains $\cmass\varphi$ at a point of $M'$ is tangent to $M'$.
\end{lemma}
\begin{proof}
In the induced metric a unit $p$-vector tangent to $M'$ is a unit $p$-vector of $M$, so $\cmass{\varphi|_{M'}}$ is a supremum over a subset of the unit $p$-vectors of $M$.
\end{proof}

\begin{lemma}[Projection]\label{lem:project}
Let $\varphi$ be a nonzero $p$-form on a Euclidean space and $K$ a subspace with $\varphi(v,\cdot\,,\dots)=0$ for all $v\in K$. Then the comass of $\varphi$ equals that of its restriction to $K^\perp$, and every plane that attains it lies in $K^\perp$.
\end{lemma}
\begin{proof}
With $\pi$ the orthogonal projection onto $K^\perp$,
\begin{equation}
\begin{gathered}
    \varphi(X_1,\dots,X_p)=\varphi(\pi X_1,\dots,\pi X_p),
\\ 
    |\pi X_1\wedge\dots\wedge\pi X_p|\le|X_1\wedge\dots\wedge X_p|=1,
  \label{eq:proj}
\end{gathered}
\end{equation}
for orthonormal $X_1,\dots,X_p$. The first equation holds because $\varphi$ is multilinear and vanishes as soon as one argument lies in $K$. For the second, write $X_i=\pi X_i+k_i$ with $k_i\in K$; then $\langle\pi X_i,\pi X_j\rangle=\delta_{ij}-\langle k_i,k_j\rangle$, so
\begin{equation}
    |\pi X_1\wedge\dots\wedge\pi X_p|^2=\det\big(\mathbf 1-\langle k_i,k_j\rangle\big)\le1,
  \label{eq:proj_norm}
\end{equation}
since the Gram matrix $\langle k_i,k_j\rangle$ has eigenvalues in $[0,1]$, with equality only if all $k_i=0$. By \eq{eq:proj},
\begin{equation}
\begin{aligned}
    |\varphi(X_1,\dots,X_p)| &\leq |\varphi(\pi X_1,\dots,\pi X_p)| 
\\
    &\leq \|\varphi\|_{K^\perp}|\pi X_1\wedge\dots\wedge\pi X_p|
\\
    &\leq \|\varphi\|_{K^\perp}|X_1\wedge\dots\wedge X_p|,
\end{aligned}
\end{equation}
where $\|\varphi\|_{K^\perp}$ is the comass of $\varphi$ restricted to $K^{\perp}$. This proves $\|\varphi\|\leq\|\varphi\|_{K^\perp}$. However, $\|\varphi\|_{K^\perp}\leq\|\varphi\|$ by Lemma~\ref{lem:restrict}. Thus $\|\varphi\|_{K^\perp}=\|\varphi\|$, and \eq{eq:proj_norm} implies that a frame with $\varphi(X_1,\dots,X_p)\ne0$ attains it only if all $X_i$ lie in $K^\perp$.
\end{proof}
\begin{lemma}[Hodge star]\label{lem:hodge}
On an oriented Euclidean space of dimension $n$, let ${\star}$ be the Hodge star given by
\begin{equation*}
    {\star}(e^{i_1}\wedge\dots\wedge e^{i_p})=\epsilon\,e^{j_1}\wedge\dots\wedge e^{j_{n-p}}
\end{equation*}
for an oriented orthonormal basis with dual basis $e^i$, where $\{j_1,\dots,j_{n-p}\}$ is the complement of $\{i_1,\dots,i_p\}$ and $\epsilon$ the sign of the permutation $(i_1,\dots,i_p,j_1,\dots,j_{n-p})$. Then $\cmass{{\star}\alpha}=\cmass\alpha$ for every $p$-form $\alpha$, and an $(n-p)$-plane attains $\cmass{{\star}\alpha}$ exactly if its orthogonal complement attains $\cmass\alpha$.
\end{lemma}
\begin{proof}
Every orthonormal $(n-p)$-frame extends to an oriented orthonormal basis $X_1,\dots,X_n$, and on it, ${\star}\alpha$ of the first $n-p$ vectors is $\pm\alpha$ of the last $p$, which span the orthogonal complement.
\end{proof}
\begin{lemma}[Top degree]\label{lem:topdeg}
On a compact connected oriented Riemannian manifold $M$ of dimension $p$ on which a connected group acts transitively by isometries, an invariant $p$-form $\varphi$ is a constant multiple of the volume form. Hence
\begin{equation*}
    \cmass\varphi = \frac{|\int_M\varphi|}{\Vol(M)},
\end{equation*}
and every tangent plane attains it.
\end{lemma}
\begin{proof}
At each point the $p$-forms are multiples of the volume form, so $\varphi=f\,\vol_M$ with a function $f$. A connected group of isometries preserves the orientation and hence $\vol_M$, so $f$ is invariant and therefore constant. Every unit $p$-vector is $\pm$ the oriented unit $p$-vector of its tangent space, so $\cmass\varphi=|f|$, attained by every tangent plane, and $\int_M\varphi=f\Vol(M)$.
\end{proof}
\begin{lemma}[Even degree]\label{lem:evendeg}
For odd $d\ge3$ every map $f:T^d\to\rp^d$ has even degree.
\end{lemma}
\begin{proof}
For odd $d$, $\rp^d$ is orientable, and the degree is an integer. The cohomology $H^*(\rp^d;\bZ_2)=\bZ_2[a]/(a^{d+1})$, with $a$ of degree one, has $a^d$ as generator of $H^d$, so
\begin{equation*}
\deg f\bmod 2=\langle f^*(a^d),[T^d]\rangle=\langle(f^*a)^d,[T^d]\rangle .
\end{equation*}
$H^*(T^d;\bZ_2)$ is the exterior algebra on classes $x_1,\dots,x_d$ of degree one, with $x_i^2=0$, so every $b=\sum_ic_ix_i$ has $b^2=\sum_ic_i^2x_i^2+2\sum_{i<j}c_ic_jx_ix_j=0$ modulo two. Hence $(f^*a)^d=0$ for $d\ge2$, and $\deg f$ is even.
\end{proof}

\subsection{Results from the literature}
\label{sm:literature}
\emph{Wirtinger's and Kraines's inequalities.} On a Euclidean vector space with an orthogonal complex structure $I$ ($I^2=-1$, $g(IX,IY)=g(X,Y)$) and K\"ahler form $\omega(X,Y)=g(IX,Y)$,
\begin{equation*}
    \Big\lVert \frac{\omega^k}{k!}\Big\rVert=1,
\end{equation*}
attained exactly on the complex $k$-planes~\cite{Federer1969,HarveyLawson1982}. For orthogonal complex structures $I_1,I_2$ that anticommute and $I_3=\pm I_1I_2$, with K\"ahler forms $\omega_a$, the Kraines form has
\begin{equation*}
\Big\lVert\frac16\sum_{a=1}^3\omega_a\wedge\omega_a\Big\rVert=1,
\end{equation*}
attained exactly on the quaternionic lines~\cite{Kraines1966,Berger1972}.

\emph{The first Pontryagin form.} On the tangent space $\bR^{s\times r}$ of $\tGr_r(\bR^{r+s})$ (Sec.~\ref{sm:realgr}),
\begin{equation*}
    p_1=-\frac1{8\pi^2}\tr(\Omega^E\wedge\Omega^E),
\end{equation*}
with $\Omega^E$ the curvature of Eq.~(\ref{eq:Omega}).
\begin{theorem}[Gluck, Mackenzie and Morgan; Gu; Dadok and Harvey]\label{thm:gmm}
In the Frobenius metric of $\bR^{s\times r}$ the comass of $2\pi^2p_1$ is $\frac32$ if $r\ge s\ge4$, $\frac43$ if $r\ge4$ and $s=3$, and $\sqrt{3/2}$ if $r=s=3$.
\end{theorem}
Theorem~4.2 of Ref.~\cite{GluckMackenzieMorgan1995} gives the values for $s=3$, for $s=4$ and for $r=s=3$, with the maximum attained only on one orbit of planes; the values for $r\ge s\ge4$ were also obtained in Ref.~\cite{Gu1998}, and Theorem~2 of Ref.~\cite{DadokHarvey1999} proves all cases except $r=s=3$. The form $p^{r,s}$ of Ref.~\cite{GluckMackenzieMorgan1995} is the form that Ref.~\cite{DadokHarvey1999} writes on $s\times r$ matrices as
\begin{equation*}
\begin{split}\Phi(A,B,C,D)={}&\frac12\big(\langle A\times B,C\times D\rangle+\langle A\times C,D\times B\rangle\\&+\langle A\times D,B\times C\rangle\big),\end{split}
\end{equation*}
where $A\times B=AB^T-BA^T$ and $\langle A,B\rangle=\tr AB^T$. $\Phi$ equals $-2\pi^2p_1$: By Eq.~(\ref{eq:Omega}), $A\times B=\Omega^\perp(A,B)$, and since $\Omega^\perp$ is antisymmetric, $\langle A\times B,C\times D\rangle=-\tr(\Omega^\perp_{AB}\Omega^\perp_{CD})$. The three terms of $\Phi$ are the three ways of pairing $A,B,C,D$, with the signs of the wedge product, so
\begin{equation}
\begin{aligned}
    \Phi&=-\frac14\tr(\Omega^\perp\wedge\Omega^\perp)(A,B,C,D)
\\
    &=2\pi^2p_1 (E^\perp)
\\
    &=-2\pi^2p_1(E).
\end{aligned}
\end{equation}
The last equality is the Whitney formula $p(E)\,p(E^\perp)=1$, which holds for the invariant forms themselves by the uniqueness part of Proposition~\ref{prop:invariant}(a).

\section{Real cohomology of the classifying spaces}
\label{sm:cohomology}
The periodic table in Figure~\ref{fig:periodic} rests on three facts. The invariant forms on a classifying space represent its real cohomology classes [Proposition~\ref{prop:invariant}(a)]. The generators of this cohomology are classical~\cite{GreubHalperinVanstone1976}. Every generator is detected by a sphere [Proposition~\ref{prop:invariant}(c)]. This section first describes the classifying spaces as symmetric spaces (Sec.~\ref{sm:pairs}), then proves Proposition~\ref{prop:invariant} (Sec.~\ref{app:proof_invariant}), and then states the generators row by row.
What is worked out here is the identification of the generators with the forms of the main text, the statements on the contracted Euler forms, and the proof of Proposition~\ref{prop:invariant}(c).

\subsection{The ten symmetric spaces}
\label{sm:pairs}
Let $G$ be the group of Proposition~\ref{prop:invariant}: the identity component of the group of unitary matrices $V$ that commute with the symmetry operators of the class, acting on flattened Hamiltonians by $Q\mapsto VQV^\dagger$. In the chiral classes $V=\mathrm{diag}(V_1,V_2)$ and the action on the block is $h\mapsto V_1hV_2^\dagger$. Table~\ref{tab:cohomology} lists $G$ and the identity component $K_0$ of the stabilizer of a point, for $r,s,N\ge1$.

\begin{table*}[t]
\caption{\label{tab:cohomology}Generators of the real cohomology of the classifying spaces. $G$: the group of Proposition~\ref{prop:invariant}; $K_0$: identity component of the stabilizer; $\widetilde\M=G/K_0$. Stable generators: $\ch_k$ of the occupied bundle (degree $2k$), $p_k$ of the real occupied bundle (degree $4k$), and the winding forms $\nu_{2k-1}$ of the block $h$ (degree $2k-1$); a generator is indecomposable exactly for the values of $k$ given. Unstable generators are listed with their degree in brackets; $e$ and $e_L$ exist for even $r$ and $N$, $\bar e$ for even $s$, $e_L^\flat$ for odd $r$ and $s$, and $e^\flat$ for even $N$. In row AII, $r$ and $s$ count bands and are even. In rows DIII and CII the block $h$ is a $2N\times2N$ matrix.}
\begin{ruledtabular}
\begin{tabular}{llllll}
class & $G$ & $K_0$ & $\widetilde\M$ & stable generators & unstable generators\\
\hline
A & $\U(r+s)$ & $\U(r)\times\U(s)$ & $\Gr_r(\bC^{r+s})$ & $\ch_k$, $k\le\min(r,s)$ & ---\\
AIII & $\U(N)\times\U(N)$ & $\U(N)$ & $\U(N)$ & $\nu_{2k-1}$, $k\le N$ & ---\\
AI & $\SO(r+s)$ & $\SO(r)\times\SO(s)$ & $\tGr_r(\bR^{r+s})$ & $p_k$, $2k<\min(r,s)$ & $e$ [$r$], $\bar e$ [$s$], $e_L^\flat$ [$r+s-1$]\\
BDI & $\SO(N)\times\SO(N)$ & $\SO(N)$ & $\SO(N)$ & $\nu_{2k-1}$, $k$ even, $k\le N-1$ & $e^\flat$ [$N-1$]\\
D & $\SO(2N)$ & $\U(N)$ & $\SO(2N)/\U(N)$ & $\ch_k$, $k$ odd, $k\le N-1$ & ---\\
DIII & $\U(2N)$ & $\Sp(N)$ & $\U(2N)/\Sp(N)$ & $\nu_{2k-1}$, $k$ odd, $k\le2N-1$ & ---\\
AII & $\Sp(\frac{r+s}2)$ & $\Sp(\frac r2)\times\Sp(\frac s2)$ & $\Gr_{r/2}(\bH^{(r+s)/2})$ & $\ch_k$, $k$ even, $k\le\min(r,s)$ & ---\\
CII & $\Sp(N)\times\Sp(N)$ & $\Sp(N)$ & $\Sp(N)$ & $\nu_{2k-1}$, $k$ even, $k\le2N$ & ---\\
C & $\Sp(N)$ & $\U(N)$ & $\Sp(N)/\U(N)$ & $\ch_k$, $k$ odd, $k\le N$ & ---\\
CI & $\U(N)$ & $\SO(N)$ & $\U(N)/\SO(N)$ & $\nu_{2k-1}$, $k$ odd, $k\le N$ & $e_L$ [$N$]\\
\end{tabular}
\end{ruledtabular}
\end{table*}

Proposition~\ref{prop:invariant}(a) rests on \'E.~Cartan's theorem on compact symmetric spaces~\cite{ECartan1929}. A compact Riemannian manifold is a compact symmetric space of a compact group $G$ of isometries if $G$ acts transitively and every point $Q_0$ has a symmetry $s_{Q_0}$: an isometry that fixes $Q_0$, acts as $-1$ on the tangent space at $Q_0$, and normalizes $G$, i.e.\ $s_{Q_0}\circ V\circ s_{Q_0}^{-1}=\sigma(V)\in G$ for $V\in G$, where $V$ also denotes the map $Q\mapsto VQV^\dagger$. The symmetry $s_{Q_0}$ acts on the points of the space and the involution $\sigma$ on the group. The value $-1$ makes invariant forms closed, and the relation between $s_{Q_0}$ and $\sigma$ makes $s_{Q_0}$ map invariant forms to invariant forms (Sec.~\ref{app:proof_invariant}). The involution $\sigma$ fixes the stabilizer of $Q_0$, since $VQ_0V^\dagger=Q_0$ means that $V$ commutes with $Q_0$; in particular, $\sigma$ maps $K_0$ to itself. Three facts show that every component of $\M$ is a compact symmetric space of $G$.
\begin{itemize}
\item $G$ acts transitively on every connected component of $\M$. The space $\M$ is connected except in rows BDI and D, where $\Or(N)$ and $\Or(2N)/\U(N)$ have two components, exchanged by a symmetry-preserving basis-change of determinant $-1$.
\item For every $Q_0\in\M$ the map $s_{Q_0}(Q)=Q_0QQ_0$ sends $\M$ to itself: $Q_0QQ_0$ is Hermitian, squares to one, has the same numbers of positive and negative eigenvalues as $Q$, and commutes or anticommutes with each symmetry operator as $Q$ does. It fixes $Q_0$ and therefore maps the component of $Q_0$ to itself, it is an isometry of the metric~\eqref{eq:gM}, and it acts as $-1$ on the tangent space at $Q_0$, since a tangent vector $\delta Q$ anticommutes with $Q_0$ (differentiate $Q^2=1$), so that $s_{Q_0}(Q_0+\epsilon\,\delta Q)=Q_0-\epsilon\,\delta Q$.
\item $s_{Q_0}$ maps $G$ to itself, $s_{Q_0}\circ V\circ s_{Q_0}^{-1}\in G$ for $V\in G$; Sec.~\ref{app:proof_invariant} uses this to show that $s_{Q_0}$ maps $G$-invariant forms to $G$-invariant forms. With $\sigma(V)=Q_0VQ_0$,
\begin{equation}
\begin{aligned}
    s_{Q_0}(VQV^\dagger)&=(Q_0VQ_0)(Q_0QQ_0)(Q_0V^\dagger Q_0)
\\
    &=\sigma(V)\,s_{Q_0}(Q)\,\sigma(V)^\dagger,
\end{aligned}
\end{equation}
so $s_{Q_0}\circ V\circ s_{Q_0}^{-1}$ is the action of $\sigma(V)$, and it remains to see that $\sigma(V)\in G$. The matrix $\sigma(V)$ is unitary, as a product of the unitary matrices $Q_0$, $V$, $Q_0$ ($Q_0$ is Hermitian and squares to one). A symmetry operator $A$ commutes or anticommutes with $Q_0$, as with every $Q\in\M$, and commutes with $V$, so
\begin{equation}
\begin{aligned}
    A\,\sigma(V)A^{-1}&=(AQ_0A^{-1})(AVA^{-1})(AQ_0A^{-1})
\\
    &=(\pm Q_0)\,V(\pm Q_0)=\sigma(V).
\end{aligned}
\end{equation}
Finally $\sigma$ maps a path in $G$ from $\mathbf 1$ to $V$ to a path from $\mathbf 1$ to $\sigma(V)$, so $\sigma(V)$ lies in the identity component.
\end{itemize}
The stabilizer of a point is connected except in rows AI and CI. There it has two components: the rotations of $\bR^{r+s}$ that map the occupied plane to itself may preserve or reverse its orientation, and the real orthogonal matrices that fix a Lagrangian subspace may have determinant $\pm1$. Its identity component $K_0$ consists of those that preserve the orientation, and $\widetilde\M=G/K_0$ is a double cover of $\M$: the Grassmannian $\tGr_r(\bR^{r+s})$ of oriented planes, and $\U(N)/\SO(N)$, a point of which is a Lagrangian subspace with an orientation. In the other rows we write $\widetilde\M$ for one component of $\M$.

The covering $\widetilde\M$ is used for the computation because Cartan's formula of Sec.~\ref{sm:generators} requires a connected stabilizer. Working on $\widetilde\M$ loses no generality. In rows BDI and D the two components of $\M$ are exchanged by an isometry that preserves the symmetries, and the Bloch map of a band, defined on the connected torus, lies in one of them. In rows AI and CI the covering $\widetilde\M\to\M$ preserves the metric, so a form on $\M$ and its pull-back to $\widetilde\M$ have the same comass; the bounds for the forms on $\M$, which are all stable forms and $e_L^\flat$, hold for every band. Only $e$, $\bar e$ and $e_L$ change sign under the reversal of orientation and are forms on $\widetilde\M$ alone. A band whose real occupied bundle is oriented has a Bloch map into $\widetilde\M$; a band whose real occupied bundle is not orientable still satisfies their pointwise bounds, since $\lvert Q^*e\rvert$ is defined, but it has no Euler number. 

\subsection{\texorpdfstring{Proof of Proposition~\ref{prop:invariant}}{Proof of Proposition 1}}
\label{app:proof_invariant}
(a) By Sec.~\ref{sm:pairs} each component of $\M$ is a compact symmetric space of the compact connected group $G$. On such a space every $G$-invariant form is closed, and every real cohomology class contains exactly one invariant form~\cite{ECartan1929}. Closedness is seen directly. The symmetry $s=s_{Q_0}$ acts as $-1$ on the tangent space at $Q_0$, and it maps invariant forms to invariant forms: the identity $s\circ V=\sigma(V)\circ s$ of Sec.~\ref{sm:pairs} gives for $V\in G$
\begin{equation*}
    V^*(s^*\varphi)=(s\circ V)^*\varphi=(\sigma(V)\circ s)^*\varphi=s^*\big(\sigma(V)^*\varphi\big)=s^*\varphi .
\end{equation*}
At $Q_0$, where $s$ acts as $-1$, an invariant $p$-form obeys $(s^*\varphi)_{Q_0}=(-1)^p\varphi_{Q_0}$. Both $s^*\varphi$ and $(-1)^p\varphi$ are invariant and $G$ acts transitively, so they agree everywhere. The same holds for the invariant $(p+1)$-form $\dd\varphi$, so
\begin{equation*}
    (-1)^{p+1}\dd\varphi = s^*\dd\varphi=\dd (s^*\varphi)=(-1)^p\dd\varphi,
\end{equation*}
i.e.\ $\dd\varphi=0$. The same statements hold on the double covers $\widetilde\M$ of rows AI and CI, with $s_{Q_0}$ replaced by the map $gK_0\mapsto\sigma(g)K_0$ of $\widetilde\M=G/K_0$, which is well defined because $\sigma$ maps $K_0$ to itself (Sec.~\ref{sm:pairs}): $\sigma$ is a homomorphism, so $\sigma(gk)=\sigma(g)\sigma(k)=\sigma(g)k$ for $k\in K_0$.

Every real cohomology class contains exactly one invariant form. For existence, let $\varphi$ be closed and $\bar\varphi=\int_GT^*\varphi\,\dd T$ its average with respect to the Haar measure of the compact group $G$, the invariant measure of total mass one. For every cycle $Z$,
\begin{equation*}
\int_ZT^*\varphi=\int_{T(Z)}\varphi=\int_Z\varphi,
\end{equation*}
because $T$ is homotopic to the identity; hence $\bar\varphi$ has the same periods as $\varphi$, and $\bar\varphi-\varphi$, being closed with zero periods, is exact, while $\bar\varphi$ is invariant. For uniqueness, let an invariant form be exact, $\varphi=\dd\psi$. The average $\bar\psi$ is invariant, hence closed, and $\dd\bar\psi=\int_GT^*\dd\psi\,\dd T=\varphi$, so $\varphi=0$. Sums and wedge products of invariant forms are invariant, and the map to cohomology preserves them, so the invariant forms on $\widetilde\M$ are a ring isomorphic to $H^*(\widetilde\M;\bR)$, and such a form is a sum of products of invariant forms of lower degree exactly if its class is decomposable, i.e.\ a sum of products of classes of positive degree. The invariant forms on $\M$ are those invariant forms on $\widetilde\M$ that are unchanged by the reversal of orientation; they are a subring, isomorphic to $H^*(\M;\bR)$.

(b) Let $\varphi$ be closed. By (a) its average $\bar\varphi$ is the only invariant form in its class. The comass is the supremum of $|\varphi(\xi)|$ over unit simple $p$-vectors, hence a convex function of $\varphi$, and isometries preserve it (Lemma~\ref{lem:convex}), so
\begin{equation*}
\cmass{\bar\varphi}\le\int_G\cmass{T^*\varphi}\,\dd T=\cmass\varphi.
\end{equation*}

(c) In a product of positive-degree forms of total degree $d$, each factor pulls back to a class on $S^d$ of degree between $0$ and $d$, and $H^k(S^d;\bR)=0$ for $0<k<d$, so the product pulls back to zero. Over the Brillouin zone $T^d$ every closed $p$-form is cohomologous to $\sum_Ia_I\,\dd k_I/(2\pi)^p$, where $I$ runs over the coordinate $p$-subtori $T_I$, $\dd k_I$ is the product of their $\dd k_i$, and $a_I$ is the integral of the form over $T_I$. The integral of a product depends only on the classes of the factors, so $\int_{T^d}Q^*(\alpha\wedge\beta)=\sum_I\pm a_I(\alpha)\,a_{I^c}(\beta)$, with $I^c$ the complementary subtorus: a polynomial in the integrals of the factors over subtori. The converse is Proposition~\ref{prop:spheres} of Sec.~\ref{sm:spheres}, where the hypotheses (formality, after a reduction to simply connected spaces) are verified.

\subsection{Generators}
\label{sm:generators}
\subsubsection{Cartan's formula}
\label{sm:cartanformula}
For a compact connected group $G$ let $H^*(BG;\bR)$ be its ring of real characteristic classes, i.e.\ of $G$-invariant polynomials on its Lie algebra; all cohomology in this section has real coefficients. (In topology this is the cohomology of the classifying space $BG$ of the group, which should not be confused with the classifying space $\M$ of a symmetry class.) $H^*(BG;\bR)$ is a polynomial ring on generators $f_1,\dots,f_\ell$, with $\ell$ the rank of $G$, and $H^*(G;\bR)$ is the exterior algebra on primitive generators $y_i$ of degree $\deg f_i-1$, primitive meaning that the class pulls back to $y_i\otimes1+1\otimes y_i$ under the multiplication $G\times G\to G$ (see also Lemma~\ref{lem:primitive}). The $y_i$ are represented by the Chern--Simons forms of the $f_i$ [Eq.~(\ref{eq:cs})].

Let $\rho^*:H^*(BG;\bR)\to H^*(BK_0;\bR)$ be the restriction of characteristic classes from $G$ to $K_0$. For a symmetric pair the $f_i$ can be chosen such that $\rho^*f_i=0$ for $i>a$, with $\ell-a$ the difference of the ranks of $G$ and $K_0$, and then~\cite{GreubHalperinVanstone1976}
\begin{equation}
\begin{aligned}
    &H^*(G/K_0;\bR)
\\
    &\cong\frac{H^*(BK_0;\bR)}{(\rho^*f_1,\dots,\rho^*f_a)}\otimes\Lambda[x_{a+1},\dots,x_\ell],
  \label{eq:cartanpair}
\end{aligned}
\end{equation}
with $\deg x_i=\deg f_i-1$. The $x_i$ pull back to the $y_i$ under the projection $G\to G/K_0$. The inputs are the rings of invariant polynomials of the three families of classical groups~\cite{MilnorStasheff1974,Borel1953}. For $X$ in the Lie algebra they are generated by the terms of
\begin{equation*}
\begin{alignedat}{2}
    \det\big(1+\tfrac{iX}{2\pi}\big)&=1+c_1+\dots+c_n, &X&\in\mathfrak u(n),
\\
    \det\big(1+\tfrac{iX}{2\pi}\big)&=1+q_1+\dots+q_n, &X&\in\mathfrak{sp}(n)\!\subset\!\mathfrak u(2n),
\\
    \det\big(1+\tfrac{X}{2\pi}\big)&=1+p_1+\dots+p_{\lfloor n/2\rfloor},\; &X&\in\mathfrak{so}(n),
\end{alignedat}
\end{equation*}
with $q_k$ the term of degree $2k$ in $X$ (for $\mathfrak{sp}(n)$ the terms of odd degree vanish), and, for even $n$, by $e=\Pf(X/2\pi)$, with $e^2=p_{n/2}$ since $\det=\Pf^2$. Evaluated on the curvature of a bundle they give its characteristic forms, as in Eq.~\eqref{eq:pk}. As rings,
\begin{equation*}
\begin{aligned}
    H^*(B\U(n))&=\bR[c_1,\dots,c_n],\qquad \deg c_k=2k,
\\ 
    H^*(B\Sp(n))&=\bR[q_1,\dots,q_n],\qquad \deg q_k=4k,
\\ 
    H^*(B\SO(n))&=
    \begin{cases}
    \bR[p_1,\dots,p_{(n-1)/2}], & n\text{ odd},\\ \bR[p_1,\dots,p_{n/2-1},e], & n\text{ even},
    \end{cases}
\end{aligned}
\end{equation*}
with $\deg p_k=4k$.
Up to nonzero factors and modulo products, $c_k$ and $\ch_k$ agree: by Newton's identity for the power sums of the Chern roots,
\begin{equation*}
\ch_k=\frac{(-1)^{k-1}}{(k-1)!}\,c_k+(\text{polynomial in }c_1,\dots,c_{k-1}).
\end{equation*}
For each row below we give the space $\widetilde\M=G/K_0$, the ring $H^*(BK_0;\bR)$, the relations $\rho^*f_i=0$ and the exterior generators, and the indecomposable classes.

\emph{Occupied and empty bundles.} The occupied bundle $E$ over $\widetilde\M$ has as its fiber at $Q$ the occupied states, the $-1$ eigenspace of $Q$, and the empty bundle $E^\perp$ the $+1$ eigenspace; in row AI the fibers are the real states, those fixed by $\mathcal A$. At $Q_0$ the stabilizer $K_0$ acts on the two fibers, and an invariant polynomial on its Lie algebra, evaluated on the Berry curvatures of $E$ and $E^\perp$, is an invariant form on $\widetilde\M$; for instance $c_k$ of the factor $\U(r)$ in row A gives the Chern form $c_k(E)$. This is how $H^*(BK_0;\bR)$ enters Eq.~\eqref{eq:cartanpair}. The map $\rho^*$ restricts a polynomial from the Lie algebra of $G$ to that of $K_0$, and the form it gives on $\widetilde\M$ is the characteristic form of $E\oplus E^\perp$. This bundle is trivial, since at every $Q$ the occupied and empty states together span all orbitals; hence $\rho^*f_i=0$ in cohomology, and in fact as forms, because an invariant exact form vanishes (Sec.~\ref{app:proof_invariant}). For $f=c_1$ the relation reads $\Tr F+\Tr\bar F=0$, with $\bar F$ the Berry curvature of the empty states.
\label{sm:bundles}

\subsubsection{The rings, row by row}
\begin{itemize}
\item \emph{Row A.} $\widetilde\M=\U(r+s)/\U(r)\times\U(s)=\Gr_r(\bC^{r+s})$; the ranks are equal. $H^*(BK_0;\bR)=\bR[c_1,\dots,c_r]\otimes\bR[\bar c_1,\dots,\bar c_s]$ where the generators $c_j$ come from the factor $\U(r)$ and $\bar{c}_j$ from $\U(s)$. The determinant of a block-diagonal matrix $\mathrm{diag}(X_1,X_2)$, $X_1\in\mathfrak u(r)$, $X_2\in\mathfrak u(s)$, factorizes, so the relations are the Whitney formula $c\,\bar{c}=1$, where $c=1+c_1+\cdots+c_r,\, \bar{c}=1+\bar{c}_1+\cdots+\bar{c}_s$ are the total Chern class. As a result,
\begin{equation*}
H^*(\Gr_r(\bC^{r+s});\bR)=\frac{\bR[c_1,\dots,c_r,\bar c_1,\dots,\bar c_s]}{(c\,\bar{c}=1)}.
\end{equation*}
The part of degree $2k$ of the relation is $c_k+\bar c_k=(\text{products})$. It expresses $\bar c_k$ through the $c_j$, and for $k>s$, where $\bar c_k=0$, it makes $c_k$ a product. Hence $c_k$, and by Newton's identity $\ch_k$, is indecomposable exactly for $k\le\min(r,s)$.
\item \emph{Row AII.} $\widetilde\M=\Sp(\frac{r+s}2)/\Sp(\frac r2)\times\Sp(\frac s2)$, the quaternionic Grassmannian; the ranks are equal. As in row A, with $q=1+q_1+\dots+q_{r/2}$ from the factor $\Sp(\frac r2)$ and $\bar q$ from $\Sp(\frac s2)$,
\begin{equation*}
\begin{aligned}
&H^*(\Gr_{r/2}(\bH^{(r+s)/2});\bR)\\
&=\frac{\bR[q_1,\dots,q_{r/2},\bar q_1,\dots,\bar q_{s/2}]}{(q\,\bar q=1)},
\end{aligned}
\end{equation*}
and $q_j$ is indecomposable exactly for $j\le\min(\frac r2,\frac s2)$. To pass to $\ch_k$, view $E$ as a complex bundle of rank $r$: $E\cong\bar E$, so $c_k(E)=0$ for odd $k$, and $c_{2j}(E)=q_j(E)$ (the restriction from $\U(r)$ to $\Sp(\frac r2)$). By Newton's identity $\ch_{2j}$ is a nonzero multiple of $q_j$ plus products, so $\ch_k$ is indecomposable exactly for even $k\le\min(r,s)$.
\item \emph{Row AI.} $\widetilde\M=\SO(r+s)/\SO(r)\times\SO(s)=\tGr_r(\bR^{r+s})$. $H^*(BK_0;\bR)$ is generated by the Pontryagin classes $p_k$ of the factor $\SO(r)$ and $\bar p_k$ of $\SO(s)$, and by the Euler class $e$ of $\SO(r)$ if $r$ is even and $\bar e$ of $\SO(s)$ if $s$ is even; we write $p=1+p_1+\dots+p_{\lfloor r/2\rfloor}$ with $p_{r/2}=e^2$ for even $r$, and likewise $\bar p$. The determinant and the Pfaffian of a block-diagonal matrix factorize, so the relations are the Whitney formula $p\,\bar p=1$ and, for even $r+s$, $e\,\bar e=0$; a Pfaffian of odd size is zero, so for odd $r$ and $s$ the Euler class of $\SO(r+s)$ restricts to zero:
\begin{itemize}
\item[--] $r$ and $s$ even: the ranks are equal, and the relation $e\,\bar e=0$ is added;
\begin{equation*}
\begin{aligned}
    &H^{*}(\tGr_r(\bR^{r+s});\bR)
    \\
    &=\frac{\bR[p_1,\dots,p_{r/2-1},e,\bar{p}_1,\dots,\bar{p}_{s/2-1},\bar{e}]}{(p\,\bar{p}=1,\ e\,\bar{e}=0)}
\end{aligned}
\end{equation*}
\item[--] $r$ and $s$ odd: $E$ and $E^\perp$ have no Euler class, the Euler class of $\SO(r+s)$ restricts to zero, the rank of $G$ exceeds that of $K_0$ by one, and its transgression is an exterior generator $x_{r+s-1}$ (its form, $e_L^\flat$, is given below);
\begin{equation*}
\begin{aligned}
    &H^{*}(\tGr_r(\bR^{r+s});\bR)
    \\
    &=\frac{\bR[p_1,\dots,p_{(r-1)/2},\bar{p}_1,\dots,\bar{p}_{(s-1)/2}]}{(p\,\bar{p}=1)} \otimes \Lambda[x_{r+s-1}]
\end{aligned}
\end{equation*}
\item[--] $r+s$ odd: the ranks are equal, and there are only the Whitney relations; if $r$ is even (and with $r$ and $s$ exchanged if $s$ is even),
\begin{equation*}
\begin{aligned}
    &H^{*}(\tGr_r(\bR^{r+s});\bR)
    \\
    &=\frac{\bR[p_1,\dots,p_{r/2-1},e,\bar{p}_1,\dots,\bar{p}_{(s-1)/2}]}{(p\,\bar{p}=1)}
\end{aligned}
\end{equation*}
\end{itemize}
The part of degree $4k$ of the Whitney relations is $p_k+\bar p_k$$=(\text{products})$, which makes $p_k$ a product for $2k>s$; with $p_{r/2}=e^2$ and $\bar p_{s/2}=\bar e^2$, $p_k$ is indecomposable on $\tGr_r(\bR^{r+s})$ exactly if $2k<\min(r,s)$; for instance $p_1=e^2$ if $r=2$ and $p_1=-\bar e^2$ if $s=2$. The cohomology of the unoriented Grassmannian $\M$ is the part unchanged by the reversal of orientation, which changes the signs of $e$ and $\bar e$ and fixes the $p_k$ and $x_{r+s-1}$. There $e^2$ and $\bar e^2$ are no longer products, and $p_k$ is indecomposable for $k\le\min(\lfloor r/2\rfloor,\lfloor s/2\rfloor)$.
\item \emph{Rows D and C.} $\widetilde\M=\SO(2N)/\U(N)$, the orthogonal complex structures of $\bR^{2N}$, and $\Sp(N)/\U(N)$; the ranks are equal. $H^*(BK_0;\bR)=\bR[c_1,\dots,c_N]$ with $c_j=c_j(E)$; the occupied bundle $E$ is complex of rank $N$, and $E^\perp=\bar E$. An element $X$ of $\mathfrak u(N)$, viewed as an element of $\so(2N)$ or of $\mathfrak{sp}(N)$, has the eigenvalues of $X$ and of $\bar X$. Hence $\rho^*q=c\,\bar c$ in row C, and in row D $\rho^*p=c\,\bar c$ up to the sign $(-1)^k$ in degree $4k$ and $\rho^*e=\pm c_N$; the signs do not affect the relations. Here $\bar c=1-c_1+c_2-\dots+(-1)^Nc_N$ is the total Chern class of $\bar E=E^\perp$. The relations are therefore $c(E)\,c(\bar E)=1$, with $c_N=0$ in addition in row D:
\begin{equation*}
\begin{aligned}
H^*(\SO(2N)/\U(N);\bR)&=\frac{\bR[c_1,\dots,c_N]}{(c\,\bar c=1,\ c_N=0)},\\
H^*(\Sp(N)/\U(N);\bR)&=\frac{\bR[c_1,\dots,c_N]}{(c\,\bar c=1)}.
\end{aligned}
\end{equation*}
Since $c_j(\bar E)=(-1)^jc_j(E)$, the part of degree $2k$ of the relation is $(1+(-1)^k)c_k=(\text{products})$, which makes $c_k$ a product for even $k$ and is empty in its linear part for odd $k$. The indecomposable classes are the $c_k$, or $\ch_k$, with $k$ odd, $k\le N$ in row C and $k\le N-1$ in row D.
\item \emph{Group rows.} $\widetilde\M=(G\times G)/G=G$ with $G=\U(N)$, $\SO(N)$, $\Sp(N)$, and $K_0$ the diagonal. $H^*(BK_0;\bR)=H^*(BG;\bR)$, and both $f_i\otimes1$ and $1\otimes f_i$ restrict to $f_i$. The relations $f_i=0$ leave the first factor of Eq.~\eqref{eq:cartanpair} equal to $\bR$, and the differences $f_i\otimes1-1\otimes f_i$ restrict to zero, so the generators are the primitive classes of $G$:
\begin{equation*}
\begin{aligned}
H^*(\U(N);\bR)&=\Lambda[x_1,x_3,\dots,x_{2N-1}],\\
H^*(\Sp(N);\bR)&=\Lambda[x_3,x_7,\dots,x_{4N-1}],\\
H^*(\SO(2n+1);\bR)&=\Lambda[x_3,x_7,\dots,x_{4n-1}],\\
H^*(\SO(2n);\bR)&=\Lambda[x_3,x_7,\dots,x_{4n-5},x_{2n-1}],
\end{aligned}
\end{equation*}
with $x_{2n-1}$ the transgression of the Euler class.
\item \emph{Rows DIII and CI.} $\widetilde\M=\U(2N)/\Sp(N)$ and $\U(N)/\SO(N)$. In row DIII, $\bC^{2N}$ restricted to $\Sp(N)$ is a quaternionic bundle, so $c_{2j}$ restricts to $q_j$ and $c_{2j-1}$ to zero. The $q_j$ are used up as relations, so the first factor of Eq.~\eqref{eq:cartanpair} is $\bR$, and the transgressions of $c_{2j-1}$, $j\le N$, are exterior generators of the degrees $4j-3$. In row CI, $\bC^N$ restricted to $\SO(N)$ is the complexification of $\bR^N$, so $c_{2j}$ restricts to $(-1)^jp_j$ and $c_{2j-1}$ to zero; for even $N$, $c_N$ restricts to $(-1)^{N/2}e^2$. Hence the first factor is $\bR[e]/(e^2)$ for even $N$ and $\bR$ for odd $N$, and the exterior generators, the transgressions of the $c_{2j-1}$, have the degrees $4j-3$ with $2j-1\le N$:
\begin{equation*}
\begin{aligned}
H^*(\U(2N)/\Sp(N);\bR)&=\Lambda[x_1,x_5,\dots,x_{4N-3}],\\
H^*(\U(N)/\SO(N);\bR)&=\Lambda[x_{4j-3}:2j-1\le N]\\
&\phantom{=}\ \otimes\begin{cases}\bR[e]/(e^2),&N\text{ even},\\ \bR,&N\text{ odd},\end{cases}
\end{aligned}
\end{equation*}
with $e$ the class of $e_L$. In particular all Pontryagin classes of the Lagrangian bundle and $e_L^2$ vanish.
\end{itemize}

\subsubsection{Stable generators as forms}
\label{sm:stablegen}
Each generator is represented by a form computed from the Bloch Hamiltonian, and this form is the invariant form of its class.
\begin{itemize}
\item $\ch_k$ and $p_k$ are polynomials in the Berry curvature of the occupied bundle (Sec.~\ref{sec:stable}), whose connection is $G$-invariant; they are therefore the invariant forms of their classes. In rows D and C, $E^\perp\cong\bar E$ gives $\ch_k(E)+(-1)^k\ch_k(E)=0$ (Sec.~\ref{sm:bundles}): the forms $\ch_k$ with $k$ even vanish identically. In rows AII and AI the antiunitary symmetry gives $E\cong\bar E$, and the $\ch_k$ with $k$ odd vanish. In row AI, $\ch_{2k}$ of the complexified bundle equals $p_k$ up to a nonzero factor and products, and $p_1=\ch_2$.
\item The form $\nu_{2k-1}$ of Eq.~\eqref{eq:nuk} is bi-invariant on $\U(m)$ and represents a generator of degree $2k-1$ of the cohomology of the unitary group. Under transposition and under complex conjugation of $h$,
\begin{equation}
\begin{gathered}
\nu_{2k-1}(h^T)=(-1)^{k-1}\nu_{2k-1}(h),\\
\nu_{2k-1}(\bar h)=(-1)^{k}\nu_{2k-1}(h).
\end{gathered}
\label{eq:nuparity}
\end{equation}
The first follows from reversing the order of the $2k-1$ one-forms in the trace, which gives the sign $(-1)^{(2k-1)(k-1)}=(-1)^{k-1}$; the second from the first, since $\bar h=(h^T)^{-1}$ and $h\mapsto h^{-1}$ changes the sign of $\nu_{2k-1}$. Hence $\nu_{2k-1}$ vanishes identically for $k$ odd on $\Or(N)$ and $\Sp(N)$, where $\bar h$ is $h$ or a conjugate of $h$, and for $k$ even on the symmetric unitary matrices (row CI) and the antisymmetric ones (row DIII). On $\SO(N)$ and $\Sp(N)$ the surviving forms, with $k$ in the range of Table~\ref{tab:cohomology}, represent the primitive generators, since restriction to a subgroup commutes with transgression and $c_{2j}$ restricts to $(-1)^jp_j$ or $q_j$. On $\SO(N)$ with $N$ even, $c_N$ restricts to $(-1)^{N/2}e^2$, a product, so the Chern--Simons form of $\ch_N$ restricted to $\SO(N)$ is exact on the group (the transgression of a product vanishes), and an invariant exact form is zero (Sec.~\ref{app:proof_invariant}); hence $\nu_{2N-1}$ vanishes.
\item For rows CI and DIII we use the following lemma.
\end{itemize}

\begin{lemma}[Primitive classes]\label{lem:primitive}
Let $y$ be a closed form on a compact connected Lie group $G$ whose class is primitive, i.e.\ pulls back to $[y]\otimes1+1\otimes[y]$ under the multiplication $G\times G\to G$. For maps $f_1,f_2$ from a closed oriented manifold of the dimension of $y$ to $G$,
\begin{equation*}
    \int(f_1f_2)^*y = \int f_1^*y+\int f_2^*y,\quad\int(f_1^{-1})^*y=-\int f_1^*y.
\end{equation*}
The bi-invariant three-forms on $\SO(4)$ and the transgression forms of invariant polynomials are of this kind~\cite{HCartan1950,ChernSimons1974,GreubHalperinVanstone1976}.
\end{lemma}
\begin{proof}
The pointwise product $f_1f_2$ is the composition of $(f_1,f_2)$ with the multiplication $m$. Since $m^*[y]=\pi_1^*[y]+\pi_2^*[y]$ with the projections $\pi_i:G\times G\to G$, and $\pi_i\circ(f_1,f_2)=f_i$, $\int(f_1f_2)^*y=\int f_1^*y+\int f_2^*y$. Applied to $f_2=f_1^{-1}$, for which $f_1f_1^{-1}$ is constant, this gives the second identity.
\end{proof}

\begin{lemma}[Cartan embedding]
\label{lem:cartanemb}
Let $\sigma$ be an involutive automorphism of a compact connected Lie group $G$, $K$ a subgroup fixed pointwise by $\sigma$, and $\iota:G/K\to G$, $\iota(gK)=g\,\sigma(g)^{-1}$. Let $y$ be a closed form on $G$ whose class is primitive and nonzero, with $\sigma^*[y]=\epsilon[y]$, $\epsilon=\pm1$. Then the class of $\iota^*y$ pulls back to $(1-\epsilon)[y]$ under $G\to G/K$. In particular $\iota^*y$ is not exact if $\epsilon=-1$.
\end{lemma}
\begin{proof}
The composition of $G\to G/K$ with $\iota$ is $\psi(g)=g\,\sigma(g)^{-1}$, the pointwise product of the identity and of $g\mapsto\sigma(g)^{-1}$. A primitive class pulls back under a pointwise product of two maps to the sum of its pull-backs, and under inversion to its negative (proof of Lemma~\ref{lem:primitive}). Hence $\psi^*[y]=[y]-\sigma^*[y]$.
\end{proof}
In the chiral rows, with $h_0$ the block of $Q_0$, the involution of Sec.~\ref{sm:pairs} is $\sigma(\mathrm{diag}(V_1,V_2))=\mathrm{diag}(h_0V_2h_0^\dagger,h_0^\dagger V_1h_0)$; in rows CI and DIII, where $V_2=\bar V_1$, it is $\sigma(V)=h_0\bar Vh_0^\dagger$, with $h_0=\mathbf 1$ in row CI and $h_0$ antisymmetric in row DIII. The symmetric unitary matrices are $h=VV^T=V\sigma(V)^{-1}$ with $\sigma(V)=\bar V$, and the antisymmetric ones are $h=Vh_0V^T=V\sigma(V)^{-1}h_0$ with $\sigma(V)=h_0\bar Vh_0^{-1}$. In both cases $\sigma^*\nu_{2k-1}=(-1)^k\nu_{2k-1}$ by Eq.~\eqref{eq:nuparity}. By Lemma~\ref{lem:cartanemb} the classes of the forms $\nu_{2k-1}$ with $k$ odd on $\U(N)/\Or(N)$ and $\U(2N)/\Sp(N)$ pull back to twice the primitive generators of the unitary group. They are therefore indecomposable, since a product would pull back to a product, and they are the generators of Table~\ref{tab:cohomology}. (On $\U(N)/\SO(N)$ with $N$ even the generators are fixed only up to multiples of $e$; the forms $\nu_{2k-1}$ are unchanged by the reversal of orientation, which fixes this freedom.)

\subsubsection{The transgression of the Euler class}
\label{app:proof_tau}
The cohomology of a compact group is generated by the Chern--Simons forms of the invariant polynomials on its Lie algebra~\cite{GreubHalperinVanstone1976}: the winding forms $\nu_{2k-1}$ are, up to sign, those of $\ch_k$, and the contracted Euler forms are those of the Euler class. Let $\vartheta=g^{-1}\dd g$ be the Maurer--Cartan form of $G$, and consider the connections $u\vartheta$, $0\le u\le1$, on $[0,1]\times G$. By the Maurer--Cartan equation $\dd\vartheta=-\vartheta\wedge\vartheta$ their curvature is
\begin{equation*}
R_u=\dd(u\vartheta)+u^2\vartheta\wedge\vartheta=\dd u\wedge\vartheta+(u^2-u)\,\vartheta^2 .
\end{equation*}
For $f$ of degree $k$, viewed as a symmetric $k$-linear form with $f(A)=f(A,\dots,A)$, the part of $f(R_u)$ that contains $\dd u$ is $k\,(u^2-u)^{k-1}\,\dd u\wedge f(\vartheta,\vartheta^2,\dots,\vartheta^2)$, and $\tau(f)$ is its integral over $u$, a Beta integral:
\begin{equation}
\begin{aligned}
\tau(f)&=k\int_0^1(u^2-u)^{k-1}\dd u\;f(\vartheta,\vartheta^2,\dots,\vartheta^2)\\
&=\frac{k(-1)^{k-1}((k-1)!)^2}{(2k-1)!}\,f(\vartheta,\vartheta^2,\dots,\vartheta^2).
\end{aligned}
\label{eq:cs}
\end{equation}

The contracted Euler forms $e^\flat$ and $e_L^\flat$ of Sec.~\ref{sec:unstable_chains} are the Chern--Simons form~(\ref{eq:cs}) of the Euler class $f=\Pf(\,\cdot\,/2\pi)$, of degree $m$, on the orthogonal group~\cite{ChernSimons1974}, which the next subsection uses to identify them with generators. Pulled back by $O(\bk)\in\Or(2m)$ with $\vartheta=O^{-1}\dd O$, it is
\begin{equation}
\begin{gathered}
    \tau(e)=b_m\, \Pf_{\rm pol}\big(\vartheta,\vartheta^2,\dots,\vartheta^2\big),
\\
    b_m=\frac{m(-1)^{m-1}((m-1)!)^2}{(2m-1)!\,(2\pi)^m},
  \label{eq:tau}
\end{gathered}
\end{equation}
where $\Pf_{\rm pol}$ is the polarization of the Pfaffian, the symmetric multilinear form
\begin{equation}
\begin{aligned}
    &\Pfpol(A_1,\dots,A_m) 
\\
    &= \frac1{2^m\,m!}\,\varepsilon_{a_1\cdots a_{2m}}(A_1)_{a_1a_2}\cdots(A_m)_{a_{2m-1}a_{2m}}
\end{aligned}
\end{equation}
on antisymmetric $2m\times2m$ matrices, with $\Pfpol(A,\dots,A)=\Pf A$.
The density $h^*e^\flat$ is $\tau(e)$ with $O$ the flattened block $h$ of a BDI Hamiltonian $\big(\begin{smallmatrix}0&h\\h^T&0\end{smallmatrix}\big)$, and $Q^*e_L^\flat$ is $\tau(e)$ with $O=Q$ of an AI band. This holds at every momentum (Proposition~\ref{prop:tau}).

\begin{proposition}[Normalization of contracted Euler forms]\label{prop:tau}
For a BDI band with block $h(\bk)\in\SO(2m)$, $h^*e^\flat=\tau(e)$ with $O=h$ in Eq.~\eqref{eq:tau}; for an AI band with $Q(\bk)\in\Or(2m)$, $Q^*e_L^\flat=\tau(e)$ with $O=Q$. Both hold at every momentum.
\end{proposition}
\begin{proof}
Let $s=\sin\frac t2$, $c=\cos\frac t2$. In the extension~(\ref{eq:extension}) of the BDI band, $H=\cos t\,J+\sin t\,Q'$ with $J=\mathrm{diag}(\mathbf 1,-\mathbf 1)$ and
\begin{equation*}
Q'=\begin{pmatrix}0&h\\h^T&0\end{pmatrix},\qquad F=\begin{pmatrix}-sh\\c\mathbf 1\end{pmatrix},
\end{equation*}
the columns of $F$ are orthonormal occupied states, $F^TF=s^2h^Th+c^2=\mathbf 1$, and
\begin{equation*}
HF=\begin{pmatrix}h\,(c\sin t-s\cos t)\\-(s\sin t+c\cos t)\mathbf 1\end{pmatrix}=\begin{pmatrix}sh\\-c\mathbf 1\end{pmatrix}=-F
\end{equation*}
by $\sin(t-\frac t2)=s$ and $\cos(t-\frac t2)=c$. Moreover
\begin{equation*}
F^T\dd F=s^2h^T\dd h+(s\,\dd s+c\,\dd c)\mathbf 1=s^2\vartheta,
\end{equation*}
since $s\,\dd s+c\,\dd c=\frac12\dd(s^2+c^2)=0$.
In the CI extension $h=\cos t+i\sin t\,Q=e^{it Q}$ of the AI band, $V=e^{it Q/2}=c+isQ$ obeys $VV^T=h$ ($Q$ is real symmetric, so $V^T=V$ and $V^2=h$), and with $V^{-1}=c-isQ$ and $c\,\dd s-s\,\dd c=\frac12\dd t$
\begin{equation*}
V^{-1}\dd V=\frac i2Q\,\dd t+ics\,\dd Q+s^2Q\,\dd Q,
\end{equation*}
whose real part, the connection of the Lagrangian bundle, is $s^2\vartheta$ with $\vartheta=Q^{-1}\dd Q$. In both cases the connection is $u\vartheta$ with $u=\sin^2\frac t2$ increasing from $0$ to $1$ and no $\dd t$ component, i.e.\ the pull-back by $t\mapsto u$ of the connection on $[0,1]\times T^{d-1}$ used to derive Eq.~\eqref{eq:tau}. The integral of the Euler form over $t$, i.e.\ over $u$, is therefore $\tau(e)$, pointwise in $\bk$. By Eq.~(\ref{eq:extdensity}) the same integral is
\begin{equation*}
Q'^*\varphi^\flat\,\frac1{a_p}\int_0^\pi\sin^{p-1}t\,\dd t=Q'^*\varphi^\flat,
\end{equation*}
for $\varphi=e$ and $\varphi=e_L$.
\end{proof}

\subsubsection{Unstable generators as forms}
\label{sm:unstablegen}
The generators that are not in these families are $e$, $\bar e$, $e_L$, the class of degree $r+s-1$ of row AI with $r$ and $s$ odd and the class of degree $N-1$ of row BDI. The first three are the Euler forms of the main text. The following items show that the five forms $e$, $\bar e$, $e_L$, $e^\flat$ and $e_L^\flat$ represent these generators. The first four are detected by spheres and are therefore indecomposable [Proposition~\ref{prop:invariant}(c), first statement].
\begin{itemize}
\item $e$ (degree $r$, $r$ even) and $\bar e$ (degree $s$, $s$ even). $e$ integrates to $2$ over $S^r=\tGr_r(\bR^{r+1})\subset\tGr_r(\bR^{r+s})$, where the occupied bundle is the tangent bundle of the sphere. Likewise $\bar e$ integrates to $2$ over the sphere $S^s$ of planes $W\oplus\ell$, with $W$ a fixed $(r-1)$-plane and $\ell$ a line in $W^\perp=\bR^{s+1}$, where the empty bundle is the tangent bundle.
\item $e_L$ (degree $N$, $N$ even): the complexification of the tangent bundle of $S^N$ is trivial, because it is stably trivial and its rank $N$ is in the stable range. A trivialization makes each tangent space a totally real subspace of $\bC^N$. The totally real subspaces retract onto the Lagrangian ones, so there is a map $S^N\to\U(N)/\Or(N)$ whose Lagrangian bundle is the tangent bundle, with Euler number $2$. It lifts to $\U(N)/\SO(N)$ because the sphere is simply connected.
\item $e^\flat$ on $\SO(N)$, $N$ even (degree $N-1$), is the transgression form $\tau(e)$ of Eq.~\eqref{eq:tau}. Transgression forms of invariant polynomials represent primitive classes~\cite{HCartan1950,ChernSimons1974,GreubHalperinVanstone1976}. Let $c:S^{N-1}\to\SO(N)$ be the clutching function of the tangent bundle of $S^N$, the map along the equator that glues the trivial bundles over the two hemispheres into the tangent bundle. The extension~\eqref{eq:extension} of the corresponding BDI band has this bundle as its occupied bundle (proof of Proposition~\ref{prop:tau}), so $\int c^*e^\flat=\pm2$. Hence the class of $e^\flat$ is nonzero and indecomposable; it is the primitive generator that comes from the Euler class. For $N\equiv0\pmod4$ the winding form $\nu_{N-1}$ has the same degree; the two are independent because conjugation by a reflection $R$, $h\mapsto RhR^T$, reverses $e^\flat$ and not $\nu_{N-1}$, since $\Pf(RAR^T)=\det R\,\Pf A$.
\item $e_L^\flat$ on $\tGr_j(\bR^m)$ with $j$ and $m-j$ odd (degree $m-1$). By Proposition~\ref{prop:tau}, $e_L^\flat$ is the pull-back of $\tau(e)$ by $Q=1-2P\in\Or(m)$. With $\sigma$ the conjugation by $Q_0$, $Q=VQ_0V^{-1}=V\sigma(V)^{-1}Q_0$, so this map is the Cartan embedding followed by a translation, which changes $\tau(e)$ at most by a sign. Since $\Pf(RAR^T)=\det R\,\Pf A$ and $\det Q_0=(-1)^j=-1$, $\sigma^*\tau(e)=-\tau(e)$. The class of $\tau(e)$ is primitive and nonzero by the previous item. By Lemma~\ref{lem:cartanemb}, $e_L^\flat$ is not exact. All generators of $\tGr_j(\bR^m)$ in Table~\ref{tab:cohomology} but one have even degree, so the cohomology of degree $m-1$ is spanned by the remaining generator. Hence $e_L^\flat$ is a nonzero multiple of it, and it is indecomposable because every product of classes of positive degree that contains it has a higher degree. For $j$ and $m-j$ even, $e_L^\flat$ vanishes, because the cohomology is in even degrees only.
\end{itemize}
The form $e_L^\flat$ depends on $Q$ alone and $e^\flat$ on $h$ alone; they need no orientation. The Euler forms $e$, $\bar e$ and $e_L$ change sign when the orientation is reversed and are forms on $\widetilde\M$ only.

\subsubsection{Completeness}
\label{sm:completeness}
By the classical rings of Sec.~\ref{sm:cartanformula} and the list above, the generators of Table~\ref{tab:cohomology} are all the indecomposable classes of $\widetilde\M$. The stable generators are those that exist for all sufficiently large numbers of bands; outside the range of $k$ given in the table the corresponding form vanishes or is a sum of products. The degrees of the stable generators of the real rows are $4k$, $4k-1$, $4k-2$, $4k-3$ in rows AI and AII, BDI and CII, D and C, DIII and CI: a stable $d$-form exists on the real row $j$ ($j=0,\dots,7$ for AI, BDI, D, DIII, AII, CII, C, CI) exactly if $d+j\equiv0\pmod4$, in agreement with the rational homotopy groups of the stable classifying spaces~\cite{Bott1959}. The unstable generators exist only at the ranks given: they are the Euler classes $e$, $\bar e$, $e_L$ and the two transgressions $e^\flat$ and $e_L^\flat$, and there are no others.

\subsection{Detection by spheres}
\label{sm:spheres}
The second statement of Proposition~\ref{prop:invariant}(c) is the following.
\begin{proposition}
\label{prop:spheres}
Let $x$ be an indecomposable class of degree $d$ on a component of $\widetilde\M$. Then $\int_{S^d}f^*x\ne0$ for some map $f:S^d\to\widetilde\M$.
\end{proposition}
\begin{proof}
Each component of $\widetilde\M$ is simply connected; or a circle; or $S^1\times Y$ with $Y$ simply connected ($\U(N)$, $\U(2N)/\Sp(N)$ and $\U(N)/\SO(N)$, by $(z,AK_0)\mapsto\mathrm{diag}(z,1,\dots,1)AK_0$ with $A$ of determinant one), where the circle class is detected by the circle; or $\SO(N)$, $N\ge3$, doubly covered by $\Spin(N)$ with the same real cohomology. It suffices to treat a simply connected compact symmetric space or Lie group $Y$. Such a $Y$ is formal: its invariant forms are closed and represent its cohomology (Sec.~\ref{app:proof_invariant}). For a formal, simply connected space whose cohomology is finite-dimensional in each degree, the indecomposable quotient of the cohomology in degree $d$ injects into the dual of $\pi_d(Y)\otimes\bR$ under the dual of the Hurewicz map, which sends the homotopy class of $f:S^d\to Y$ to $f_*[S^d]$~\cite{HalperinStasheff1979,FelixHalperinThomas2001}. An indecomposable class is therefore nonzero on some sphere.
\end{proof}
Table~\ref{tab:spheres} lists explicit spheres for the forms of Table~\ref{tab:constants}. The integrals of $e$, $\bar e$, $e_L$ and $e^\flat$ are those of Sec.~\ref{sm:generators}; for $L_q$ they are given by Eq.~(\ref{eq:wLR}); the double cover $\SU(2)\to\SO(3)$ has degree $2$; for $e_L^\flat$ with $r=1$ or $s=1$, $S^d$ covers $\rp^d$ twice, and $e_L^\flat$ integrates to $\pm1$ over $\rp^d$ (proof of Proposition~\ref{prop:topdeg}); for $r$ and $s$ odd, Lemma~\ref{lem:cartanemb} doubles the value $\pm2$ of $e^\flat$ on the clutching map.

\begin{table}[h]
\small
\caption{\label{tab:spheres}Explicit spheres that detect forms of Table~\ref{tab:constants}, with the value of the integral. The clutching map $S^{N-1}\to\SO(N)$ is that of the tangent bundle of $S^N$; for $e_L^\flat$, $N=r+s$, it is projected to $\tGr_r(\bR^{r+s})$ and Lemma~\ref{lem:cartanemb} applies.}
\begin{ruledtabular}
\begin{tabular}{lll}
form & sphere & integral\\
\hline
framed diagonal, Fig.~\ref{fig:periodic} & Dirac Bloch sphere & $\ne0$\\
$\nu_3$, $N\ne3$ & $\SU(2)$ block; $L_q$ & $\pm1$\\
$\nu_3$ on $\SO(3)$ & $\SU(2)\to\SO(3)$ & $2$\\
$p_1$, $r,s\ge4$ & model~(\ref{eq:dirac8}) & $\pm2$\\
$e$, $\bar e$ & $S^r$, $S^s$ (Sec.~\ref{sm:generators}) & $2$\\
$e_L$ & $S^N\to\U(N)/\SO(N)$ & $2$\\
$e^\flat$ & clutching map of $TS^N$ & $\pm2$\\
$e_L^\flat$, $r=1$ or $s=1$ & $S^d\to\rp^d$ & $\pm2$\\
$e_L^\flat$, $r,s$ odd & clutching map, projected & $\pm4$\\
\end{tabular}
\end{ruledtabular}
\end{table}

Two remarks delimit the statement. First, it concerns $\widetilde\M$, and ``product'' means a product of invariant forms on $\widetilde\M$. On the unoriented Grassmannian of row AI the analogous statement fails: for $r$ even and $r\le s$, $p_{r/2}$ is not a sum of products of invariant forms on $\Gr_r(\bR^{r+s})$, but it is $e^2$ on the cover and vanishes on every sphere, since spheres of dimension at least two lift to the cover; the same holds for $p_{s/2}(E^\perp)$ if $s$ is even and $s\le r$. This is the reason for the proviso on orientability in Proposition~\ref{prop:invariant}(c). In row CI no such form occurs, and the orientation is needed only for $e_L$ to be defined. Second, outside the ranges of Table~\ref{tab:cohomology} a form listed in a cell of Fig.~\ref{fig:periodic} vanishes or is a sum of products: for example $\ch_k$ for $k>\min(r,s)$ in row A, $\ch_N$ in row D, and on $\widetilde\M$ the form $p_1=e^2$ or $-\bar e^2$ for $\min(r,s)=2$. The bounds of Table~\ref{tab:constants} for these cases hold, but they bound a product of lower invariants.

\section{\texorpdfstring{Stable forms}{Stable forms}}
\label{sm:stable}
This section treats the stable forms of Table~\ref{tab:constants} other than the Chern form $\ch_1$ and the second Chern form of one Kramers pair, which are Wirtinger's and Kraines's inequalities (main text, Sec.~\ref{sec:calib_basics}). It proves the comass of the winding form $\nu_1$ (Sec.~\ref{app:proof_aiii}) and of the second Chern form $\ch_2$ at every rank (Sec.~\ref{sm:ch2}), and converts the known comass values of $\nu_3$ (Sec.~\ref{app:proof_nu3rank}) and of $p_1$ (Sec.~\ref{sm:p1}) to the per-state metric.

\subsection{The winding form of rank \texorpdfstring{$N$}{N}}
\label{app:proof_aiii}
\begin{proposition}[$\nu_1$]\label{prop:nu1}
For a chiral block $h$ of size $N$ in rows AIII, DIII and CI,
\begin{equation*}
\Big|\frac1{2\pi i}\Tr(h^{-1}\partial h)\Big|\le\frac N\pi\sqrt g,
\end{equation*}
with equality exactly when $h=e^{i\theta(k)}h_0$.
\end{proposition}

\emph{Setup.} Write $h^{-1}\partial h=iX$ with $X$ Hermitian. The winding density is $\frac1{2\pi}\Tr X$ and the metric is $g=\frac1{4N}\Tr X^2$ (Sec.~\ref{app:conventions}). \emph{Upper bound.} By the Cauchy--Schwarz inequality for the inner product $\Tr(AB)$ of Hermitian matrices, applied to $\mathbf 1$ and $X$,
\begin{equation*}
|\Tr X|^2\le \Tr\mathbf 1\,\Tr X^2=N\Tr X^2=4N^2g,
\end{equation*}
so $|\frac1{2\pi}\Tr X|\le(N/\pi)\sqrt g$, with equality exactly when $X$ is proportional to $\mathbf 1$. \emph{Attained on} $X\propto\mathbf 1$, i.e.\ $h=e^{i\theta(k)}h_0$, which is symmetric or antisymmetric if $h_0$ is.

\subsection{\texorpdfstring{The winding three-form at every rank}{The winding three-form at every rank}}
\label{app:proof_nu3rank}
\begin{proposition}[$\nu_3$; Ref.~\cite{Tasaki1985}]\label{prop:nu3}
In the per-state metric the comass of $\nu_3$ is
\begin{equation*}
\cmass{\nu_3}=\begin{cases}\sqrt2\,N^{3/2}/\pi^2, & \U(N),\ N\ge2,\ \text{and }\Sp(N/2),\\ N^{3/2}/2\pi^2, & \SO(N),\ N\ge4,\\ 3\sqrt6/4\pi^2, & \SO(3);\end{cases}
\end{equation*}
on $\SO(3)$, $\int h^*\nu_3$ is the degree of $h$ and is even on $T^3$. Here
\begin{equation*}
\begin{gathered}\nu_3=-\frac1{24\pi^2}\Tr\vartheta^3\quad\text{on }\U(N)\text{ and }\Sp(N/2),\\ \nu_3=-\frac1{48\pi^2}\Tr\vartheta^3\quad\text{on }\SO(N),\end{gathered}
\end{equation*}
with $\vartheta=h^{-1}\dd h$.
\end{proposition}

\emph{Setup.} Let the chiral block take values in a group with Lie algebra $\mathfrak k\subset\mathfrak u(N)$: $\U(N)$, $\Sp(N/2)$ or $\SO(N)$. The values $X=\vartheta(v)$ of $\vartheta$ on tangent vectors $v$ are anti-Hermitian matrices in $\mathfrak k$, and we write $|X|^2=\Tr X^\dagger X$, so that the per-state metric is $g=|X|^2/4N$ (Sec.~\ref{app:conventions}). With the wedge convention of Sec.~\ref{app:conventions} and the cyclicity of the trace,
\begin{equation*}
\begin{split}
    \Tr\vartheta^3(X,Y,Z)&=\sum_{\sigma\in S_3}\mathrm{sgn}(\sigma)\Tr(X_{\sigma_1}X_{\sigma_2}X_{\sigma_3})
\\
    &=3\Tr(XYZ)-3\Tr(XZY)
\\
    &=3\Tr(X[Y,Z]),
\end{split}
\end{equation*}
with $(X_1,X_2,X_3)=(X,Y,Z)$. \emph{Upper bound.} Tasaki proved that on a compact simple Lie algebra with a bi-invariant inner product the three-form $\langle X,[Y,Z]\rangle$ has comass $|\delta|$, the length of the highest root, and attains it on the $\mathfrak{su}(2)$ subalgebra of the highest root and on its conjugates~\cite[Theorem~5]{Tasaki1985}. In the norm $|X|^2=\Tr X^\dagger X$ the length is $c=|\delta|=\sqrt2$ on $\mathfrak{su}(N)$ and $\mathfrak{sp}(N/2)$, $1$ on $\so(N)$ with $N\ge5$, and $1/\sqrt2$ on $\so(3)$. On $\mathfrak u(N)$ the comass is that of $\mathfrak{su}(N)$, since adding multiples of $\mathbf 1$ to $X,Y,Z$ does not change $\Tr(X[Y,Z])$ and the projection onto $\mathfrak{su}(N)$ does not increase norms. On a $g$-orthonormal triple, for which $|X|^2=|Y|^2=|Z|^2=4N$, therefore
\begin{equation*}
|\Tr(X[Y,Z])|\le c\,(4N)^{3/2}.
\end{equation*}
Hence
\begin{equation*}
\Big|\frac1{24\pi^2}\Tr\vartheta^3\Big|\le\frac{3c\,(4N)^{3/2}}{24\pi^2}=\frac{c\,N^{3/2}}{\pi^2}
\end{equation*}
on $\U(N)$ and $\Sp(N/2)$, and half of this on $\SO(N)$. The algebra $\so(4)=\mathfrak{su}(2)\oplus\mathfrak{su}(2)$ is not simple; for $\SO(4)$ the bound $N^{3/2}/2\pi^2=4/\pi^2$ is Proposition~\ref{prop:so4}. \emph{Attained on} an $\mathfrak{su}(2)$ subalgebra, with the $g$-orthonormal frames $X_a$, $|X_a|^2=4N$, of the following table; there $\sigma_a$ are the Pauli matrices, $L_a$ the left multiplications by $i,j,k$ on $\bR^4=\bH$, and $(\ell_a)_{bc}=-\varepsilon_{abc}$ the generators of $\so(3)$.
\begin{center}
\begin{tabular}{llll}
\hline\hline
group & $c$ & frame $X_a$ & $|\Tr(X_1[X_2,X_3])|$\\
\hline
$\U(N)$, $\Sp(N/2)$ & $\sqrt2$ & $\sqrt{2N}\,(i\sigma_a\oplus0)$ & $\sqrt2\,(4N)^{3/2}$\\
$\SO(N)$, $N\ge5$ & $1$ & $\sqrt N\,(L_a\oplus0)$ & $(4N)^{3/2}$\\
$\SO(3)$ & $1/\sqrt2$ & $\sqrt6\,\ell_a$ & $(4N)^{3/2}/\sqrt2$\\
\hline\hline
\end{tabular}
\end{center}
The commutators are $[X_2,X_3]=-2\sqrt{2N}\,X_1$, $2\sqrt N\,X_1$ and $\sqrt6\,X_1$, from $[i\sigma_2,i\sigma_3]=-2i\sigma_1$, $[L_2,L_3]=2L_1$ and $[\ell_2,\ell_3]=\ell_1$. In each case the value equals $c\,(4N)^{3/2}$, so the bound is attained, and
\begin{equation*}
\begin{gathered}\cmass{\nu_3}=\frac{c\,N^{3/2}}{\pi^2}\quad(\U(N),\ \Sp(N/2)),\\ \cmass{\nu_3}=\frac{c\,N^{3/2}}{2\pi^2}\quad(\SO(N)),\end{gathered}
\end{equation*}
which gives the values of the proposition; for $\SO(3)$, $\frac1{\sqrt2}\cdot\frac{3\sqrt3}{2\pi^2}=\frac{3\sqrt6}{4\pi^2}$. The $\SU(2)$ block of $\Sp(N/2)$ acts on one quaternionic line. In the trace metric the constant on $\U(N)$ is $\sqrt2/\pi^2$ for every $N$, as found by Palumbo~\cite{Palumbo2026calibrated}.

Since $\SO(3)$ is three-dimensional, $\nu_3$ is a form of top degree, and every tangent plane is calibrated (Lemma~\ref{lem:topdeg}). By Lemma~\ref{lem:evendeg} every map $T^3\to\SO(3)\cong\rp^3$ has even degree. Hence $\int h^*\nu_3$, the degree of $h$, is even for every band with a $3\times3$ block, and a band with $\int h^*\nu_3=2n$ has $\Vol_g\ge|n|\,8\pi^2/3\sqrt6$.
For $N=2$ in rows AIII and CII and for $N=4$ in row BDI the value is $\kappa_3=4/\pi^2$; since $\SU(2)$ is three-dimensional, every tangent plane of $\SU(2)\subset\U(2)$ attains it, and the Dirac blocks $h=n_0+i\mathbf n\cdot\sigma$ have $|\nu_3|=(4/\pi^2)\sdg$ at every momentum.

\subsection{\texorpdfstring{The first Pontryagin form}{The first Pontryagin form}}
\label{sm:p1}
\begin{proposition}[$p_1$]\label{prop:p1}
In the Frobenius metric of $\bR^{s\times r}$ the comass $\mu(r,s)=\mu(s,r)$ of $2\pi^2p_1$ is
\begin{equation}
\mu=\begin{cases}1, & \min(r,s)=2,\\ \sqrt{3/2}, & r=s=3,\\ \frac43, & \min(r,s)=3<\max(r,s),\\ \frac32, & \min(r,s)\ge4,\end{cases}
\label{eq:mrs}
\end{equation}
and $p_1=0$ if $\min(r,s)=1$. In the per-state metric
\begin{equation}
\cmass{p_1}=\frac{r^2}{2\pi^2}\,\mu(r,s),
\end{equation}
and in the trace metric $\cmass{p_1}=\mu/2\pi^2$, which is $3/4\pi^2$ whenever there are at least four occupied and four empty bands.
\end{proposition}
The comass does not change under $r\leftrightarrow s$: $p_1(E^\perp)=-p_1(E)$ (Sec.~\ref{sm:literature}, after Theorem~\ref{thm:gmm}), so $\cmass{p_1(E)}=\cmass{p_1(E^\perp)}$, and $E\mapsto E^\perp$, $X\mapsto X^T$, is an isometry of the Frobenius metrics from $\tGr_r(\bR^{r+s})$ to $\tGr_s(\bR^{r+s})$ that takes $p_1(E^\perp)$ to the $p_1$ of the occupied bundle. It suffices to take $r\ge s$.

For $s\ge3$ the values are Theorem~\ref{thm:gmm}.

For $s=2$ the value is Wirtinger's inequality. For two empty bands
\begin{equation*}
p_1(E)=-p_1(E^\perp)=-\bar e\wedge\bar e,\qquad\bar e=\frac{\Omega^\perp_{12}}{2\pi}=\frac r{2\pi}\,\omega_\perp,
\end{equation*}
with $\omega_\perp(X,Y)=g(\epsilon X,Y)$ the K\"ahler form of the rotation $\epsilon$ of the two empty states: writing $x_1,x_2$ and $y_1,y_2$ for the rows of $X$ and $Y$, $\Omega^\perp_{12}(X,Y)=x_1\cdot y_2-x_2\cdot y_1$, and with $\epsilon X$ the matrix with rows $(-x_2,x_1)$, $g(\epsilon X,Y)=\frac1r\tr\big((\epsilon X)^TY\big)=\frac1r(x_1\cdot y_2-x_2\cdot y_1)$. Since $\omega_\perp^2/2$ has comass one (Wirtinger), $\cmass{\omega_\perp^2}=2$, so
\begin{equation*}
\cmass{p_1}=\Big(\frac r{2\pi}\Big)^2\cmass{\omega_\perp^2}=\frac{r^2}{2\pi^2}.
\end{equation*}

For $s=1$ the curvature $\Omega^\perp$ of the line bundle $E^\perp$ is a $1\times1$ antisymmetric matrix and vanishes, so $p_1(E)=-p_1(E^\perp)=0$.

A unit vector of the per-state metric $g=|X|^2/r$ has Frobenius length $\sqrt r$, so a four-form has $r^2$ times its Frobenius comass (Lemma~\ref{lem:onepoint}), which gives $\cmass{p_1}=r^2\mu/2\pi^2$.

\subsection{\texorpdfstring{The second Chern form}{The second Chern form}}
\label{sm:ch2}
The $r$ complex occupied bands can be read as $2r$ real bands. This embeds the complex Grassmannian in a real one without changing the metric, and the first Pontryagin form of the real bands is twice the second Chern form of the complex ones. The bound then follows from the comass of $p_1$ (Theorem~\ref{thm:gmm}), and a Dirac plane attains it.
\begin{theorem}[Second Chern form]\label{prop:ch2rank}
(a) For $r$ occupied and $s$ empty complex bands with $r,s\ge2$,
\begin{equation}
\begin{gathered}
|\ch_2|\le\frac{3r^2}{2\pi^2}\,\sdg=\frac3{2\pi^2}\sqrt{\det g^{\rm tr}},\\
\Vol_{g^{\rm tr}}\ge\frac{2\pi^2}3\,|C_2| ,
\end{gathered}
\label{sm-eq:ch2rank}
\end{equation}
and the constant is the comass. If $r=1$ or $s=1$ (with $rs\ge2$), $\ch_2=\pm\frac12\ch_1^{\,2}$ and the comass is $r^2/\pi^2$. (b) The same bound~\eqref{sm-eq:ch2rank}, with the same comass, holds in class AII for $r/2$ occupied Kramers pairs and at least one empty pair.
\end{theorem}
\begin{proof}
(a) \emph{Setup.} Regard the occupied bundle $E$ as a real bundle $E_\bR$ of rank $2r$ in $\bR^{2r+2s}$. A tangent vector $A=A'+iA''\in\bC^{s\times r}$ of $\Gr_r(\bC^{r+s})$, with real matrices $A'$ and $A''$, becomes the real matrix
\begin{equation*}
X=\begin{pmatrix}A'&-A''\\A''&A'\end{pmatrix}\in\bR^{2s\times2r},\qquad \frac{|X|^2}{2r}=\frac{\Tr A^\dagger A}{r}.
\end{equation*}
The two sides of the second equation are the per-state metrics of $\tGr_{2r}(\bR^{2r+2s})$ and of $\Gr_r(\bC^{r+s})$ (Sec.~\ref{sm:realgr}), so the complex Grassmannian is a submanifold of the real one with the induced metric. The curvature of $E_\bR$ is the real form of the anti-Hermitian curvature $-iF$ of $E$, and
\begin{equation*}
p_1(E_\bR)=\ch_2(E\oplus\bar E)=2\,\ch_2(E)
\end{equation*}
as forms. The first equality holds because the complexification $E_\bR\otimes\bC=E\oplus\bar E$ has $c_1=0$, so that $p_1(E_\bR)=-c_2(E\oplus\bar E)=\ch_2(E\oplus\bar E)$; the second because $\ch_2(\bar E)=\ch_2(E)$.

\emph{Upper bound.} The comass does not increase under restriction to a submanifold (Lemma~\ref{lem:restrict}). Since $2r,2s\ge4$, Eq.~\eqref{eq:mrs} gives $\mu(2r,2s)=\frac32$, and
\begin{equation*}
\cmass{\ch_2}\le\frac12\cmass{p_1}=\frac12\cdot\frac{(2r)^2}{2\pi^2}\cdot\frac32=\frac{3r^2}{2\pi^2}.
\end{equation*}
\emph{Attained on} the plane spanned by the four tangent vectors
\begin{equation*}
A_\mu=\tau_\mu\oplus0,\qquad(\tau_0,\tau_1,\tau_2,\tau_3)=(\mathbf 1,i\sigma_x,i\sigma_y,i\sigma_z),
\end{equation*}
on which two occupied bands move into two empty bands as in the four-band Dirac model of Eq.~(\ref{eq:hd}) and the other $r-2$ occupied bands do not move. For the two moving bands alone, Eq.~(\ref{eq:cd}) gives $|\ch_2|=\kappa_4\sqrt{\det g_2}$ with their per-state metric $g_2$. The trace metric of the two bands is that of all $r$ bands, $2g_2=rg$, so
\begin{equation*}
\begin{aligned}
|\ch_2|&=\kappa_4\sqrt{\det g_2}=\kappa_4\Big(\frac r2\Big)^2\sdg\\
&=\frac6{\pi^2}\cdot\frac{r^2}4\,\sdg=\frac{3r^2}{2\pi^2}\,\sdg .
\end{aligned}
\end{equation*}
For $r=1$ or $s=1$ we use that a line bundle has $\ch_2=\frac12\ch_1^{\,2}$. For $r=1$ this is the statement. For $s=1$ it applies to $E^\perp$, and $\ch_k(E)=-\ch_k(E^\perp)$ (Sec.~\ref{sm:bundles}) gives $\ch_2(E)=-\frac12\ch_1(E)^2$. With $\ch_1=(r/\pi)\,\omega$ and $\cmass{\omega^2}=2$ (Wirtinger's inequality, Sec.~\ref{sm:literature}),
\begin{equation*}
\cmass{\ch_2}=\frac12\Big(\frac r\pi\Big)^2\cmass{\omega^2}=\frac{r^2}{\pi^2}.
\end{equation*}
(b) The quaternionic Grassmannian is the set of points of $\Gr_r(\bC^{r+s})$ fixed by the antiunitary symmetry, with the restricted metric, so the bound of (a) holds on it (Lemma~\ref{lem:restrict}). It is attained if the plane $A_\mu=\tau_\mu\oplus0$, taken from one occupied Kramers pair to one empty pair, is tangent to the quaternionic Grassmannian, i.e.\ if each $A_\mu$ commutes with the symmetry. In a basis in which the symmetry is $i\sigma_yK$ on each pair, this condition is
\begin{equation*}
\sigma_y\,\bar A_\mu\,\sigma_y=A_\mu ,
\end{equation*}
which holds for every real combination of $\mathbf 1,i\sigma_x,i\sigma_y,i\sigma_z$.
\end{proof}
For one Kramers pair this is Eq.~(\ref{eq:kramers}). In the trace metric the constant $3/2\pi^2$ does not depend on the numbers of bands; it is the Dirac value of Refs.~\cite{MeraZhangGoldman2022,Lim2026QK,ZhaoWu2026,HwangYuCho2026}, which therefore bounds the second Chern density of every complex band system with at least two occupied and two empty bands.

\section{\texorpdfstring{Unstable forms}{Unstable forms}}
\label{sm:unstable}
This section gives the comass values of the Euler forms $e$ and $\bar e$ of real bands, which follow from Ref.~\cite{GluckMorganZiller1989}, and proves those of the Lagrangian Euler form $e_L$ for $N=2$ and $N=4$.

\subsection{Euler forms of real bands}
\label{sm:euler}
The proof uses the planes on which $e$ attains its comass, which are known. Let $E_0\subset\bR^{2m+s}$ be an occupied $2m$-plane and $u$ a unit vector orthogonal to $E_0$, one real empty state. The oriented $2m$-planes contained in the $(2m+1)$-dimensional space $E_0\oplus\bR u$ form a sphere
\begin{equation*}
S^{2m}=\tGr_{2m}(E_0\oplus\bR u)\subset\tGr_{2m}(\bR^{2m+s}),
\end{equation*}
since each such plane is fixed by its unit normal in $E_0\oplus\bR u$. At $E_0$ the tangent vectors of this sphere are the matrices $X=uw^T$, $w\in\bR^{2m}$, with $u$ read as a vector of $E_0^\perp=\bR^s$ (Sec.~\ref{sm:realgr}); they move the occupied states only into $u$. Gluck, Morgan and Ziller proved that the Euler form $e=\Pf(\Omega^E/2\pi)$, with $\Omega^E$ of Eq.~\eqref{eq:Omega}, attains its comass on the tangent planes of these spheres and, for $m\ge2$, only there~\cite[Proposition~2.1 and the remark after it]{GluckMorganZiller1989}: for linearly independent $X_1,\dots,X_{2m}$ and $m\ge2$,
\begin{equation}
\begin{gathered}
|e(X_1,\dots,X_{2m})|=\cmass e\,|X_1\wedge\dots\wedge X_{2m}|\\
\iff\quad\mathrm{span}\{X_i\}=\{uw^T:w\in\bR^{2m}\}
\end{gathered}
\label{eq:gmzplanes}
\end{equation}
for a unit vector $u\in\bR^s$. For $m=1$, $e$ is a multiple of the K\"ahler form of the quadric $\tGr_2(\bR^{2+s})$ and attains its comass on its complex lines, which include the tangent planes of the spheres. Gluck, Morgan and Ziller do not give the value of $\cmass e$; Theorem~\ref{thm:euler} computes it from these planes.

\begin{theorem}[Euler forms; Ref.~\cite{GluckMorganZiller1989}]\label{thm:euler}
Let $m,s\ge1$ and $e=\Pf(\Omega^E/2\pi)$ on $\tGr_{2m}(\bR^{2m+s})$. Its comass in the Frobenius and in the per-state metric is
\begin{equation}
\begin{gathered}
    \cmass{\Pf\Omega^E}_{\rm F}=(2m-1)!!,
\\
    \cmass e=(2m-1)!!\,\Big(\frac m\pi\Big)^m ,
\label{eq:eulercomass}
\end{gathered}
\end{equation}
i.e.\ $1/\pi$, $12/\pi^2$, $405/\pi^3$, $26880/\pi^4$ for $2m=2,4,6,8$. For $m\ge2$ a $2m$-plane attains it if and only if it is $\{uw^T:w\in\bR^{2m}\}$ for a unit vector $u\in\bR^s$, i.e.\ the tangent plane of a sphere $\tGr_{2m}(\bR^{2m}\oplus\bR u)=S^{2m}$. For $m=1$ the planes that attain it are the complex lines of the quadric $\tGr_2(\bR^{2+s})$.
\end{theorem}
\begin{proof}
By Eq.~\eqref{eq:gmzplanes} for $m\ge2$, and by the statement for $m=1$ above, the tangent planes of $S^{2m}$ attain the comass of $e$; for $m\ge2$ they are the only such planes, and for $m=1$ the planes are the complex lines. The comass is therefore the value of $|e|$ on a unit tangent plane of $S^{2m}$.

On $S^{2m}$ the form $e$ is invariant under $\SO(2m+1)$, hence a constant multiple of the volume form (Lemma~\ref{lem:topdeg}), and $\int_{S^{2m}}e=2$ (Sec.~\ref{sm:unstablegen}). In the Frobenius metric $S^{2m}$ is the unit sphere: for $s=1$ a tangent vector $X=w^T$ moves the empty state, a unit vector, by $|w|=|X|$. Since $e=\Pf\Omega^E/(2\pi)^m$,
\begin{equation*}
\begin{gathered}
\cmass{\Pf\Omega^E}_{\rm F}=(2\pi)^m\,\frac{2}{\Vol(S^{2m})}=(2m-1)!!,\\
\Vol(S^{2m})=\frac{2^{m+1}\pi^m}{(2m-1)!!}.
\end{gathered}
\end{equation*}
The per-state metric is $g=|X|^2/2m$ (Sec.~\ref{sm:realgr}), so a $g$-unit vector has $|X|=\sqrt{2m}$, and on a $g$-orthonormal frame a $2m$-form takes $(2m)^m$ times its value on a Frobenius-orthonormal one:
\begin{equation*}
\cmass e=\frac{(2m)^m}{(2\pi)^m}\,(2m-1)!!=(2m-1)!!\,\Big(\frac m\pi\Big)^m .
\end{equation*}
\end{proof}

For $r=4$ this is the entry $12/\pi^2$ of Table~\ref{tab:constants}, for every number $s$ of empty bands. A tangent vector $X$ is the operator $(1-P)\,\partial_\mu P$ restricted to the occupied states (Sec.~\ref{sm:realgr}), so on a plane $\{uw^T\}$ every momentum derivative maps the occupied states into the single empty state $u$; this is Eq.~\eqref{eq:eulersat} of the main text.

For empty bands, the map $E\mapsto E^\perp$, $X\mapsto X^T$, is an isometry of the Frobenius metrics from $\tGr_r(\bR^{r+s})$ to $\tGr_s(\bR^{r+s})$ that takes $\bar e$ to the Euler form of the tautological bundle. In the metric per empty state, $|X|^2/s$, the comass of $\bar e$ for $s=2n$ empty bands is therefore $(2n-1)!!\,(n/\pi)^n$. The metric per occupied state, $|X|^2/r$, is $s/r$ times that metric, so the comass of a $2n$-form is multiplied by $(r/s)^n$ (Lemma~\ref{lem:onepoint}):
\begin{equation*}
\cmass{\bar e}=(2n-1)!!\,\Big(\frac n\pi\Big)^n\Big(\frac r{2n}\Big)^n=(2n-1)!!\,\Big(\frac r{2\pi}\Big)^n ,
\end{equation*}
i.e.\ $r/2\pi$ for $s=2$ and $3r^2/4\pi^2$ for $s=4$.

\subsection{The Lagrangian Euler form for \texorpdfstring{$N=2$}{N=2}}
\label{app:proof_ci}
\begin{proposition}[$e_L$, $N=2$]\label{prop:ci2}
Let $h=e^{i\alpha}W$ with $W=m_0+i(m_1\sigma_x+m_2\sigma_z)$ and $m=(m_0,m_1,m_2)\in S^2$. Then
\begin{gather*}
e_L=-\frac1{4\pi}\,m\cdot(\partial_xm\times\partial_ym)\,\dd k_x\wedge\dd k_y,\\
g=\tfrac14\big(\dd\alpha^2+\dd m\cdot\dd m\big),
\end{gather*}
and $\cmass{e_L}=1/\pi$, attained exactly on the planes on which $\dd\alpha=0$. For a band, $4\det g-(\Pf R_{xy})^2=\frac14\big|\partial_x\alpha\,\partial_ym-\partial_y\alpha\,\partial_xm\big|^2$.
\end{proposition}
The idea is that $h$ consists of a phase $e^{i\alpha}$ and a point $m$ of a two-sphere. The Euler form is the area form of this sphere and does not involve $\alpha$, while the metric is the sum of the metrics of the circle and of the sphere. A change of $\alpha$ therefore adds to the metric and not to $e_L$.

Every symmetric unitary $2\times2$ matrix has this form: $e^{2i\alpha}=\det h$, and an element of $\SU(2)$ is symmetric exactly when it has no component along $i\sigma_y$. The pairs $(\alpha,m)$ and $(\alpha+\pi,-m)$ give the same $h$.

\emph{Setup.} We need a unitary $V$ with $VV^T=h$ and the real symmetric part $X$ of $V^{-1}\dd V$ (Sec.~\ref{sm:realgr}). Take the symmetric square root
\begin{equation*}
V=e^{i\alpha/2}\,q,\qquad q=W^{1/2}=w_0+i(w_1\sigma_x+w_2\sigma_z),
\end{equation*}
which satisfies $VV^T=V^2=h$, with $m_0=2w_0^2-1$ and $m_j=2w_0w_j$. Since $q$ is a unit quaternion, $q^{-1}=\bar q=w_0-i(w_1\sigma_x+w_2\sigma_z)$ and, using $\sigma_x\sigma_z=-i\sigma_y$ and $w_0\dd w_0+w_1\dd w_1+w_2\dd w_2=0$,
\begin{equation*}
\begin{gathered}
q^{-1}\dd q=i(b_1\sigma_x+b_2\sigma_z)-i\,(w_1\dd w_2-w_2\dd w_1)\,\sigma_y ,\\
b_j=w_0\dd w_j-w_j\dd w_0 .
\end{gathered}
\end{equation*}
The term along $i\sigma_y$ is real antisymmetric. With $V^{-1}\dd V=\frac i2\dd\alpha+q^{-1}\dd q$, the real symmetric part of $V^{-1}\dd V$ and the curvature are therefore
\begin{equation*}
\begin{gathered}
X=\frac12\dd\alpha+b_1\sigma_x+b_2\sigma_z,\\
R=X\wedge X=b_1\wedge b_2\,[\sigma_x,\sigma_z]=-2\,b_1\wedge b_2\;i\sigma_y,
\end{gathered}
\end{equation*}
so $\Pf R=-2\,b_1\wedge b_2$, in which $\dd\alpha$ does not appear.

In polar coordinates $m=(\cos\beta,\sin\beta\,\hat u)$, $w=(\cos\frac\beta2,\sin\frac\beta2\,\hat u)$ with $\hat u=(\cos\phi,\sin\phi)$, the one-forms $b=(b_1,b_2)$ are
\begin{equation*}
b=\frac12\dd\beta\,\hat u+\frac12\sin\beta\,\dd\hat u,
\end{equation*}
hence, with $\dd\hat u=(-\sin\phi,\cos\phi)\,\dd\phi$,
\begin{equation*}
\begin{gathered}
b_1\wedge b_2=\frac14\sin\beta\,\dd\beta\wedge\dd\phi,\\
b\cdot b=\frac14\big(\dd\beta^2+\sin^2\beta\,\dd\phi^2\big)=\frac14\dd m\cdot\dd m .
\end{gathered}
\end{equation*}
The first is $\frac14$ of the area form of the unit sphere of $m$. This gives
\begin{equation*}
\begin{gathered}e_L=\frac1{2\pi}\Pf R=-\frac1{4\pi}m\cdot(\partial_xm\times\partial_ym)\,\dd k_x\wedge\dd k_y,\\ g=\frac12\Tr(XX)=\frac14(\dd\alpha^2+\dd m\cdot\dd m).\end{gathered}
\end{equation*}

\emph{Upper bound.} In this metric the direction of $\alpha$ is orthogonal to those of $m$, and $e_L$ vanishes when one of its arguments is along $\alpha$. By Lemma~\ref{lem:project} the comass of $e_L$ is therefore its comass on the sphere of $m$. This sphere has radius $\frac12$, and on it $e_L$ is a form of top degree,
\begin{equation*}
\begin{aligned}
e_L&=-\frac1{4\pi}\,(\text{area form of the unit sphere})\\
&=-\frac1\pi\,(\text{area form of the sphere of radius }\tfrac12),
\end{aligned}
\end{equation*}
so $\cmass{e_L}=1/\pi$ (Lemma~\ref{lem:topdeg}), attained exactly on the planes tangent to the sphere, i.e.\ on which $\dd\alpha=0$.

For the identity of the proposition, put $M_{\mu\nu}=\partial_\mu m\cdot\partial_\nu m$ and $u=\partial\alpha$, so that $4g=M+uu^T$; the matrix determinant lemma gives
\begin{equation*}
\begin{split}
16\det g&=\det M+u^T\mathrm{adj}(M)\,u\\
&=\big(m\cdot\partial_xm\times\partial_ym\big)^2+\big|\partial_x\alpha\,\partial_ym-\partial_y\alpha\,\partial_xm\big|^2,
\end{split}
\end{equation*}
and with $(\Pf R_{xy})^2=\frac14(m\cdot\partial_xm\times\partial_ym)^2$ this is the identity of the proposition.

\subsection{The Lagrangian Euler form of four bands}
\label{sm:ci4}
On $\U(4)/\SO(4)$ the tangent space is $\Sym(4)\ni X$ with $g=\frac14\tr X^2$ and $R(X,Y)=[X,Y]$ [Eq.~(\ref{eq:ciX})], so $e_L=\Pf(R/2\pi)$; write $\varphi_L(X_1,\dots,X_4)=\Pf R(X_1,\dots,X_4)$, so that $e_L=\varphi_L/4\pi^2$. The comass of $\varphi_L$ is found in three steps.
\begin{enumerate}
\item[(i)] Multiples of $\mathbf 1$ commute with every matrix, so $\varphi_L$ does not depend on the traces of the $X_i$. Its comass is its comass on the traceless symmetric matrices $\Sym_0(4)$, a space of dimension nine.
\item[(ii)] $\Sym_0(4)$ is isometric to the space $M_3(\bR)$ of real $3\times3$ matrices, the tangent space of $\tGr_3(\bR^6)$, by a map $\iota$ that turns $\varphi_L$ into the form $\Psi=2\pi^2p_1$ of Eq.~\eqref{eq:Psi} (Lemma~\ref{lem:iota}). This is the isomorphism $\SU(4)/\SO(4)\cong\SO(6)/\SO(3)\times\SO(3)=\tGr_3(\bR^6)$ on tangent spaces.
\item[(iii)] The comass of $\Psi$ is $\sqrt{3/2}$ (Theorem~\ref{thm:gmm} with $r=s=3$).
\end{enumerate}

On $M_3(\bR)$, the tangent space of $\tGr_3(\bR^6)$, let
\begin{equation}
\begin{gathered}
\Psi(Y_1,\dots,Y_4)=\omega_{12}\cdot\omega_{34}-\omega_{13}\cdot\omega_{24}+\omega_{14}\cdot\omega_{23},\\
\omega_{ij}=\vecop\Omega^E(Y_i,Y_j),
\end{gathered}
\label{eq:Psi}
\end{equation}
and $\Psi_\perp$ the same with $\Omega^\perp$. $\Psi$ is invariant under $Y\mapsto AYB^T$, $A,B\in\SO(3)$, and $\Psi=2\pi^2p_1(E)$, with $p_1(E)=-\frac1{8\pi^2}\tr(\Omega^E\wedge\Omega^E)$ the first Pontryagin form of the occupied bundle: since $\vecop A\cdot\vecop B=-\frac12\tr AB$, $\Psi=-\frac14\tr(\Omega^E\wedge\Omega^E)$, as for $\Phi$ in Sec.~\ref{sm:literature}.

\begin{lemma}\label{lem:psiperp}
$\Psi_\perp=-\Psi$.
\end{lemma}
\begin{proof}
$\Psi_\perp=2\pi^2p_1(E^\perp)$ in the same way, and $p_1(E^\perp)=-p_1(E)$ (Sec.~\ref{sm:literature}, after Theorem~\ref{thm:gmm}).
\end{proof}
On the orthonormal frame
\begin{equation}
P_0=\big(\tfrac1{\sqrt3}\mathbf 1,\ \tfrac1{\sqrt2}L_1,\ \tfrac1{\sqrt2}L_2,\ \tfrac1{\sqrt2}L_3\big),\qquad (L_k)_{ij}=-\varepsilon_{ijk},
\label{eq:P0}
\end{equation}
the value of $\Psi$ is $-\sqrt6/2$. With index $0$ for $\frac1{\sqrt3}\mathbf 1$ and $k,l=1,2,3$ for $\frac1{\sqrt2}L_k$, Eq.~\eqref{eq:Omega} gives $\Omega^E(\frac1{\sqrt3}\mathbf 1,\frac1{\sqrt2}L_k)=\frac1{\sqrt6}(L_k-L_k^T)=\frac2{\sqrt6}L_k$ and $\Omega^E(\frac1{\sqrt2}L_k,\frac1{\sqrt2}L_l)=-\frac12[L_k,L_l]=-\frac12\varepsilon_{klm}L_m$. Since $\vecop L_k=-e_k$, with $e_k$ the unit vectors of $\bR^3$,
\begin{equation*}
\begin{gathered}
\omega_{0k}=-\frac2{\sqrt6}\,e_k,\qquad\omega_{kl}=\frac12\,\varepsilon_{klm}\,e_m,\\
\Psi(P_0)=\omega_{01}\cdot\omega_{23}-\omega_{02}\cdot\omega_{13}+\omega_{03}\cdot\omega_{12}\\
=3\cdot\Big(-\frac1{\sqrt6}\Big)=-\frac{\sqrt6}2 .
\end{gathered}
\end{equation*}
By Theorem~\ref{thm:gmm} with $r=s=3$ the comass of $\Psi$ in the Frobenius metric of $M_3(\bR)$ is $\sqrt{3/2}=\sqrt6/2$, so the frame $P_0$, which spans $\bR\mathbf 1\oplus\so(3)$, attains it.

A traceless symmetric $4\times4$ matrix acts on the six-dimensional space of two-forms of $\bR^4$, and this action exchanges the self-dual and the anti-self-dual two-forms. Its off-diagonal block is a $3\times3$ matrix, which defines $\iota$.

\begin{lemma}\label{lem:iota}
For $X\in\Sym_0(4)$, the traceless symmetric matrices, let $D_X(u\wedge v)=Xu\wedge v+u\wedge Xv$ be its action on $\Lambda^2\bR^4=\Lambda_+\oplus\Lambda_-$, the sum of the $\pm1$ eigenspaces of the Hodge star.
\begin{enumerate}
\item[(a)] $D_X$ anticommutes with the Hodge star, so
\begin{equation*}
D_X=\begin{pmatrix}0&\iota(X)^T\\ \iota(X)&0\end{pmatrix}
\end{equation*}
with $\iota(X)\in\mathrm{Hom}(\Lambda_+,\Lambda_-)\cong M_3(\bR)$ in orthonormal bases.
\item[(b)] $\iota:\Sym_0(4)\to M_3(\bR)$ is an $\SO(4)$-equivariant linear isometry of the Frobenius products.
\item[(c)] $\varphi_L(X_1,\dots,X_4)=\Psi(\iota X_1,\dots,\iota X_4)$, and $\varphi_L$ does not change when multiples of $\mathbf 1$ are added to the $X_i$.
\end{enumerate}
\end{lemma}
\begin{proof}
(a) $D_X$ is a derivation, so
\begin{equation*}
D_X\alpha\wedge\beta+\alpha\wedge D_X\beta=\tr X\,\alpha\wedge\beta=0
\end{equation*}
for two-forms $\alpha,\beta$. With $\alpha\wedge{\star}\beta=\langle\alpha,\beta\rangle\vol$ and $D_X$ symmetric,
\begin{equation*}
\alpha\wedge D_X{\star}\beta=-\langle D_X\alpha,\beta\rangle\vol=-\alpha\wedge{\star}D_X\beta.
\end{equation*}

(b) $\Sym_0(4)\cong\Lambda_+\otimes\Lambda_-$ is irreducible under $\SO(4)$, so the equivariant map $\iota$ is a multiple of an isometry. For $X=\frac1{\sqrt2}\mathrm{diag}(1,-1,0,0)$, in the bases $\frac1{\sqrt2}(e_{12}\pm e_{34})$, $\frac1{\sqrt2}(e_{13}\pm e_{42})$, $\frac1{\sqrt2}(e_{14}\pm e_{23})$ of $\Lambda_\pm$ ($e_{ij}=e_i\wedge e_j$), $D_X$ annihilates $e_{12}$ and $e_{34}$ and multiplies $e_{13},e_{14}$ by $\frac1{\sqrt2}$ and $e_{42},e_{23}$ by $-\frac1{\sqrt2}$, so $\iota(X)=\frac1{\sqrt2}\mathrm{diag}(0,1,1)$, which has unit norm.
(c) $X\mapsto D_X$ is a Lie algebra homomorphism, so
\begin{equation*}
D_{[X,Y]}=[D_X,D_Y]=\mathrm{diag}\big(\Omega^E(\iota X,\iota Y),\Omega^\perp(\iota X,\iota Y)\big).
\end{equation*}
For $A\in\so(4)$ with rotation vectors $a_\pm=\vecop(D_A|_{\Lambda_\pm})$, $\Pf A=\frac14(|a_+|^2-|a_-|^2)$: as $\Lambda_+$ and $\Lambda_-$ are inequivalent irreducible $\SO(4)$-modules, every invariant quadratic form on $\so(4)\cong\Lambda_+\oplus\Lambda_-$ is $\alpha|a_+|^2+\beta|a_-|^2$, and $A=e_1\wedge e_2$ ($|a_\pm|=1$, $\Pf A=0$) and $A=e_1\wedge e_2+e_3\wedge e_4$ ($|a_+|=2$, $a_-=0$, $\Pf A=1$) fix $\alpha=-\beta=\frac14$. Polarizing, and using
\begin{equation*}
\begin{split}\Pf R(X_1,\dots,X_4)=2\big[&\Pfpol(R_{12},R_{34})-\Pfpol(R_{13},R_{24})\\&+\Pfpol(R_{14},R_{23})\big]\end{split}
\end{equation*}
with $R_{ij}=R(X_i,X_j)$, gives
\begin{equation*}
\varphi_L=\frac12(\Psi\circ\iota-\Psi_\perp\circ\iota)=\Psi\circ\iota
\end{equation*}
by Lemma~\ref{lem:psiperp}. Finally $[\mathbf 1,X]=0$.
\end{proof}

\begin{theorem}[Lagrangian Euler form, $N=4$]\label{thm:ci4}
The comass of $e_L$ is $\sqrt{3/2}/(4\pi^2)$ in the Frobenius metric and
\begin{equation}
\cmass{e_L}=\frac{2\sqrt6}{\pi^2}
\end{equation}
in the per-state metric $g=\frac14\tr X^2$, a factor $1/\sqrt6$ below the comass of $e$ on $\tGr_4(\bR^8)$. It is attained on the traceless part of $\{ue^T+eu^T:u\in\bR^4\}$ for a unit vector $e\in\bR^4$, and only on planes in $\Sym_0(4)$, i.e.\ only where $\dd\arg\det h=0$.
\end{theorem}
\begin{proof}
By Lemma~\ref{lem:iota}(c) the trace direction lies in the kernel of $\varphi_L$, so by Lemma~\ref{lem:project} the comass is that of the restriction to $\Sym_0(4)$, and only planes in $\Sym_0(4)$ attain it. These are the planes on which $\dd\arg\det h=0$: since $V^{-1}\dd V=B+i X$ with $B$ antisymmetric, $\dd\log\det V=i\tr X$ and $\dd\arg\det h=2\tr X$.

By Lemma~\ref{lem:iota}(b,c) and Theorem~\ref{thm:gmm} the comass of $\varphi_L$ on $\Sym_0(4)$ is $\sqrt{3/2}$, and the Frobenius comass of $e_L=\varphi_L/4\pi^2$ is $\sqrt{3/2}/4\pi^2$.

The map $\iota$ maps the stated plane onto the frame $P_0$ of Eq.~\eqref{eq:P0}, where $|\Psi|=\sqrt6/2=\sqrt{3/2}$: under the stabilizer $\SO(3)$ of $e$, $\Lambda_\pm$ are both the vector representation, $M_3(\bR)=\bR\mathbf 1\oplus\so(3)\oplus\Sym_0(3)$, and the plane, of type $\mathbf1\oplus\mathbf3$, is mapped equivariantly onto $\bR\mathbf 1\oplus\so(3)$ (onto $\bR C\oplus C\,\so(3)$ with $C\in\Or(3)$ for other orthonormal bases of $\Lambda_\pm$, which does not change $|\Psi|$).

Unit vectors of $g$ have $|X|=2$, so a four-form has $2^4$ times its Frobenius comass, and
\begin{equation*}
\cmass{e_L}=\frac{2^4\sqrt{3/2}}{(2\pi)^2}=\frac{2\sqrt6}{\pi^2},\qquad\frac{2\sqrt6/\pi^2}{12/\pi^2}=\frac1{\sqrt6}.
\end{equation*}
\end{proof}

In terms of bundles, the isomorphism of step (ii) sends the bundle $\Lambda_+L$ of self-dual two-forms of the Lagrangian bundle $L$ to the occupied bundle of $\tGr_3(\bR^6)$. Hence
\begin{equation*}
e_L=\frac1{4\pi^2}\Psi\circ\iota=\frac12p_1(\Lambda_+L),
\end{equation*}
consistent with $p_1(\Lambda_+L)=p_1(L)+2e(L)$ and $p_1(L)=0$. This is why the comass of $e_L$ is that of the Pontryagin form of a Grassmannian and not that of an Euler form.

\section{\texorpdfstring{Joint bounds in four dimensions}{Joint bounds in four dimensions}}
\label{sm:d4}
This section gives the joint range of two four-forms, for four real occupied bands and for two occupied complex bands, which bounds the corresponding pairs of invariants (Sec.~\ref{sec:products}).

\subsection{\texorpdfstring{Two Kraines forms of four real bands}{Two Kraines forms of four real bands}}
\label{sm:kraines4}
Let $r=4$ and identify the occupied space with $\bR^4=\bH$. Let $L_a$ and $R_a$, $a=1,2,3$, be the left and right multiplications by $i,j,k$. They are antisymmetric $4\times4$ matrices that span $\so(4)$, with $L_a^2=R_a^2=-1$, $[L_a,R_b]=0$, $\tr L_a^TL_b=\tr R_a^TR_b=4\delta_{ab}$ and $\tr L_a^TR_b=0$. On the tangent space $\bR^{s\times4}$ of $\tGr_4(\bR^{4+s})$, with $g=|X|^2/4$, the maps $X\mapsto XL_a$ are three anticommuting orthogonal complex structures, and so are $X\mapsto XR_a$. Let $\omega_a^L(X,Y)=g(XL_a,Y)$ and $\omega_a^R(X,Y)=g(XR_a,Y)$ be their K\"ahler forms, and
\begin{equation}
K_L=\frac16\sum_a\omega_a^L\wedge\omega_a^L,\qquad K_R=\frac16\sum_a\omega_a^R\wedge\omega_a^R
\end{equation}
the two Kraines forms.
\begin{lemma}\label{lem:kraines4}
For every $s\ge1$, (i) $K_L$ and $K_R$ have comass one, and a plane is calibrated by $\pm K_L$ ($\pm K_R$) exactly if it is invariant under $X\mapsto XL_a$ ($X\mapsto XR_a$); (ii)
\begin{equation}
e=\frac6{\pi^2}\,(K_L-K_R),\qquad p_1=\frac{12}{\pi^2}\,(K_L+K_R).
\label{eq:ep1}
\end{equation}
\end{lemma}
\begin{proof}
(i) The maps $X\mapsto XL_a$ are $g$-orthogonal complex structures that anticommute, and the composition of the first two is $\pm$ the third, since $L_1L_2=L_3$; the same holds for $X\mapsto XR_a$. Each triple therefore makes $(\bR^{s\times4},g)$ a quaternionic Hermitian space $\bH^s$, whose Kraines form is $K_L$ (respectively $K_R$), and (i) is Kraines's inequality of Sec.~\ref{sm:literature}~\cite[Theorem~8]{Tasaki1985}: the planes on which $\pm K_L$ attains one are those invariant under the three structures. (ii) is Eqs.~(D17)--(D24) of Ref.~\cite{Palumbo2026calibrated}, an identity at one point that holds for every $s$. There $\pm\hat e+\frac12\hat p_1$, with $\hat e=\frac{4\pi^2}3e$ and $\hat p_1=\frac{4\pi^2}3p_1$, are the Kraines forms $\frac16\sum_a\omega_a^\pm\wedge\omega_a^\pm$ built from the self-dual combinations $\omega^+_a=\Omega^E_{12}+\Omega^E_{34},\ \Omega^E_{13}-\Omega^E_{24},\ \Omega^E_{14}+\Omega^E_{23}$ and the anti-self-dual ones $\omega^-_a$. In the basis $1,i,j,k$ of $\bH$ the matrix $L_a$ is minus the self-dual matrix of $\omega_a^+$, and $\tr(L_a^T\Omega^E(X,Y))=2\tr((XL_a)^TY)=8\,\omega_a^L(X,Y)$, so $\omega_a^+=-4\,\omega_a^L$; likewise $\omega_a^-=-4\,\omega_a^R$. Hence $\pm\hat e+\frac12\hat p_1$ are $16K_L$ and $16K_R$, and
\begin{equation*}
e=\frac3{8\pi^2}\cdot16\,(K_L-K_R),\qquad p_1=\frac3{4\pi^2}\cdot16\,(K_L+K_R),
\end{equation*}
which is Eq.~\eqref{eq:ep1}.
\end{proof}

\subsection{\texorpdfstring{Joint range of $e$ and $p_1$ for four real occupied bands}{Joint range of e and p1 for four real occupied bands}}
\label{sm:jointreal}
\begin{theorem}[Four real occupied bands; $s\ge4$: Ref.~\cite{Palumbo2026calibrated}]\label{prop:hexagon_real}
Let $r=4$, $s\ge1$, and $c_s=\frac23\mu(4,s)$, i.e.\ $c_1=0$, $c_2=\frac23$, $c_3=\frac89$ and $c_s=1$ for $s\ge4$. On every tangent four-plane of unit volume
\begin{equation}
|K_L|\le1,\qquad|K_R|\le1,\qquad|K_L+K_R|\le c_s ,
\label{eq:hexreal}
\end{equation}
and the convex hull of the values $(K_L,K_R)$ is the polygon~\eqref{eq:hexreal}. Equivalently,
\begin{equation*}
|p_1\pm2e|\le\frac{24}{\pi^2}\sdg,\qquad|p_1|\le\frac{12c_s}{\pi^2}\sdg,
\end{equation*}
and a band with Euler number $\chi=\int e$ and Pontryagin number $P_1=\int p_1$ obeys
\begin{equation}
\Vol_g\ge\frac{\pi^2}{12}\max\Big\{\frac{|P_1|}{c_s},\ |\chi|+\frac{|P_1|}2\Big\}.
\label{eq:jointreal}
\end{equation}
(for $s=1$, $P_1=0$ and the first entry is absent).
\end{theorem}
\begin{proof}
For $s\ge4$ the theorem is Sec.~IV and Appendix~D of Ref.~\cite{Palumbo2026calibrated}, written in the per-state metric; we prove $s\le3$.

The inequalities are Lemma~\ref{lem:kraines4} and Eq.~\eqref{eq:mrs}: the first two are part (i), and by part (ii) the third is the comass of $p_1$, which is $16\mu(4,s)/2\pi^2=12c_s/\pi^2$ in the per-state metric (Lemma~\ref{lem:onepoint}).

The polygon has the vertices $\pm(1,-1)$, $\pm(1,c_s-1)$ and $\pm(c_s-1,1)$. We give planes on which $K_L=1$ and $K_R$ takes the values $-1$ and $c_s-1$. Let $u_1,\dots,u_{n}$ be unit quaternions, $n\le\min(s,4)$, and let $X(q)\in\bR^{s\times4}$, $q\in\bH$, be the matrix with the rows
\begin{equation*}
\frac2{\sqrt n}\,q\,u_k\quad(k=1,\dots,n),\qquad 0\quad(k>n),
\end{equation*}
so that $g(X(q),X(q))=|q|^2$; the matrices $X(q)$ span a four-plane. Since $X\mapsto XL_a$ multiplies each row from the left by $-e_a$, with $e_a=i,j,k$, this plane is invariant under $X\mapsto XL_a$, so $K_L=1$ for one orientation. Likewise $X\mapsto XR_a$ multiplies each row from the right by $-e_a$, so
\begin{equation*}
\begin{gathered}
\omega_a^R\big(X(q),X(q')\big)=-\frac1n\sum_k\langle q\,u_ke_a\bar u_k,\,q'\rangle=\real(m_a\,\bar qq'),\\
m_a=\frac1n\sum_ku_k\,e_a\,\bar u_k ,
\end{gathered}
\end{equation*}
with $m_a$ an imaginary quaternion; this two-form is $|m_a|$ times the K\"ahler form of a right multiplication, whose orientation is opposite. Hence
\begin{equation*}
K_R=-\frac13\sum_a|m_a|^2=-\frac13|\bar M|^2,
\end{equation*}
where $\bar M$ is the average of the rotations $x\mapsto u_kx\bar u_k$ of $\bR^3$. For $u=(1)$, $(1,i)$, $(1,i,j)$ and $(1,i,j,k)$, $\bar M=\mathbf 1$, $\mathrm{diag}(1,0,0)$, $\frac13\mathrm{diag}(1,1,-1)$ and $0$, so $(K_L,K_R)=(1,c_s-1)$ for $n=s=1,2,3$, and $(1,0)$ for $n=4$. The plane with one nonzero row gives $(1,-1)$ for every $s$. With the reversed orientation and with $L\leftrightarrow R$ (rows $u_kq$) these are all vertices.

Equation~\eqref{eq:jointreal} follows by integrating $|p_1\pm2e|$ and $|p_1|$.
\end{proof}
For $s=1$, Eq.~\eqref{eq:jointreal} is the Euler bound alone, and for $s=2,3$ the Pontryagin face is closer than for $s\ge4$. The plane with $u=(1)$ is the tangent plane of $S^4=\tGr_4(\bR^5)$, and the one with $u=(1,i,j,k)$ is the Dirac plane of the eight-band model~(\ref{eq:dirac8}): that model fills half of the Euler bound but saturates $|p_1|\le(12/\pi^2)\sdg$ and one of the two bounds $|p_1\pm2e|\le(24/\pi^2)\sdg$.

\subsection{\texorpdfstring{Joint range of $\ch_2$ and $\ch_1^{\,2}$ for two occupied complex bands}{Joint range of the second Chern form and the square of the first}}
\label{sm:jointcplx}
For $r=2$ let
\begin{equation}
\begin{gathered}
a=\frac{\pi^2}8\,\ch_1^{\,2},\qquad b=\frac{\pi^2}{24}\,\big(4\ch_2-\ch_1^{\,2}\big),\\
\pi^2\ch_2=2a+6b .
\end{gathered}
\end{equation}
\begin{theorem}[Two occupied complex bands]\label{prop:hexagon_cplx}
On every tangent four-plane of unit volume, for every $s\ge2$,
\begin{equation}
|a|\le1,\qquad|b|\le1,\qquad|a+3b|\le3 ,
\label{eq:hexcplx_s}
\end{equation}
i.e.\ $|\ch_1^{\,2}|\le8/\pi^2$, $|4\ch_2-\ch_1^{\,2}|\le24/\pi^2$ and $|\ch_2|\le6/\pi^2$. For $s=2$ (four bands), in addition
\begin{equation}
|2a+3b|\le3,\qquad\text{i.e.}\qquad|4\ch_2+\ch_1^{\,2}|\le\frac{24}{\pi^2},
\label{eq:hexcplx}
\end{equation}
the convex hull of the values $(a,b)$ is the hexagon with vertices $\pm(0,1)$, $\pm(1,\frac13)$, $\pm(1,-1)$, and
\begin{equation}
\Vol_g\ge\frac{\pi^2}{24}\max\Big\{3\,\Big|\!\int\!\ch_1^{\,2}\Big|,\ 4|C_2|+\Big|\!\int\!\ch_1^{\,2}\Big|\Big\}.
\label{eq:jointcplx}
\end{equation}
\end{theorem}
\begin{proof}
The first bound is Wirtinger's inequality with $\ch_1=(2/\pi)\,\omega$, and the third is Theorem~\ref{prop:ch2rank}. The second is Eq.~(63) of Ref.~\cite{ZhaoWu2026}, which holds for every $s$: their $c_2+\frac14c_1\wedge c_1$ is our $\ch_2-\frac14\ch_1^{\,2}$, since their $c_2$ is $\ch_2-\frac12\ch_1^{\,2}$, and their metric is the trace metric $g^{\rm tr}=2g$, so that their bound reads $|\ch_2-\frac14\ch_1^{\,2}|\le(6/\pi^2)\sdg$, i.e.\ $|b|\le1$.

For $s=2$ the map $P\mapsto1-P$ is an isometry that exchanges $E$ and $E^\perp$, and $\ch_k(E^\perp)=-\ch_k(E)$, so $4\ch_2+\ch_1^{\,2}$ of $E$ is minus $4\ch_2-\ch_1^{\,2}$ of $E^\perp$ and has the same comass.

The vertices are attained, up to orientation, on the Dirac plane $A_\mu=\tau_\mu$, where $(a,b)=(0,\pm1)$; on the planes $A=(\alpha,0)$, $\alpha\in\bC^2$, on which one occupied band moves, where $(a,b)=\pm(1,\frac13)$; and on the planes $A=w\phi^\dagger$, $\phi\in\bC^2$, on which the two bands map to one empty state $w$, where $(a,b)=\pm(1,-1)$.

Equation~\eqref{eq:jointcplx} follows by integration.
\end{proof}

\section{\texorpdfstring{Dimensional reduction}{Dimensional reduction}}
\label{sm:contracted}
This section proves Theorem~\ref{thm:descent} and Corollary~\ref{cor:clock}, and treats the contracted Euler forms of Sec.~\ref{sec:unstable_chains}: the entries of top degree, the two three-forms on $\SO(4)$, and the comass of $e_L^\flat$ on $\tGr_3(\bR^6)$. Their transgression formula (Proposition~\ref{prop:tau}) and their identification with the generators of the cohomology are in Sec.~\ref{sm:generators}.

\subsection{\texorpdfstring{Proof of Theorem~\ref{thm:descent} and Corollary~\ref{cor:clock}}{Proof of Theorem 1 and Corollary 1}}
\label{app:proof_descent}
Throughout, $\M$ is embedded in the real vector space of Hermitian matrices with the inner product~\eqref{eq:gM}, and $X$ denotes a tangent vector of $\M$, a Hermitian matrix $\delta Q$ of Sec.~\ref{app:conventions}, and $G$ acts by conjugation with unitary matrices that commute with the symmetry operators of the class.

The proof uses two facts about the equator $\Mp=\{Q\in\M:\ QJ=-JQ\}$ of Eq.~\eqref{eq:Mprime}: it is totally geodesic with the parallel normal field $J$, and the paths $\ell_Q$ from $J$ to $-J$ are carried into each other by symmetry-preserving basis-changes. Parts (a)--(c) then follow in a few lines each.

\emph{The equator.} Consider the reflection
\begin{equation*}
Q\mapsto-JQJ .
\end{equation*}
It preserves $\M$: it preserves $Q^2=1$, the rank (since $r=s$ when $\Mp$ is nonempty), and the symmetry constraints, which $J$ obeys itself. Its differential $X\mapsto-JXJ$ preserves Eq.~\eqref{eq:gM}, so the reflection is an isometry. Its fixed-point set is $\Mp$, which is therefore totally geodesic: a geodesic of $\M$ that starts tangent to $\Mp$ is fixed by the reflection and stays in $\Mp$. At $Q\in\Mp$, $T_Q\Mp$ is the $+1$ eigenspace of $X\mapsto-JXJ$ in $T_Q\M$, and $J$ lies in the $-1$ eigenspace, so it is normal. The Levi-Civita derivative of a tangent field of $\M$ is the projection of its ambient derivative; that of the constant field $J$ vanishes. Hence $J$ is parallel along $\Mp$ as a section of $T\M|_{\Mp}$.

\emph{Sliding along the paths.} For $Q\in\Mp$ the path of Eq.~(\ref{eq:extension}) is $\ell_Q(t)=\cos t\,J+\sin t\,Q$, from $J$ to $-J$ through $Q$. Let $\Lambda=JQ$. Since $J$ and $Q$ anticommute,
\begin{equation*}
\begin{gathered}
\Lambda^\dagger=QJ=-\Lambda,\qquad\Lambda^2=-J^2Q^2=-1,\\
\Lambda J=-J\Lambda,\qquad\Lambda Q=-Q\Lambda .
\end{gathered}
\end{equation*}
A tangent vector $X$ of $\Mp$ anticommutes with $Q$ and, being fixed by $X\mapsto-JXJ$, with $J$, so it commutes with $\Lambda$. The matrix $\Lambda$ also commutes with the symmetry operators of the class, because $J$ and $Q$ obey the same symmetry constraints. Hence
\begin{equation*}
E_s=e^{s\Lambda/2}=\cos\frac s2+\sin\frac s2\,\Lambda\in G,
\end{equation*}
and conjugation by $E_s$ rotates the plane spanned by $J$ and $Q$ by the angle $s$ and fixes the tangent vectors of $\Mp$:
\begin{equation*}
E_s\,\ell_Q(t)\,E_s^{-1}=\ell_Q(t-s),\qquad E_sXE_s^{-1}=X .
\end{equation*}

The map $(Q,t)\mapsto\ell_Q(t)$ sends $X\in T_Q\Mp$ to $X\sin t$ and $\partial_t$ to $\ell_Q'(t)$. The vector $\ell_Q'(t)$ has length $|J|=\frac12$. It is orthogonal to $X$ at $t=\frac\pi2$, where $\ell_Q'=-J$ is normal to $\Mp$, and by the sliding it is orthogonal to $X$ for all $t$. This gives the metric of Eq.~(\ref{eq:extdensity}). For a $G$-invariant $\varphi$ the sliding also gives
\begin{equation*}
\begin{split}\varphi_{\ell_Q(t)}(\ell_Q'(t),X_1\sin t,\dots)&=\sin^{p-1}t\,\varphi_Q(-J,X_1,\dots)\\&=\sin^{p-1}t\,\varphi^\flat(X_1,\dots)/a_p,\end{split}
\end{equation*}
the density of Eq.~(\ref{eq:extdensity}).

The metric that $\Mp$ inherits from $\M$ compares with the per-state metric of the next class as follows. On a Grassmannian row the per-state metric is $g(X,X)=\Tr X^2/8r$, and on a group row it is $g=\frac1{4N}\Tr(\dd h^\dagger\dd h)$ (Sec.~\ref{app:conventions}). If the parent space is the Grassmannian of $N$ planes in $\bC^{2N}$ and $J=\mathrm{diag}(\mathbf 1_N,-\mathbf 1_N)$, its equator consists of $Q=\big(\begin{smallmatrix}0&h\\h^\dagger&0\end{smallmatrix}\big)$ with $h\in\U(N)$, and $\Tr\,\delta Q^2=2\Tr(\delta h^\dagger\delta h)$ gives the per-state metric of $\U(N)$. If the parent space is $\U(N)$ and $J$ is the block $h=\mathbf 1$, its equator consists of $h=iW$ with $W^2=1$; with $W=1-2P$ and $r'=\Tr P$,
\begin{equation*}
\frac1{4N}\Tr\,\delta W^2=\frac{8r'}{4N}\,\frac{\Tr(P\,\delta P\,\delta P)}{r'}=\frac{2r'}N\,g_{r'},
\end{equation*}
with $g_{r'}$ the per-state metric of the Grassmannian of $r'$-planes, since $\delta W^2=4\,\delta P^2$ and $\Tr\delta P^2=2\Tr(P\,\delta P\,\delta P)$. The two metrics agree at half filling, $r'=N/2$. The steps DIII\,$\to$\,AII and CI\,$\to$\,AI are restrictions of AIII\,$\to$\,A and give the same factor.

For part (a), note that basis-changes $T\in G$ with $TJT^{-1}=J$ commute with the reflection, preserve $\Mp$, and map the vector $J$ at $Q$ to the vector $J$ at $T(Q)$; since $T^*\varphi=\varphi$, $T^*\varphi^\flat=\varphi^\flat$. A $G$-invariant tensor field on a symmetric space is parallel, because the Levi-Civita connection is the canonical connection~\cite{KobayashiNomizu1969}. As $\Mp$ is totally geodesic, its Levi-Civita connection is the restriction of that of $\M$, and
\begin{equation*}
\nabla_X(\iota_J\varphi)=\iota_{\nabla_XJ}\varphi+\iota_J\nabla_X\varphi=0
\end{equation*}
for $X$ tangent to $\Mp$. So $\varphi^\flat$ is parallel, hence closed. Closedness needs the invariance of $\varphi$: contractions of a closed form with a general unit vector field are not closed.

For part (b), integrating the density of the previous paragraph over $0\le t\le\pi$ gives $\varphi^\flat$, with the orientation $(\partial_t,X_1,\dots)$. The map $(Q,t)\mapsto\ell_Q(t)$ factors through the suspension of $\Mp$; it is Milnor's map~\cite{Milnor1963}, and integration along it is the cohomology suspension. Applied to a band $Q'$ of the class of $\Mp$, it gives $\int Q'^*\varphi^\flat=\int Q^*\varphi$ for the extension~(\ref{eq:extension}).

For part (c), let $\zeta$ be a unit simple $(p-1)$-vector tangent to $\Mp$. Then $J\perp\zeta$, so $(J/|J|)\wedge\zeta$ is a unit simple $p$-vector and
\begin{equation*}
|\varphi^\flat(\zeta)|=a_p|J|\,\big|\varphi\big((J/|J|)\wedge\zeta\big)\big|\le\frac12a_p\cmass\varphi.
\end{equation*}
The unit $(p-1)$-planes tangent to $\Mp$ form a compact set, so the maximum of the left side is attained, and equality holds if and only if $\varphi$ attains its comass on a plane $(J/|J|)\wedge\zeta$.

We now prove Corollary~\ref{cor:clock}, first on the complex rows. At a point $Q$ of the equator of $J=\mathrm{diag}(\mathbf 1_N,-\mathbf 1_N)$ the tangent vectors $X$ are
\begin{equation*}
Q=\begin{pmatrix}0&h\\h^\dagger&0\end{pmatrix},\qquad X=\begin{pmatrix}0&hY\\(hY)^\dagger&0\end{pmatrix},\qquad Y\in\mathfrak u(N),
\end{equation*}
and $\ch_k(J,\dots)$ is a single trace of words in $Y_1,\dots,Y_{2k-1}$, alternated over their order, i.e.\ an $N$-independent multiple of $\nu_{2k-1}$. Likewise, on the equator of $J=\mathbf 1$ in $\U(N)$, $h=iW$ with $W^2=1$, the contraction of $\nu_{2k-1}$ is a single trace in $W$ and $[Y_i,W]$, an $N$-independent multiple of $\ch_{k-1}$ of an eigenbundle of $W$. 

The multiples follow from part (b): a Dirac sphere $S^j$ through $\pm J$ is swept by the geodesics $\ell_Q$ from its equator with degree one, so $\int_{S^{j-1}}\varphi^\flat=\pm\int_{S^j}\varphi=\pm1$ for $\varphi$ normalized on Dirac spheres, and $\varphi^\flat$ is $\pm$ the normalized form of the next class. 

A real or quaternionic classifying space is a subspace of the complex one that contains $J$, and its equator is the intersection with $\Mp$, so the contraction of a restricted form is the restriction of the contracted form. If the restricted form integrates to $c$ over the Dirac spheres of its row, its contraction integrates to $\pm c$ over their equators, which are the Dirac spheres of the next row, by part (b); dividing by $c$ gives Eq.~(\ref{eq:clock}) for the forms normalized on each row. 

On row AI the restriction of $\ch_4$ is $(p_1^{\,2}-2p_2)/12$. Since $H^4(S^8)=0$, $p_1$ is exact on the eight-dimensional Dirac sphere, so $\int p_1^{\,2}=0$ and $\int p_2=\mp6$ there, and $-p_2/6$ differs from $\ch_4$ by $p_1^{\,2}/12$. The contraction of this product is an invariant form whose class, the suspension of a product, is zero [part (b)], so it vanishes (Proposition~\ref{prop:invariant}(a)); hence $(-p_2/6)^\flat=\pm\nu_7$.

\subsection{\texorpdfstring{Top-degree entries}{Top-degree entries}}
\label{sm:topdegree}
\begin{proposition}[Top-degree entries]\label{prop:topdeg}
(a) On $\SO(2)$ (BDI;\,1, $N=2$), $\cmass{e^\flat}=1/\pi$. (b) On $\rp^d$ with $d$ odd (class AI), $\cmass{e_L^\flat}=2/\Vol(S^d)$ for one occupied band among $d+1$ and $\cmass{e_L^\flat}=2d^{d/2}/\Vol(S^d)$ for one empty band, i.e.\ $3\sqrt3/\pi^2$ for $d=3$. In both cases every tangent plane attains the comass, $\int Q^*e_L^\flat$ is the degree of the map $T^d\to\rp^d$, and this degree is even for $d\ge3$ (Lemma~\ref{lem:evendeg}).
\end{proposition}
By Lemma~\ref{lem:topdeg} the comass is the absolute value of the integral divided by the volume.

\begin{itemize}
\item BDI;\,1, $N=2$. On $\SO(2)$, with $h$ the rotation by the angle $\beta$, the metric of Sec.~\ref{app:conventions} is $g=\frac1{4N}\Tr(\dd h^T\dd h)=\frac14\dd\beta^2$, so the circle has length $\pi$. By Eq.~\eqref{eq:tau} with $m=1$, $b_1=1/2\pi$ and $e^\flat=\vartheta_{12}/2\pi=\pm\dd\beta/2\pi$, which integrates to $\pm1$ over it, hence $\cmass{e^\flat}=1/\pi$.
\item AI, one occupied band among $d+1$ real bands. With $Q=1-2uu^T$ the metric is $g=|\dd u|^2$, so $\M=\rp^d$ is the unit sphere with antipodal points identified, of volume $\frac12\Vol(S^d)$. At $Q_0=1-2uu^T$ and for orthonormal $v_1,\dots,v_d\perp u$, $\vartheta(v)=-2(vu^T-uv^T)$ and $\vartheta^2(v,w)=4(wv^T-vw^T)$, and Eq.~\eqref{eq:tau} with $d=2m-1$ gives $e_L^\flat(v_1,\dots,v_d)=-(m-1)!/\pi^m=-2/\Vol(S^d)$. So $e_L^\flat$ integrates to $\pm1$ over $\rp^d$, and $\cmass{e_L^\flat}=2/\Vol(S^d)$. For one empty band, $Q=2nn^T-1$ with $n$ the empty state, and the per-state metric of the $d$ occupied bands is $g=|\dd n|^2/d$, so $\rp^d$ has radius $1/\sqrt d$ and $\cmass{e_L^\flat}=2d^{d/2}/\Vol(S^d)$, i.e.\ $3\sqrt3/\pi^2$ for $d=3$.
\end{itemize}

\subsection{\texorpdfstring{The three-forms on $\SO(4)$}{The three-forms on SO(4)}}
\label{app:proof_cartan3}
\label{app:proof_frames}
\begin{proposition}[$\nu_3$ and $e^\flat$ on $\SO(4)$]\label{prop:so4}
Let $\mathrm{vol}_L$ and $\mathrm{vol}_R$ be the unit volume forms of the two ideals of $\mathfrak{so}(4)=\mathfrak{su}(2)_L\oplus\mathfrak{su}(2)_R$ in the metric $g=\frac1{16}\Tr(\partial h^T\partial h)$. With suitable orientations,
\begin{gather*}
\nu_3=\kappa_3\,(\mathrm{vol}_L+\mathrm{vol}_R),\qquad e^\flat=\kappa_3\,(\mathrm{vol}_R-\mathrm{vol}_L),\\
\kappa_3=4/\pi^2,
\end{gather*}
both forms have comass $\kappa_3$, attained by $L_q$ and $R_q$, and their integrals are given by Eq.~(\ref{eq:wLR}) for every $h:T^3\to\SO(4)$, after multiplication by a map $O:T^3\to\SO(2)$ that does not change them.
\end{proposition}

\emph{Setup and upper bound.} On $\SO(4)$ the integer normalization is $\nu_3=-\frac1{48\pi^2}\int\Tr\vartheta^3$ with $\vartheta=h^{-1}\dd h$, half the winding of Corollary~\ref{cor:clock} in $\U(4)$, since each generator $L_q$, $R_q$ of $\pi_3(\SO(4))=\bZ^2$ has winding $2$ there. The Lie algebra $\mathfrak{so}(4)=\mathfrak{su}(2)_L\oplus\mathfrak{su}(2)_R$ is an orthogonal sum of commuting ideals, so a bi-invariant three-form is a combination of the unit volume forms $\mathrm{vol}_L$ and $\mathrm{vol}_R$ of the two ideals, since $\mathfrak{su}(2)$ and $\Lambda^2\mathfrak{su}(2)\cong\mathfrak{su}(2)$ contain no invariant vectors, so that no invariant form mixes the two ideals. The maps $L_q$ and $R_q$ of Sec.~\ref{sec:unstable_chains} are isometric embeddings of the Bloch sphere of radius $\frac12$, since $\Tr(L_v^TL_v)=4|v|^2$ and $g=\frac1{16}\Tr(\partial h^T\partial h)$, and by Eq.~(\ref{eq:wLR}) they have $\nu_3=\deg q$ and $\int h^*e^\flat=-\deg q$ for $h=L_q$, and $\nu_3=\int h^*e^\flat=\deg q$ for $h=R_q$; hence the density of $\nu_3$ is $\kappa_3(\mathrm{vol}_L+\mathrm{vol}_R)$ and that of $e^\flat$, which is bi-invariant because $\Pf$ is invariant under conjugation by $\SO(4)$, is $\kappa_3(\mathrm{vol}_R-\mathrm{vol}_L)$, with suitable orientations. A unit simple three-vector $\xi$ in $\bR^3\oplus\bR^3$ can be written, in orthonormal bases $e_i$ and $f_i$ of the two summands given by its principal angles $\theta_i$, as $\xi=\bigwedge_i(\cos\theta_ie_i+\sin\theta_if_i)$, so
\begin{equation*}
\begin{split}
|\mathrm{vol}_L(\xi)|+|\mathrm{vol}_R(\xi)|&=\prod_i|\cos\theta_i|+\prod_i|\sin\theta_i|\\
&\le|\cos\theta_1\cos\theta_2|+|\sin\theta_1\sin\theta_2|\le1 .
\end{split}
\end{equation*}
The comass of both forms is therefore $\kappa_3$, attained by $L_q$ and $R_q$.

\emph{Invariants.} For $h=L_{q_L}R_{q_R}$ the pull-back of a bi-invariant three-form on $\SO(4)$ to $S^3\times S^3$ is a combination of the volume forms of the two factors, so Eq.~(\ref{eq:wLR}) follows from the values on $L_q$ and $R_q$. At $q=1$ the tangent vectors along $i,j,k$ are $L_i,L_j,L_k$ and $-R_i,-R_j,-R_k$, with $R_a$ as in Sec.~\ref{sm:d4}. Since $L_iL_jL_k=(-R_i)(-R_j)(-R_k)=-1$ and $L_iL_kL_j=(-R_i)(-R_k)(-R_j)=1$, $\Tr\vartheta^3$ takes the value $3\Tr(XYZ)-3\Tr(XZY)=-24$ on both triples, so the density of $\nu_3$ is $+1/2\pi^2$ times the volume form of the unit $S^3$ in both cases, while Eq.~\eqref{eq:tau} gives $-1/2\pi^2$ for $L_q$ and $+1/2\pi^2$ for $R_q$. Integration over $S^3$, of volume $2\pi^2$, gives Eq.~(\ref{eq:wLR}).

\emph{Lift.} For any $h:T^3\to\SO(4)$ and $O:T^3\to\SO(2)$ the integrals of $h$ and $hO$ agree. Bi-invariant three-forms $\varphi$ on $\SO(4)$ are primitive: under the multiplication map their pull-back is $\varphi\otimes1+1\otimes\varphi$ up to an exact form, so $\int(hO)^*\varphi=\int h^*\varphi+\int O^*\varphi$ (Lemma~\ref{lem:primitive}). Since $\varphi$ restricts to zero on the circle $\SO(2)$, $O^*\varphi=0$. If $h$ does not lift to $S^3\times S^3$, its obstruction is a class in $H^1(T^3;\bZ_2)$, and a map $O$ that winds once along the cycles on which the class is nonzero removes it, since a loop that winds once in $\SO(2)$ generates $\pi_1(\SO(4))=\bZ_2$; hence Eq.~(\ref{eq:wLR}) holds for $hO$ and gives the integrals of $h$.

\emph{Real Hopf insulator.} Let $h=(u_1^c,u_2^c,u_1^v,u_2^v)$ be the oriented real frame of a four-band real insulator with two occupied bands, $hx=\bar zxw$, so that $q_L=\bar z$ and $q_R=\bar w$. With $a_z$ the $i$-component of $z\,\dd\bar z$, the Hopf invariant of Ref.~\cite{LimKimYang2023} is $\chi_z=-\frac1{4\pi^2}\int a_z\wedge\dd a_z$. The one-form $\mu=-\dd z\,\bar z$ obeys $\dd\mu=-\mu\wedge\mu$, so $\dd\mu_1=-2\mu_2\wedge\mu_3$; since $a_z=z^*\mu_1$ and $\mu_1\wedge\mu_2\wedge\mu_3=-\vol_{S^3}$, $a_z\wedge\dd a_z=2z^*\vol_{S^3}$ and $\chi_z=-\deg z=\deg q_L$. Likewise $\chi_w=\deg q_R$, and Eq.~(\ref{eq:wLR}) gives $\chi_w-\chi_z=\int h^*e^\flat$, $\chi_z+\chi_w=\nu_3$. The metric of the chiral Hamiltonian with block $h$ is $\frac1{16}\Tr(\dd h^T\dd h)=\frac1{16}\sum_{a,b}(u_a\cdot\dd u_b)^2$; the terms within the empty and within the occupied pair give $\frac18(A_c^2+A_v^2)$, with $A_c=u_2^c\cdot\dd u_1^c$ and $A_v=u_2^v\cdot\dd u_1^v$, and the terms between the pairs give $\frac18\Tr(P\,\dd P\,\dd P)=\frac14g$.

\subsection{The contracted Lagrangian form on \texorpdfstring{$\tGr_3(\bR^6)$}{Gr+(3,6;R)}}
\label{sm:eLflat}
The comass of $e_L^\flat$ on $\tGr_3(\bR^6)$ is found in three steps. First, $e_L^\flat$ is written through the curvatures $\Omega^E$ and $\Omega^\perp$ (Lemma~\ref{lem:block}). Second, the invariant five-forms on the tangent space $M_3(\bR)$ form a one-dimensional space, spanned by the Hodge dual ${\star}\Psi$ of the form $\Psi=2\pi^2p_1$ of Eq.~\eqref{eq:Psi}; hence $e_L^\flat$ is a multiple of ${\star}\Psi$, and one evaluation gives the multiple (Lemma~\ref{lem:star}). Third, ${\star}\Psi$ has the comass of $\Psi$ (Lemma~\ref{lem:hodge}), which is known (Theorem~\ref{thm:gmm}).

\emph{Setup.} On $\tGr_3(\bR^6)$ ($r=s=3$) the embedding $Q=\mathbf 1-2P$ gives at $Q_0=\mathrm{diag}(-\mathbf 1_3,\mathbf 1_3)$ the Maurer--Cartan form
\begin{equation*}
\vartheta(Y)=Q\,\dd Q(Y)=2\begin{pmatrix}0&Y^T\\-Y&0\end{pmatrix},
\end{equation*}
and $e_L^\flat$ is $\tau(e)$ of Eq.~\eqref{eq:tau} with $m=3$, $b_3=1/80\pi^3$ (Proposition~\ref{prop:tau}).

\begin{lemma}[Block formula]\label{lem:block}
For $Y_1,\dots,Y_5\in M_3(\bR)$,
\begin{equation}
\begin{aligned}
    & e_L^\flat(Y_1,\dots,Y_5)={}\frac2{15\pi^3}\sum_{(c|ab|de)}\op{sgn}(c,a,b,d,e)
\\
    &\qquad\times\big\langle Y_c\,\vecop\Omega^E(Y_a,Y_b),\ \vecop\Omega^\perp(Y_d,Y_e)\big\rangle ,
\end{aligned}
\label{eq:block}
\end{equation}
summed over the 30 choices of $c$ and of $a<b$, $d<e$ that partition $\{1,\dots,5\}\setminus\{c\}$.
\end{lemma}
\begin{proof}
For $6\times6$ antisymmetric matrices, $A$ off-diagonal and $B$, $C$ block-diagonal,
\begin{equation*}
A=\begin{pmatrix}0&R\\-R^T&0\end{pmatrix},\qquad\begin{gathered}B=\mathrm{diag}(B_1,B_2),\\ C=\mathrm{diag}(C_1,C_2),\end{gathered}
\end{equation*}
the only nonzero terms of
\begin{equation*}
\Pfpol(A,B,C)=\frac1{48}\varepsilon_{a_1\cdots a_6}A_{a_1a_2}B_{a_3a_4}C_{a_5a_6}
\end{equation*}
take one index from each block for $A$ and the remaining pairs for $B$ and $C$: if $A$ takes the indices $i$ of the first block and $j$ of the second, either $B$ takes the two other indices of the first block and $C$ those of the second, which gives $(b_1)_iR_{ij}(c_2)_j$, or the reverse, which gives $(c_1)_iR_{ij}(b_2)_j$. Each of $A$, $B$, $C$ can take its two indices in either order, a factor $8$, which gives
\begin{equation*}
\Pfpol(A,B,C)=\frac16\big(b_1^TRc_2+c_1^TRb_2\big)
\end{equation*}
with $b_i=\vecop B_i$, $c_i=\vecop C_i$. The wedge product of the one-form $\vartheta$ and two two-forms $\vartheta^2$, evaluated on five vectors, is the signed sum over these shuffles: by the wedge convention it is $\frac1{1!\,2!\,2!}\sum_{\sigma\in S_5}$, and each of the 30 shuffles $(c|ab|de)$ arises from $2\cdot2$ permutations with the same sign. Here $R=2Y_c^T$ and $\vartheta^2(Y_a,Y_b)=-4\,\mathrm{diag}(\Omega^E_{ab},\Omega^\perp_{ab})$, so
\begin{equation*}
\begin{split}&\Pfpol\big(\vartheta(Y_c),\vartheta^2(Y_a,Y_b),\vartheta^2(Y_d,Y_e)\big)\\&\quad=\frac{16}3\big(\langle Y_c\omega^E_{ab},\omega^\perp_{de}\rangle+\langle Y_c\omega^E_{de},\omega^\perp_{ab}\rangle\big)\end{split}
\end{equation*}
with $\omega=\vecop\Omega$. The two terms give equal sums over the shuffles, since $(c|ab|de)$ and $(c|de|ab)$ differ by an even permutation, and $b_3\cdot\frac{32}3=\frac2{15\pi^3}$.
\end{proof}

\begin{lemma}\label{lem:star}
$e_L^\flat=\pm\frac2{3\pi^3}\,{\star}\Psi$, with ${\star}$ the Hodge star of $(M_3(\bR),\text{Frobenius})\cong\bR^9$.
\end{lemma}
\begin{proof}
Both are invariant five-forms, and ${\star}$ maps the invariant four-forms (a one-dimensional space) isomorphically onto the invariant five-forms, so they are proportional. On an orthonormal basis $S_1,\dots,S_5$ of $\Sym_0(3)$, the orthogonal complement of $P_0$, Eq.~\eqref{eq:block} applies with $\vecop\Omega^E=\vecop\Omega^\perp=\vecop[S_a,S_b]\equiv\omega_{ab}$. Take the basis $(D_1,D_2,E_1,E_2,E_3)$ with
\begin{equation*}
\begin{gathered}
D_1=\tfrac1{\sqrt2}\,\mathrm{diag}(1,-1,0),\qquad D_2=\tfrac1{\sqrt6}\,\mathrm{diag}(1,1,-2),\\
E_k=\tfrac1{\sqrt2}\big(e_ie_j^T+e_je_i^T\big),
\end{gathered}
\end{equation*}
where $(i,j,k)$ is a cyclic permutation of $(1,2,3)$ and the $e_i$ are the unit vectors of $\bR^3$. For $D=\mathrm{diag}(d_1,d_2,d_3)$ write $\alpha(D)=(d_2-d_3,\,d_3-d_1,\,d_1-d_2)$. Then $\omega(D,E_k)=\alpha_k(D)\,e_k/\sqrt2$, $\omega(E_i,E_j)=-\frac12e_k$ and $\omega(D_1,D_2)=0$, while $De_k=d_ke_k$, $E_ie_j=e_k/\sqrt2$ and $E_ie_i=0$. Since $S_c$ is symmetric, the summand of Eq.~\eqref{eq:block} is unchanged when $(ab)$ and $(de)$ are exchanged, so the sum is twice the sum over the 15 unordered pairings. Two kinds of pairings are nonzero. For $c=D_\mu$ the pairings $\{D_\nu E_i\,|\,E_jE_k\}$, $\nu\ne\mu$, add up to
\begin{equation*}
-\frac1{2\sqrt2}\sum_i\big[(D_1)_{ii}\,\alpha_i(D_2)-(D_2)_{ii}\,\alpha_i(D_1)\big]=-\frac{\sqrt6}2 ,
\end{equation*}
and for $c=E_i$ the pairings $\{D_1E_j\,|\,D_2E_k\}$ and $\{D_1E_k\,|\,D_2E_j\}$ add up to
\begin{equation*}
-\frac1{2\sqrt2}\sum_i\big(\alpha(D_1)\times\alpha(D_2)\big)_i=-\frac{3\sqrt6}4 ,
\end{equation*}
with $\alpha(D_1)=(-1,-1,2)/\sqrt2$ and $\alpha(D_2)=(3,-3,0)/\sqrt6$. The sum over the 30 shuffles is therefore $2(-\sqrt6/2-3\sqrt6/4)=-5\sqrt6/2$, and $+5\sqrt6/2$ for the opposite orientation of the basis, so
\begin{equation*}
\begin{gathered}e_L^\flat(S_1,\dots,S_5)=\frac{\sqrt6}{3\pi^3},\\ {\star}\Psi(S_1,\dots,S_5)=\pm\Psi(P_0)=\mp\frac{\sqrt6}2.\end{gathered}
\end{equation*}

\end{proof}

\begin{theorem}[$e_L^\flat$ on $\tGr_3(\bR^6)$; calibration of $\SU(3)/\SO(3)$: Ref.~\cite{GluckMackenzieMorgan1995}]\label{thm:eLflat}
The comass of $e_L^\flat$ is $\sqrt{2/3}/\pi^3$ in the Frobenius metric and
\begin{equation}
\cmass{e_L^\flat}=\frac{9\sqrt2}{\pi^3}
\end{equation}
in the per-state metric $g=|Y|^2/3$. It is attained on $\Sym_0(3)$, the tangent space of the totally geodesic special Lagrangian Grassmannian $\SU(3)/\SO(3)\subset\tGr_3(\bR^6)$, which is therefore calibrated by $e_L^\flat/\cmass{e_L^\flat}$, and $\int_{\SU(3)/\SO(3)}e_L^\flat=\pm1$.
\end{theorem}
\begin{proof}
By Lemmas~\ref{lem:hodge} and~\ref{lem:star} and Theorem~\ref{thm:gmm}, in the Frobenius metric
\begin{equation*}
\cmass{e_L^\flat}=\frac2{3\pi^3}\sqrt{3/2}=\frac{\sqrt{2/3}}{\pi^3},
\end{equation*}
attained on $P_0^\perp=\Sym_0(3)$. 

Unit vectors of $g$ have $|Y|=\sqrt3$, and $(\sqrt3)^5\sqrt{2/3}/\pi^3=9\sqrt2/\pi^3$. 

The space $\Sym_0(3)$ is a Lie triple system, $[[\Sym_0,\Sym_0],\Sym_0]\subset\Sym_0$, so that its geodesics sweep out a totally geodesic submanifold, the orbit $\{U\bR^3:U\in\SU(3)\}\cong\SU(3)/\SO(3)$ of special Lagrangian planes in $\bC^3=\bR^6$. On it $e_L^\flat$ is $\SU(3)$-invariant and so $\pm\cmass{e_L^\flat}$ times the volume form. 

The induced metric is the normal metric of $\langle A,B\rangle=-\tr AB$ on $\mathfrak{su}(3)$, i.e.\ the restriction of this inner product to the orthogonal complement of $\so(3)$, in which $\Vol\SU(3)=16\sqrt3\,\pi^5$~\cite{Macdonald1980} and $\Vol\SO(3)=16\sqrt2\,\pi^2$ (a rotation by $\theta$ has length $\sqrt2\,\theta$, so $\SO(3)$ is a three-sphere of radius $2\sqrt2$ with antipodal points identified). Hence $\Vol(\SU(3)/\SO(3))=\sqrt{3/2}\,\pi^3$ and
\begin{equation*}
\int_{\SU(3)/\SO(3)}e_L^\flat=\pm\frac{\sqrt{2/3}}{\pi^3}\cdot\sqrt{3/2}\,\pi^3=\pm1.
\end{equation*}

\end{proof}

\section{Bands that attain the bounds}
\label{sm:models}
Table~\ref{tab:models} of the main text gives, for every entry of Table~\ref{tab:constants} with $d\le4$, a lattice model that attains the bound. The models are flattened Hamiltonians $Q(\bk)$ or chiral blocks $h(\bk)$, written with the unit vector
\begin{equation*}
\begin{gathered}n=\frac{\mathbf d}{|\mathbf d|}\in S^d,\\ \mathbf d(\bk)=\Big(\sin k_1,\dots,\sin k_d,\ M+\sum_{a=1}^d(1-\cos k_a)\Big),\end{gathered}
\end{equation*}
with $-2<M<0$, for which $n$ has degree $\pm1$ (Sec.~\ref{sec:review_dirac}); its last component is called $n_0$. The $\sigma$ are Pauli matrices, the $\Gamma$ are the five $4\times4$ matrices of Eq.~(\ref{eq:hd}) for $d=4$, and $L_q$, $R_q$ are the left and right multiplications by a quaternion on $\bR^4=\bH$ (Secs.~\ref{sec:euler_real} and~\ref{sec:unstable_chains}), with $n\cdot L=n_1L_i+n_2L_j+n_3L_k$ for $n\in S^2$ and $L_n$, $R_n$ the multiplications by the unit quaternion $n_0+n_1i+n_2j+n_3k$ for $n\in S^3$.

``Fixed bands'' are momentum-independent orbitals added to a model: occupied ($Q=-1$), empty ($Q=+1$), or a block $\mathbf 1$ added to $h$; in class D, where $\mathcal B$ is the complex conjugation, they come in pairs $\sigma_y$. They do not change the density and multiply the per-state metric by a constant. The model with fixed bands attains the comass of the larger space whenever the comass in the Frobenius metric is the same for both sizes (Lemma~\ref{lem:onepoint}), which holds in every row where fixed bands appear.

\subsection{Models that attain the bound at every momentum}
\label{sm:models_every}
Each model that attains its bound at every momentum is a composition $\iota\circ f$, where $f$ is $n$, or $(n(k_1,k_2),n(k_3,k_4))$ for the two models on $S^2\times S^2$, and $\iota$ maps the sphere or $S^2\times S^2$ into $\M$ with every tangent plane of its image attaining the comass. Where $\dd f$ has full rank, the tangent plane of the band is a tangent plane of the image, and the density and $\sdg$ both carry the factor $\lvert\det\dd f\rvert$; at a fold both vanish. The tangent planes of the image attain the comass for one of three reasons.
\begin{itemize}
\item \emph{Top degree.} The image is a whole component of the space, of dimension $d$, on which an invariant $d$-form is a constant multiple of the volume form (Lemma~\ref{lem:topdeg}): $\SO(4)/\U(2)=S^2$ (D;\,2), $\SO(2)$ and $\SO(3)$ (BDI;\,1 and 3), $\tGr_2(\bR^4)=S^2\times S^2$ ($p_1$, $r=s=2$), $S^r=\tGr_r(\bR^{r+1})$ and $S^s$ ($e$, $\bar e$), and $\rp^d$ ($e_L^\flat$). With fixed bands the image lies in a larger space, and the remark on fixed bands at the beginning of this section applies.
\item \emph{Complex submanifolds.} On a complex Grassmannian $\ch_1$ is a multiple of the K\"ahler form, so by Wirtinger's inequality $\ch_1$ attains its comass on complex planes. The image of the band of row A;\,2 in Table~\ref{tab:models}, $\frac12(1-n\cdot\sigma)$ with momentum-independent bands added, and that of row C;\,2, $r$ identical copies of it, is a Bloch sphere $\cp^1$; its tangent planes are invariant under the complex structure of the Grassmannian, i.e.\ complex planes.
\item \emph{Attaining planes.} The image is swept out from one point by symmetries of the class, so all its tangent planes are images of one, and that one is a plane named in the corresponding proof; or its tangent planes satisfy the condition for equality of that proof. The circles $e^{ik}\mathbf 1_N$ and $e^{ik}i\sigma_y\otimes\mathbf 1_{N/2}$ are tangent to the trace direction, which is dual to $\nu_1$. The $\SU(2)$ block, $\{L_q\}$ and $\{R_q\}$ attain $\nu_3$ and $e^\flat$ (Propositions~\ref{prop:nu3} and~\ref{prop:so4}). The tangent planes of the Dirac spheres $Q=n\cdot\Gamma$ are equivalent under $\Spin(5)$ to the plane $A_\mu=\tau_\mu\oplus0$ of Theorem~\ref{prop:ch2rank}, and those of the model~(\ref{eq:dirac8}) to the plane $u=(1,i,j,k)$ of Theorem~\ref{prop:hexagon_real}, on which $\lvert p_1\rvert=(12/\pi^2)\sdg$. The model of $e_L$ with $N=2$ has $\dd\alpha=0$, the condition of Proposition~\ref{prop:ci2}.
\end{itemize}

The models of Sec.~\ref{sm:models_cycles} are of the same kind, with images that are not spheres.

\subsection{Models on calibrated cycles}
\label{sm:models_cycles}
For three entries we construct the image first and then a band that covers it. In two of them $n=(\mathbf n,n_0)\in S^4$ is the Dirac vector, $\hat n=\mathbf n/|\mathbf n|$, and $\psi=\frac\pi4(1-n_0)\in[0,\frac\pi2]$. A band attains the bound at a momentum when its tangent vectors there lie in a plane that attains the comass; if they are linearly dependent, both sides vanish.

For $e_L$ with $N=4$ let $h=e^{i\psi}(1-\hat n\hat n^T)+e^{-3i\psi}\hat n\hat n^T$. It is symmetric and unitary, and it is a smooth function of $\bk$, since $e^{-4i\psi}-1$ vanishes at $n_0=\pm1$ as $|\mathbf n|^2$ does. With $P=\hat n\hat n^T$, $V=e^{i\psi/2}(1-P+e^{-2i\psi}P)$ satisfies $h=VV^T$, and $\partial P=\partial\hat n\,\hat n^T+\hat n\,\partial\hat n^T$, $P\,\partial\hat n=0$ give
\begin{equation*}
\begin{gathered}V^{-1}\partial V=(\cos2\psi-1)\big(\partial\hat n\,\hat n^T-\hat n\,\partial\hat n^T\big)\\+i\Big[\tfrac12\partial\psi\,(1-4P)-\sin2\psi\,\partial P\Big].\end{gathered}
\end{equation*}
The first term is real antisymmetric, so the bracket is $X$ [main text, Eq.~(\smref{eq:ciX})]. It lies in the traceless part of $\{ue^T+eu^T:u\in\bR^4\}$ with $e=\hat n$: $u=e$ gives $1-4P$ up to a factor, and $u=\partial\hat n\perp e$ gives $\partial P$. By Theorem~\ref{thm:ci4} this plane attains the comass of $e_L$, for every unit vector $e$.

For $p_1$ with $r=s=3$ let $A\in\SO(3)$ be the rotation $y\mapsto\hat ny\bar{\hat n}$ of the imaginary quaternions, $J=\big(\begin{smallmatrix}0&-A^T\\A&0\end{smallmatrix}\big)$, $\gamma=e^{\psi J}$ and
\begin{equation*}
Q=\gamma Q_0\gamma^{-1}=-\begin{pmatrix}\cos2\psi&\sin2\psi\,A^T\\ \sin2\psi\,A&-\cos2\psi\end{pmatrix}.
\end{equation*}
$Q$ is smooth because $\sin2\psi$ vanishes at $n_0=\pm1$ as $|\mathbf n|^2$ does, and $|\mathbf n|^2A$ is the polynomial map $y\mapsto\mathbf ny\bar{\mathbf n}$. Since $J^2=-1$, $\gamma=\cos\psi+\sin\psi\,J$, and with $a=A^T\partial A\in\so(3)$,
\begin{equation*}
\gamma^{-1}\partial\gamma=\partial\psi\,J+\tfrac12\sin2\psi\,\partial J+\sin^2\!\psi\,\mathrm{diag}(a,-AaA^T).
\end{equation*}
The last term commutes with $Q_0$. Since $\partial Q=\gamma[\gamma^{-1}\partial\gamma,Q_0]\gamma^{-1}$ and $\gamma$ is an isometry that preserves $p_1$, the tangent vectors of the band are, up to $\gamma$, the lower-left blocks $X=A\big(\partial\psi\,\mathbf 1+\tfrac12\sin2\psi\,a\big)$ of the first two terms. They lie in $A\,(\bR\mathbf 1\oplus\so(3))$, the image under $Y\mapsto AY$ of the plane of the frame $P_0$ of Eq.~\eqref{eq:P0}. $\Psi$ is invariant under $Y\mapsto AY$ (Sec.~\ref{sm:ci4}), so this plane attains the comass of Theorem~\ref{thm:gmm}.

For $p_1$ with $r\ge5$ and $s=3$ identify $\bR^8$ with $\mathfrak{su}(3)$, with the inner product $-\frac12\tr XY$, and for a line $\ell\subset\bC^3$ let the empty space $E(\ell)=\mathfrak{su}(\ell^\perp)$ be the traceless anti-Hermitian matrices that act on $\ell^\perp$ and vanish on $\ell$. The adjoint action of $\SU(3)$ is a connected group of isometries of $\tGr_3(\bR^8)$ that preserves $p_1$ and maps $E(\ell)$ to $E(u\ell)$, so it suffices to find the tangent plane at $\ell=\bC e_3$. Moving $\ell$ by $e^{tY}$ with $Y=\big(\begin{smallmatrix}0&w\\-w^\dagger&0\end{smallmatrix}\big)$, $w\in\bC^2$, moves $b\in E(\bC e_3)=\mathfrak{su}(2)$ by $[Y,b]=-\big(\begin{smallmatrix}0&bw\\w^\dagger b&0\end{smallmatrix}\big)$, which is orthogonal to $E$. Identify $\bC^2$ with $\bH$ and $\mathfrak{su}(2)$ with $\op{Im}\bH$ so that $bw$ is the quaternion product. The tangent vector, as a map from the occupied space $\bR\,\mathrm{diag}(i,i,-2i)\oplus\bH$ to $E$, is then the transpose of $b\mapsto-bw$, i.e.\ $0$ on the first summand and $x\mapsto\op{Im}(x\bar w)$ on $\bH$, up to a constant factor. Since $\op{Im}(x\bar w)=-\op{Im}(w\bar x)$ and $x\mapsto\bar x$ is in $\Or(4)$, these vectors form the plane of the frame $\frac1{\sqrt3}\op{Im}L_{e_\mu}$ of Sec.~\ref{sm:models_43} up to $\Or(4)$, with a zero column added. Adding a zero column does not change $\Phi$ (Sec.~\ref{sm:literature}), and the comass of Theorem~\ref{thm:gmm} is $\frac43$ for every $r\ge4$, so this plane attains the comass for $(r,s)=(5,3)$. The band uses $\ell(\bk)=\bC(a\otimes b+b\otimes a)\subset\mathrm{Sym}^2\bC^2=\bC^3$, with $a$ and $b$ the occupied states of $n(k_1,k_2)\cdot\sigma$ and $n(k_3,k_4)\cdot\sigma$; $\ell$ depends only on the two projectors and is smooth. For $r\ge6$ add fixed occupied bands, and for $r=3$, $s\ge5$ use $-Q$.

\subsection{Four occupied and three empty real bands}
\label{sm:models_43}
For a frame $A_1,\dots,A_4$ of $s\times r$ matrices let
\begin{equation*}
\begin{gathered}Q(\bk)=e^{G(\bk)}Q_0\,e^{-G(\bk)},\\ G=\begin{pmatrix}0&-X^T\\X&0\end{pmatrix},\qquad X(\bk)=\sum_\mu\sin k_\mu\,A_\mu,\end{gathered}
\end{equation*}
with $Q_0=\mathrm{diag}(-\mathbf 1_r,\mathbf 1_s)$. At $\bk=0$ the tangent plane of this band is spanned by the $A_\mu$. For $(r,s)=(4,3)$ the frame is $A_\mu=\frac1{\sqrt3}\op{Im}L_{e_\mu}$, the last three rows of the matrices of left multiplication by $1,i,j,k$; for $(3,4)$ use $-Q$. Row $a$ of the matrix of $L_q$ is the quaternion $\bar qe_a$, so the frame spans the plane with rows $q\,u_k$, $u=(i,j,k)$, of the proof of Theorem~\ref{prop:hexagon_real}, for which $\bar M=-\frac13\mathbf 1$ and $(K_L,K_R)=(1,-\frac19)$; by Eq.~(\ref{eq:ep1}), on a plane of unit Frobenius volume $2\pi^2p_1=\frac32(K_L+K_R)=\frac43$, the comass of Theorem~\ref{thm:gmm}. The frame $e^{G(\bk)}$ is periodic and contracts to a constant under $G\to tG$, so the invariant of this band vanishes. No band of this size does better:
\begin{proposition}[No calibrated four-folds]\label{prop:no43}
No four-dimensional submanifold of $\tGr_4(\bR^7)$ has all its tangent planes attaining the comass of $p_1$. Hence a band with $(r,s)=(4,3)$ or $(3,4)$ that satisfies $|Q^*p_1|=\cmass{p_1}\sdg$ at every momentum has $Q^*p_1=0$ at every momentum.
\end{proposition}
\begin{proof}
If $Q^*p_1\ne0$ at a momentum, then $\det g>0$ near it, and $Q$ embeds a neighborhood as a four-dimensional submanifold whose tangent planes attain the comass. The case $(3,4)$ follows from $(4,3)$ by $E\mapsto E^\perp$, an isometry that maps $p_1$ to $-p_1$ (Sec.~\ref{sm:literature}). It remains to exclude such a submanifold $\mathcal N\subset\tGr_4(\bR^7)$, which we may take connected.

Identify the occupied space with $\bH$ and the empty space with $\op{Im}\bH$, so that tangent vectors are maps $X:\bH\to\op{Im}\bH$, and let $X_q(x)=\op{Im}(qx)$ and $\Pi=\{X_q:q\in\bH\}$, the plane of the frame above. By Theorem~2 of Ref.~\cite{DadokHarvey1999} the planes that attain the comass form one orbit of $\Or(4)\times\Or(3)$, which acts on $\tGr_4(\bR^7)$ by isometries that preserve $|p_1|$; after such an isometry the tangent planes of $\mathcal N$ lie in the orbit of $\Pi$ under $K=\SO(4)\times\SO(3)$. Write the elements of $\mathfrak k=\so(4)\oplus\so(3)$ as $(\lambda,\mu,\nu)$ with $\lambda,\mu,\nu\in\op{Im}\bH$, acting on $\bH$ by $x\mapsto\lambda x+x\mu$ and on $\op{Im}\bH$ by $y\mapsto\nu y-y\nu$, and on tangent vectors by $(\rho(\lambda,\mu,\nu)X)(x)=[\nu,X(x)]-X(\lambda x+x\mu)$. Then
\begin{equation*}
\begin{gathered}
\rho(\lambda,-\nu,\nu)X_q=X_{\nu q-q\lambda},\\
\rho(0,\beta,\beta)X_q=X_{\beta q}-2T_{q,\beta},\qquad T_{q,\beta}(x)=\op{Im}(qx\beta).
\end{gathered}
\end{equation*}
So $\mathfrak h=\{\mu=-\nu\}$ preserves $\Pi$, and $\mathfrak m=\{(0,\beta,\beta)\}$ is a complement. In the Frobenius inner product, $\sum_e\bar eue=4\,\mathrm{Re}\,u$ over $e=1,i,j,k$ gives $\langle X_q,X_{q'}\rangle=3\langle q,q'\rangle$ and $\langle T_{q,\beta},X_{q'}\rangle=-\langle\beta q,q'\rangle$, so the component of $\rho(0,\beta,\beta)X_q$ orthogonal to $\Pi$ is $-2n_{q,\beta}$, with
\begin{equation*}
n_{q,\beta}(x)=\op{Im}(qx\beta)+\tfrac13\op{Im}(\beta qx).
\end{equation*}
Let $\gamma$ be a map from $\mathcal N$ to $\SO(7)$ with $\gamma(E_0)$ the point of $\mathcal N$, $E_0$ the occupied space of $Q_0$, and with $\gamma^{-1}\dd\gamma=\theta+\kappa$, where $\kappa\in\mathfrak k$ and $\theta=G(X_\phi)$ takes values in $\Pi$, $\phi$ being an $\bH$-valued coframe of $\mathcal N$. Such a map exists locally because the tangent planes lie in the $K$-orbit of $\Pi$. The Maurer--Cartan equation, split by $[\mathfrak k,\mathfrak p]\subset\mathfrak p$ and $[\mathfrak p,\mathfrak p]\subset\mathfrak k$, gives
\begin{equation*}
\dd\theta+[\kappa\wedge\theta]=0,\qquad \dd\kappa+\tfrac12[\kappa\wedge\kappa]+\tfrac12[\theta\wedge\theta]=0.
\end{equation*}
Write $\kappa=\kappa_{\mathfrak h}+(0,\beta,\beta)$ with $\beta=B(\phi)$ for a linear map $B:\bH\to\op{Im}\bH$ at each point. Since $\dd\theta=G(X_{\dd\phi})$ and $\rho(\kappa_{\mathfrak h})$ preserve $\Pi$, the component of the first equation orthogonal to $\Pi$ is
\begin{equation*}
n_{w,B(v)}=n_{v,B(w)}\qquad\text{for all }v,w\in\bH.
\end{equation*}
Let $b=B(1)$. At $v=1$ and $x=1$ this gives $\frac43B(w)=\op{Im}(wb)+\frac13\op{Im}(bw)$. Take a unit imaginary quaternion $u$ orthogonal to $b$, so that $ub=-bu$ and $B(u)=\frac12ub$, and evaluate at $v=1$, $w=u$ and $x=-u$: the left side is $\op{Im}(b)+\frac13\op{Im}(b)=\frac43b$, and the right side is $\frac12b-\frac16\,ubu=\frac13b$. Hence $b=0$, so $B=0$ and $\kappa=\kappa_{\mathfrak h}$. Then $\dd\kappa$ and $[\kappa\wedge\kappa]$ lie in $\mathfrak h$, and by the second equation so does $[\theta\wedge\theta]$, i.e.\ $[G(X_v),G(X_w)]\in\mathfrak h$ for all $v,w\in\bH$. But $[G(X_1),G(X_i)]=(\lambda,\mu,\nu)=(-\frac32i,\frac12i,i)$, which has $\mu\ne-\nu$.
\end{proof}
For $(r,s)=(5,3)$ the complement of $\mathfrak h$ is larger and the same equations have solutions; the band of Sec.~\ref{sm:models_cycles} on $\cp^2$ is one.

\subsection{Integrated bounds and even invariants}
\label{sm:models_integrated}
The integrated bound is attained only where the density has one sign: the one-dimensional winding models do so, e.g.\ $h=e^{ik}\mathbf 1_N$ has $\Vol_g=\pi=(\pi/N)|\nu_1|$, while the lattice Dirac models have folds. The class-D model has Chern number $\pm2$, and the model on $S^2\times S^2$ has Pontryagin number $\pm2$. These are the smallest nonzero values. For some entries the integer of Table~\ref{tab:constants} is always even, so a band with a nonzero invariant has at least twice the quantum volume $1/\cmass\varphi$, and a model with invariant $\pm1$ cannot exist.
\begin{proposition}[Even invariants]\label{prop:even}
For a periodic Bloch map $Q:T^d\to\M$ the following integers are even: the Chern number in class D; the winding number $\nu_1$ in class DIII; $\int p_1$ on row AI; $\chi=\int e$ for $s=1$, and for $s\le3$ in four dimensions; $\int\bar e$ for $r=1$, and for $r\le3$ in four dimensions; $\int e_L^\flat$ for one occupied or one empty band and $d\ge3$; and $\int h^*\nu_3$ on $\SO(3)$. The evenness of $\int p_1$ holds also when $Q$ is periodic only up to a constant rotation (Sec.~\ref{sm:orbital_physical}).
\end{proposition}
\begin{proof}
In class D, let $\M=\SO(2N)/\U(N)$, on which $E=\SO(2N)\times_{\U(N)}\bC^N$. For $N=1$, $\M$ is a point. For $N\ge2$, the exact homotopy sequence of the fibration $\U(N)\to\SO(2N)\to\M$ reads
\begin{equation*}
\begin{gathered}0=\pi_2(\SO(2N))\to\pi_2(\M)\xrightarrow{\ \partial\ }\pi_1(\U(N))\\ \to\pi_1(\SO(2N))\to\pi_1(\M)\to\pi_0(\U(N))=0 .\end{gathered}
\end{equation*}
Here $\pi_1(\U(N))=\bZ$, by the winding of the determinant, and $\pi_1(\SO(2N))=\bZ_2$. The loop $\mathrm{diag}(e^{i\theta},1,\dots,1)$ is the rotation of one plane by $\theta$, which generates $\pi_1(\SO(2N))$, so the middle map is the reduction modulo two. Hence $\pi_1(\M)=0$, and $\partial$ maps $\pi_2(\M)$ onto $2\bZ$. For $f:S^2\to\M$ the bundle $f^*E$ is glued along the equator by the loop $\partial[f]$, and its Chern number is the winding of $\det\partial[f]$, which is even. Since $\M$ is simply connected, every class in $H_2(\M;\bZ)$ is the image of a sphere (Hurewicz), so the Chern number $\langle c_1(E),Q_*[T^2]\rangle$ of every band is even.

In class DIII, $\det h=(\Pf h)^2$, so the winding of $\det h$ is twice that of $\Pf h$.

Reduced mod 2, the Euler class is the top Stiefel--Whitney class and $p_1$ is $w_2^2$~\cite{MilnorStasheff1974}. Since $E\oplus E^\perp$ is trivial, $w(E)\,w(E^\perp)=1$~\cite{MilnorStasheff1974}, and for $s\le3$ with $w_1=0$ this gives $w_4(E)=w_2(E^\perp)^2$. On $T^4$ the square of every class in $H^2(T^4;\bZ_2)$ vanishes, because $H^*(T^4;\bZ_2)$ is the exterior algebra on classes of degree one (Lemma~\ref{lem:evendeg}). Hence $\int p_1$ and $\chi$ are even.%

For $e$ with $s=1$, $\chi=2\deg n$ (main text, Sec.~\ref{sec:euler_real}). The same arguments apply to $\bar e$ with $r$ and $s$ exchanged.

For $e_L^\flat$ and for $\nu_3$ on $\SO(3)\cong\rp^3$, the integral is the degree of a map $T^d\to\rp^d$, which is even for $d\ge3$ (Lemma~\ref{lem:evendeg}).
\end{proof}

\end{document}